\documentclass[%
 reprint,
superscriptaddress,
nofootinbib,
nobibnotes,
 amsmath,amssymb,
 aps,
pre
]{revtex4-2}
\usepackage{graphicx}
\usepackage[all,cmtip]{xy}
\usepackage{float}
\usepackage{wrapfig}
\usepackage{enumitem}
\usepackage{amsmath,stackengine}
\usepackage{amssymb}
\usepackage{marginnote}
\usepackage{comment}
\usepackage[dvipsnames]{xcolor}
\usepackage{url}
\usepackage{esint}
\usepackage{multirow}
\usepackage{comment}
\usepackage{tikz}
\usetikzlibrary{arrows.meta}

\usepackage{listings}
\usepackage{xcolor}
\usepackage{siunitx}
\usepackage{pgfplots}
\usepackage{subcaption}

\pgfplotsset{compat=1.9, , every axis/.append style={font=\footnotesize}}
\usepgfplotslibrary{external}
\usepackage{xspace}
\usepackage{tensor}
\usepackage{physics}
\usepackage[margin=1in]{geometry}
\usepackage{amsmath,amssymb,amsthm}
\usepackage{booktabs}
\usepackage{array}

\definecolor{codegray}{rgb}{0.5,0.5,0.5}
\definecolor{codered}{rgb}{0.75,0,0}
\definecolor{backcolour}{rgb}{0.95,0.95,0.92}
\lstdefinestyle{mystyle}{
    backgroundcolor=\color{backcolour},
    keywordstyle=\color{blue},
    numberstyle=\tiny\color{codegray},
    stringstyle=\color{codered},
    basicstyle=\ttfamily\footnotesize,
    breakatwhitespace=false,         
    captionpos=b,                    
    keepspaces=true,                 
    numbers=left,                    
    numbersep=5pt,                  
    showspaces=false,                
    showstringspaces=false,
    showtabs=false,                  
    tabsize=2
}
\providecommand{\texorpdfstring}[2]{#1}

\newcommand{\C}{\mathcal{C}}

\newcommand{\Z}{\mathbb{Z}}

\newcommand{\HH}{\mathbb{H}}
\newcommand{\ZZ}{\mathbb{Z}}
\newcommand{\Sp}{\mathrm{Sp}}
\newcommand{\SU}{\mathrm{SU}}

\newcommand{\SO}{\mathrm{SO}}
\newcommand{\Dic}{\mathrm{Dic}}
\newcommand{\ab}{\mathrm{ab}}
\newcommand{\Cl}[1]{\mathcal{C}_{#1}}

\newcommand{\Conj}{\mathrm{Conj}}
\theoremstyle{remark}

\newcommand{\IP}[1]{{\color{blue}Ishaan:~#1}}

\begin{document}
\title{Topological defects in altermagnets in three dimensions}
\author{Ishaan U. Patel}\email{iup20@cam.ac.uk}
\affiliation{Department of Physics, University of Virginia, Charlottesville, Virginia 22904-4714, USA}\affiliation{Cavendish Laboratory, Department of Physics, University of Cambridge, Cambridge CB3 0HE, United Kingdom}
\author{Jeffrey C. Y. Teo}\email{ct5wa@virginia.edu}
\affiliation{Department of Physics, University of Virginia, Charlottesville, Virginia 22904-4714, USA}

\date{\today}

\begin{abstract}
We classify topological defects in the classical Landau theory of continuous nematic altermagnets in three dimensions. The unconventional magnetic order preserves spatial translation and inversion but breaks rotation and time-reversal symmetries. It has vanishing net spin magnetization in the perturbative limit. We focus on the (spin 1) triplet, (spin 2) quadrupolar, and (spin 3) octupolar phases of altermagnets, where the order parameter minimally couples the electron's spin and momentum. We present all ordered phases and their corresponding rotational stabilizer subgroups. We completely classify all spatial topological defects, where the spatial modulations of the altermagnetic order parameter cannot be continuously removed. This includes domain walls, vortices, monopoles, as well as the topological textures of periodic flux cycles, skyrmions and hopfions. We analytically and numerically address the energetic stability and favorability of some of these defects and textures. In particular, we derive stable solutions of confined vortices of spin current in quadrupolar and octupolar altermagnets. By allowing specific topological terms in the Landau energy, we predict the appearance of periodic skyrmion and hopfion lattices.

\end{abstract}

\maketitle

\tableofcontents

\section{Introduction}

Altermagnetism refers to a broad class of magnetically ordered states that cannot be described as either ferromagnetic or antiferromagnetic~\cite{vsmejkal2022beyond,vsmejkal2022emerging}. What distinguishes these states is the type of crystalline symmetry that, combined with time reversal $\mathcal{T}$, leaves the spin configuration unchanged. In a ferromagnet no such symmetry exists, and the material acquires a net magnetization. In a collinear antiferromagnet, a lattice translation or inversion undoes the spin flip, and the bands remain spin degenerate. In an altermagnet, neither a translation nor inversion can undo the spin flip, but a rotation or a reflection can~\cite{vsmejkal2022beyond,fernandes2024topological}. The result is a compensated magnet whose bands are nonetheless spin split, with a $d$-, $g$- or $i$-wave pattern that alternates in sign across the Brillouin zone in the absence of spin--orbit coupling (SOC). This splitting has now been observed directly in MnTe~\cite{krempasky2024altermagnetic} and resolved in the bulk of CrSb~\cite{long20263d}. To illustrate the distinction, consider the low-energy single-body potential
\begin{equation}
U_A(\mathbf{p})=\frac{1}{2m'}\,n_{ijk}\,p^ip^j\sigma^k,
\end{equation}\label{eq:d-wave altermagnetic potential example}
which is the leading momentum-dependent spin splitting about the $\Gamma$ point~\cite{roig2024minimal,rao2024tunable,fernandes2024topological}. When $n_{ijk}=\delta_{ij}m_k$, the splitting $p^2\,\mathbf{m}\cdot\boldsymbol{\sigma}$ has the same sign everywhere on the Fermi surface, and no rotation can compensate the sign change of $\mathbf{m}$ under $\mathcal{T}$; this is a ferromagnet. When instead $n_{ijk}=d_{ij}m_k$ with $d_{ij}$ traceless, for example $(p_x^2-p_y^2)\sigma^z$, the splitting changes sign under a fourfold rotation, which therefore undoes time reversal; this is a $d$-wave altermagnet, and it requires no SOC. A collinear antiferromagnet produces no such term. Within this description, $g$- and $i$-wave altermagnets appear only at $4th$ and $6th$ order in momentum respectively.

A spin splitting that alternates in sign around the Fermi surface was in fact studied well before the term altermagnetism, as a Pomeranchuk instability~\cite{pomeranchuk1959stability} of a Fermi liquid in a spin-triplet channel with orbital angular momentum $l>0$. Wu and Zhang showed that such an instability generates an effective SOC from interactions alone, by analogy with the A and B phases of superfluid $^3$He~\cite{wu2004dynamic}. Wu, Sun, Fradkin and Zhang then studied these states, termed unconventional magnets, for general $l$~\cite{wu2007fermi}. The unconventional magnetism order parameter is defined as a spin multipole on the Fermi surface, $n^{\mu b}=\langle\psi^\dagger\sigma^\mu g_{l,b}(\hat{\mathbf{k}})\psi\rangle$, where $g_{l,b}$ are the $l$-th partial-wave form factors. The mean-field theory decomposition of the Fermi-liquid in this order paramater realizes the single particle term Eq.~\eqref{eq:d-wave altermagnetic potential example} \cite{wu2007fermi}. 
In the same work, the residual symmetries of these phases were found to combine spin and lattice rotations by different angles, i.e., what are now called spin-group symmetries, and the Goldstone modes and topological defects were classified.
The collinear $d$-wave $\alpha$ phase, also called the nematic-spin-nematic phase~\cite{oganesyan2001quantum,fradkin2010nematic}, has the same symmetry as a $d$-wave altermagnet, and the two are adiabatically connected~\cite{jungwirth2024altermagnets,qian2025fragile,yuan2026unconventional}. More recently, Yuan, Pan and Wu included explicit SOC, in which case the quadratic Ginzburg--Landau coefficients depend on the total angular momentum $J$~\cite{yuan2026unconventional}. They considered the $p$-wave channel in three dimensions, finding gyrotropic, Rashba and Dresselhaus-type phases, and the $d$-wave channel in two dimensions, which splits into components with $J_z=\pm1,\pm2,\pm3$; in both cases they classified the topological defects of the resulting phases.

Altermagnets can also be described in terms of magnetic multipoles. A magnetization with angular momentum $l$ carries a magnetic multipole of rank $l+1$, so that a $d$-wave altermagnet is characterized by a magnetic octupole rather than by the magnetic dipole of a ferromagnet~\cite{fernandes2024topological,bhowal2024ferroically,mcclarty2024landau}. The rank-3, time-reversal-odd octupole tensor further decomposes into a totally symmetric octupole, a magnetic toroidal quadrupole, and two magnetic dipoles, one of which is the anisotropic magnetic dipole~\cite{urru2022magnetic,sato2026quantum,hayami2021essential,hayami2022spin}. This suggests interpreting $n_{ijk}(\mathbf{r})$ as a coarse-grained magnetic-octupole density.

Such a spatially varying altermagnetic order has received little attention. Altermagnetic domain walls are predicted to carry a gradient of magnetization~\cite{gomonay2024structure}, spin-splitter torques make the current-driven motion of textures anisotropic~\cite{vakili2025spin}, and domains have been imaged in MnTe~\cite{amin2024nanoscale}. However, all of these works consider a collinear N\'eel vector. Topological defects of unconventional magnets were classified without SOC in Ref.~\onlinecite{wu2007fermi}, and with SOC for the three-dimensional $p$-wave and two-dimensional $d$-wave channels in Ref.~\onlinecite{yuan2026unconventional}. Similar order-parameter spaces also appear in biaxial and octupolar liquid crystals~\cite{Mermin79,gaeta2023review} and in superfluid $^3$He~\cite{volovik_mineev_1977}. To our knowledge, the three-dimensional $d$-wave channel with SOC, i.e., the case relevant to altermagnets, has not been treated.

\subsection{Summary of results}
\begin{figure*}
    \centering
    \includegraphics[width=\linewidth]{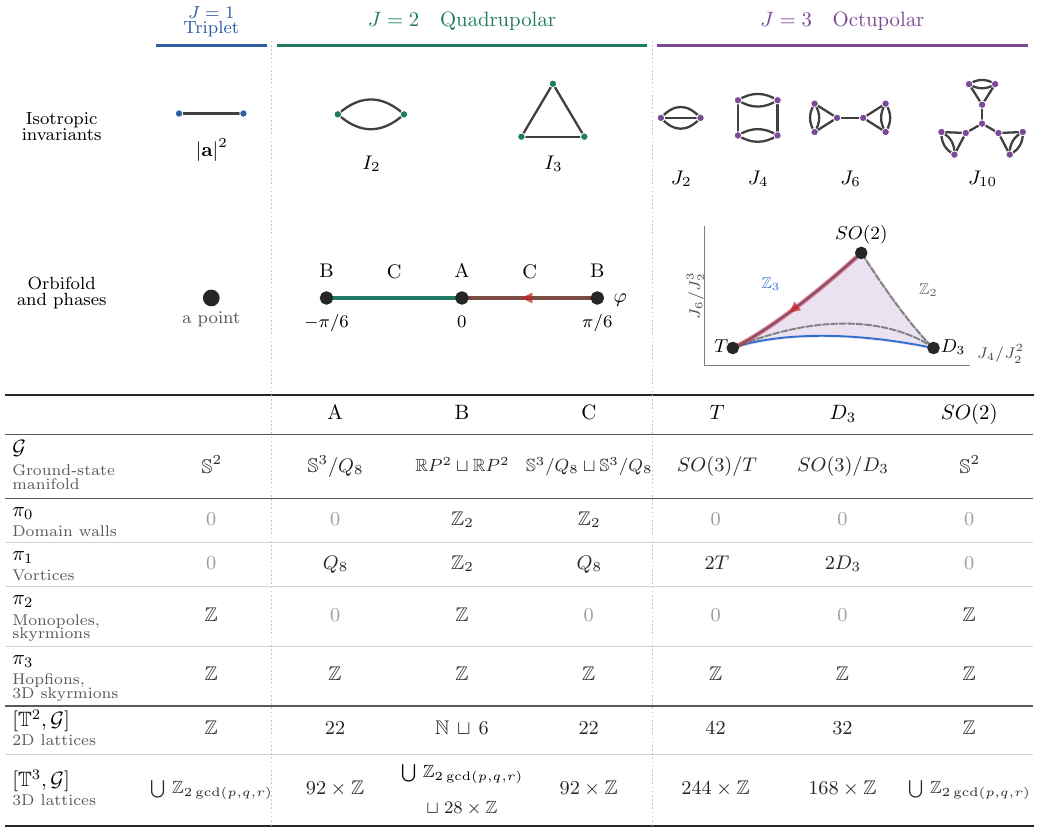}
    \caption{Summary of the three altermagnetic sectors, $J=1,2,3$. Top: isotropic invariants, drawn as contraction diagrams, where each vertex is a copy of the order parameter and each line is a summed index. Middle: the orbifold $\mathbb{S}^{2J}/SO(3)$ with the ordered phases marked; for $J=3$ it is projected onto $(J_4/J_2^2,\,J_6/J_2^3)$. The red arrows follow the order parameter of a fundamental vortex from its core to the far field. Bottom: the ground-state manifold $\mathcal{G}$ of each phase, its homotopy groups, and the free homotopy classes of maps from $\mathbb{T}^2$ and $\mathbb{T}^3$. An integer counts the number of flux configurations up to conjugation, $\times\,\mathbb{Z}$ is the 3D skyrmion number per unit cell, and $\mathbb{Z}_{2\gcd(p,q,r)}$ is the Pontryagin invariant at fixed 2D skyrmion numbers $(p,q,r)$.}
    \label{fig:outline}
\end{figure*}

We now highlight our results. By considering the $SO(3)$ decomposition of the unconventional magnetism order parameter $n_{ijk}$ in three dimensions, we classify all of the possible Landau theories and topological defects in each $SO(3)$/total angular momentum sector. Within each sector, we analyze the finite temperature phase transitions arising in $6th$ order Landau theories and find explicit solutions to topologically protected order parameter textures realized within these Landau theories. In addition to studying the topology of the order-parameter textures in real-space, we analyze the topology of the resultant spin-textures on a sphere in momentum space, which show that the bands are topologically trivial yet have non-trivial phase space topology. The collection of order parameter spaces, orbifolds, and topological defects considered in this paper are summarized in Fig.~\ref{fig:outline}. We give a more detailed summary of the paper below.
\bigbreak

Our model \eqref{eq: altermagnetic potential} is the the generic Hamiltonian in three-dimensions that is linear in spin and quadratic in momentum. The model breaks time-reversal symmetry and is inversion symmetric. The first part of this article describes the $SO(3)$ decomposition \eqref{eq:nijkdecomposition} of $n_{ijk}$ into its total angular momentum sectors and includes the projection formula \eqref{eq:Vproj}, onto each irreducible sector as well as the polynomial representation Eq.~\eqref{eq:pol tens formula} of the order parameter in the octupolar sector. This discussion is followed by the spin textures (Figs.~\ref{fig:triplet spin texture},\ref{fig: quintet spin textures}, and \ref{fig: septet spin textures}) of each irreducible sector, where in the perturbative limit, we find that the spin-textures on the Fermi-sphere for the quintet order parameter define tangent vector fields to the Fermi-sphere and the 
septet spin textures are geometrically related to their stabilizer subgroup. In this same limit, we compute the magnetization of order parameters from which we define the ferromagnetic triplet sector \eqref{eq:ferrovector} and the altermagnetic triplet \eqref{eq:altermagnetvector}, quadrupolar \eqref{quintet}, and octupolar \eqref{eq: spin3 proj} sectors where the magnetization is vanishing and non-vanishing respectively.
\bigbreak
We begin our study of the topological defects in the familiar setting of a vector order parameter $\mathbf{a}(\mathbf{r})$ with a quartic Landau theory (Eq.~\eqref{eq:tripletenergies}). Isolated topological defects in this case are classified by the degree of $\mathbf{a}(\mathbf{r})$ Eq.~\eqref{eq: triplet degree}. For order parameter textures on a contractible 2D region $\Omega$ in real space that are constant on the boundary,  Eq.~\eqref{eq: triplet degree} counts the number of Skyrmions in $\Omega$. If $\Omega$ is instead a sphere in real space,  Eq~.\eqref{eq: triplet degree} counts the number of monopoles enclosed by $\Omega$. 3D textures in the order paramater, i.e where $\Omega$ is a solid ball with the order paramater being constant on the boundary, are classified by Eq.~\eqref{eq: Hopf invariant} and known as Hopfions. A 2D periodic lattice of defects is again topologically classified by the degree and describes a lattice of Skyrmions; however, the analogous 3D periodic lattice of defects is instead classified by the Pontrayagin number (Eq.~\eqref{eq:Pontryagin}). This invariant matches the Hopf number and gives a Hopfion lattice only when there are no Skyrmions on the boundary $\partial \mathbb{T}^3$ of the $3$D unit cell.Otherwise, where there are Skyrmions on $\partial \mathbb{T}^3$, we obtain a Hopf-Skyrmion lattice. We provide variational solutions that are lower in energy than the spatially uniform state to all of the isolated and periodic $2$D and $3$D defects discussed above except for the Hopf-Skyrmion lattice
\bigbreak
Within the quadrupolar sector, we define the quadrupolar isotropic invariants Eq.~\eqref{eq:quintet isotropic invariants}. Any Landau theory near the phase transition can be expressed as a polynomial of these invariants. We consider the 6th order Landau theory  (Eq.~\eqref{eq:quintetenergies})which realize two quadrapolar altermagnetic phases denoted by the $A$ and $B$ phases. Along the critical line between these phases, we introduce an additional $6th$ order term which separates these phases by a first order phase transition (Figs.\ref{fig: Discontinuous phase transition} and \ref{fig:ABCPhases}). The addition of this $6th$ order term realizes an additional phase between the $A$ and $B$ phase, which we denote the $C$ phase. The ground state manifolds/order parameter spaces of the $A,B,$ and $C$ phases are $\mathbb{S}^3/Q_8,\mathbb{R}P^2\cup \mathbb{R}P^2,$ and $\mathbb{S}^3/Q_8\cup \mathbb{S}^3/Q_8$ respectively. The homotopy groups of these manifolds are listed in Table~\ref{tab:spin2homotopy}. The $B$ and $C$ phases host domain walls, which we show for the $B$ phase in Fig.~\eqref{fig:domainwallplot}. All higher other topological defects are identical between the $A$ and $C$ phases. The $A$ and $B$ phases exhibit quaternionic and $\mathbb{Z}_2$ vortices respectively. The un-pointed classification of the vorticies are given Appendix \ref{app: Group thy}. We analytically describe (Eq.~\eqref{eq:quintet vortex split}) numerically find that the lowest energy solution for a $\pi-$ vortex about the $z-$axis in the $A$ phase splits into two $\pi$ vorticies about the $x$ and $y$ axis respectively where the order parameter doesn't vanish at the core, but instead transitions to the $B$ phase (Fig.~\ref{fig:pivortexsplit}).

The $B$ phase exhibits two-dimensional topological textures, whose un-pointed classification is given by $\mathbb{N}$ for both isolated and periodic textures (Eqs.~\eqref{freeS2RP2} and~\eqref{T2RP20}), whose energetics may be mapped explictly back onto the triplet case (Eqs.~\eqref{eq:quintet to triplet derivs}, and \eqref{eq:quintet to triplet anisotropy}). However, the $A$ phase doesn't host such textures as $\pi_2(\mathbb{S}^3)=0$. Even in this case, there is still topological data encoded in maps $N:\mathbb{T}^2\rightarrow\mathbb{S}^3/Q_8$ resulting from 1D topological textures on the 1-skeleton $(\mathbb{T}^2)^{(1)}\cong \mathbb{S}^1\vee\mathbb{S}$, classified by Eq.~\eqref{T2S3}, that are distinct from the quaternionic vorticies described above. Such 1D textures arise from maps from $\mathbb{T}^2$, and hence we refer to such textures as $2D$ periodic fluxes or $2D$ flux configurations. The $B$ phase also hosts $2D$ flux configurations (Eq.~\eqref{T2RP21}). The flux configurations are in the $B$ phase are qualitatively different than those in the $A$ phase as $\pi_2(\mathbb{R}P^2)\neq0$ allows for topologically non-trivial twists in the 2-cell. The $A$ and $B$ phases host isolated (and periodic) 3D topological textures such as isolated (lattices of) $3D$ Skyrmions (Eq.~\eqref{eq:quintet degree}) and Hopfions (Eq.~\eqref{eq: Hopf invariant}) respectively. The $A$ phase hosts $3D$ flux configurations (\eqref{eq:S3/Q8 3D flux configs}) that arise from nontrivial topology on the 1-skeleton $(\mathbb{T}^3)^{(1)}$ that can exist simultaneously with any 3D Skyrmion lattice. The periodic textures in the $B$ phase are exceptionally rich (Eq.~\eqref{T3RP21}) and arise from the combination of Hopf-Skyrmion lattices with 3D flux configurations.
\bigbreak
Landau theories in the octupolar sector may be written as polynomials in the octupolar isotropic invariants (Eq.~\eqref{eq:septet isotropic invariants}). The minima of a 6th order Landau theory realize the phases with the highest symmetry stabilizers: the $T$, $D_3$, and $SO(2)$ phases, which have $T, D_3$, and $SO(2)$ stabilizer respectively as seen in Fig.~\ref{fig: S6 mod SO(3) projection}. As in the quadrupolar case the $T,D_3,$ and $SO(2)$ phases may be separated by first order transitions by adding additional (8th order) terms to the Landau free energy along the critical lines between the phases(Fig.~\ref{fig:septet 6th order Landau phase diagram}). The addition of this terms realizes the $\mathbb{Z}_2$ phase between the $SO(2)$ and $D_3$ phases and the $T$ and $D_3$ phases as well as the $\mathbb{Z}_3$ phase between the $SO(2)$ and $T$ phases  and the $T$ and $D_3$ phase. (Figs.~\ref{fig: S6 mod SO(3) projection} and \ref{fig:outline}). The homotopy groups of the phases with nontrivial $SO(3)$ stabilizer are listed in Table~\ref{tab:spin3homotopy}. The $T$ and $D_3$ phases exhibit vorticies that don't vanish at the vortex core and instead continuously transition into the $SO(2)$ phase. We predict (Eq.~\eqref{eq:septet vortex split}) numerically find that the $\pi-$vortex along the $z$ axis in the $T$-phase splits into two $2\pi/3$ vorticies along the $(111)$ and $(\overline{1}\overline{1}1)$ axes (Fig.~\ref{fig:septet split pi-vortex}), showing that the $2\pi/3$ vorticies (Fig.~\ref{fig:2pi3vortex}) are fundamental in the $T$ phase. 

The 2D and 3D topological textures exhibited by the octupolar order parameters are similar to the quadrupolar case. The $SO(2)$ phase exhibits the same isolated and periodic textures as the $A$ phase above with the caveat that since $\pi_1(\mathbb{S}^2)=0$ there are no $2D$ or $3D$ flux configurations. The remaining $T,D_3,\mathbb{Z}_2$ and $\mathbb{Z}_3$ have ground state manifolds $SO(3)/D$ with $D$ discrete. The collection of topological textures realized in these phases are analogous to those realized in the quadrupolar $B$ phase and are discussed in detail in sections \ref{sec:septet monopoles} and \ref{sec:septet hopfions}.

\section{Altermagnetic potential}

We study the minimum nonlinear coupling between electron momentum $p^i$ and spin $\sigma^i$ that is described by the single-body semiclassical altermagnetic potential for a spin-$1/2$ electron \cite{roig2024minimal, rao2024tunable,fernandes2024topological}
\begin{equation}\label{eq: altermagnetic potential}
    U_{A}(\mathbf{r},\mathbf{p}) = \frac{1}{2m'}n_{ijk}(\mathbf{r})p^{i}p^{j}\sigma^k.
\end{equation}
Here $i,j,k=1,2,3=x,y,z$ are the spatial coordinate indices, $\sigma^i$ are the Pauli spin matrices, and $m'$ is some non-universal mass parameter so that the real altermagnet order parameter $n_{ijk}$ is dimensionless. The potential break time-reversal symmetry, but unlike an anti-ferromagnet, it preserves inversion. In later sections on topological defects, we consider slow spatial modulations $n_{ijk}({\bf r})$ with $|\nabla n_{ijk}(\mathbf{r})|\ll1/L$, where $L$ is a macroscopic length scale of the system. Below a critical temperature $T_c$, the order paramater $n_{ijk}$ is nonzero and above $T_c$ the electronic material is taken to be $SO(3)$ rotation and time-reversal ($\mathcal{T}$) symmetric in low-energy. The altermagnet tensor $n_{ijk}$ is symmetric under the exchange of the first two indices, $n_{ijk}=n_{jik}$, and therefore $n_{ijk}\in\mathbb{R}^{18}$ has 18 real linearly independent order components.

The $SO(3)$ and $\mathcal{T}$ transformations of $n_{ijk}$ are 
\begin{align}\label{eq:transformation laws}
    \begin{split}
    n_{ijk}&\xrightarrow{R}
    (R\cdot n)_{ijk}
    =
    R^{i'}_{i}
    R^{j'}_j
    R^{k'}_k
    n_{i'j'k'} \\
    n_{ijk}&\xrightarrow{\mathcal{T}}
    -n_{ijk},
    \end{split}
\end{align} where $R$ is a three-dimensional rotation in $SO(3)$. 
Aside from a ferromagnetic sector that we describe below, the order parameters $n_{ijk}$ describe non-collinear altermagnetic ordering in a material with non-vanishing spin-orbit coupling~\cite{yuan2026unconventional,cheong2024altermagnetism,sandratskii2026spin}.
In this paper, we focus on the topologically non-trivial spatial modulations of the order parameter $n_{ijk}(\mathbf{r})$ in altermagnets. 

To classify the topological defects governed by the symmetries Eq.~\eqref{eq:transformation laws}
we first decompose the order parameter $n_{ijk}$ into its $SO(3)$ irreducible components~{\cite{urru2022magnetic,sato2026quantum}}
\begin{equation}\begin{split}
    \mathbb{R}^{18}&=\left\{n_{ijk}:n_{ijk}=n_{jik}\in\mathbb{R}\right\}\\&=[1]\oplus[1]\oplus[2]\oplus[3],\\
    n_{ijk}&=n^M_{ijk}+n^{M'}_{ijk}+n^{MQ}_{ijk}+n^{MO}_{ijk,}
\end{split}\label{eq:nijkdecomposition}\end{equation}
where $j$ is the spin of the irreducible representation space $[j]$. Each component is individually closed under time-reversal symmetry $\mathcal{T}$ in \eqref{eq:transformation laws}. It is worth noting that the irreducible representation decomposition of $\mathbb{R}^{18}$ under a discrete point group may not factor through the $SO(3)$ ones in \eqref{eq:nijkdecomposition}~\cite{fernandes2024topological}.

Order parameters $n^M$ in the first triplet sector $[1]$ can be expressed using a ferromagnetic vector ${\bf f}=(f_1,f_2,f_3)$ 
\begin{align}n^{M}_{ijk} =\delta_{ij}f_k &, \quad f_k = \frac{1}{3}\mathrm{Tr}_k(n),\label{eq:ferrovector}\end{align} where $\mathrm{Tr}_k(n)=\sum_{i=1}^3n_{iik}$ traces out the first two indices of the 3-tensor. Eq.~\eqref{eq:ferrovector} projects $\mathbb{R}^{18}$ onto the first triplet sector [1] and determines the ferromagnetic component $n^M_{ijk}$ for any $n_{ijk}$. Order parameters $n^{M'}$ in the second triplet sector $[1]$ in \eqref{eq:nijkdecomposition} can be expressed using an altermagnetic vector~${\bf a}=(a_1,a_2,a_3)$ 
\begin{align}\begin{split}&n^{M'}_{ijk}=a_{(i}\delta_{j)k}-\frac{1}{3}\delta_{ij}a_k  \\&  a_k  = \frac{9}{10}\left(\mathrm {Tr}_k(n_{(ijk)})-\frac{5}{3}f_k\right)\end{split}\label{eq:altermagnetvector}\end{align} where $\alpha_{(ij)k}=(\alpha_{ijk}+\alpha_{jik})/2$ and $\alpha_{(ijk)}=(\alpha_{ijk}+\alpha_{jki}+\alpha_{kij})/3$ are symmetrized combinations.  
 $n^{M'}$, along with all the other altermagnetic sectors below, have vanishing trace $\mathrm{Tr}_k(n^{M'})=0$. Eq.~\eqref{eq:altermagnetvector} projects $\mathbb{R}^{18}$ onto the second triplet sector [1] and determines the altermagnetic vector component $n^{M'}_{ijk}$ for any $n_{ijk}$.

The first order parameter $n^M_{ijk}$, which is uniquely specified by the vector $\bf{f}$, gives rise to a Zeeman-like potential from \eqref{eq: altermagnetic potential} which causes the spins to align with $-\bf{f}$. Thus, we refer to $n^{M}_{ijk}$ as ferromagnetic order parameters. The order parameter $n^{M'}_{ijk}$, which is uniquely specified by $\bf{a}$, gives rise to the momentum space analog of the anisotropic magnetic dipole moment (AMD)~\cite{hayami2021essential}. In particular, 
$\bf{a}$ is a pseudeo-vector that is odd under $\mathcal{T}$. Combining a perturbative potential \eqref{eq: altermagnetic potential} with an isotropic metallic band $H_0=p^2/2m$, the resulting spin texture on one of the split Fermi surfaces in momentum space is shown in Fig.~(\ref{fig:triplet spin texture}) below. 

\begin{figure}[H]
    \centering
    \includegraphics[width=0.3\textwidth]{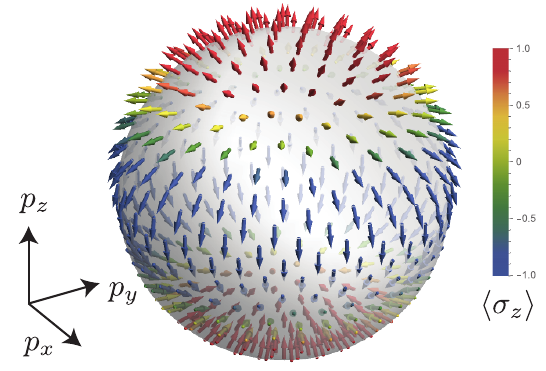}
    \caption{Spin texture $\langle\vec{\boldsymbol\sigma}\rangle_{\bf p}$ on the inner Fermi surface of an isotropic metallic band under a perturbative altermagnetic potential \eqref{eq: altermagnetic potential} with respect to the anisotropic magnetic dipole order parameter $n^{M'}_{ijk}$ in \eqref{eq:altermagnetvector} and altermagnetic vector ${\bf a}=(0,0,1)$. 
    }\label{fig:triplet spin texture}
\end{figure}

The altermagnetic potential \eqref{eq: altermagnetic potential} is a small perturbation to the isotropic metallic band $H_0=p^2/2m$ with Fermi energy $\varepsilon_f=|{\bf p}_f|^2/2m$ if $m\ll m'$ and $\sum_{k=1}^3(p_f^ip_f^jn_{ijk})^2\lesssim|{\bf p}_f|^4$. In this case, the spherical Fermi surface at $\varepsilon_f$ splits into an inner and outer Fermi surfaces with the perturbed Fermi momentum $\left(1\pm\delta\right){\bf p_f}$, where $\delta\approx\frac{m}{2m'|{\bf p}_f|^2}\sqrt{\sum_{k=1}^3(p_f^ip_f^jn_{ijk})^2}$ up to linear order in $m/m'$. Figure~\ref{fig:triplet spin texture} plots the spin expectation value \begin{align}\langle\sigma_k\rangle_{\bf p}=\frac{{\bf n}({
\bf p})\cdot \hat{\mathbf{e}}_k}{|{\bf n}({\bf p})|},\quad {\bf n}({\bf p})=p^ip^jn_{ijk}\hat{\bf e}_k\label{eq:spintexture}\end{align} of electrons with momentum ${\bf p}$ on the inner Fermi surface when the altermagnet order parameter $n_{ijk}=n^{M'}_{ijk}$ lives inside the second triplet sector [1] and corresponds to the altermagnetic vector ${\bf a}=(0,0,1)$.

Here, we compute the net spin magnetization in this perturbative limit. The total magnetization due to the electron spins is the integral 
\begin{equation}\begin{split} {\bf M} &= \frac{g\mu_B}{2}\int\frac{d^3\bf{p}}{(2\pi)^3}\left(f_+(\mathbf{p})-f_-(\mathbf{p})\right)\langle\vec{\boldsymbol\sigma}_{\bf{p}}\rangle\\
&\approx\frac{g\mu_B}{2}\int\frac{d^3\bf{p}}{(2\pi)^3}F(|{\bf p}|^2) {\bf n}({\bf p})\\
&=\frac{g\mu_B}{2}\int\frac{d^3\bf{p}}{(2\pi)^3}F(|{\bf p}|^2)\frac{|{\bf p}|^2}{3}\mathrm{Tr}_k(n)\hat{\bf e}_k,\\
F(|{\bf p}|^2)&\approx\frac{\beta}{4m'}\mathrm{sech}^2\left(\frac{\beta}{2}\left(\frac{|{\bf p}|^2}{2m}-\varepsilon_f
\right)\right)\\&\quad\quad\quad\quad\quad\quad\quad\quad\quad\quad+O((m/m')^2),
\end{split}\label{eq:magnetization}\end{equation}
where $\beta=1/(k_BT)$, $\mu_B>0$ is the Bohr magneton and $g$ is the electron's $g$-factor. $f_\pm(\mathbf{p})=\left[1+e^{\beta(E_\pm({\bf p})-\varepsilon_f)}\right]^{-1}$ are the Fermi-Dirac distribution associated to the two metallic bands $E_\pm({\bf p})=\frac{|{\bf p}|^2}{2m}\pm\frac{|{\bf n}({\bf p})|}{2m'}$ that are split by the perturbative altermagnetic potential and have opposite spin alignments $\mp\langle\vec{\boldsymbol\sigma}\rangle_{\bf p}$. For the altermagnetic order parameters $n^{M'}$, $n^{MQ}$ and $n^{MO}$, $\mathrm{Tr}_k(n)=0$ and therefore the net spin magnetization vanishes.

The magnetic quadrupole order parameter $n^{MQ}_{ijk}\in [2]$ and magnetic octupole order parameter $n^{MO}_{ijk}\in [3]$ are defined below in Eq.~\eqref{eq: spin3 proj} and Eq.~\eqref{quintet}. The order parameter belonging to the septet sector $n^{MO}_{ijk}\in [3]$ satisfies $n^{MO}_{ijk} = n^{MO}_{(ijk)}$ and $\mathrm{Tr}_k(n_{ijk}) = n_{iik}=0$. The octupole component $n^{MO}_{ijk}$ of an order parameter $n_{ijk}$ can be extracted by  removing the two vector components $n^M_{ijk}$ and $n^{M'}_{ijk}$ and symmetrizing $(ijk)$.
\begin{align}\label{eq: spin3 proj}
     n^{MO}_{ijk}=(n-n^M-n^{M'})_{(ijk)}\in [3] .
\end{align}
Notice that removing quadrupole component $n^{MQ}_{ijk}$ is unnecessary here as $n^{MQ}_{(ijk)}=0$, as seen in Eq.~\eqref{quintet} below.
Associated to any symmetric three tensor $T_{ijk}$ is a unique cubic harmonic polynomial, where one may recover the tensor $T_{ijk}$ from the polynomial by differentiation 
\begin{align}\label{eq:pol tens formula}
    \begin{split}
        &P_T({\bf x})=T_{ijk}x^ix^jx^k,\\
        &T_{ijk} = \frac{1}{6}\partial _i\partial_j\partial_kP_T({\bf x}).
    \end{split}
\end{align} 
Here ${\bf x}=(x,y,z)=(x^1,x^2,x^3)$ are the polynomial variables and not the position coordinates in real space.
A symmetric traceless three tensor has 7 degrees of freedom. All $P_T(x,y,z)$ can be written as a $\mathbb{R}$ linear combination of the 7 cubic polynomials
\begin{align}\label{eq: cubic polys}
    \begin{split}
    &g_1=2xyz,\; g_2=(x^2-y^2)z,\; g_3=(y^2-z^2)x,\\& g_4=(z^2-x^2)y,\; g_5=\frac{2x^3-3x(y^2+z^2)}{\sqrt{15}},\\&g_6=\frac{2y^3-3y(z^2+x^2)}{\sqrt{15}}, \; g_7=\frac{2z^3-3z(x^2+y^2)}{\sqrt{15}},
    \end{split}
\end{align}
where the polynomials satisfy $\nabla^2g_a=0$ and $\ev{g_a,g_b}=\delta_{ab}$, for $a,b=1,\ldots,7$, with the inner product being defined as
\begin{equation}
    \langle g,h\rangle = \frac{2}{\pi^{3/2}}\int_{\mathbb{R}^3} d^3{\bf x} e^{-|{\bf x}|^2}g({\bf x})h({\bf x}).
\end{equation}

The irreducible quintet sector contains order paramaters $n^{MQ}_{ijk}\in [2]$, which obey the following.
\begin{align}\begin{split}\label{eq:spin2relations}&n^{MQ}_{jik}=n^{MQ}_{ijk},\quad\mathrm{Tr}_k(n^{MQ})=n^{MQ}_{iik}=0,\\&n^{MQ}_{ijk}+n^{MQ}_{jki}+n^{MQ}_{kij}=0.\end{split}\end{align} 
Order parameters satisfying Eq.~\eqref{eq:spin2relations} can be uniquely expressed in terms of a traceless, symmetric, real, $3\times3$ matrix $N$.
\begin{align}
    \begin{split}\label{quintet}
        n^{MQ}_{ijk}=N_{il}\varepsilon_{ljk}-N_{jl}\varepsilon_{ilk}, \quad &N_{ii'}=\frac{1}{3}n^{MQ}_{ijk}\varepsilon_{i'jk},
    \end{split}
\end{align} where $\varepsilon_{ijk}={\bf e}_i\cdot({\bf e}_j\times{\bf e}_k)$ is the anti-symmetric Levi-Civita symbol and repeated indices in an equation are summed over. The quintet component $n^{MQ}_{ijk}$ of any order parameter $n_{ijk}$ can be obtained by subtracting off the other sectors, $n^{MQ}=n-(n^{M}+n^{M'}+n^{MO})$.

Here, we present the spin textures \eqref{eq:spintexture} of some of the altermagnetic perturbations $n^{MQ}_{ijk}$ and $n^{MO}_{ijk}$ in the quadrupole and octupole sectors. Like the spin texture in the altermagnetic dipole case in fig.~\ref{fig:triplet spin texture}, we assume the altermagnetic potential \eqref{eq: altermagnetic potential} is a weak perturbation to an isotropic metallic Hamiltonian, and we plot the ${\bf n}({\bf p})$ vector in \eqref{eq:spintexture} that is parallel to the spin expectation $\langle\vec{\boldsymbol\sigma}\rangle_{\bf p}$ on the inner Fermi surface. We begin with the quadrupole case. The spin orientation ${\bf n}({\bf p})$ associated to a quadrupole order paramater $n^{MQ}_{ijk}$ is perpendicular to the radial direction because ${\bf p}\cdot{\bf n}({\bf p})=n^{MQ}_{ijk}p^ip^jp^k =n^{MQ}_{(ijk)}p^ip^jp^k=0$. For small $m/m'$, the spin split Fermi surfaces are almost spherical. The spin orientation ${\bf n}({\bf p})$ is almost a tangent vector field, and from the hairy ball theorem \cite{bott1982differential}, it must have total degree two. \begin{align}&\mathrm{degree}\left({\bf n}^{MQ}\right)=\sum_{\mbox{ \scriptsize zeros }{\bf p}_0}\mathrm{index}({\bf p}_0)\\&=\#(\mathrm{vortices})-\#(\mbox{saddle points})=2,\nonumber\end{align} where $\mathrm{index}({\bf p}_0)$ of an isolated zero of the vector field, ${\bf n}({\bf p}_0)=0$, is the  winding number of ${\bf n}$ around ${\bf p}_0$. In particular, the spin texture must vanish at some points on the sphere, as shown in Fig.~\ref{fig: quintet spin textures} below.  

\begin{figure}[H]
\centering
\includegraphics[width=0.45\textwidth]{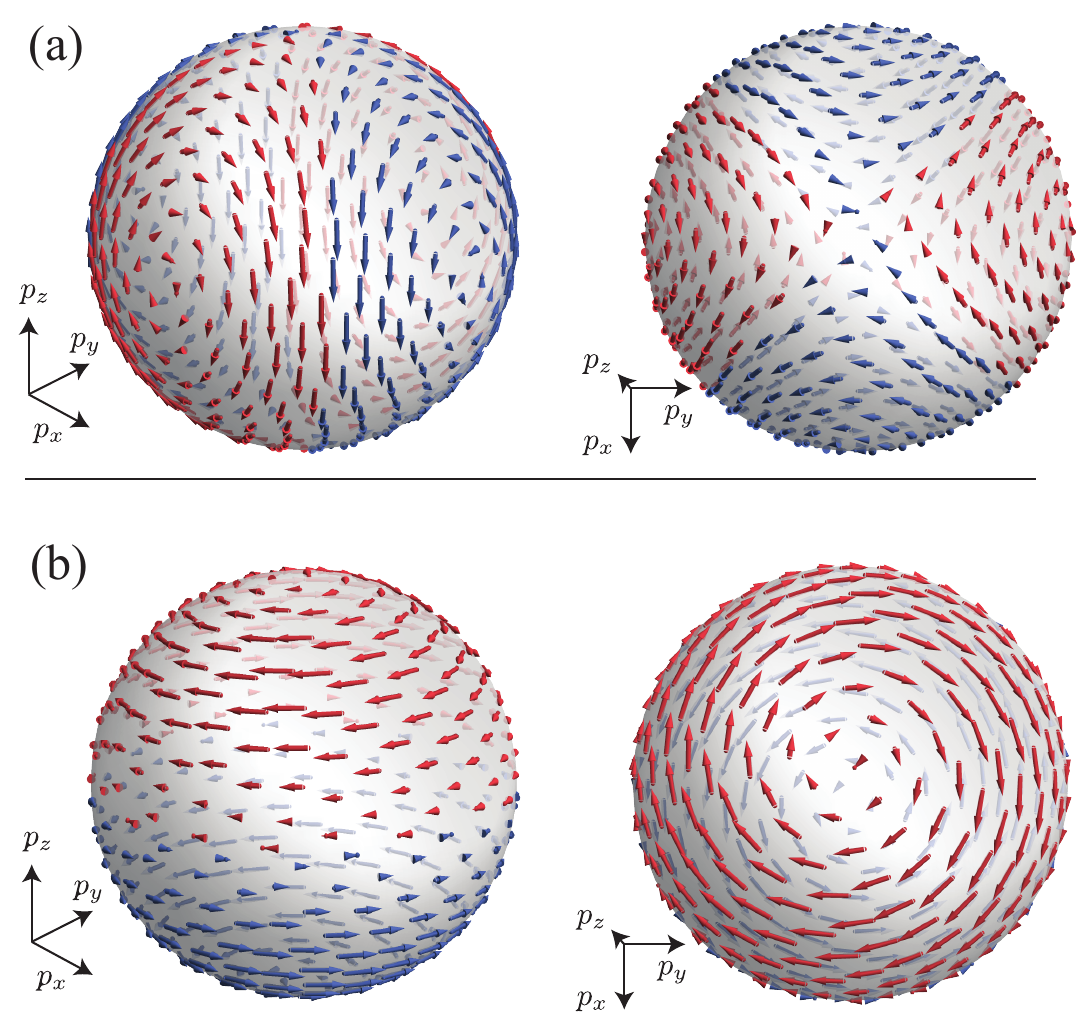}
    \caption{Spin orientation vectors ${\bf n}({\bf p})$ on the inner Fermi surface of an isotropic metallic band under a perturbative altermagnetic potential \eqref{eq: altermagnetic potential} with respect to two quadruple order parameters $n^{MQ}_{ijk}$. (a) A $D_2$ symmetric $n^{MQ}_{ijk}$ with $N=\mathrm{diag}(1,-1,0)$ in \eqref{quintet}. (b) A $SO(2)$ symmetric $n^{MQ}_{ijk}$ with $N=\mathrm{diag}(1,1,-2)$.
    }\label{fig: quintet spin textures}
\end{figure}

Fig.~\ref{fig: quintet spin textures} shows the spin orientations of electrons on one of the two spin split Fermi surfaces of an isotropic metallic band $H_0=p^2/(2m)$ under a perturbative altermagnetic potential \eqref{eq: altermagnetic potential} with respect to a quadrupole order parameter $n^{MQ}_{ijk}\in[2]$. The altermagnet in fig.~\ref{fig: quintet spin textures}(a) has a $D_2$ point group symmetry and the order parameter $n^{MQ}_{ijk}$ can be chosen in \eqref{quintet} to be $N=\mathrm{diag}(1,-1,0)$. The altermagnetic potential vanishes at six points on the Fermi surface where the metallic bands are doubly degenerate and the spin vector ${\bf n}({\bf p}_0)$ vanishes. The four zeros in the $p_xp_y$ plane are vortices with $\mathrm{index}({\bf p}_0)=1$. The left panel in fig.~\ref{fig: quintet spin textures}(a) shows two vortices at the centers of the two regions with red and blue arrows. The right panel in fig.~\ref{fig: quintet spin textures}(a) shows the saddle point at the north pole. The saddle points at the north and south poles each have $\mathrm{index}({\bf p}_0)=-1$. The altermagnet in fig.~\ref{fig: quintet spin textures}(b) is $SO(2)$ rotation symmetric about the $z$-axis and the order parameter $n^{MQ}_{ijk}$ can be chosen in \eqref{quintet} to be $N=\mathrm{diag}(1,1,-2)$. The potential vanishes at the north and south poles as well as on the equator of the Fermi surface, forming vortices on the poles and a degenerate nodal line on the equator. We notice in passing that the spin texture in fig.~\ref{fig: quintet spin textures}(a) is the momentum space analog of the magnetic torodial quadrupole~\cite{hayami2022spin}.

\begin{figure}[H]
\centering
\includegraphics[width=0.47\textwidth]{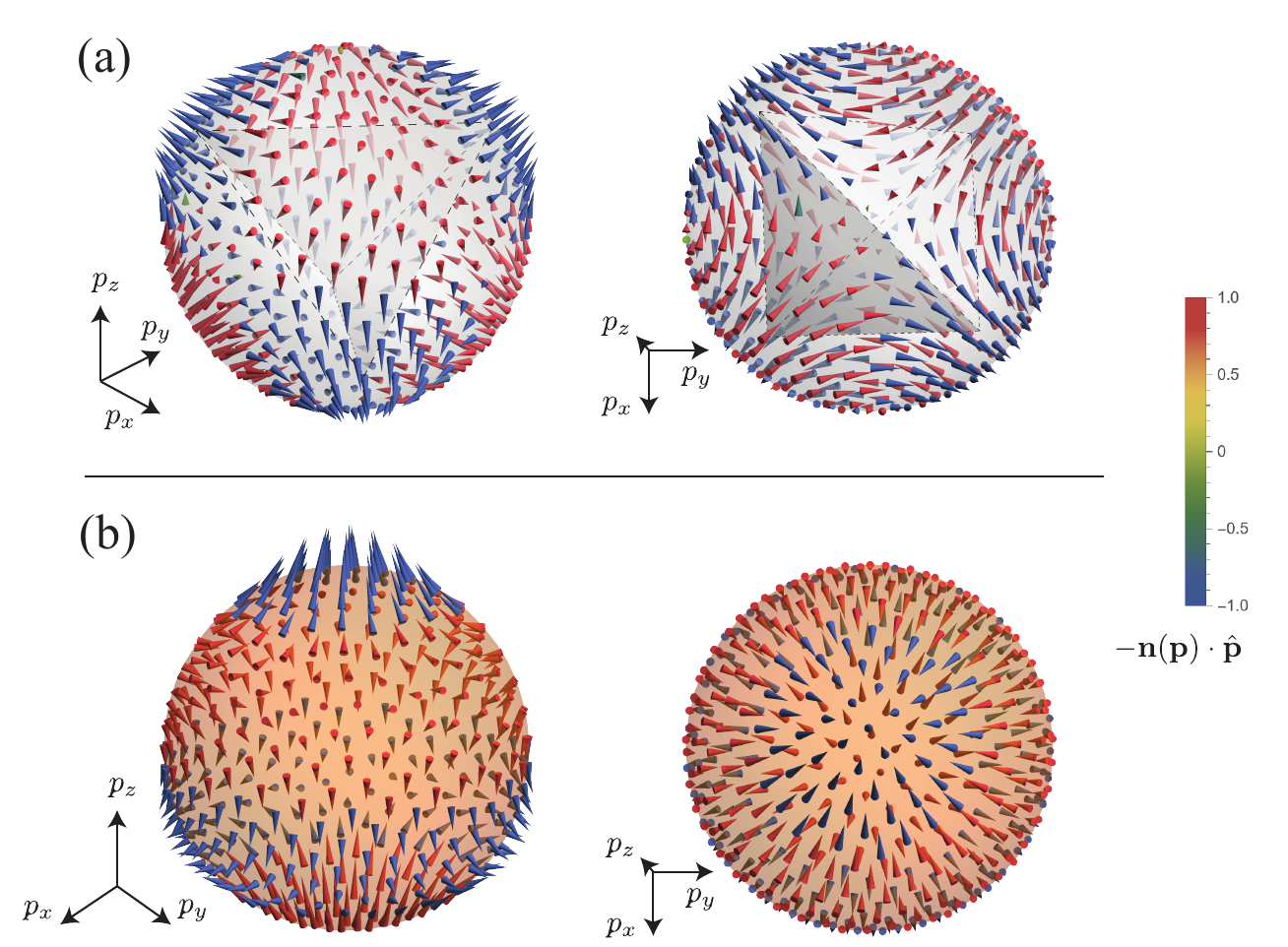}
    \caption{Spin orientation vectors ${\bf n}({\bf p})$ on the inner Fermi surface of an isotropic metallic band under a perturbative altermagnetic potential \eqref{eq: altermagnetic potential} with respect to two octuple order parameters $n^{MO}_{ijk}$. (a) A tetrahedral ($T_d$) symmetric $n^{MO}_{ijk}$ with respect to the cubic harmonic polynomial $P_T=g_1=2xyz$ in \eqref{eq:pol tens formula} and \eqref{eq: cubic polys}. (b) A $SO(2)$ symmetric $n^{MO}_{ijk}$ with with respect to the polynomial $P_T=g_7=(2z^3-3z(x^2+y^2))/\sqrt{15}$.}\label{fig: septet spin textures}
\end{figure}

Fig.~\ref{fig: septet spin textures} shows the spin orientations ${\bf n}({\bf p})$ of electrons on spin split Fermi surfaces with an altermagnetic octupole order parameter $n^{MO}_{ijk}\in[3]$. We present two particular cases. Fig.~\ref{fig: septet spin textures} plots the case for an order parameter with tetrahedral point group $T_d$ symmetry. It is associated to the cubic harmonic polynomial $g_1=2xyz$ according to \eqref{eq:pol tens formula} and \eqref{eq: cubic polys}. There are six zeros where ${\bf n}({\bf p})=0$ and spin split metallic bands cross. They are located along the $p_x$, $p_y$, and $p_z$ axes, which cut through the middle of the edges of the tetrahedron. The right panel of figure \ref{fig: septet spin textures}(a) shows one of these saddle points at the center of the plot. The left panel of fig.~\ref{fig: septet spin textures}(a) highlights the (blue) spin vectors along the threefold symmetric axes, which intersect the Fermi surface at the momentum points ${\bf p}$ at the corners of the tetrahedron. At these momentum, the electron spin orientation is either parallel or opposite to its momentum, ${\bf n}({\bf p})=n^{MO}_{ijk}p_ip_j\hat{\bf e}_k=\lambda{\bf p}$, where $\lambda$ and ${\bf p}$ can be treated as the generalized eigenvalue and eigenvectors of the symmetric 3-tensor $n^{MO}_{ijk}$ \cite{gaeta2023review}. 
Fig.~\ref{fig: septet spin textures}(b) plots the case for an order parameter with $SO(2)$ rotation symmetry about the $z$ axis. The corresponding cubic harmonic polynomial to $n^{MO}_{ijk}$ is $g_7=(2z^3-3z(x^2+y^2))/\sqrt{15}$. The spin texture on the Fermi surface is rotation symmetric about the $p_z$ axis. There are no zeros of the spin orientation vector field ${\bf n}({\bf p})$ on the Fermi surface.

There are other symmetric octupole altermagnetic cases with rotation point group $\mathbb{Z}_2$, $\mathbb{Z}_3$, and the dihedral $D_3$ (more details in section~\ref{sec:Septet}). Here, we briefly describe the pattern of zeros of the spin orientation ${\bf n}({\bf p})$ on the spin split Fermi surfaces in these cases. There is a 1-parameter family of octupolar altermagnetic order parameters in $[3]$ that are twofold symmetric (up to $SO(3)$ basis transformations), as can be seen in fig.~\ref{fig: S6 mod SO(3)} and \ref{fig: S6 mod SO(3) projection}. This $\mathbb{Z}_2$ line contains higher symmetry points with the extended rotation groups $T_d$, $D_3$ and $SO(2)$. For altermagnets along the $\mathbb{Z}_2$ line in between the $T_d$ and $D_3$ points, the spin orientation vector ${\bf n}({\bf p})$ has four zeros (saddle points) on the (almost) spherical Fermi surface on a plane perpendicular to the twofold axis. They pairwise approach one another as the order parameter moves towards the $D_3$ point. At the $D_3$ point, the two pairs of zeros meet along the threefold axis. ${\bf n}({\bf p})$ has no zeros and the Fermi surfaces are non-degenerate beyond the $D_3$ point towards the $SO(2)$ point. At the other end of the $\mathbb{Z}_2$ line near the $T_d$ point, two of the six zeros in the $T_d$ case on the twofold axis immediately become gapped and non-degenerate as the order parameter moves away from the $T_d$ point on the $\mathbb{Z}_2$ line. The other four zeros on the momentum plane perpendicular to the twofold axis start to pair up and move towards their partner. As can be seen from Fig.~\ref{fig: S6 mod SO(3)}, there is an additional $\mathbb{Z}_3$ line that intersects the $\mathbb{Z}_2$ line at the three high symmetry points mentioned above. The spin textures associated to order parameters along the $\mathbb{Z}_3$ line have no zeros except at the $T_d$ and $D_3$ points.


Lastly, we conclude this section by introducing (rotation and time-reversal symmetric) Landau energy terms $V[n_{ijk}]$ that splits the four irreducible sectors $[1]\oplus[1]\oplus[2]\oplus[3]$ of order parameters $n_{ijk}$. From the projection formulas for each $SO(3)$ irreducible component of $n_{ijk}$ in \eqref{eq:nijkdecomposition}, \eqref{eq:ferrovector}, \eqref{eq:altermagnetvector} and \eqref{eq: spin3 proj}, 
we may introduce the potential term
\begin{align}
    \begin{split}
    V[n_{ijk}]= -&\sum\limits_{l=1}^4\alpha_l(P_l(n_{ijk}))^2,        
    \\
    P_1(n_{ijk})=n^M_{ijk}&,\;\;P_2(n_{ijk})=n^{M'}_{ijk},
    \\P_3(n_{ijk})
= n^{MQ}_{ijk}&,\;\;P_4(n_{ijk})=n^{MO}_{ijk},
\end{split}\label{eq:Vproj}
\end{align}
where the scalar product $(A_{ijk})^2=A_{ijk}A^{ijk}$, for any 3-tensor $A_{ijk}$, is rotation and time-reversal symmetric under \eqref{eq:transformation laws}. Thus, we may in principle tune the coefficients $\alpha_{1,2,3,4}$ to favor a particular $SO(3)$-irreducible sector in low-energy.


\section{Triplet altermagnet}\label{sec:triplets}

In this section, we consider the cases where the altermagnetic order parameter $n_{ijk}=n^{M'}_{ijk}$ is in the second triplet sector [1] and are of one-to-one correspondence to the altermagnetic vector ${\bf a}$ (see eq.\eqref{eq:altermagnetvector}). The projection onto this sector can be energetically favored by having only the $\alpha_2>0$ term in the potential energy \eqref{eq:Vproj}. We focus on topological defects of modulating altermagnetic vector ${\bf a}({\bf r})$. The topological classification of such defects is analogous to those in conventional ferromagnets (as well as the ferromagnetic $n_{ijk}=n^M_{ijk}$ in the first triplet sector), because the order parameters are also pseudo-vector fields. We will omit the ferromagnetic cases because they follow the same description. We will first present the ground state manifold -- where the altermagnetic vector $\mathbf{a}({\bf r})$ lives -- in the classical Landau perspective. We will then give explicit vector fields ${\bf a}({\bf r})$ as examples of topological defects within such ground state manifold (also known as order parameter space). This section serves as an introduction to the ideas and techniques that will be used when analyzing the quintet and septet order parameters. 

\subsection{Effective Landau theory and ground states}\label{sec:tripletLandauGS}

As previously described in \eqref{eq:altermagnetvector}, the triplet altermagnetic order parameter $n^{M'}_{ijk}$ is uniquely specified by the altermagnetic vector $\mathbf{a}=(a_1,a_2,a_3)$ and the two obey the compatible $SO(3)$ rotation rule, $n^{M'}_{ijk}\to R_i^{i'}R_j^{j'}R_k^{k'}n^{M'}_{i'j'k'}$ and $a_i\to R_i^ja_j$, where $R=\left(R_i^j\right)_{3\times3}$ is a rotation matrix. Both are odd under time-reversal $\mathcal{T}$. Assuming the symmetries are not explicitly broken in the parent normal metallic phase and are only broken spontaneously by the altermagnet ground state, the Landau energy density $\mathcal{E}[{\bf a}({\bf r})]$ is $SO(3)$ and $\mathcal{T}$ symmetric. Up to quartic order in the order parameter, the Landau energy density is 
\begin{align}
\mathcal{E}\left[{\bf a}({\bf r})\right]&=\kappa\partial_ia_j\partial_ia_j-\alpha(T)|{\bf a}({\bf r})|^2+\beta|{\bf a}({\bf r})|^4
\label{eq:tripletenergies}\end{align}
where $\alpha(T)$ is positive (negative) when the temperature is below (above) the critical transition temperature $T_c$ of the altermagnet.

In the low-temperature ordered phase, the vectors $\mathbf{a}$ that minimize the Landau potential energy density in \eqref{eq:tripletenergies} live on a two-dimensional sphere 
\begin{equation}\label{Triplet GSM}
    \mathbb{S}^2 = \left\{{\bf a} \in \mathbb{R}^3: |\mathbf{a}| =\sqrt{\frac{\alpha(T)}{2\beta}}\right \}.
\end{equation}
In other words, the Landau ground state manifold consists of vectors with the same altermagnetization strength $|{\bf a}|$ and a ground state is uniquely specified by the altermagnetic direction $\hat{\bf a}={\bf a}/|{\bf a}|$. We here highlight two features that will be useful in the later quintet and septet cases.

First, the ground state manifold $\mathbb{S}^2$ is an orbit of $SO(3)$ and $\mathcal{T}$. Within this orbit, any two vectors with the same ground state energy are related to each other under $SO(3)$ rotation or time-reversal $\mathcal{T}$. This is a consequence of the symmetries (rather than the details) of the Landau energy density. While it is possible for a general symmetric higher order Landau potential energy density $\mathcal{V}[{\bf a}]=-\alpha|{\bf a}|^2+\beta|{\bf a}|^2+\gamma|{\bf a}|^4+\ldots$ to accidentally have multiple disjoint spherical orbits that share the same ground state energy, the multiplicity is unstable upon perturbations to the Landau parameters. Generically, the ground state manifold is a single orbit of $SO(3)$ and $\mathcal{T}$. In the current case, the manifold must be $\mathbb{S}^2$ with some radius. It is path-connected and is closed under time-reversal $\mathcal{T}$. In later cases, we will see examples where the ground state manifold is separated into two disjoint components, where each connected component is a $SO(3)$ orbit and the two components are mutually related by time-reversal.

Second, a ground state needs not break all $SO(3)$ symmetry (although it must break $\mathcal{T}$). For any ground state specified by an altermagnetic vector ${\bf a}$, the ground state is symmetric under any $SO(2)$ rotation about an axis parallel to ${\bf a}$. The rotational symmetry subgroup $\Sigma$ of a ground state is known as a stabilizer subgroup. In this paper, the stabilizer subgroup $\Sigma$ of a general altermagnetic ground state is either trivial (the identity group), a discrete rotation point group, or like in the current triplet case, the $SO(2)$ rotations about some fixed axis. By the orbit-stabilizer theorem~\cite{Mermin79,lee2003smooth}, the connected component of the ground state manifold is (diffeomorphic to) the quotient space $SO(3)/\Sigma$. In the current case, $\mathbb{S}^2\cong SO(3)/SO(2)$.

\subsection{Topological defects}
Having established the order parameter space $\mathbb{S}^2$ of the altermagnetic triplet phase, we now give a brief introduction to homotopy groups~\cite{hatcher2005algebraic} that classify the topologically non-trivial spatial modulations of the altermagnetic vector $\mathbf{a}(\mathbf{r})$ around topological defects. The $d^{\mathrm th}$ homotopy group of a pointed topological space $(X,x_0)$ denoted by $\pi_d(X,x_0)$ is a group over the set $[(\mathbb{S}^d,*), (X,x_0)]$, whose elements are the equivalence classes of homotopic pointed continuous maps from $(\mathbb{S}^d,*)$ to $(X,x_0)$. Here, two pointed maps $f,g:\mathbb{S}^d\rightarrow X$ are homotopic, $f\simeq g$, if there is a base point preserving homotopy (i.e.~continuous deformation) $h:\mathbb{S}^d\times[0,1]\to X$ between the two so that $h(x,0)=f(x)$, $h(x,1)=g(x)$, and $h(\ast,t)=x_0$. An equivalence class of mutually homotopic maps is known as a homotopy class. A map is homotopically trivial (nullhomotopic) and lives inside the trivial homotopy class if it is homotopic to the constant map. The first four homotopy groups of the order parameter space $X=\mathbb{S}^2$ are 
\begin{align}\label{eq:homotopy of S^2}
    \pi_0(\mathbb{S}^2)=\pi_1(\mathbb{S}^2) = 0,\; \pi_2(\mathbb{S}^2)=\mathbb{Z},\; \pi_3(\mathbb{S}^2) = \mathbb{Z}.
\end{align}
It is common to suppress the base point in writing $\pi_d(X)$ since $\pi_d(X,x_0) \cong \pi_d(X,x_1)$ if there is a path connecting $x_0$ and $x_1$. However, it is essential to remember that homotopy groups are defined for pointed topological spaces. Free (un-pointed) homotopy classes in $[\mathbb{S}^d,X]=\pi_d(X)/\pi_1(X)$ may not in general be identical to pointed homotopy classes in $\pi_d(X)$ unless the space $X$ is simply connected, i.e.~the fundamental group $\pi_1(X)$ is trivial. 

Now we proceed to apply homotopy groups to classify topological defects of altermagnets in real space $\mathbb{R}^3$. There are three types of (local) topological defects, domain walls, line defects (vortices), and point defects (monopoles). The altermagnetic order parameter $n_{ijk}({\bf r})$ -- equivalently the altermagnetic vector $\mathbf{a}(\mathbf{r})$ for triplets -- is continuous everywhere in real space where the altermagnet resides except near the defect plane, line, and point. The discontinuous singularity at the defect cannot be removed because the order parameter $n_{ijk}:\mathbb{S}^d\to X$ winds topologically around a local spherical neighborhood $\mathbb{S}^d$ surrounding a point on the defect, for $d=0,1,2$ respectively. A topological defect, or equivalently the winding of the order parameter around it, is classified by the homotopy group $\pi_d(X)$ of the order parameter space $X$ (if $X$ is simply connected or if there is a base point ${\bf r}_0$ in space where the order parameter is fixed). A trivial defect is one where the singularity can be removed and the neighboring order parameter $n_{ijk}({\bf r})$ is homotopically trivial. In addition to monopoles, vortices, and domain walls, there is another type of topological defects known as a topological texture, where there is no discontinuous singularities in the order parameter. If the boundary of a convex altermagnet region $\Omega$ has a fixed order parameter value, the spatial modulation of the order parameter inside the convex region is topologically classified by $\pi_3(X)$. This is because the order parameter can be regarded as a continuous map from $\mathbb{S}^3\to X$, where the 3-sphere $\mathbb{S}^3$ is (homeomorphic to) $\Omega/\partial\Omega$, the convex region after collapsing its boundary to a single point. Lower dimensional topological textures can be present on an altermagnet wire or thin film with fixed boundary condition. They are classified by $\pi_1(X)$ and $\pi_2(X)$. These textures can also exist in a layered three-dimensional bulk where the order parameter can vary along one or two directions but is translationally invariant along the normal axes. 

For triplet altermagnets, the ground state manifold $X=\mathbb{S}^2$ is simply connected and therefore there is no non-trivial domain walls, vortices or 1D textures. The non-trivial second homotopy group $\pi_2(\mathbb{S}^2)=\mathbb{Z}$ counts the monopole charges of a point defect or the skyrmion number of a 2D texture. The third homotopy group $\pi_3(\mathbb{S}^2)=\mathbb{Z}$ counts the Hopf number of a 3D texture, referred to as a hopfion. These classifications are further discussed below.

\subsubsection{Monopoles and 2D skyrmions}\label{sec:tripletskyrmions}
The first non-trivial homotopy group of the sphere is $\pi_2(\mathbb{S}^2)=\mathbb{Z}$. It topologically classifies triplet altermagnetic monopoles in three dimensions as well as skyrmion textures in two dimensions. The integral classification is given by the (Brouwer) degree~\cite{BrouwerberAV} of continuous maps $\hat{\bf a}:M^2\to\mathbb{S}^2$, where $M^2$ is a connected two-dimensional orientable closed surface. 
\begin{equation}\label{eq: triplet degree}
    \deg(\mathbf{a})=\frac{1}{4\pi}\int_{M^2}\hat{\bf a}\cdot\left(\partial_1\hat{\bf a}\times\partial_2\hat{\bf a}\right)dx^1dx^2,
\end{equation}
where $x^1,x^2$ are local differentiable coordinates of the surface $M^2$. The degree counts the number of times the map $\hat{\bf a}$ wraps $M^2$ around the target space $\mathbb{S}^2$, and must be an integer. From the Hopf degree theorem~\cite{HopfDegreeThm}, two maps from $M^2\to\mathbb{S}^2$ are homotopic if and only if they have the same degree. 

In our case, $M^2$ can be a boundary surface $\partial\Omega$ of a three-dimensional region $\Omega$ in an altermagnet, and $\hat{\bf a}({\bf r})$ is the triplet altermagnet direction at position ${\bf r}$. Assume the order parameter is regular on the boundary surface. The degree \eqref{eq: triplet degree} counts the total monopole charge in the bounded region. For instance, $M^2$ can be a spherical shell containing an isolated point defect at its center, the degree \eqref{eq: triplet degree} topologically classifies continuous order parameter $\hat{\bf a}:\mathbb{S}^2\to\mathbb{S}^2$ on the spherical shell and assigns an integer to each homotopy class in $\pi_2(\mathbb{S}^2)$. 

Meanwhile, $M^2$ can be a closed surface of a non-singular skyrmion texture. (i) For a triplet altermagnet thin film occupying a 2D disc $D^2$ in space with a fixed boundary condition, $\hat{\bf a}({\bf r})=\hat{\bf a}_0$ for any point ${\bf r}$ on the boundary $\partial D^2$, the order parameter becomes a map $\hat{\bf a}:D^2/\partial D^2\to\mathbb{S}^2$, where $M^2=D^2/\partial D^2=\mathbb{S}^2$ after collapsing the boundary to a single point. The degree \eqref{eq: triplet degree} counts the total skyrmion number on the disc. (ii) If an altermagnet thin film has a bi-periodic triplet order parameter ${\bf a}({\bf r}+{\bf L}_1)={\bf a}({\bf r}+{\bf L}_2)={\bf a}({\bf r})$, then $M^2$ is the torus $\mathbb{T}^2=\mathbb{R}^2/\mathcal{L}$ where $\mathcal{L}$ is the 2D lattice with periods ${\bf L}_{1,2}$. The degree \eqref{eq: triplet degree} counts the skyrmion number of a single unit cell on the altermagnet skyrmion lattice. Skyrmions can also be present in 3D materials if there is a (discrete or continuous) translation symmetry along a vertical axis away from the 2D plane where the skyrmion texture resides.

\begin{figure}[H]
\centering
    \begin{subfigure}[b]{0.15\textwidth}            
            \includegraphics[width=\textwidth]{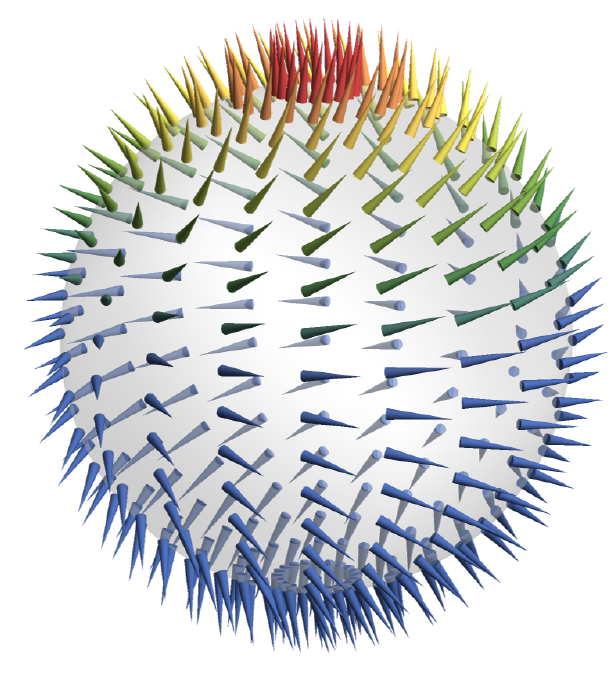}
            \caption{Monopole}
            \label{fig: triplet pi_2}
    \end{subfigure}
     \quad
    \begin{subfigure}[b]{0.3\textwidth}
            \centering
            \includegraphics[width=\textwidth]{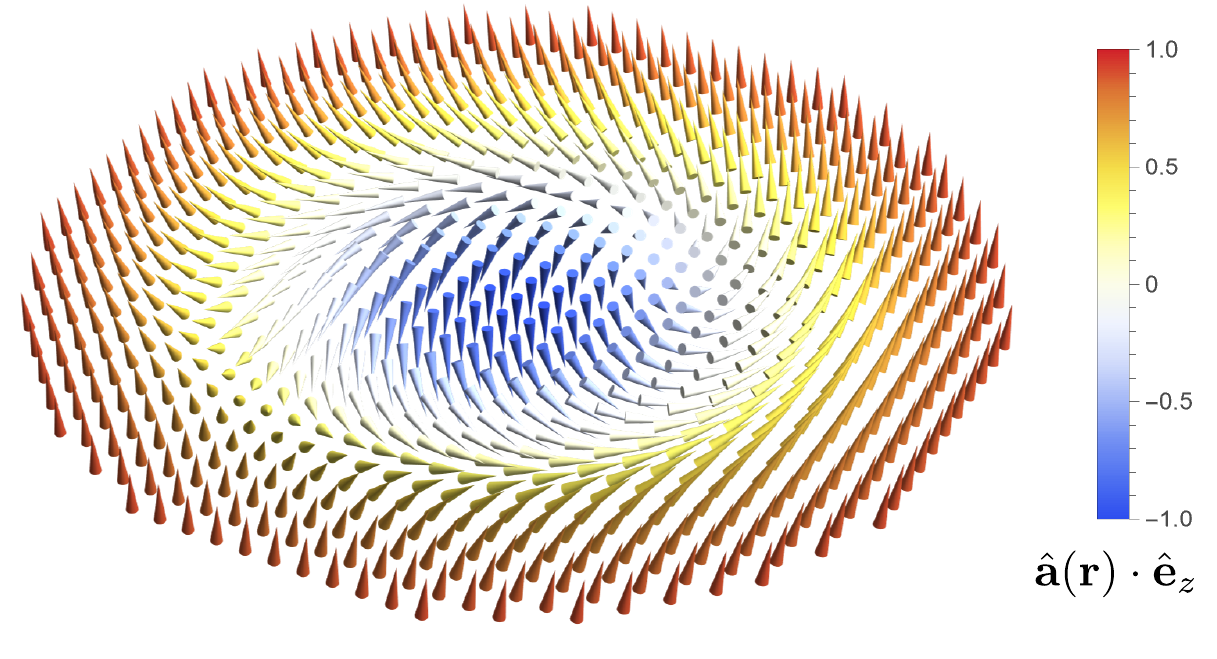}
            \caption{Skyrmion}
            \label{fig: triplet pi_2 skyrmion}
    \end{subfigure}
    \caption{
    (a) Altermagnetic vector field of a topologically nontrivial monopole with $\deg({\bf a})=1$.
    (b) Altermagnetic vector field of a topologically nontrivial skyrmion texture with $\deg({\bf a})=1$.
    }\label{fig:triplet altermagnetic textures}
\end{figure}

Figure~\ref{fig:triplet altermagnetic textures} shows the triplet altermagetic vector field ${\bf a}({\bf r})$ around a monopole in (a) and on a 2D skyrmion in (b). The vector field in (a) has direction $\hat{\bf a}(\theta,\phi)=R(\varphi_0,\hat{\bf n})\hat{\bf e}_r$, where $\hat{\bf e}_r=\sin\theta\cos\phi\hat{\bf e}_x+\sin\theta\sin\phi\hat{\bf e}_y+\cos\theta\hat{\bf e}_z$ is the radial unit vector at the polar and azimuthal angle $(\theta,\phi)$ in real space. $R(\varphi_0,\hat{\bf n})$ is the $SO(3)$ rotation matrix of the rotation angle $\varphi_0$ about the $\hat{\bf n}$ axis. The degree of the monopole is 1, and is independent from the global rotation $R(\varphi_0,\hat{\bf n})$. In fig.~\ref{fig:triplet altermagnetic textures}, we present the one with $\varphi_0=\pi/3$ and $\hat{\bf n}=\hat{\bf e}_z$. The vector field in (b) has direction $\hat{\bf a}(x,y)=\hat{\bf s}_2(e^{i\varphi_0}(x+iy))$, where $\hat{\bf s}_2:\mathbb{C}\to\mathbb{S}^2$ is the (inverse) stereographic projection map \begin{align}\hat{\bf s}_2(w)=\frac{(2l\mathrm{Re}(w),2l\mathrm{Im}(w),|w|^2-l^2)}{|w|^2+l^2}\label{2Dstereo}\end{align} from the complex plane with coordinates $w=x+iy$ to the unit sphere, where $l$ is some length scale that sets the size of the skyrmion. [Conversely, if $\hat{\bf s}_2(w)=\sin\vartheta\cos\varphi\hat{\bf e}_x+\sin\vartheta\sin\varphi\hat{\bf e}_y+\cos\vartheta\hat{\bf e}_z$, then $w=le^{i\varphi}\cot(\vartheta/2)$.] The skyrmion obeys the isotropic boundary condition $\hat{\bf a}((x,y)\to\infty)=\hat{\bf e}_z$ and it has degree 1. 

An isolated skyrmion in two-dimensions can be energetically stabilized by adding the Dzyaloshinsky–Moriya interaction (DMI)~\cite{Dzyaloshinsky58,Moriya60,Dzyaloshinsky64} and an out-of-plane altermagnetic anisoptropy to the Landau energy density \eqref{eq:tripletenergies}. \begin{align}\mathcal{U}_{\mathrm{Sk}}[{\bf a}({\bf r})]=D{\bf a}\cdot\left(\nabla\times{\bf a}\right)+u_0\left[|{\bf a}|^2-({\bf a}\cdot\hat{\bf z})^2\right]^2.\label{DMIanisotropy}\end{align} The DMI term itself is not bounded below, but when combined with the exchange kinetic energy in \eqref{eq:tripletenergies}, they become \begin{align}\begin{split}&\kappa|\nabla{\bf a}|^2+D{\bf a}\cdot\left(\nabla\times{\bf a}\right)=\kappa B_{ij}B_{ij}-\frac{D^2}{2\kappa}|{\bf a}|^2,\label{BPS}\end{split}\end{align} 
where $B_{ij}=\partial_ia_j+(D/2\kappa)\varepsilon_{ijk}a_k$. The second term in \eqref{BPS} can be grouped together with the $\alpha(T)$ term in the Landau potential energy density in \eqref{eq:tripletenergies}. Hence, the overall Landau theory $\mathcal{E}+\mathcal{U}_{\mathrm{Sk}}$ is bounded below because $B_{ij}B_{ij}\geq0$. 

Eq.\eqref{2Dstereo} provides a variational ansatz of a cylindrically symmetric skyrmion configuration in 2D, ${\bf a}(x,y)=a_0\hat{\bf s}_2(e^{i\varphi_0}(x+iy))=a_0(\sin\Theta\cos(\phi+\varphi_0),\sin\Theta\sin(\phi+\varphi_0),\cos\Theta)$. Here, $|{\bf a}(x,y)|$ is pinned at $a_0=\sqrt{\alpha(T)/2\beta}$, if the Landau potential parameters are strong, $\left\{\alpha(T),\beta\right\}\gg\left\{\frac{D^2}{2\kappa},u_0\right\}$, when the altermagnet is deep inside its ordered phase. The azimuthal angle of the altermagnetic vector in this ansatz decreases monotonically from $\pi$ to 0 according to $\cos\Theta=(\rho^2-l^2)/(\rho^2+l^2)$, where $x+iy=\rho e^{i\phi}$. $l>0$ represents the linear size of the skyrmion and is the variational parameter. The total Landau energy is \begin{align}\begin{split}E&=\int d^2{\bf r}\left(\mathcal{E}+\mathcal{U}_{\mathrm{Sk}}\right)\\&=E_0+4\pi a_0^2\left(2\kappa+Dl\sin\varphi_0+\frac{4}{3}a_0^2u_0l^2\right),\end{split}\label{skyrmionE1}\end{align} where $E_0$ is the constant defectless ground state energy. The variational energy has a minimum at skyrmion size $l_\ast=\frac{3|D|}{8a_0^2u_0}$, angle $\varphi_0=-\mathrm{sgn}(D)\pi/2$, and energy \begin{align}E_{\mathrm{min}}=E_0+8\pi a_0^2\kappa\left(1-\frac{3D^2}{32a_0^2u_0\kappa}\right).\end{align} The skyrmion energy is lower than that of the defectless ground state, $E_{\mathrm{min}}<E_0$, when the DMI is sufficiently strong, $D^2>32a_0^2u_0\kappa/3$.

\begin{figure}[H]
\centering
    \includegraphics[width=0.49\textwidth]{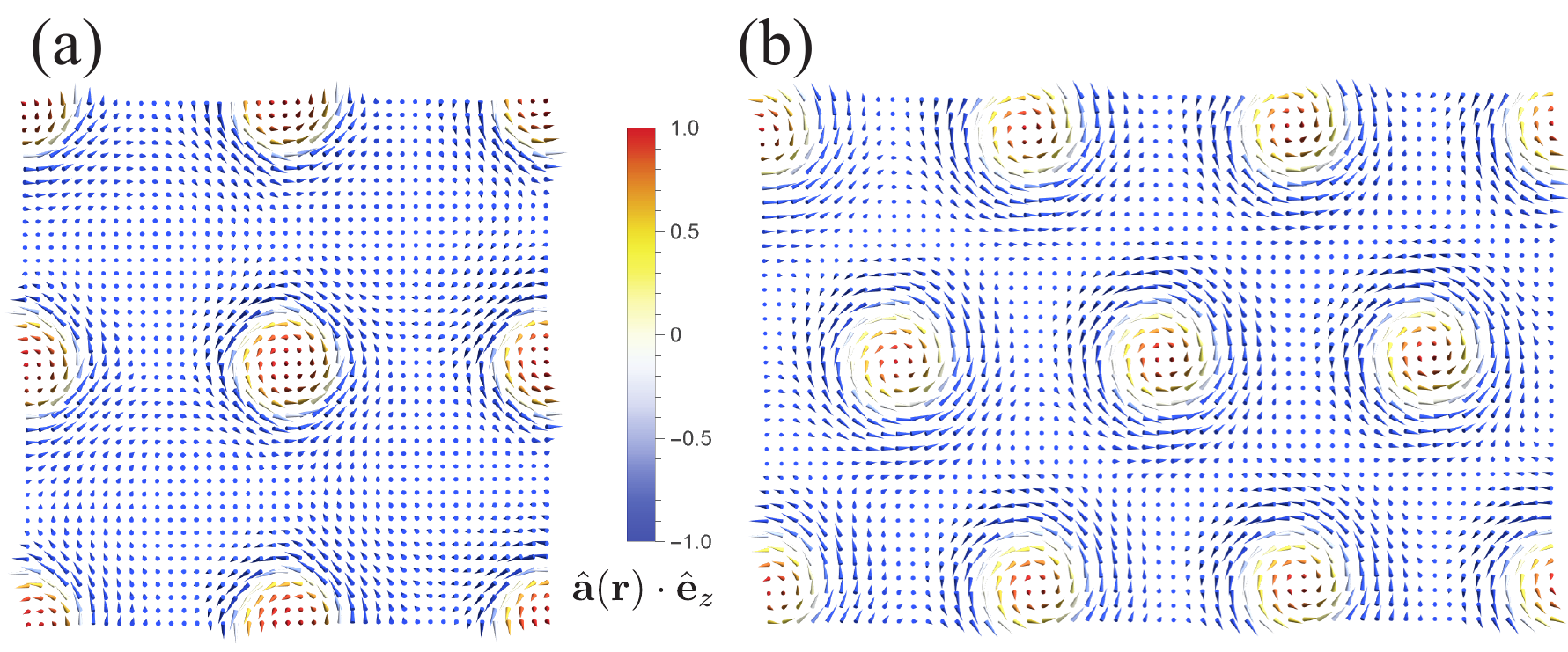}
    \caption{
    Periodic skyrmion lattice (SkL) textures $\hat{\bf a}({\bf r})={\bf a}({\bf r})/|{\bf a}({\bf r})|$ on (a) a square lattice from \eqref{periodicsquareskyrmion} with $(v,\delta)=(0.3,0.8)$, and (b) a triangular lattice from \eqref{periodichexagonskyrmion} with $(v,\delta)=(0.1,3.5)$. Both has skyrmion number $\deg({\bf a})=1$ in each periodic unit-cell.
    }\label{fig:skyrmionlattice}
\end{figure}

When the system size $L$ is significantly larger than the skyrmion size $l_\ast$, multiple skyrmions appear and they arrange themselves in a lattice if the altermagnetic texture ${\bf a}({\bf r})={\bf a}({\bf r}+{\bf R})$ is spatially periodic. Figure~\ref{fig:skyrmionlattice} shows the (normalized) triplet altermagnetization vector field $\hat{\bf a}({\bf r})$ for two periodic skyrmion lattice (SkL) textures in 2D. Fig.~\ref{fig:skyrmionlattice}(a) has a square lattice structure with 
\begin{align}\begin{split}{\bf a}_\square({\bf r})&=v\left[-\sin({\bf r}\cdot{\bf b}_2)\hat{\bf e}_x+\sin({\bf r}\cdot{\bf b}_1)\hat{\bf e}_y\right]\\&\;\;\;\;\;\;+\left[-2+\delta+\cos({\bf r}\cdot{\bf b}_1)+\cos({\bf r}\cdot{\bf b}_2)\right]\hat{\bf e}_z,\end{split}\label{periodicsquareskyrmion}\end{align} 
where ${\bf b}_1=(2\pi/\mathsf{c})\hat{\bf e}_x$ and ${\bf b}_2=(2\pi/\mathsf{c})\hat{\bf e}_y$ are the reciprocal vectors of the square lattice with lattice constant $\mathsf{c}$. Fig.~\ref{fig:skyrmionlattice}(b) has a triangular lattice structure with \begin{align}
{\bf a}_\Delta({\bf r})&=-h_y({\bf r})\hat{\bf e}_x+h_x({\bf r})\hat{\bf e}_y+h_z({\bf r})\hat{\bf e}_z,\nonumber\\{\bf h}({\bf r})&=h_x({\bf r})\hat{\bf e}_x+h_y({\bf r})\hat{\bf e}_y=2vc\sum_{j=1}^3\sin\left({\bf r}\cdot{\bf b}_j\right){\bf b}_j\nonumber,\\h_z({\bf r})&=-6+\delta+2\sum_{j=1}^3\cos\left({\bf r}\cdot{\bf b}_j\right)\label{periodichexagonskyrmion}\end{align}
where ${\bf b}_1=\frac{4\pi}{\sqrt{3}\mathsf{c}}{\bf e}_y$ and ${\bf b}_2=-\frac{4\pi}{\sqrt{3}\mathsf{c}}\left(\frac{\sqrt{3}}{2}{\bf e}_x+\frac{1}{2}{\bf e}_y\right)$ are the reciprocal vectors of the triangular lattice, ${\bf b}_3={\bf b}_1+{\bf b_2}$, and $\mathsf{c}$ is the lattice constant. The skyrmion number in each periodic unit-cell is $\deg({\bf a})=1$ when $0<\delta<2$ for the square lattice, or $0<\delta<8$ for the triangular lattice.

\begin{figure}[H]
\centering
    \includegraphics[width=0.49\textwidth]{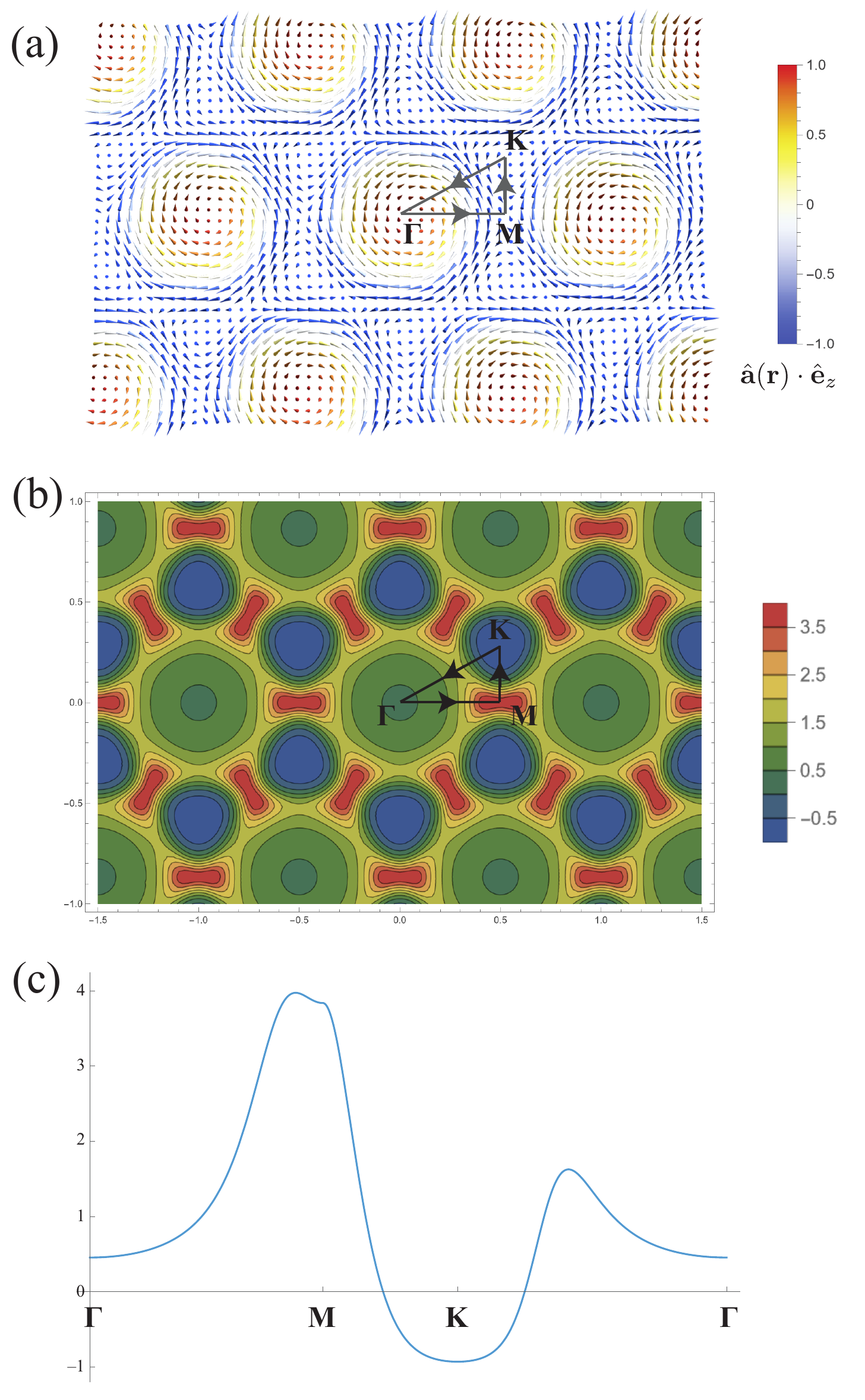}
    \caption{
    Hexagonal skyrmion lattice (SkL) model \eqref{periodichexagonskyrmion} that minimizes the variational Landau energy \eqref{SkLEnergy} when $D^2=15a_0^2u_0\kappa$.  (a) The SkL texture of altermagnetic vector. (b) Contour plot of the curvature $F=\hat{\bf a}\cdot\left(\partial_x\hat{\bf a}\times\partial_y\hat{\bf a}\right)/(4\pi)$ (in units of $1/\mathsf{c}^2$) in 2D space (in units of lattice constant $\mathsf{c}$). (c) Curvature plot along the high symmetry path $\Gamma\to\mathrm{M}\to\mathrm{K}\to\Gamma$.
    }\label{fig:hexagonSkL}
\end{figure}

The DM interaction and altermagnetic anisotropy potential in \eqref{DMIanisotropy} can stabilize a skyrmion lattice (SkL). To demonstrate this, we take the variational altermagnetic vector configuration ${\bf a}({\bf r})=a_0R_z(\varphi_0)\hat{\bf a}_\triangle({\bf r})$, where $\hat{\bf a}_\triangle({\bf r})={\bf a}_\triangle({\bf r})/|{\bf a}_\triangle({\bf r})|$ is the triangular SkL texture defined in \eqref{periodichexagonskyrmion}. Here, the altermagnetic strength $a_0=|{\bf a}({\bf r})|=\sqrt{\alpha(T)/2\beta}$ is pinned for strong $\alpha(T),\beta$, and $R_z(\varphi_0)$ is the rotation about the $z$-axis by the angle $\varphi_0$.  The variational parameters are the model variables $v>0$ and $0<\delta<8$, the lattice constant $\mathsf{c}>0$, and the angle $\varphi_0$. The energy of the 2D altermagnet (above the defectless ground state energy $E_0$) per unit area is \begin{align}&\frac{E(v,\delta,\mathsf{c},\varphi_0)-E_0}{\mathrm{Area}}\nonumber\\&=\frac{2}{\sqrt{3}\mathsf{c}^2}\int_{\mathrm{unitcell}}d^2{\bf r}\left(\kappa|\nabla{\bf a}|^2+\mathcal{U}_{\mathrm{Sk}}\right)\label{SkLEnergy}\\&=\frac{2a_0^2}{\sqrt{3}\mathsf{c}^2}\Big[\kappa f(v,\delta)+D\mathsf{c}\cos(\varphi_0)g(v,\delta)\nonumber\\&\quad\quad\quad\quad\quad\quad\quad\quad\quad\quad\quad\quad+a_0^2u_0\mathsf{c}^2h(v,\delta)\Big].\nonumber\end{align} The analytic functions $f(v,\delta),g(v,\delta),h(v,\delta)$ can be approximately fitted by rational functions $p(v,\delta)/q(v,\delta)$, where $p,q$ are polynomials. (The rational functions are explicitly presented in appendix~\ref{app:hexagonSkL}.) For example, when $D^2=15a_0^2u_0\kappa$, the energy \eqref{SkLEnergy}, under the rational function approximation, is minimized at $v\approx0.107$,  $\delta\approx6.32$, $\mathsf{c}\approx16.3\kappa/D$, and $\varphi_0=0$ if $D<0$ or $\pi$ if $D>0$. In this case, the SkL has a lower energy than the defectless ground state with $(E_{\mathrm{min}}-E_0)/\mathrm{Area}\approx-3.14a_0^4u_0$. The SkL texture of the altermagnetic vector field ${\bf a}({\bf r})$ and the curvature $F({\bf r})=\hat{\bf a}\cdot\left(\partial_x\hat{\bf a}\times\partial_y\hat{\bf a}\right)/(4\pi)$ of the energy-minimizing SkL configuration are plotted in figure~\ref{fig:hexagonSkL}. (Additional numerical results of the dependence of the minimum SkL energy $E_{min}$ and the model parameters $v,\delta,\mathsf{c}$ on the Landau parameter $\chi=D^2/(a_0^2u_0\kappa)$ can be found in appendix~\ref{app:hexagonSkL}.)

Lastly, we briefly address the prospects of energetically stabilizing an isolated monopole or monopole lattice in an altermagnet. Unlike the continuous skyrmion texture, the altermagnetic vector field ${\bf a}({\bf r})$ of a monopole in 3D is singular at the defect point, where it either becomes discontinuous or falls off to zero. At a distance far away from the monopole, the altermagnetic strength $|{\bf a}({\bf r})|\to a_0=\sqrt{\alpha(T)/2\beta}$ approaches the ground state value that minimizes the Landau potential energy. At the same time, the monopole charge given by the winding number integral \eqref{eq: triplet degree} is non-zero on any closed surface $M^2$ containing the monopole and only the monopole at large distance. Monopoles must be present between 2D planes with different skyrmion nunmbers while keeping identical boundary condition or 2D lattice periodicity. This is because the integral 2D skyrmion number in \eqref{eq: triplet degree} cannot change unless a monopole passes through $M^2$ where ${\bf a}({\bf r})$ becomes singular.

It can be shown from scaling argument~\cite{derrick1964comments} that a monopole cannot be stabilized by the 3D Landau-Ginzburg theory with the kinetic exchange energy and Landau potential in \eqref{eq:tripletenergies} together with the DM interaction. While the DM interaction $D$ in \eqref{DMIanisotropy} is negative, a monopole defect configuration is unstable and will either collapse to a singular Bloch point or expand indefinitely into a bulk helical state. We postulate that a monopole point defect with a soft core~\cite{elias2011magnetization}, i.e.~${\bf a}({\bf r})\to0$ at the defect core, can be energetically stabilized by adding to the Landau theory \eqref{eq:tripletenergies}, the DM interaction that gives a negative energy, and a quartic Skyrme-Faddeev term $\sum_{ij}|\partial_i{\bf a}\times\partial_j{\bf a}|^2$~\cite{skyrme1961nonlinear,faddeev1997stable}, or a ``Maxwell" term $F^{ij}F_{ij}$ where  $F_{ij}=\varepsilon_{lmn}a_l\partial_ia_m\partial_ja_n/(4\pi)$.



\subsubsection{Hopfions}\label{sec:triplethopfions}
The third homotopy group of the 2-sphere, $\pi_3(\mathbb{S}^2)=\mathbb{Z}$, is also nontrivial. Given a differentiable map $\mathbf{n}:S^3\rightarrow S^2$, the pre-images of two generic regular points $x_1,x_2\in \mathbb{S}^2$ trace out two (directed) loops $\gamma_1={\bf n}^{-1}(x_1)$ and $\gamma_2={\bf n}^{-1}(x_2)$ on the 3-sphere $\mathbb{S}^3$. The integral Hopf number~\cite{HopfnumberS3S2} of the map ${\bf n}$ that classifies its homotopy in $\pi_3(\mathbb{S}^2)=\mathbb{Z}$ is the linking number~\cite{bott1982differential} between the two loops, $h[{\bf n}]=\mathrm{Lk}(\gamma_1,\gamma_2)$. By choosing an orientable surface $\Sigma_1$ in $\mathbb{S}^3$ (known as a Seifert surface~\cite{SeifertSurface}) whose boundary is the first loop $\gamma_1=\partial\Sigma_1$, the linking number is the number of times (counted with signs) the second loop $\gamma_2$ passes through $\Sigma_1$. If $\gamma_2$ carries a unit current and ${\bf J}_2$ is its current distribution, the linking number is the current flux through $\Sigma_1$ given by the surface integral $\mathrm{Lk}(\gamma_1,\gamma_2)=\int_{\Sigma_1}{\bf J}_2\cdot d{\bf a}$. If the 3-sphere $\mathbb{S}^3$ is obtained by collapsing the boundary of a convex region such as a ball $B^3/\partial B^3$ or the 1-point compactification on the entire space $\mathbb{R}^3\cup\{\infty\}$, the loops are (generically) curves on flat Euclidiean space, $\gamma_1,\gamma_2:\mathbb{S}^1\to\mathbb{R}^3$ that do not intersect. The (Gauss) linking number is the degree (from eq.\eqref{eq: triplet degree}) of the Gauss map $\Gamma:\mathbb{S}^1\times\mathbb{S}^1\to\mathbb{S}^2$ and is the integral \begin{align}\begin{split}&\mathrm{Lk}(\gamma_1,\gamma_2)=\deg(\Gamma)\\&=\frac{1}{4\pi}\oint_{\gamma_1}\oint_{\gamma_2}\frac{{\bf r}_1-{\bf r}_2}{|{\bf r}_1-{\bf r}_2|^3}\cdot\left(d{\bf r}_1\times d{\bf r}_2\right)\end{split}\label{eq:GaussLinking}\end{align} where $\Gamma(s_1,s_2)=({\bf r}_1-{\bf r}_2)/|{\bf r}_1-{\bf r}_2|$ for ${\bf r}_j=\gamma_j(s_j)$. Moreover, each loop is framed. At each point on the loop $\gamma_i={\bf n}^{-1}(x_i)$, there are two normal directions associated with the two tangent vectors at $x_i$ in the target sphere $\mathbb{S}^2$. The framed loops can be represented using a ribbon. The number of times a framed loop (or ribbon) $\gamma$ twists in a loop cycle is called the self-linking number $\mathrm{Lk}(\gamma)$. The self-linking number of a pre-image is identical to the Hopf invariant $h[{\bf n}]=\mathrm{Lk}({\bf n}^{-1}(x_i))$. An example of framed loops and their mutual and self linking number can be seen in Fig.~\ref{fig:triplet hopf linking} below.

\begin{figure}[H]
    \centering\includegraphics[width=0.7\linewidth]{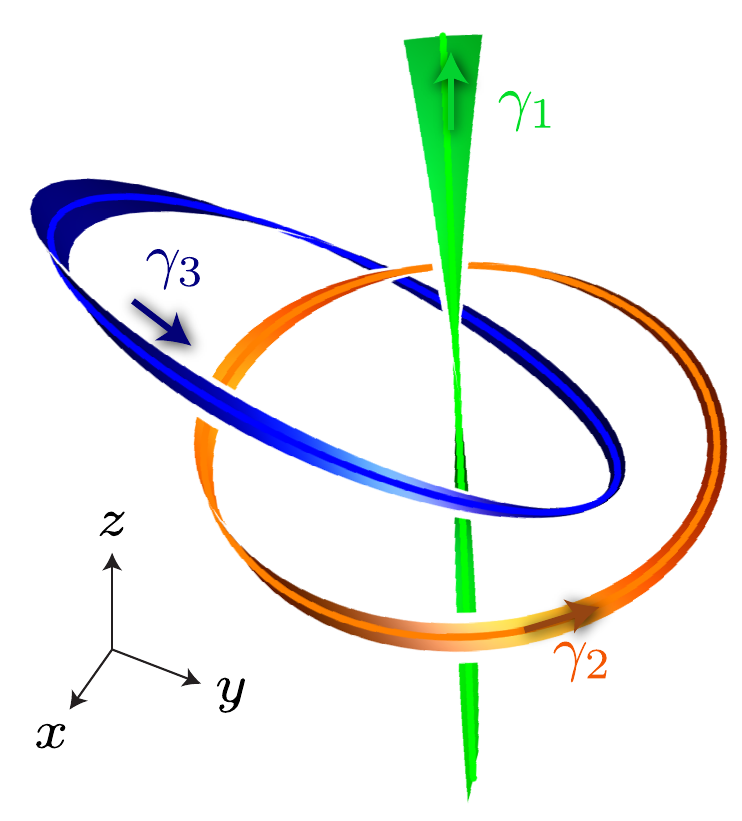}
    \caption{Loops in 3D real space with mutual and self linking number 1. Each loop $\gamma_i$ is the pre-image $\hat{\bf a}^{-1}(x_i)$ of a point $x_i\in\mathbb{S}^2$ by the altermagnetic vector field $\hat{\bf a}=\hat{p}\circ U:\mathbb{R}^3\to\mathbb{S}^2$ in \eqref{Hopfmap} and \eqref{3Dstereo}. The ribbons represent the orthogonal frames on the loops carried by $\hat{\bf a}$. Here, $x_1=\hat{\bf e}_z$, $x_2=-\hat{\bf e}_z$, $x_3=\cos\theta_0\hat{\bf e}_z+\sin\theta_0\hat{\bf e}_x$, where $\theta_0=3\pi/5$.}
    \label{fig:triplet hopf linking}
\end{figure}

The Hopf number $h[{\bf n}]=\mathrm{Lk}({\bf n}^{-1}(x_1),{\bf n}^{-1}(x_2))$ does not depend on the choice of distinct regular points $x_1,x_2\in \mathbb{S}^2$. Alternatively, one may also define the Hopf number using the Whitehead integral formula~\cite{Whitehead} (equivalently the (abelian) Chern-Simons~\cite{ChernSimons} invariant)
\begin{align}\label{eq: Hopf invariant}
    \begin{split}
    &h[\mathbf{n}] = \int_{\mathbb{S}^3} F\wedge A,
    \\&dA=F =\frac{1}{8\pi}\mathbf{n}\cdot(d\mathbf{n} \times d\mathbf{n}),
    \end{split}
\end{align} where the normalization $1/8\pi$ is chosen so that the area form $F$ integrates to 1 on the target $\mathbb{S}^2$. 
The differential 2-form $F$ -- which is the integrand of Eq.~\eqref{eq: triplet degree} and is proportional to the area form of $\mathbb{S}^2$ -- is $d$-exact on $\mathbb{S}^3$ since the 2-sphere has trivial second cohomology $H^2(\mathbb{S}^3)=0$. Thus, there is a ``vector potential" $A$, a differential 1-form, whose differential (c.f.~curl) is $dA=F$ on $\mathbb{S}^3$. The integral \eqref{eq: Hopf invariant} is invariant under a ``gauge transformation" $A\to A+d\lambda$ because $F\wedge d\lambda=d(\lambda F)$ (since $dF=0$) and the $d$-exact form integrates to zero on $\mathbb{S}^3$ from the Stokes' theorem, as $\mathbb{S}^3$ has no boundary. Equivalently, the 2-form $F$ on $\mathbb{S}^3$ extends to the attaching space $M^4_{\bf n}=\mathbb{S}^2\cup_{\bf n}B^4$ obtained by gluing the boundary $\partial B^3=\mathbb{S}^3$ of the 4-dimensional ball $B^4$ onto the 2-sphere $\mathbb{S}^2$ by ${\bf n}$. It is associated to a $2^{\mathrm{nd}}$ order cohomology class $[F]$ in $H^2(M^4)=H^2(\mathbb{S}^2)\cong\mathbb{Z}$ that is in general non-trivial, i.e.~not $d$-exact on $M^4$. The Hopf number \eqref{eq: Hopf invariant} is identical to the cup product $h[{\bf n}]=\int_{M^4}F\wedge F$ in $H^4(M^4)\cong\mathbb{Z}$.

The primitive topological texture with a unit Hopf number is the Hopf map $\hat{\bf p}:\mathbb{S}^3\to\mathbb{S}^2$, which we will review here. Let $U=u_0\mathbb{I}+u_1i\sigma_x+u_2i\sigma_y+u_3i\sigma_z$ be a matrix in $SU(2)\simeq\mathbb{S}^3$, where $u_\mu$ is a real Euclidean 4-vector with unit length $u_0^2+u_1^2+u_2^2+u_3^2=1$. The Hopf map sends it to the unit vector \begin{align}\begin{split}\hat{\bf p}&=\frac{1}{2}\mathrm{Tr}(U\sigma_z U^\dagger\vec{\boldsymbol\sigma})\\&=\begin{pmatrix}p_x\\p_y\\p_z\end{pmatrix}=\begin{pmatrix}2( u_1 u_3-u_0 u_2)\\2 (u_0 u_1 + u_2 u_3)\\u_0^2 - u_1^2 - u_2^2 + u_3^2\end{pmatrix}.\end{split}\label{Hopfmap}\end{align} 
The corresponding triplet altermagnetic Hopf texture $\hat{\bf a}({\bf r})=\hat{\bf p}(U({\bf r}))$ in 3D real space can be extracted by composing the above Hopf map with the (inverse) stereographic projection map \begin{align}
U({\bf r})=\frac{(|{\bf r}|^2-l^2)\mathbb{I}+2il(x\sigma_x+y\sigma_y+z\sigma_z)}{|{\bf r}|^2+l^2}\label{3Dstereo}
\end{align} from any point ${\bf r}=(x,y,z)$ in real space to $SU(2)\simeq\mathbb{S}^3$, where $l$ is some length scale that sets the size of the hopfion. This texture obeys the isotropic boundary condition at infinity, $\hat{\bf a}({\bf r}\to\infty)=\hat{\bf e}_3$ and it has Hopf number $h[\hat{\bf a}]=1$ by replacing the integration domain from \eqref{eq: Hopf invariant} by $\mathbb{R}^3$.

An isolated Hopfion in three-dimensions can be energetically stabilized by adding the Maxwell term and the topological Hopf term to the Landau energy density 
\begin{align}\mathcal{U}_{H}[{\bf a}({\bf r})]=\mu F_{ij}F^{ij}- \vartheta\varepsilon^{ijk}A_iF_{jk}.\label{eq:single hopfion energy}\end{align} We again consider the case where the Landau parameters $\alpha(T)$ and $\beta$ are strong and 
$a_0=|{\bf a}({\bf r})|=\sqrt{\alpha(T)/2\beta}$ is pinned. The total Landau energy of the isolated hopfion model ${\bf a}({\bf r})=a_0\hat{\bf a}({\bf r})=a_0\hat{p}(U({\bf r}))$ obtained from eq.~\eqref{Hopfmap}
and \eqref{3Dstereo} is the integral sum of \eqref{eq:tripletenergies} and \eqref{eq:single hopfion energy}, 
\begin{align}\begin{split}E&=\int d^3{\bf r}\left(\mathcal{E}+\mathcal{U}_{\mathrm{H}}\right)\\&=E_0+ \left(32|a_0|^2\pi^2l\kappa+\frac{\mu}{l}-2\vartheta\right),\end{split}\end{align} where $E_0$ is the constant featureless ground state energy. The variational energy has a minimum at Hopfion size $l=\sqrt{\frac{\mu}{32\pi^2\kappa|a_0|^2}}$ with minimized energy $E_{ min}=E_0+\sqrt{128\pi^2\kappa\mu|a_0|^2}-2\vartheta $. The Hopfion energy is lower than the defectless ground state when the energy of a Hopfion is sufficiently large, $\vartheta>\sqrt{32\pi^2\kappa \mu|a_0|^2 }$. To ensure that the energy remains bounded from below, $\vartheta$ can not run off to infinity. More precisley, the energy is guaranteed to be bounded from below if every term in the Fourier transform of Eq.~\eqref{eq:single hopfion energy} integrated over $\mathbb{R}^3$ is positive. The negative terms present in this Fourier series can be avoided by taking a sufficiently small system size $L<2\pi\mu/\theta$ that is larger than the length scale of the Hopfion, $l$. This conditions yields that 
$ 2\pi\sqrt{32\pi^2\mu\kappa|a_0|^2} >\vartheta$, which gives a range of $\vartheta$ for which the energy is bounded from below and the formation of a single Hopfion is favored over the featureless ground state. We note that for arbitrary Hopf number, the Eq.~\eqref{eq:single hopfion energy} may not be bounded from below \cite{ward1999hopf}. 

Eq.\eqref{Hopfmap} and \eqref{3Dstereo} present a single the texture of a single hopfion. In materials, it is more likely for hopfions to arise in a 3D lattice. In this case, the triplet altermagnet vector field ${\bf a}({\bf r})={\bf a}({\bf r}+{\bf R})$ is lattice periodic and defines a map $\hat{\bf a}:\mathbb{T}^3\to\mathbb{S}^2$, where $\mathbb{T}^3=\mathbb{R}^3/\mathcal{L}$ is the periodic unit cell and $\mathcal{L}\cong\mathbb{Z}^3$ is the Bravais lattice. Continuous sphere maps from the torus are homotopically classified by~\cite{Pontryagin} \begin{align}[\mathbb{T}^3,\mathbb{S}^2]=\bigcup_{p,q,r\in\mathbb{Z}}\mathbb{Z}_{2\mathrm{gcd}(p,q,r)}.\label{eq:Pontryagin}\end{align} Let ${\bf L}_{j=1,2,3}$ be the three primitive Bravais lattice vectors in $\mathcal{L}$ so that ${\bf a}({\bf r})={\bf a}({\bf r}+{\bf L}_j)$. Each pair of primitive vectors ${\bf L}_i,{\bf L}_j$ spans a periodic lattice plane and corresponds to a periodic 2D unit cell $\mathbb{T}^2_{(ij)}$. The integers $p,q,r$ in \eqref{eq:Pontryagin} specify the degrees of the restricted map $\hat{\bf a}:\mathbb{T}^2_{(23)}\cup\mathbb{T}^2_{(31)}\cup\mathbb{T}^2_{(12)}\to\mathbb{S}^2$ on the three 2D unit cells. They count the skyrmion charge in each unit-cell on the 2D $\mathbb{T}^2_{(ij)}$ plane. For example, $p=\deg\left(\hat{\bf a}:\mathbb{T}^2_{(23)}\to\mathbb{S}^2\right)$ can be determined using \eqref{eq: triplet degree}. Equivalently, $(p,q,r)$ are the integers associated with the induced homomorphism $\hat{\bf a}_\ast:H_2(\mathbb{T}^3)\cong\mathbb{Z}^3\to H_2(\mathbb{S}^2)\cong\mathbb{Z}$, which sends $(l,m,n)\to pl+qm+rn$ where $(l,m,n)$ is the 2-cycle that wraps $l,m,n$ numbers of times around the $1^{\mathrm{st}}$, $2^{\mathrm{nd}}$ and $3^{\mathrm{rd}}$ 2D unit cells. $\mathrm{gcd}(p,q,r)$ is the greatest common divisor of $p,q,r$. $\mathbb{Z}_{2\mathrm{gcd}(p,q,r)}=\mathbb{Z}/2\mathrm{gcd}(p,q,r)\mathbb{Z}$ is the cyclic group, or $\mathbb{Z}$ when $p,q,r=0$. Continuous maps from $\mathbb{T}^3\to\mathbb{S}^2$ with fixed 2-dimensional degrees $p,q,r$ are classified by the Pontryagin invariant $\nu$ in $\mathbb{Z}_{2\mathrm{gcd}(p,q,r)}$.

\begin{figure}[H]
\centering\includegraphics[width=0.45\textwidth]{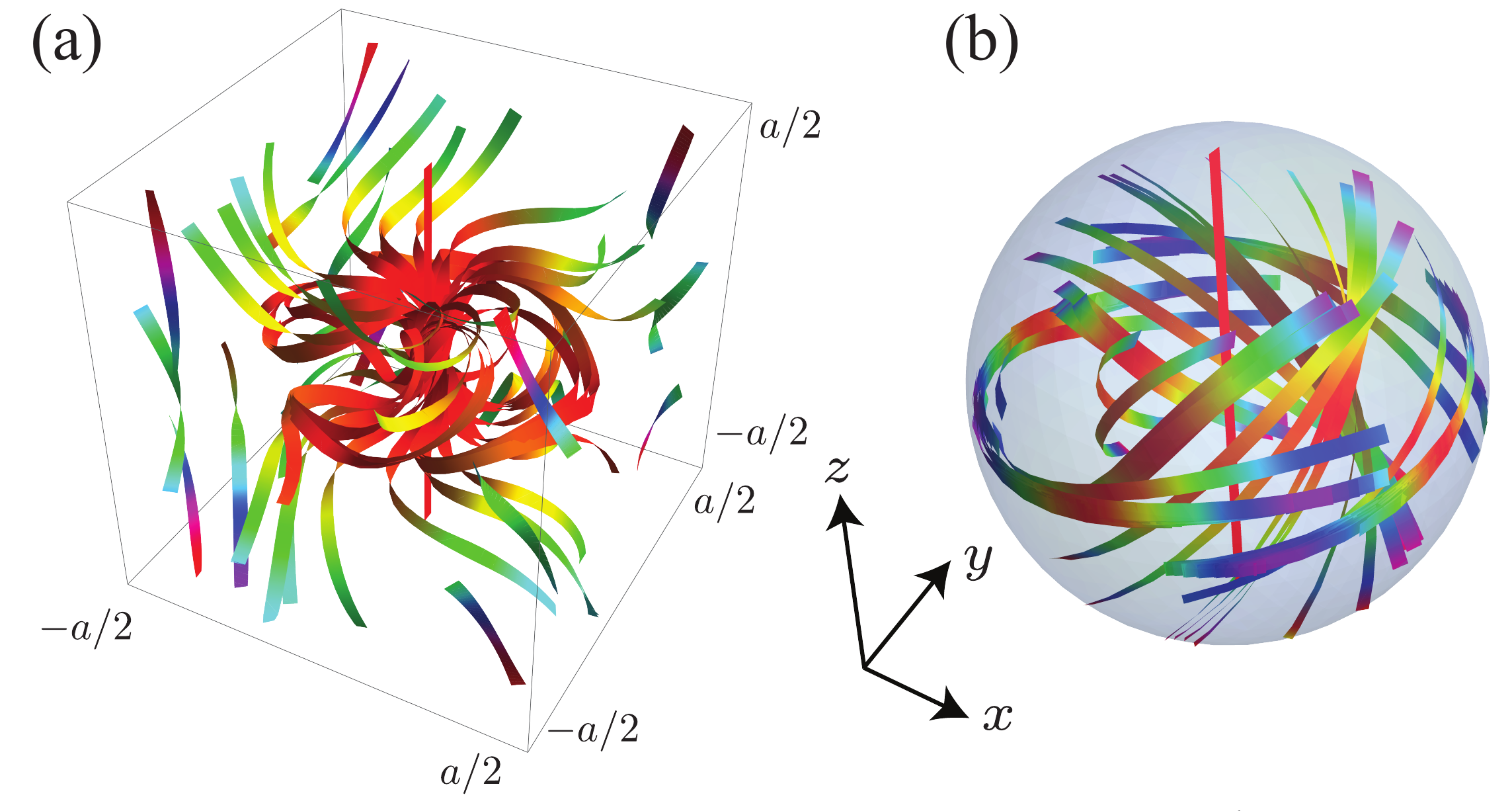}
\caption{Stream plots of the unit vector field $\hat{\bf a}({\bf r})$ in \eqref{eq:hopfionlattice} in (a) the periodic unit-cell, and (b) a neighborhood of radius $a/8$ near the center of the unit-cell. The linking of the stream contour shows the non-trivial Pontryagin number $\nu=1$ of the hopfion.}\label{fig:hopfionlattice}
\end{figure}

\paragraph{Hopfion lattice}
Here, we present an example of a non-trivial cell-periodic 3D Hopf texture with $\nu=1$ when 2D skyrmions are absent, i.e.~$(p,q,r)=(0,0,0)$. This prototype cubic lattice texture has the altermagnetic vector field 
\begin{align}
&{\bf a}({\bf r})={\bf p}\left(g({\bf r})\right)=\frac{1}{2}\mathrm{Tr}\left(g({\bf r})\sigma_zg({\bf r})^\dagger\vec{\boldsymbol\sigma}\right),\nonumber\\
&g({\bf r})=\left(-3+\epsilon+\sum_{j=1}^3\cos({\bf r}\cdot{\bf b}_j)\right)\mathbb{I}\label{eq:hopfionlattice}\\&\quad\quad\quad\quad\quad\quad+i\sum_{j=1}^3v\sin({\bf r}\cdot{\bf b}_j)\sigma_j,
\nonumber\end{align}
where the primitive cubic lattice vectors are ${\bf L}_j=a\hat{\bf e}_j$ and the reciprocal vectors are ${\bf b}_j=(2\pi/a){\bf e}_j$, for $j=1,2,3$. The invertible matrix $g({\bf r})$ can be treated as a non-zero quaternion in $\mathbb{H}^\ast=\mathbb{H}-\{0\}$ by identifying ${\bf i},{\bf j},{\bf k}=-i\sigma_{1,2,3}$. The parameter $\epsilon$ is between $0$ and $2$, and $v$ is positive. The matrix $g({\bf r})$ has positive determinant $\det(g)=|g|^2=g\bar{g}$ and can be rescaled the special unitary matrix $\hat{g}=g/|g|$. The continuous map $\hat{g}:\mathbb{T}^3\to SU(2)\simeq\mathbb{S}^3$ has degree one according to \eqref{eq:degreeS3}. The projection map ${\bf p}:\mathbb{H}^\ast\to\mathbb{R}^3-\{0\}$ is the Hopf map \eqref{Hopfmap}. Together, the non-zero vector field ${\bf a}={\bf p}\circ g:\mathbb{T}^3\to\mathbb{R}^3-\{0\}$ described a cubic hopfion lattice with Pontryagin number $\nu=1$ in each unit-cell (see figure~\ref{fig:hopfionlattice}).

In general, when 2D skyrmions are absent, the integral Pontryagin number can be defined the same way as the Hopf number \eqref{eq: Hopf invariant} by integrating over the unit-cell $\mathbb{T}^3$. $\nu=\int_{\mathbb{T}^3}F\wedge A$, where $F=dA=F_{ij}dx^i\wedge dx^j/2$, and $F_{ij}=\hat{\bf a}\cdot\left(\partial_i\hat{\bf a}\times\partial_j\hat{\bf a}\right)/(4\pi)$. The pre-image $\hat{\bf a}^{-1}(x_0)$ of a unit direction $x_0$ in $\mathbb{S}^2$ is generically a loop (or a muti-component link) that is contractible in $\mathbb{T}^3$ because ${\bf a}$ has trivial 2D degrees. The integer $\nu$ counts the linking number of two pre-images, $\nu=\mathrm{Lk}(\hat{\bf a}^{-1}(x_0),\hat{\bf a}^{-1}(x_1))$.
A Hopfion lattice can be stabilized energetically by adding to the Landau energy density \eqref{eq:tripletenergies} the density terms found in Eq.~\eqref{eq:single hopfion energy}

\begin{align}
\begin{split}
&\mathcal{N}[{\bf a}({\bf r})]=\mu F_{ij}F^{ij}-\vartheta \varepsilon^{ijk}A_iF_{jk}.
\end{split}
\end{align} The $\mu>0$ ``Maxwell" term inhibits 2D skyrmions.

The last term is the topological hopfion density, and depending on the sign of $\vartheta$, it favors a hopfion lattice with positive or negative Pontryagin number per unit-cell. With strong enough $\vartheta\gg\kappa,\mu$, the Hopfion density term out-competes the kinetic and Skyrme terms, and a hopfion lattice phase emerges.
More precisley, we considered the Hopfion lattice generated by modifying Eq.~\eqref{eq:hopfionlattice} with length scales set by $\epsilon$ and $v$.
The energy of the Hopfion lattice is
\begin{align}\begin{split}\label{eq:Hopfion lattice energy}
    &E=N E_{cell}
\\&E_{cell}=\int_{\mathbb{T}^3}\mathcal{E}[\mathbf{a}(\mathbf{r})]+\mathcal{U}_\mathrm{H},
\end{split}\end{align}
where $N=V/a^3$ is the number of cubic unit-cells present within the system of volume $V$, which we take to infinity. $\mathbb{T}^3$ is a single periodic unit-cell. 
The two dimensionless integrals entering the energy are
\begin{align}
  K(x,y) &= \int_{\mathbb{T}^3}\! d^3r\;
            \sum_{i}\big|\partial_i\hat{\mathbf a}\big|^2 , \\
  M(x,y) &= -\frac{1}{8\pi^2} \int_{\mathbb{T}^3}\! d^3r \sum_{i<j}
            \big[\hat{\mathbf a}\cdot(\partial_i\hat{\mathbf a}\times\partial_j\hat{\mathbf a})\big]^2 \nonumber.
\end{align}
Plugging these definitions into Eq.~\eqref{eq:Hopfion lattice energy}, we find the energy per unit volume to be
\begin{equation}
  E(a,\epsilon,v) = \frac{1}{a^3}\Big[\,a\,b^2\kappa\,K\!\Big(\frac{\epsilon}{a},\frac{v}{a}\Big)
      - \frac{\mu}{a}\,M\!\Big(\frac{\epsilon}{a},\frac{v}{a}\Big) - 2\vartheta\Big].
  \label{eq:Hopf lattice numerical energy}
\end{equation}
We now define reduced variables
\begin{equation}
  x \equiv \frac{\epsilon}{a},\quad
  y \equiv \frac{v}{a},\quad
  s \equiv a|b|\sqrt{\frac{\kappa}{\mu}},\quad
  t \equiv \frac{\vartheta}{|b|\sqrt{\kappa\mu}},
\end{equation}
from which Eq.~\eqref{eq:Hopf lattice numerical energy} takes the form
\begin{align}\begin{split}\label{eq:Hopfion lattice reduced vars energy}
  &E = \frac{b^4\kappa^2}{\mu} f(s,x,y;t)
  \\&f(s,x,y;t) = \frac{K(x,y)}{s^2} - \frac{M(x,y)}{s^4} - \frac{2t}{s^3}.
\end{split}\end{align}
All dependence on $\kappa$, $\mu$, $\vartheta$ and $b$ is carried by the
positive prefactor and the single parameter $t$. The map
$(a,\epsilon,v)\mapsto(s,x,y)$ is invertible for $a>0$. Stationary points of
$E$ and $f$ are therefore in one-to-one correspondence, with Hessians of the same
signature. Numerically, we find that $H(f(s,x,y;t))\geq 0\iff t>t_c=32.597$,~i.e. the energy has a minimum only if $t$ is sufficiently large. We may understand this visually by fixing $y=v/a$ and minimizing over the remaining variables,
\begin{equation}
  \mathcal F_t(y) = \min_{s,\,x} f(s,x,y;t) = \frac{E\mu}{b^4\kappa^2}\bigg|_{\min_{a,\epsilon}}.
\end{equation}
From Fig. below, we see that the function $\mathcal{F}_t(y)$ only has a minimum in $y$ for $t>t_c$.

\begin{figure}[H]
    \centering
    \includegraphics[width=1\linewidth]{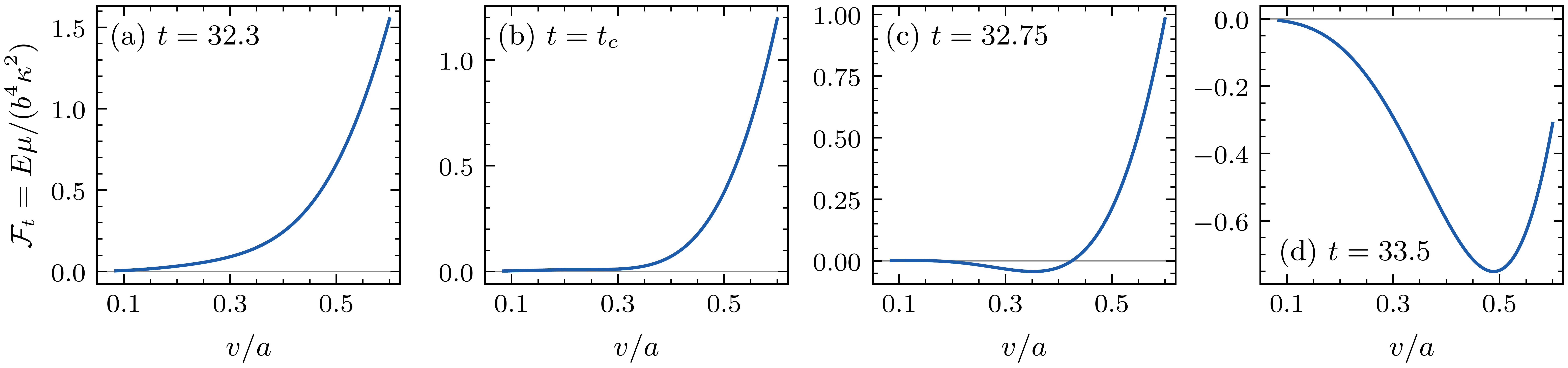}
    \caption{Energy plots versus $v$. Energy has a minimum for $t>t_c$ in (c) and (d) when the topological term $\vartheta$ is large.}
    \label{fig:Hopfion lattice critical t value}
\end{figure}

For a particular, $t>t_c$, fig below shows that the energy does indeed have a local minimum.

\begin{figure}[H]
    \centering
    \includegraphics[width=1\linewidth]{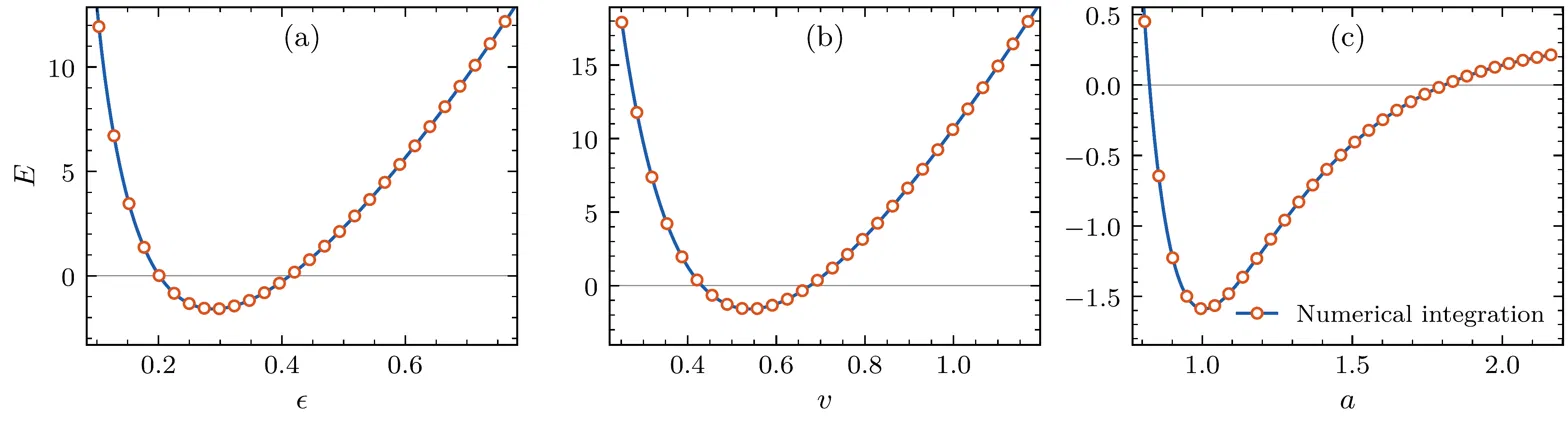}
    \caption{$t=34,\mu=1,\kappa=1,\vartheta =34$: the minimum is at $a=1.006$, $\epsilon=0.289$, $v=0.540$ with $E=-1.589$, so $a>2\pi\mu /\vartheta$.}
    \label{fig:Hopfion lattice numerical energy}
\end{figure}

For a fixed Hopf-charge $Q$ per unit cell, the energy Eq.~\eqref{eq:Hopfion lattice energy}
is bounded from below. On a compact domain the Maxwell term obeys $|M|\geq 4\pi|Q|$
\cite{ward2018hopf}, so dropping the positive kinetic term and minimizing over $a$,
\begin{equation}
  E\geq\frac{4\pi\mu|Q|}{a^4}-\frac{2\vartheta |Q|}{a^3}\geq-\frac{27\,\vartheta^4}{1024\,\pi^3\mu^3}|Q|.
\end{equation}
Our theory becomes inapplicable in the case where the Hopf charge $|Q|$ becomes too large as higher order derivative terms would no longer be negligble in Eq.~\eqref{eq:tripletenergies} and moreover our continuum description would break down as for sufficiently large $|Q|$, the order parameter would vary on length scale of the underlying lattice.

\begin{figure}[H]
    \centering\includegraphics[width=0.48\textwidth]{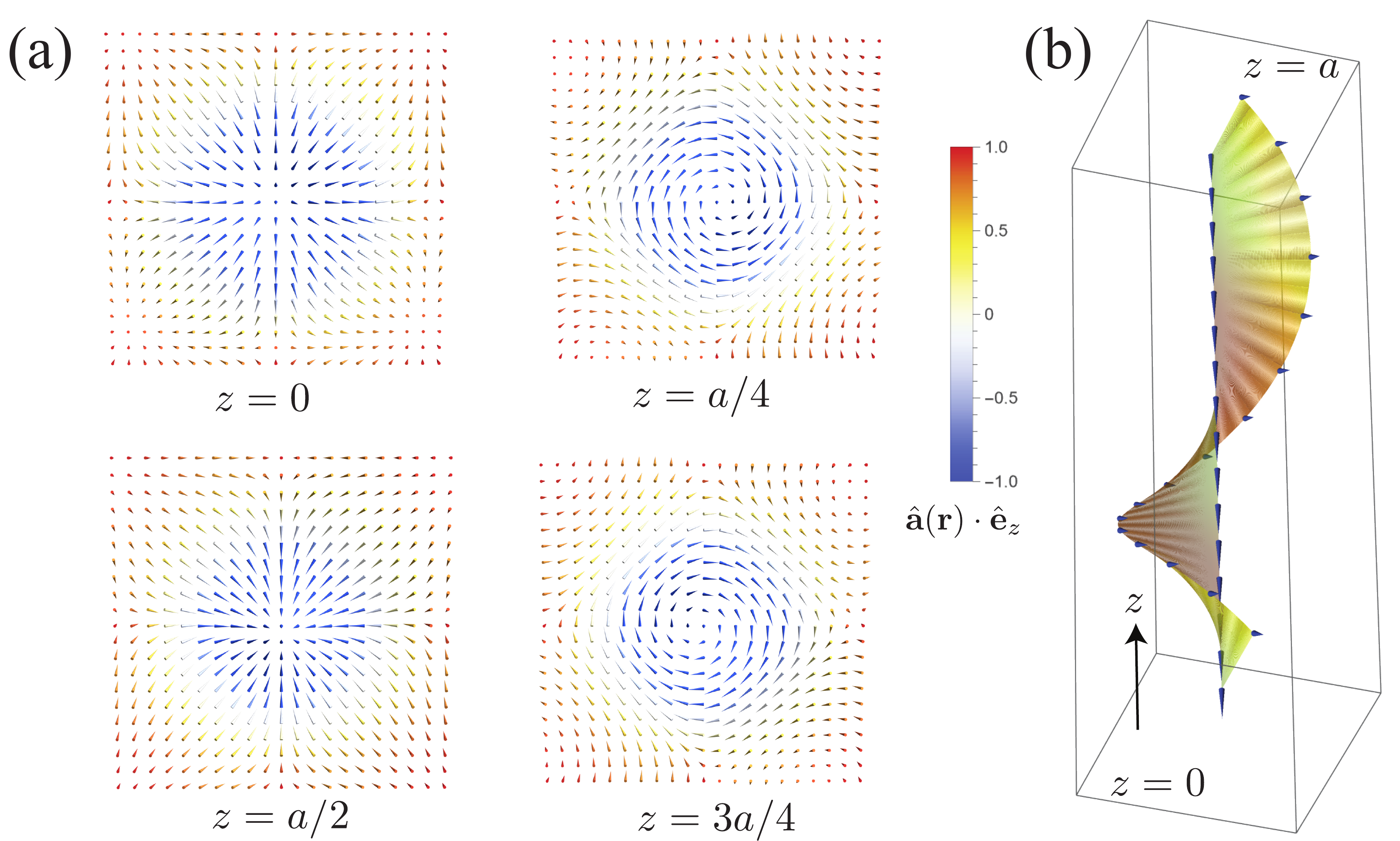}
    \caption{(a) (Normalized) vector field plots $\hat{\bf a}({\bf r})$ of the cubic periodic texture ${\bf a}(x,y,z)=R_z(2\pi z/a){\bf a}_\square(x,y)$ at fixed heights $z=0,a/4,a/2,3a/4$. (b) The framed loop (ribbon) by taking the pre-image of $\hat{\bf a}^{-1}(x_0)$, for $x_0=-\hat{\bf e}_z$.}
    \label{fig:pontryagin}
\end{figure}

\paragraph{Hopf-skyrmion lattice}\label{sec:hopfskyrmion}
Next, we present an example of a non-trivial cell-periodic texture with Pontryagin invariant $\nu=1$ (mod 2) and skyrmion number $(p,q,r)=(0,0,1)$, where hopfion and skyrmion coexist. We consider the altermagnetic vector field ${\bf a}({\bf r})=R_z({\bf r}\cdot{\bf b}_3){\bf a}_\square({\bf r})$, where ${\bf b}_i=(2\pi/a)\hat{\bf e}_i$, $a$ is the cubic lattice period, ${\bf a}_\square({\bf r})$ is the skyrmion vector field given in \eqref{periodicsquareskyrmion}, and $R_z(\phi)$ is the rotation matrix of an angle $\phi$ about the $z$-axis. The vector field ${\bf a}({\bf r})={\bf a}({\bf r}+a\hat{\bf e}_i)$ is periodic under cubic lattice translations. It has 2-dimensional degrees $(p,q,r)=(0,0,1)$ so that there is a skyrmion square lattice on all horizontal $xy$ planes (see figure~\ref{fig:skyrmionlattice}(a)). The vectors rotate about the $z$-axis as the plane moves up in $z$. The periodic altermagnetic texture is presented in figure~\ref{fig:pontryagin}(a) where the vector field is plotted over a unit cell on the $xy$-plane at discrete height $z$. 

This texture belongs to the non-trivial topological class in $\mathbb{Z}_{2\mathrm{gcd}(p,q,r)}=\mathbb{Z}_2$ in \eqref{eq:Pontryagin}. To see this, we take a point $x_0=-\hat{\bf e}_z$ on $\mathbb{S}^2$ and a tangent vector $t_0=\hat{\bf e}_x$ at $x_0$. The pre-image of this point from the map $\hat{\bf a}:\mathbb{T}^3\to\mathbb{S}^2$ is a framed loop (ribbon) in $\mathbb{T}^3$ (see figure~\ref{fig:pontryagin}(b)). The loop $\gamma_0=\hat{\bf a}^{-1}(x_0)$ is the vertical $z$-axis, and the small tangent vectors define a thin ribbon $\gamma_\varepsilon=\hat{\bf a}^{-1}(x_0+\varepsilon t_0)$ that twists by $2\pi$ around the the loop, i.e.~the framed ribbon has self linking number 1. However, unlike in the simply connected spaces $\mathbb{R}^3$ and $\mathbb{S}^3$, we may not define the self-linking number in terms of the linking between $\gamma_0$ and $\gamma_\epsilon$. Indeed, since the loop is  a non-trivial generator $[\gamma_0]\in H_1(\mathbb{T}^3)\cong\mathbb{Z}^3$ in the $z$-direction of the periodic unit cell $\mathbb{T}^3$, $\gamma_0$ has no bounding (Seifert) surface. We also see that the integrand of the Gauss linking integral \eqref{eq:GaussLinking} is discontinous for $\mathbf{r}_1,\mathbf{r}_2$ near the unit cell boundary and thus the integral is ill-defined.

The $\mathbb{Z}_2$ homotopy classification for $(p,q,r)=(0,0,1)$ can be seen diagrammatically (figure 2 in ref.\onlinecite{Kennedy16} and figure 6 in ref.\onlinecite{HopfEulerInsulators24}) which shows that a ribbon in $\mathbb{T}^3$ with an even twist is framed cobordic to the flat ribbon with no twist, but a ribbon with an odd twist is non-trivial. The Pontryagin-Thom construction~\cite{milnor1997topology,Huang2014,bott1982differential} guarantees the one-to-one correspondence between homotopy classes of smooth maps $\hat{\bf a}:\mathbb{T}^3\to\mathbb{S}^2$ and framed cobordism classes of framed loops/links/ribbons in $\mathbb{T}^3$. The Pontryagin invariant $\nu$ classifies such cobordism classes in $\mathbb{Z}_{2\mathrm{gcd}(p,q,r)}$, and in the particular example in figure~\ref{fig:pontryagin} with a single twist, $\nu=1$ in $\mathbb{Z}_2=\{0,1\}$.

We notice in passing that the Pontryagin-Thom construction and Hopf fibration have previously been used to classify topological defects in nematic liquid crystals~\cite{BryanChen2013} and topological insulators and superconductors~\cite{Kennedy16,HopfEulerInsulators24}.

\section{Quadrupolar altermagnet}\label{sec:quintetsector}
In this section, we consider the case where the altermagnet order parameter $n_{ijk}=n^{MQ}_{ijk}$ is in the quintet sector [2] in the $SO(3)$ spin decomposition \eqref{eq:nijkdecomposition}. The order parameter $n^{MQ}_{ijk}$ is uniquely specified by a $3\times 3$ traceless symmetric matrix $N_{ij}$ by Eq.~\eqref{quintet}. The projection onto this sector can be energetically favored by having only the $\alpha_3>0$ term in the potential energy \eqref{eq:Vproj}. We note that the $N$ matrix is identical to the $Q$ matrix describing uniaxial and bixaial nematics liquid crystals~\cite{de1995physics} and the traceless quadrupole moment tensor $Q_{ij}$ in electrostatics~\cite{jackson_classical_1999}.

\subsection{Effective Landau theory and ground states}

The transformation rules of $n^{MQ}_{ijk}$ in Eq.~\eqref{eq:transformation laws} define the corresponding rotation and time-reversal actions on $N$.
\begin{align}\label{eq:quintet N rotation}
    \begin{split}
    N\xrightarrow{R}RNR^T,\quad N&\xrightarrow{\mathcal{T}}-N.
    \end{split}
\end{align}
As was the case in section~\ref{sec:triplets}, we may write the Landau free energy density for the order parameter $n^{MQ}_{ijk}$ in terms of $N$, which we henceforth refer to as the order parameter in this section. 
\begin{align}
\mathcal{E}[N({\bf r})]&=\kappa\mathrm{Tr}\left(\partial_iN\partial^iN\right)+\mathcal{U}[N({\bf r})],\nonumber\\
\mathcal{U}[N]&=-\alpha(T)I_2+\beta {I_2}^2+\gamma_1{I_2}^3+\gamma_2{I_3}^2,\nonumber\\
I_2&=\mathrm{Tr}(N^2),\quad I_3=\mathrm{Tr}(N^3).
\label{eq:quintetenergies}\end{align} 
Eq.\eqref{eq:quintetenergies} contains all terms up to order $N^6$ that are symmetric under $SO(3)$ and time-reversal. The Landau parameter $\alpha(T)$ is positive in the altermagnet order phase when $T<T_c$ so that the order parameter $N$ takes non-vanishing ground state values. We assume $\gamma_1,\gamma_1+\gamma_2/6>0$ so that the energy is bounded below. In addition, we assume $\gamma_2\neq0$ so that accidental ground state degeneracies are lifted. $I_2=N_{ij}N_{ji}$ and $I_3=N_{ij}N_{jk}N_{ji}$ are the two $SO(3)$-isotropic invariants of traceless symmetric 2-tensor $N$. They form a {\em minimal integrity basis}~\cite{Zhengtensorreview94} -- any $SO(3)$-invariant polynomial $p(N)$ can be expressed as a polynomial of $I_2$ and $I_3$, and they are irreducible in that one cannot be expressed as a function of the other. Examples of other $SO(3)$-isotropic invariants include $\det(N)=I_3/3$, $\mathrm{Tr}(N^4)={I_2}^2/2$, and $\mathrm{Tr}(N^6)={I_2}^3/4+{I_3}^2/3$. We assume time-reversal symmetry is not explicitly broken by the Landau energy, and thus we only include terms that are even powers of $N$.

Two symmetric 2-tensors are related by rotation, $N_1=ON_2O^T$ for $O$ in $SO(3)$, if and only if they have identical eigenvalues $\mathrm{spec}(N)=\{\nu_1,\nu_2,\nu_3\}$. For traceless tensors, $\nu_1+\nu_2+\nu_3=0$ and the eigenvalues form a vector that can be expressed in terms of a linear combination 
\begin{align}
    \bf {v}(\rho,\varphi)=\begin{pmatrix}\nu_1\\\nu_2\\\nu_3\end{pmatrix}&=\rho\left(\cos\varphi{\bf g}_1+\sin\varphi{\bf g}_2\right),\quad\rho\geq0,\nonumber
    \\{\bf g}_1=\frac{1}{\sqrt{2}}\begin{pmatrix}1\\-1\\0\end{pmatrix}&,\quad{\bf g}_2=\frac{1}{\sqrt{6}}\begin{pmatrix}1\\1\\-2\end{pmatrix}.
    \label{eq:quintet vectors}
\end{align} 
The isotropic invariants are \begin{align}I_2=\rho^2,\quad I_3=\frac{1}{\sqrt{6}}\rho^3\sin(3\varphi).\label{eq:quintet isotropic invariants}\end{align} $\mathrm{spec}(N)$ is an unordered set and any $S_3$ permutation of the entries of the vector ${\bf v}=(\nu_1,\nu_2,\nu_3)$ corresponds to the same set of eigenvalues. The fundamental domain of the angle $\varphi$ that uniquely determines the set of eigenvalues $\mathrm{spec}(N)$ is the interval $[-\pi/6,\pi/6]$. Any angle $\varphi$ outside this interval is related to one inside by a $S_3$ permutation. For example, the threefold cyclic permutation sends $\varphi\to\varphi+2\pi/3$ while the transposition that flips $\nu_1$ and $\nu_2$ sends $\varphi\to\pi-\varphi$. 

Each 2-tuple $(\rho,\varphi)$ defines an equivalence class of traceless symmetric 2-tensors, known as a $SO(3)$ orbit (see \eqref{SO3orbits} below). The matrices $N$ in the same orbit share the same set of eigenvalues, and are related to each other by $SO(3)$ rotations. The space of these orbits is the {\em orbifold} $\mathbb{R}^5/SO(3)$, where $\mathbb{R}^5=[2]$ is the spin-2 space of traceless symmetric 2-tensors. The orbifold is a sextant on the 2D plane with restricted polar angle $-\pi/6\leq\varphi\leq\pi/6$ and radius $0\leq\rho<\infty$. In addition, time-reversal conjugation \eqref{eq:quintet N rotation} flips all eigenvalues of $N$, and in the orbifold, it sends $\mathcal{T}:(\rho,\varphi)\to(\rho,-\varphi)$. The Landau potential energy density in \eqref{eq:quintetenergies} becomes \begin{align}\mathcal{U}[N]=-\alpha(T)\rho^2+\beta\rho^4+\gamma_1\rho^6+\frac{\gamma_2}{6}\rho^6\sin^2(3\varphi).\label{eq:quintetenergy2}\end{align}

The general Landau potential energy, which may include terms with higher powers of $N$, is a function $\mathcal{U}(\rho,\varphi)$ that is bounded below and is invariant under the $S_3$ permutations $\varphi\to\varphi+2\pi/3$, $\varphi\to\pi-\varphi$ as well as time-reversal $\varphi\to-\varphi$, i.e.~$\mathcal{U}(\rho,\varphi)=\mathcal{U}(\rho,\varphi+\pi/3)=\mathcal{U}(\rho,-\varphi)$. It admits a Fourier series expansion \begin{align}\mathcal{U}(\rho,\varphi)=\sum_{m=0}^\infty u_m(\rho)\cos(6m\varphi),\label{eq:quintetenergy3}\end{align} where $u_m(0)=0$ if $m\geq1$ so that $\mathcal{U}$ is regular at $\rho=0$.

\subsubsection{Quadrupolar altermagnetic phases and order parameter spaces}

The Landau theory \eqref{eq:quintetenergies} with potential \eqref{eq:quintetenergy2} has two possible ordered phases of quadrupolar altermagnets, depending on the sign of the Landau parameter $\gamma_2$. The radius $\rho$ and angle $\varphi$ have the following ground state values. 
\begin{align}\begin{split}&\rho_0=\left(\frac{\sqrt{\beta^2+3\alpha(T)\gamma}-\beta}{3\gamma}\right)^{1/2}>0,\\
&(A):\quad\varphi_0=0,\quad\gamma=\gamma_1,\quad\mbox{if }\gamma_2>0,\\
&(B):\quad\varphi_0=\pm\frac{\pi}{6},\quad\gamma=\gamma_1+\frac{\gamma_2}{6},\quad\mbox{if }\gamma_2<0.\end{split}\label{eq:quintetGSABphases}\end{align}
The ground states of the $A$-phase form the 3-dimensional manifold $\mathcal{G}_A=\mathcal{G}_{\rho_0,0}$, while the ground states of the $B$-phase form the disconnected 2-dimensional manifold $\mathcal{G}_B=\mathcal{G}_{\rho_0,\frac{\pi}{6}}\cup\mathcal{G}_{\rho_0,-\frac{\pi}{6}}$. Here, $\mathcal{G}_{\rho,\varphi}$ is the $SO(3)$-orbit 
\begin{align}\begin{split}
\mathcal{G}_{\rho,\varphi}&=\left\{OD_{\rho,\varphi}O^T:O\in SO(3)\right\},
\end{split}\label{SO3orbits}\end{align} of traceless symmetric $3\times3$ real matrices $N$ with eigenvalues $\{\nu_1,\nu_2,\nu_3\}$ given in \eqref{eq:quintet vectors}, and $D_{\rho,\varphi}$ is the diagonal matrix with these eigenvalues. 
The ground state manifolds are well known from the theory of topological defects in liquid crystals~\cite{de1995physics}. Here, we briefly review the results. 

In the $A$-phase when $\varphi_0=0$, the eigenvalues of $N$ are non-degenerate and the ground states live inside the three-dimensional prism manifold \begin{align}\mathcal{G}_A=\mathcal{G}_{\rho,0}=\frac{SO(3)}{D_2}=\frac{SU(2)}{Q_8},\label{quintetGSMA}\end{align} 
where $SU(2)$ is the double cover of $SO(3)$. $Q_8=\{\pm\mathbb{I},\pm i\sigma_x,\pm i\sigma_y,\pm i\sigma_z\}$ is the quaternion group, which is the double cover of $D_2=\mathbb{Z}_2\times\mathbb{Z}_2$, and contains the $\pi$-rotations about the $x,y,z$ axes. $D_2\cong\{O\in SO(3):ONO^T=N\}$ is the {\em stabilizer} subgroup (up to a coordinate transformation) of any matrix $N$ in $\mathcal{G}_A$. In addition to $D_2$, the ground state manifold $\mathcal{G}_A$ is also closed under time-reversal. If $N$ is in $\mathcal{G}_A$, then so is $-N$. In other words, the time-reversal conjugate pair of ground states $\pm N$ are related to each other under a $SO(3)$ rotation $O$, $ONO^T=-N$.

In the $B$-phase when $\varphi=\pm\pi/6$, the eigenvalues of $N$ are degenerate and the ground states live inside the two-dimensional real projective spaces \begin{align}\begin{split}&\mathcal{G}_B=\mathcal{G}_{\rho,\frac{\pi}{6}}\cup\mathcal{G}_{\rho,-\frac{\pi}{6}}\\&\mathcal{G}_{\rho,\pm\frac{\pi}{6}}=\frac{SO(3)}{\mathbb{Z}_2\ltimes SO(2)}=\frac{SU(2)}{N(U(1))}=\mathbb{R}P^2.\end{split}\label{quintetGSMB}\end{align} Here, the stabilizer subgroup of a ground state $N$, $\mathbb{Z}_2\ltimes SO(2)\cong\{O\in SO(3):ONO^T=N\}$, consists of continuous rotations about a principal axis and $\pi$ rotations about perpendicular axes. The principal axis (perpendicular axes) is the non-degenerate (resp.~degenerate) eigen-space of $N$. $N(U(1))$ is the double cover of $\mathbb{Z}_2\ltimes SO(2)$ in $SU(2)$, and is known as the normalizer of $U(1)$ that consists of $SU(2)$ rotations that commute with the rotations about the principal axis. The real projective space $\mathbb{R}P^2=\mathbb{S}^2/\mathbb{Z}_2$ parametrizes 1D lines in 3D space. Each line is specified by a pair of unit vectors $\pm\hat{\bf n}$ in $\mathbb{S}^2$. Unlike in the $A$-phase, here the ground state manifold $\mathcal{G}_B$ splits into two disconnected components with $\varphi_0=\pm\pi/6$ related to each other time-reversal conjugation. Time-reversal conjugate pair of ground states $\pm N$ in $\mathcal{G}_B$ are {\em not} related to each other under $SO(3)$ rotations.

\begin{figure}[H]
\centering
    \begin{subfigure}[b]{0.45\textwidth}            
            \includegraphics[width=\textwidth]{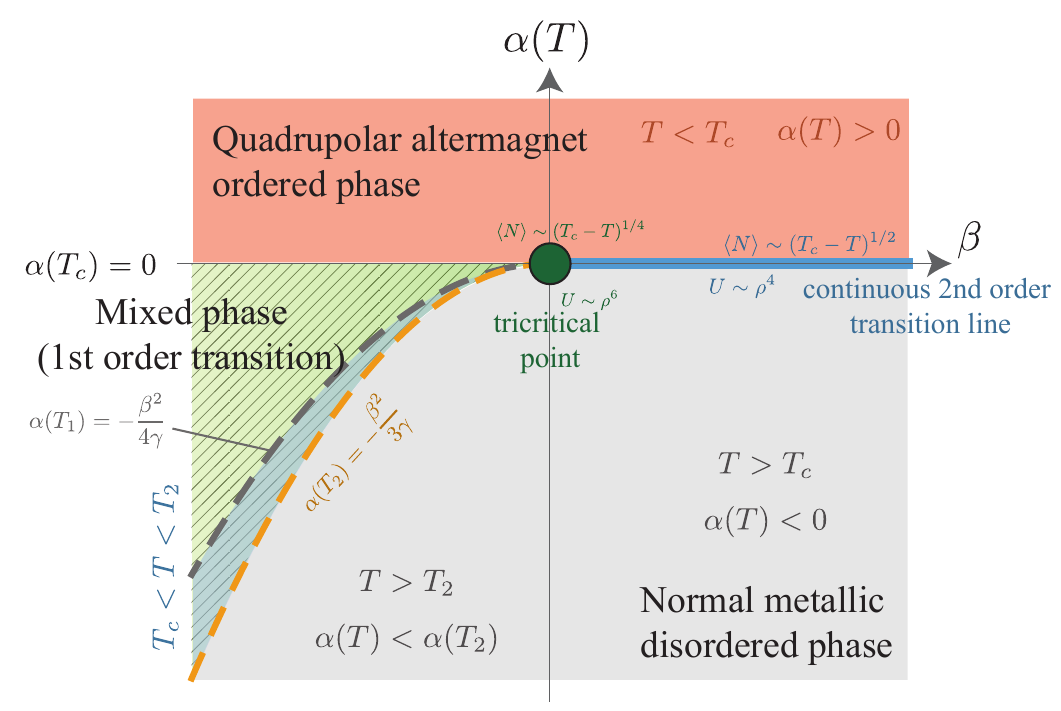}
            \caption{Quadrupolar altermagnet phase diagram}
            \label{fig: quadrupolar phase diagram}
    \end{subfigure}
     \begin{subfigure}[b]{0.4\textwidth}            
            \includegraphics[width=\textwidth]{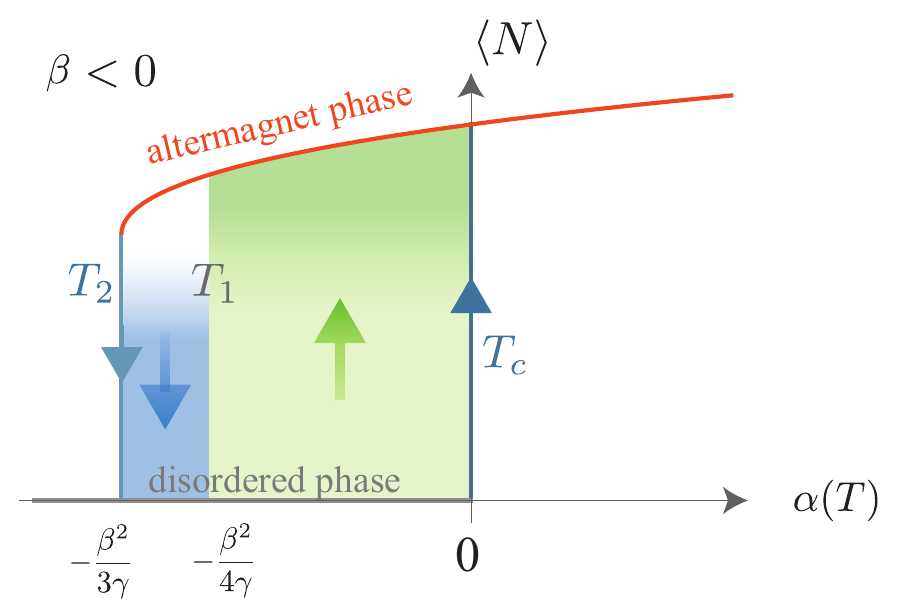}
            \caption{Discontinuous phase transition}
            \label{fig: Discontinuous phase transition}
    \end{subfigure}
\caption{(a) Phase diagram of a quadrupolar altermagnet described by the effective Landau theory \eqref{eq:quintetenergies}. $\gamma=\gamma_1$ if $\gamma_2>0$, or $\gamma=\gamma_1+\gamma_2/6$ if $\gamma_2<0$. $\langle N\rangle=\sqrt{\mathrm{Tr}(N^2)}$ is the altermagnetic magnitude. (b) Hysteresis between the altermagnet ordered phase and the normal disordered phase, when $\beta<0$ and $-\beta^2/3\gamma\leq\alpha(T)\leq0$. The arrows represent the discontinuous phase transitions.}
\end{figure}

Next, we address the phase transitions between the two quadrupolar altermagnetic phases and the normal metallic disordered phase. Phase transitions are well known in Landau theories~\cite{landau2013statistical,arovas2019thermodynamics}. Here we provide a brief summary to the $6^{\mathrm{th}}$ order Landau theory \eqref{eq:quintetenergies}. Fixing the sign of $\gamma_2$ which pins the angle to one of the values $\varphi_0=0$ or $\pm\pi/6$, the Landau potential energy \eqref{eq:quintetenergy2} becomes $\mathcal{U}=-\alpha(T)\rho^2+\beta\rho^4+\gamma\rho^6$, where $\gamma>0$ and $\rho=\langle N\rangle\equiv\sqrt{\mathrm{Tr}(N^2)}\geq0$. The ground state is ordered when the energy is minimized by a finite $\langle\rho\rangle>0$. The ordered and disordered phases are presented in the phase diagram in figure~\ref{fig: quadrupolar phase diagram}. The quadrupolar altermagnetic phase occupies the region when (i) $\alpha(T),\beta>0$ and (ii) $\alpha(T)>-\beta^2/3\gamma$ and $\beta\leq0$. When $\alpha(T)>0$, the Landau potential energy has a unique minimum at $\langle\rho\rangle=\rho_0>0$ in \eqref{eq:quintetGSABphases}. In normal metallic disordered phase in the region outside of (i) and (ii), the Landau potential energy has a unique minimum at $\langle\rho\rangle=0$ and the altermagnetic order parameter vanishes. The Landau theory predicts a continuous second-order transition at $\alpha(T_c)=0$ for finite positive $\beta>0$. However, the $\phi^4$ mean-field description of the transition is unstable to thermal fluctuations in three dimensions. The continuous transition likely belongs to the 3D Ising universality class.

On the other hand, for finite negative $\beta<0$, the pure altermagnetic ordered phase ($\alpha(T)>0$) and the normal metallic disordered phase ($\alpha(T)<-\beta^2/3\gamma$) are separated by a mixed phase region ($0>\alpha(T)>-\beta^2/3\gamma$) where a discontinuous first-order phase transition occurs. In the mixed phase (stripped region in figure~\ref{fig: quadrupolar phase diagram}), the Landau potential energy has two local minima, one at $\langle\rho\rangle=\rho_0$ in \eqref{eq:quintetGSABphases}, and another at $\langle\rho\rangle=0$. Therefore, the ordered and disordered states can coexist. The ordered ground state has a lower (greater) Landau energy than the disordered one if $0>\alpha(T)>-\beta^2/4\gamma$ (resp.~$\alpha(T)<-\beta^2/4\gamma$). When temperature cycles between $T_2>T>T_c$, where $\alpha(T_c)=0$ and $\alpha(T_2)=-\beta^2/3\gamma$, the material undergoes a hysteresis between the altermagnetic and disordered ground states (see figure~\ref{fig: Discontinuous phase transition}). Near $\beta=0$, the Landau theory is dominated by the $\rho^6$ order term. The $\phi^6$ theory is stable in three dimensions, and the phase transition belongs to the tricritical universality class. 

\begin{figure}[H]
\centering
    \includegraphics[width=0.45\textwidth]{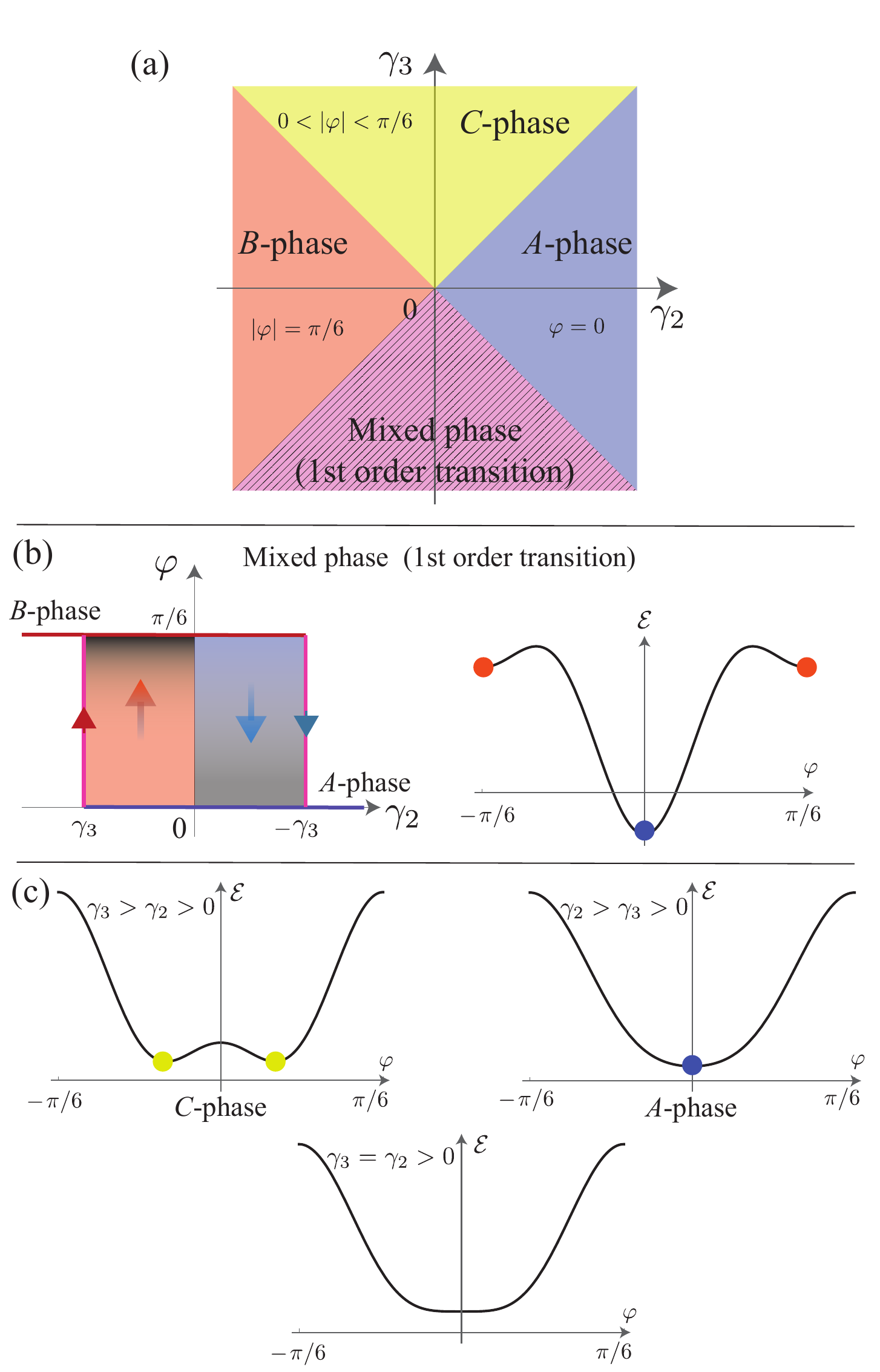}
\caption{(a) Phase diagram on the $\gamma_2,\gamma_3$ plane. (b) Hysteresis between the $A$ and $B$ phases when $-\gamma_3>|\gamma_2|>0$ and coexisting energy minima at $\varphi=0,\pm\pi/6$. (c) Energy minima at intermediate angles $0<|\varphi|<\pi/6$ when $\gamma_3>|\gamma_2|>0.$}\label{fig:ABCPhases}
\end{figure}

In low temperature, the quadrupolar altermagnetic $A$ and $B$ phases can be separated by a first-order transition. To see this, we introduce an additional $6^{\mathrm{th}}$ order term, $\gamma_3\rho^6\cos(12\varphi)/48$, to the Landau potential energy density \eqref{eq:quintetenergy2}. This term is one of the terms allowed by $SO(3)$ and time-reversal symmetry in \eqref{eq:quintetenergy3}. We assume $\gamma_1\gg|\gamma_2|,|\gamma_3|$ so that the potential energy is bounded below. First, we consider negative $\gamma_3<0$, which represents the generic case. When $\gamma_2$ lies between $\pm\gamma_3$, the Landau energy has local minima at both $\langle\varphi\rangle=0$ and $\langle\varphi\rangle=\pm\pi/6$. Hence, the $A$-phase (when $\gamma_2>|\gamma_3|$) and the $B$-phase (when $\gamma_2<-|\gamma_3|$) are separated by a mixed phase where the two classes of ground states can coexist (see figure~\ref{fig:ABCPhases}(a)). The $A$-phase has a lower (greater) ground state energy than the $B$-phase when $\gamma_2>0$ (resp.~$\gamma_2<0$). Hence, when cycling between positive and negative $\gamma_2$, the altermagnet undergoes hysteresis first-order transitions between the $A$ and $B$ phases where the angle order parameter $\langle\varphi\rangle$ jumps discontinuously between 0 and $\pm\pi/6$ (see figure~\ref{fig:ABCPhases}(b)). 

Next, we consider positive $\gamma_3>0$. Now, when $\gamma_2$ lies between $\pm\gamma_3$, the Landau energy has local minima at the intermediate angles $\langle\varphi\rangle=\pm\frac{1}{6}\cos^{-1}(\gamma_2/\gamma_3)$. This gives a third quadrupolar altermagnetic phase -- the $C$-phase (see figure~\ref{fig:ABCPhases}(a)) -- where the ground state manifold is the disconnected three-dimensional space \begin{align}\mathcal{G}_C=\mathcal{G}_{\rho,\langle\varphi\rangle}\cup\mathcal{G}_{\rho,-\langle\varphi\rangle}=\frac{SU(2)}{Q_8}\cup\frac{SU(2)}{Q_8}.\label{quintetGSMC}\end{align} In this case, when $\gamma_2$ is tuned from positive to negative, the $A$-phase ground state manifold $\mathcal{G}_A$ in \eqref{quintetGSMA} first splits into the disconnected time-reversal conjugate pair in \eqref{quintetGSMC} at $\gamma_2=\gamma_3$. The angle parameter $|\varphi|$ continuously increases in magnitude from 0 to $\pi/6$ within the $C$-phase. When $\gamma_2=-\gamma_3$, the three-dimensional ground state manifold $\mathcal{G}_C$ collapses into the two-dimensional manifold $\mathcal{G}_B$ in \eqref{quintetGSMB} of the $B$-phase. (See figure~\ref{fig:ABCPhases}(c).) However, this continuous crossover is unstable to higher order terms in the Landau potential \eqref{eq:quintetenergy3}. Generically, multiple local minima of the Landau energy at intermediate angles in addition to 0 and $\pm\pi/6$ allow co-existence of the $A$, $B$, and $C$-phases, thus giving rise to first-order hysteresis transitions between the three phases.

\subsection{Topological Defects}\label{sec:quadrupolar defects}
We now study the topology of the ground state manifolds / order parameter spaces determined above through their lowest few homotopy groups, which are summarized in table~\ref{tab:spin2homotopy}. The non-trivial homotopy groups $\pi_{0,1,2,3}$ classify topological domain walls, vortices, 2D skyrmions (monopoles), and 3D textures. In the following, we present and describe these topological defects.
\begin{table}[H]
\centering\begin{tabular}{l|lll}
&$\mathcal{G}_A$&$\mathcal{G}_B$&$\mathcal{G}_C$\\\hline
$\pi_0$&0&$\mathbb{Z}_2$&$\mathbb{Z}_2$\\
$\pi_1$&$Q_8$&$\mathbb{Z}_2$&$Q_8$\\
$\pi_2$&0&$\mathbb{Z}$&0\\
$\pi_3$&$\mathbb{Z}$&$\mathbb{Z}$&$\mathbb{Z}$
\end{tabular}
\caption{Lowest few homotopy groups $\pi_d(\mathcal{G})$ of the order parameter spaces $\mathcal{G}_A=\mathbb{S}^3/Q_8$, $\mathcal{G}_B=\mathbb{R}P^2\cup\mathbb{R}P^2$, and $\mathcal{G}_C=(\mathbb{S}^3/Q_8)\cup(\mathbb{S}^3/Q_8)$ of the three quadrupolar altermagnetic phases.}\label{tab:spin2homotopy}
\end{table}


\subsubsection{Domain walls}

The order parameter spaces $\mathcal{G}_{B/C}=\mathcal{G}_{\rho_0,\varphi_0}\cup\mathcal{G}_{\rho_0,-\varphi_0}$, for non-zero $\varphi_0$, has two disconnected components, $\pi_0(\mathcal{G}_{B/C})=\mathbb{Z}_2$, that are related by time-reversal (TR) conjugation. This means that there can be domain walls that separate regions in real space where $\det(N)$ of the ground state order parameter $N$ has opposite signs. The phase angle $\varphi$ flips sign across the domain wall, and the altermagnetic order parameters on opposite sides of the domain wall are not related by a $SO(3)$ rotation. On the other hand, in the $A$-phase where $\varphi_0=0$, the order parameter space $\mathcal{G}_A$ is path-connected, $\pi_0(\mathcal{G}_A)=0$, and the order parameter has zero determinant, $\det(N)=0$. Although each non-vanishing order parameter $N$ still spontaneously breaks time-reversal symmetry \eqref{eq:quintet N rotation}, the order parameter space $\mathcal{G}_A$ is closed under time-reversal conjugation. Thus, there is no topologically protected domain wall in the $A$-phase. 

Here we present the domain wall solution in the $B$-phase. Domain walls in the $C$-phase are qualitatively similar and will be omitted. Suppose there is a domain wall along the $xy$ plane, and the order parameter asymptotically approaches $N(z\to\pm\infty)=N_\pm$, where $N_\pm$ belong in the TR opposite components $\mathcal{G}_{\rho_0,\pm\pi/6}$ of the order parameter space $\mathcal{G}_B$. Assume translation symmetry in the $x,y$ directions. The domain wall solution $N({\bf r})=N(z)$ minimizes the energy density \begin{align}\frac{E[N(z)]}{A}=\int_{-\infty}^\infty dz\left\{\kappa\mathrm{Tr}\left[\left(\frac{dN}{dz}\right)^2\right]+\mathcal{U}[N]\right\},\label{domainwallenergy}\end{align} where $A$ is the surface area of the domain wall, and $\mathcal{U}[N]$ is the Landau potential \eqref{eq:quintetenergy2}. Diagonalizing $N=ODO^T$, where $O$ is in $SO(3)$ and $D$ is traceless diagonal, the kinetic exchange term becomes \begin{align}&\mathrm{Tr}\left[\left(\frac{dN}{dz}\right)^2\right]\\&=\mathrm{Tr}\left[\left(\frac{dD}{dz}\right)^2\right]+2\left\{\mathrm{Tr}\left[\left(LD\right)^2\right]-\mathrm{Tr}\left(L^2D^2\right)\right\},\nonumber\end{align} where $L=O^TdO/dz$ is anti-symmetric. $\mathrm{Tr}\left[\left(LD\right)^2\right]\geq\mathrm{Tr}\left(L^2D^2\right)$ and the equality holds only when $L=0$, i.e.~$O$ is a uniform constant across the domain wall. Up to a coordinate rotation, we may take $O=\mathbb{I}$ and $N=D$ to be diagonal. Moreover, if $\gamma_1\gg-\gamma_2>0$, the Landau potential \eqref{eq:quintetenergy2} pins $\sqrt{\mathrm{Tr}(N^2)}$ close to the constant ground state value $\rho_0$ in \eqref{eq:quintetGSABphases}. we may approximate $N(z)\approx\mathrm{diag}({\bf v}(\rho_0,\varphi(z)))$, where ${\bf v}(\rho_0,\varphi(z))$ is the vector defined in \eqref{eq:quintet vectors} whose entries are the three eigenvalues of $N(z)$. We set the asymptotic boundary conditions of the domain wall to be $\varphi(z\to\pm\infty)=\pm\pi/6$. We point out that the two asymptotic values of the order parameters $N(z\to\pm\infty)=N_\pm$ are not minus of each other. This is to minimize the distance $\|N_+-N_-\|$ and the domain wall energy, where $\|M\|=\sqrt{\mathrm{Tr}(M^TM)}$ is the Frobenius matrix norm. 
The order parameters on opposite sides of the domain wall, 
$N_+=\rho_0(2,-1,-1)/\sqrt{6}$ and $N_-=\rho_0(1,-2,1)/\sqrt{6}=-RN_+R^T$, are related by a magnetic rotation $R\mathcal{T}$, where $\mathcal{T}$ is the time-reversal operator \eqref{eq:quintet N rotation} and $R$ is a $SO(3)$ rotation, such as the twofold rotation about $(\bar{1}10)$ or the threefold rotation about $(\bar{1}11)$. 

\begin{figure}[H]
\centering\includegraphics[width=0.4\textwidth]{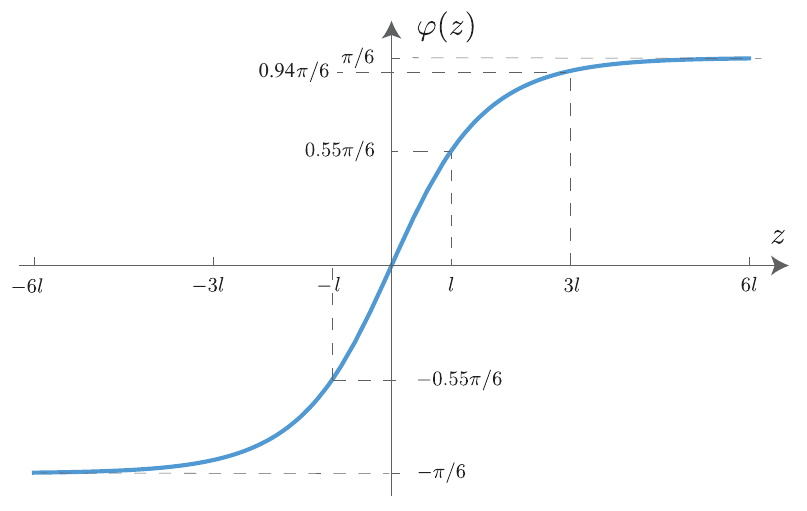}
\caption{The angle $\varphi(z)$ in \eqref{kinksolution} of a kink soliton in a quadrupolar altermagnet in its $B$-phase.}\label{fig:domainwallplot}
\end{figure}

The energy minimizing equation $\delta E/\delta N=0$ gives the static sine-Gordon equation \begin{align}\frac{d^2\varphi}{dz^2}=\frac{\gamma_2\rho_0^4}{4\kappa}\sin(6\varphi).\end{align} It has the exact kink soliton solution \begin{align}\begin{split}&\varphi(z)=\frac{2}{3}\tan^{-1}\left(e^{z/l}\right)-\frac{\pi}{6},\quad l=\sqrt{\frac{2\kappa}{3|\gamma_2|\rho_0^4}}\end{split}\label{kinksolution}\end{align} that obeys the domain wall asymptotic boundary condition $\varphi(z\to\pm\infty)=\pm\pi/6$. (See figure~\ref{fig:domainwallplot}.) The above solution is unique assuming $\varphi(z)$ increases monotonically from $-\pi/6$ to $\pi/6$ and the angle is reflected about the $xy$ plane, $\varphi(z)=-\varphi(-z)$. The length scale $l$ above is the characteristic thickness of the domain wall. Substituting the solution into \eqref{domainwallenergy}, the domain wall energy is $E-E_0=2|\gamma_2|\rho_0^6lA/3$ above the uniform ground state energy $E_0$.

\subsubsection{Vortices}\label{sec:spin2vortices}
Topological line defects (or vortices) are classified by homotopy classes $[N(\phi)]$ in the fundamental group $\pi_1(\mathcal{G})$. The order parameter $N({\phi})=N({\bf r}(\phi))$ winds continuously on a loop ${\bf r}(\phi)$ in real space that is far away from any defects when $\phi$ runs from 0 to $2\pi$. $N({\bf r})$ minimizes the Landau potential \eqref{eq:quintetenergies} and \eqref{eq:quintetenergy2}. It lives in the order parameter space $\mathcal{G}$ of ground states. The homotopy class $[N(\phi)]$ is the set of loops in $\mathcal{G}$ that can be mutually deformed into one another continuously while keeping an unchanged fixed point $N_0=N(0)=N(2\pi)$. The homotopy class $[N(\phi)]$ counts the total vorticity of the topological line defects inside the loop. As can be seen from table \ref{tab:spin2homotopy}, the fundamental group is nontrivial for all three phases. We note in passing that the non-abelian nature of $\pi_1(\mathcal{G}_{A/C})$ can give rise to path dependent addition of vorticies, which has been observed experimentally \cite{Mermin79,WuSmalyukh25}. 

We first present vortices in the $A$ and $C$ phases, where the connected component of the order parameter space is the $SO(3)$ orbit $\mathcal{G}=\mathcal{G}_{\rho_0,\varphi}$ defined in \eqref{SO3orbits}, and is the prism manifold \eqref{quintetGSMA}, for $\varphi\neq \pm \pi/6$. The fundamental group is the quaternion group $\pi_1(\mathcal{G})=Q_8$. The order parameter on the loop can be continuously diagonalized $N(\phi)=O(\phi)D_{\rho_0,\varphi}O(\phi)^T$, where $O(\phi)$ is a matrix in $SO(3)$. The path $O(\phi)=\exp[\boldsymbol\theta(\phi)\cdot{\bf L}]$ lifts continuously to a path $U(\phi)=\exp[-i\boldsymbol\theta(\phi)\cdot\boldsymbol\sigma/2]$ in $SU(2)$. If the loop $N(\phi)$ has fixed initial and final point $N(0)=N(2\pi)=D_{\rho_0,\varphi}$, then we can set $\boldsymbol\theta(0)=0$ and $U(0)=\mathbb{I}$ be the identity. The $SO(3)$-holonomy $O(2\pi)$ commutes with the non-degenerate $D_{\rho_0,\varphi}$ and thus belongs in the stabilizer subgroup $D_2$ of twofold rotations about the $x,y,z$-axes. The $SU(2)$-holonomy $U(2\pi)$ lives in $Q_8$ -- the double cover of $D_2$ -- and is one of the 8 matrices $\pm\mathbb{I},\pm i\sigma_x,\pm i\sigma_y,\pm i\sigma_z$. All loops in the same homotopy equivalent class $[N(\phi)]$ have the identical $SU(2)$-holonomy.

The fixed point condition $N(0)=N(2\pi)=D_{\rho_0,\varphi}$ is unphysical. Relaxing this and allowing un-restricted initial and end points, the homotopy classes of (un-pointed) loops are the five conjugacy classes in $\pi_1(\mathcal{G})$, \begin{align}\left[\mathbb{S}^1,\mathcal{G}_{A,C}\right]=\left\{\{\mathbb{I}\},\{-\mathbb{I}\},\{\pm i\sigma_x\},\{\pm i\sigma_y\},\{\pm i\sigma_z\}\right\}.\label{pi1GAC}\end{align} Here, we present two vortex prototypes. First, vortices with the $\pi$-holonomy $\{\pm i\sigma_z\}$ is topologically equivalent to $N_z^\pi(\phi)=R_z(\phi/2)D_{\rho_0,\varphi}R_z(\phi/2)^T$, where $R_z(\phi/2)=\exp(i\phi L_z/2)$ is the $\phi/2$ rotation in $SO(3)$ about the $z$-axis. For example, in the $A$ phase where $\varphi=0$, $D_{\rho_0,0}=\rho_0\mathrm{diag}(1,-1,0)/\sqrt{2}$ and the quadrupolar altermagnet parameter loop is \begin{align}N_z^\pi(\phi)=\frac{\rho_0}{\sqrt{2}}\begin{pmatrix}\cos\phi&\sin\phi&0\\\sin\phi&-\cos\phi&0\\0&0&0\end{pmatrix}.\label{pivortexA}\end{align} 
$\pi$-vortices $N^\pi_{x,y}$ with holonomy $\{\pm i\sigma_{x,y}\}$ can be generated by replacing the rotation matrix by $R_{x,y}(\phi/2)=\exp(i\phi L_{x,y}/2)$. Second, vortices with the $2\pi$-holonomy $\{-\mathbb{I}\}$ is topologically equivalent to $N^{2\pi}(\phi)=R_{\bf n}(\phi)D_{\rho_0,\varphi}R_{\bf n}(\phi)^T$, where $R_{\bf n}(\phi)=\exp(\phi{\bf n}\cdot{\bf L})$ is the $\phi$ rotation in $SO(3)$ about the ${\bf n}$ axis, for any unit vector ${\bf n}$. While $\pi$ and $2\pi$ vortices are topological, $4\pi$ vortices such as $N^{4\pi}(\phi)=R_{\bf n}(2\phi)D_{\rho_0,\varphi}R_{\bf n}(2\phi)^T$ are trivial. This is because the $4\pi$ twist $R_{\bf n}(2\phi)$, for $\phi\in[0,2\pi]$, is a contractible loop in $SO(3)$ and has trivial holonomy $U(2\pi)=\mathbb{I}$.

Next, we present vortices in the $B$ phase. The connected component of the order parameter space is the $SO(3)$ orbit $\mathcal{G}=\mathcal{G}_{\rho_0,\pi/6}$ defined in \eqref{SO3orbits} and is identical to the real projective space \eqref{quintetGSMB}. The fundamental group is $\pi_1(\mathcal{G})=\mathbb{Z}_2$. Since it is abelian, pointed and un-pointed homotopy classes are identical. The non-trivial loop is topologically equivalent to the $\pi$-vortex \begin{align}\begin{split}N_B^\pi(\phi)&=R_z(\phi/2)D_{\rho_0,\pi/6}R_z(\phi/2)^T\\&=\frac{\rho_0}{2\sqrt{6}}\begin{pmatrix}1&0&0\\0&1&0\\0&0&-2\end{pmatrix}+\frac{\sqrt{3}}{2}N^\pi_z(\phi),\end{split}\label{pivortexB}\end{align} where $D_{\rho_0,\pi/6}=\rho_0\mathrm{diag}(2,-1,-1)/\sqrt{6}$ and $N^\pi_z(\phi)$ is the $\pi$-vortex in the $A$ phase in \eqref{pivortexA}. Unlike in the $A$ and $C$ phases, here $2\pi$-vortices, such as $N^{2\pi}(\phi)=R_{\bf n}(\phi)D_{\rho_0,\pi/6}R_{\bf n}(\phi)^T$, are trivial because the $R_{\bf n}(\phi)$ loop, for any direction ${\bf n}$, is homotopically equivalent to the $R_x(\phi)$ loop in $SO(3)$, and $R_x(\phi)D_{\rho_0,\pi/6}R_x(\phi)^T=D_{\rho_0,\pi/6}$ is constant.

Besides homotopy groups, homology provides an alternative topological characterization of vortices. Each order parameter loop $N(\phi)$ is a map $\mathbb{S}^1\to\mathcal{G}$, which induces the homomorphism $N_\ast:H_1(\mathbb{S}^1)\to H_1(\mathcal{G})$ between the first singular homology groups. It assigns a vortex index $\mathrm{ind}[N(\phi)]=N_\ast(1|_{\mathbb{S}^1})$ in $H_1(\mathcal{G})$, where $1|_{\mathbb{S}^1}$ is the primitive cycle in $H_1(\mathbb{S}^1)=\mathbb{Z}$. The first homology group of the connected component of the order parameter space $\mathcal{G}$ is either (i) $H_1(\mathcal{G}_{\rho_0,\varphi})=D_2=\mathbb{Z}_2\times\mathbb{Z}_2$ in the $A$ and $C$ phases, for $-\pi/6<\varphi<\pi/6$, or (ii) $H_1(\mathcal{G}_{\rho_0,\pm\pi/6})=\mathbb{Z}_2$ in the $B$ phase, for $\varphi=\pi/6$. 

In case (i), the order parameter matrix $N(\phi)$ has distinct eigenvalues $\nu_{1,2,3}$, and it can be diagonalized into $N(\phi)=O(\phi)D_{\rho_0,\varphi}O(\phi)^T$. The orthogonal matrix $O(\phi)$ can be chosen continuously in $\phi$ from $0$ to $2\pi$, but it is in general not periodic, i.e.~$O(0)\neq O(2\pi)$. For example, the $\pi$-vortex \eqref{pivortexA} has $O(\phi)=R_z(\phi/2)$, which is not $2\pi$-periodic. The homological vortex index is the ordered spectrum \begin{align}\mathrm{ind}[N(\phi)]=\left((-1)^{s_1},(-1)^{s_2},(-1)^{s_3}\right)\label{homologicalindex1}\end{align} of the holonomy $O(2\pi)O(0)^T$, which in this case is a diagonal matrix with $\pm1$ diagonal entries. Since $O(\phi)$ has constant determinant, $\det(O(0))=\det(O(2\pi))$, the signs are correlated, $(-1)^{s_1+s_2+s_3}=1$, and therefore the vortex index $\mathrm{ind}[N(\phi)]$ belongs to the group $H_1(\mathcal{G})=\mathbb{Z}_2\times\mathbb{Z}_2$. For example, the $\pi$-vortex \eqref{pivortexA} has index $(-1,-1,1)$. Each of the three signs $(-1)^{s_j}$ is the Berry phase of the evolution of the real eigenvector ${\bf u}_j(\phi)$ of $N(\phi)$ with eigenvalue $\nu_j$. The real eigen-spaces of $\nu_j$ form a real line bundle $E_j=\bigcup_{\phi}\mathrm{span}_{\mathbb{R}}\{{\bf u}_j(\phi)\}$ over the circle $\mathbb{S}^1$ where $\phi$ resides, and $(-1)^{s_j}$ is the first Stiefel-Whitney class $[E_j]$ in $H_1(\mathbb{S}^1,\mathbb{Z}_2)=\mathbb{Z}_2$. The Berry phase $(-1)^{s_j}$ is negative when $E_j$ is the non-orientable M\"obius strip. 

In case (ii) in the $B$-phase when $\phi=\pm\pi/6$, the spectrum $\nu_1,\nu_2=\nu_3$ of $N(\phi)$ is degenerate. The real line bundle $E_1$ of eigenvalue $\nu_1$ and the plane bundle $E_1^\perp$ of the remaining degenerate eigenvalues are either both orientable or both non-orientable. Therefore, in this case, there is only one $\mathbb{Z}_2$ vortex index $\mathrm{ind}[N(\phi)]=(-1)^{s_1}$, which is the Berry phase of the non-degenerate real eigenvector ${\bf u}_1(\phi)$ of $N(\phi)$. For example, the sign is negative for the $\pi$-vortex in \eqref{pivortexB}.

The homological classification of the vortex index is convenient in that it maintains an abelian additive structure. If $\Omega$ is an open bounded orientable surface in real space, the boundary $\partial\Omega$ is a collection of (directed) loops $\mathcal{C}_1\cup\ldots\cup\mathcal{C}_N$. If the order parameter $N({\bf r})$ is non-singular on the boundary $\partial\Omega$, the total vortex flux through $\Omega$ is the sum of the vortex index on each loop from \eqref{homologicalindex1} \begin{align}\mathrm{ind}_{\Omega}\left[N({\bf r})\right]=\sum_{I=1}^N\mathrm{ind}\left[N|_{\mathcal{C}_I}\right],\label{homologicalindex2}\end{align} which is an element in the abelian group $H_1(\mathcal{G})$. The previous (un-pointed) homotopy classification $[\mathbb{S}^1,\mathcal{G}]$ in the $A,C$ phases in \eqref{pi1GAC} does not have a group structure and cannot be used in defining the vortex flux through a surface. On the other hand, the homological invariant \eqref{homologicalindex1} and \eqref{homologicalindex2} cannot distinguish between the $2\pi$-vortex (the $\{-\mathbb{I}\}$ class in \eqref{pi1GAC}) and the trivial vortex (the $\{\mathbb{I}\}$ class).

After classifying topological vortices in a quadrupolar altermagnet using the angular dependence of the order parameter, we now move on to the radial behavior of the altermagnetic strength near a vortex. The Landau energy \eqref{eq:quintetenergies} is minimized when $\delta E/\delta N=0$, i.e. \begin{align}\begin{split}\kappa\nabla^2N&=\left(-\alpha+2\beta I_2+3\gamma_1I_2^2\right)N\\&\quad\quad+3\gamma_2I_3\left({N^2}-\frac{1}{3}I_2\mathbb{I}\right)\end{split}\label{vortexEOM}\end{align} where $I_2=\rho_0^2n(r)^2$, $I_3=\rho^3_0n(r)^3\sin{(3\varphi)}/\sqrt{6}$. We assume the separation of the spatial radial and angular variables in the order parameter. \begin{align}N(r,\phi)=n(r)N(\phi),\label{vortexseparationofvariables}\end{align} where $n(r)$ is a positive scalar function of the radial position $r$ away from the vertical defect line. The altermagnetic strength $\sqrt{\mathrm{Tr}(N(r,\phi)^2)}=\rho_0n(r)$ increases from 0 at the vortex core at $r=0$, and asymptotically approaches $\rho_0=\sqrt{\mathrm{Tr}(N(\phi)^2)}$ in \eqref{eq:quintetGSABphases} away from the defect when $r$ is large. We present the case where $N(\phi)$ is the $\pi$-vortex $\{\pm i\sigma_z\}$ given in \eqref{pivortexA} in the $A$-phase, where $\varphi=0$ and $I_3=0$. 

\begin{figure}[H]
    \centering \includegraphics[width=0.99\linewidth]{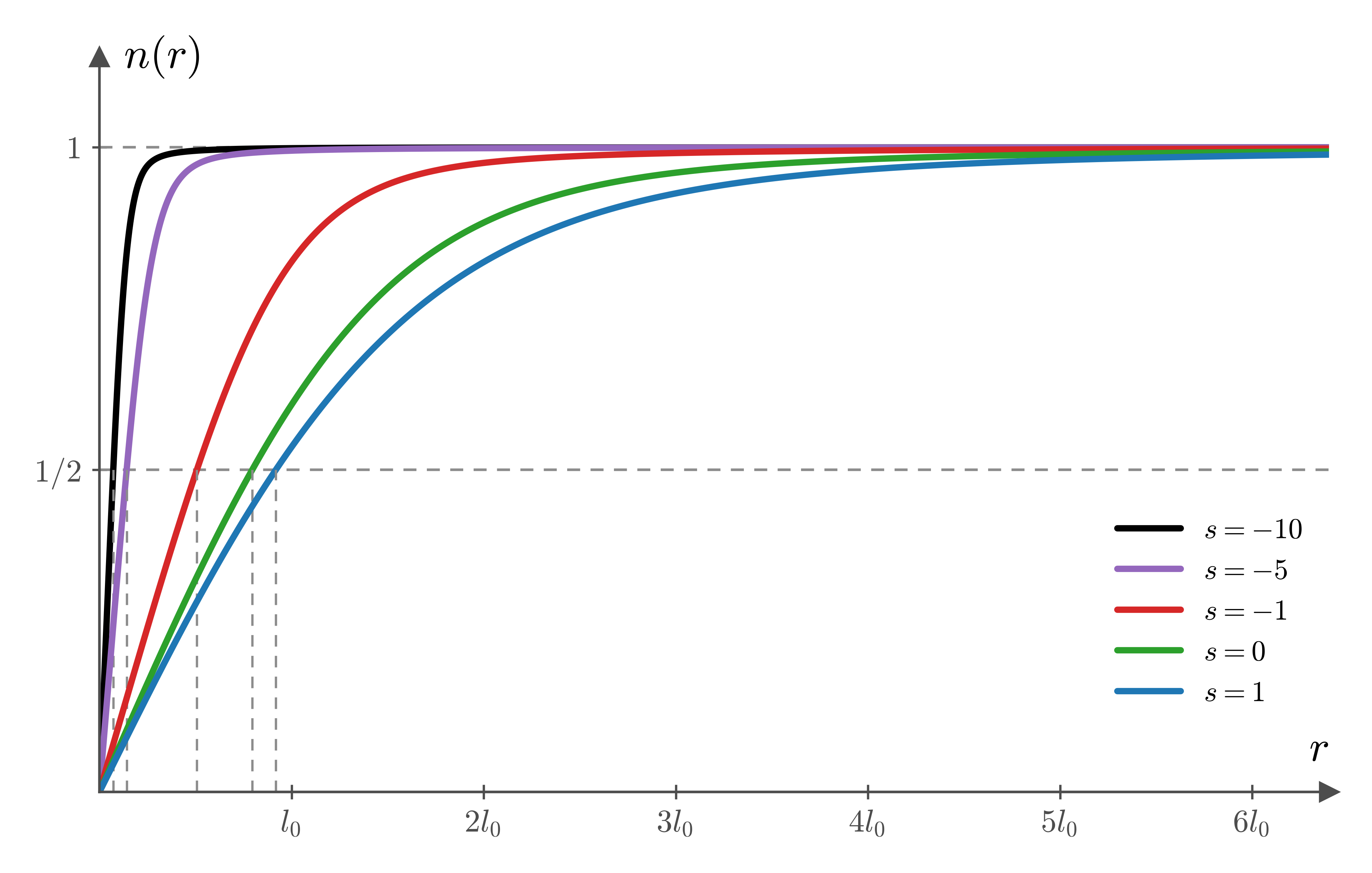}
    \caption{The quadrupolar altermagnetic strength $n(r)=\sqrt{\mathrm{Tr}(N({\bf r}){^2})}/\rho_0$ (in units of $\rho_0$ in \eqref{eq:quintetGSABphases}) at a distance $r$ away from the $\pi$-vortex line with homotopy class $\{\pm i\sigma_z\}$. The plots are generated by numerical solutions to the vortex equation \eqref{pivortexeq2} with a few chosen Landau parameter ratios $s=\beta/\sqrt{3\alpha\gamma_1}$.}
    \label{fig:pivortices}
\end{figure}

In this case, the Laplacian is \begin{align}\nabla^2N=\left[\frac{1}{r}\frac{d}{dr}\left(r\frac{dn(r)}{dr}\right)-\frac{n(r)}{r^2}\right]N^\pi(\phi).\end{align} By writing $x=r/l_0$ for $l_0=\sqrt{\kappa/\alpha}$, \eqref{vortexEOM} gives the 1-parameter family of non-linear differential equations \begin{align}\left[\frac{1}{x}\frac{d}{dx}\left(x\frac{d}{dx}\right)-\frac{1}{x^2}\right]n&=-n+Bn^3+Cn^5,\nonumber\\B=\frac{2\beta\rho_0^2}{\alpha}&=1-C,\label{pivortexeq2}\\C=\frac{3\gamma_1\rho_0^4}{\alpha}&=\left(\sqrt{1+s^2}-s\right)^2>0,\nonumber\end{align} controlled by the single dimensionless real parameter $s=\beta/\sqrt{3\alpha\gamma_1}$. Eq.~\eqref{pivortexeq2} can be solved numerically. Figure~\ref{fig:pivortices} plots the altermagnetic strength $n(r)$ at a distance $r$ away from the vortex line. 

For small $r$, $n(r)\ll1$ and the non-linear terms in \eqref{pivortexeq2} can be dropped, and the altermagnet strength $n(r)\propto J_1\left(r/l_0\right)$ is approximately proportional to the Bessel function and grows linearly immediately away from the vortex line. As the Landau parameter ratio $s=\beta/\sqrt{3\alpha\gamma_1}$ increases, the characteristic radius $r_0$ of the vortex -- where $n(r_0)=1/2$ -- increases monotonically, and the slope $dn/dr|_{r=0}\approx1/(2r_0)$ at the vortex core decreases monotonically. The characteristic radius is bounded above by $r_0<l_0$.  For large $r\gg l_0$, the altermagnet strength asymptotically approaches $n(r)\approx1-\frac{1}{2(1+C)}(r/l_0)^{-2}+O((r/l_0)^{-4})$, which obeys \eqref{pivortexeq2} up to $O((r/l_0)^{-4})$ terms. The Landau energy $E=L\int^Rrdrd\phi (\mathcal{E}[N(r,\phi)]-\mathcal{E}_0)$ of the vortex, above that of the defectless ground state, is logarithmic divergent $E\to2\pi\rho_0^2\kappa L\log(R/l_0)$ in large radial distance $R$ from the vortex, where $L$ is the length of the vortex. This is due to the kinetic exchange energy density $\kappa|\nabla N|^2$ and the long-range angular dependence $N(r\gg\lambda_0,\phi)\to\rho_0N(\phi)$. Hence, vortices appear only as logarithmically confined vortex anti-vortex pairs, vortex loops, or vortex lattices.

The separable ansatz \eqref{vortexseparationofvariables}  forces $N$ to vanish at the core by continuity.  However, continuity at $r=0$ only requires $N(0,\phi)$ to be invariant under rotations about the vortex line, which allows an additional possibility: the core is at the $\mathbb{R}P^2$ point $\varphi=\pm\pi/6$ with director along the $z$-axis. Indeed, the most general $\pi$-vortex about the $z$-axis that is symmetric under a spatial rotation combined with the corresponding rotation of the order parameter is
\begin{align}
N=\rho_0R_z(\tfrac{\phi}{2})\left[n_A(r)D_{1,0}+n_B(r)D_{\pi/6,1}^z\right]R_z(\tfrac{\phi}{2})^T,\label{pivortexRP2}
\end{align}
where $D_{1,0}=\mathrm{diag}(1,-1,0)/\sqrt{2}$ and $D_{1,\pi/6}^z=\mathrm{diag}(-1,-1,2)/\sqrt{6}$ are diagonal representatives of the $A$- and $B$-phase ground states. Since $D_{1,\pi/6}^z$ commutes with $R_z$, $N$ is continuous at $r=0$ $\iff$ $n_A(0)=0$, i.e.~the core is either $N=0$ or the $\mathbb{R}P^2$ point .

Cores of this type are known in uniaxial nematics. Schopohl and Sluckin found numerically that the core is biaxial, with a uniaxial order parameter of opposite sign along the $z$-axis at the center \cite{SchopohlSluckin87}. Using the same two-component ansatz as \eqref{pivortexRP2}, Di Fratta \emph{et al.} proved that this solution is the global minimizer of the Landau-de Gennes energy when the cubic term is small \cite{DiFratta16}. Our situation differs from the cases studied in liquid crystals as $\mathcal{T}$ symmetry of the disorderd phase only permits us to have even powers of $N$ in the Landau free energy. Moreover, we are interested in the $\pi$-vortex in the $A$ phase, which is the reverse situation. We now show when the $\mathbb{R}P^2$ core for a $\pi-$vortex in the $B-$phase is energetically favorable.

Substituting \eqref{pivortexRP2} into \eqref{vortexEOM} gives
\begin{align}\begin{split}
\mathcal{D}_2\,n_A&=M\,n_A-g\,P\,n_An_B,\\
\mathcal{D}_0\,n_B&=M\,n_B+\frac{g}{2}P\left(n_B^2-n_A^2\right),
\end{split}\label{pivortexRP2eq}\end{align}
where $\mathcal{D}_\ell=\frac{1}{x}\frac{d}{dx}\left(x\frac{d}{dx}\right)-\frac{\ell^2}{4x^2}$, $M=-1+Bn^2+Cn^4$, $P=n_B^3-3n_A^2n_B=n^3\sin(3\varphi)$, $n=\sqrt{n_A^2+n_B^2}$ and $g=\gamma_2\rho_0^4/\alpha=\gamma_2C/(3\gamma_1)$, with $n_A(0)=n_B'(0)=0$ and $n_A(\infty)=1$, $n_B(\infty)=0$. Setting $n_B=0$ recovers \eqref{pivortexeq2}, as expected. Notice that $n_B$ has no centrifugal term ($l=0$), i.e. an $\mathbb{R}P^2$ core costs no gradient energy and avoids the cost of suppressing the altermagnetic strength, at the expense of the anisotropy $\propto\gamma_2$.

\begin{figure}[H]
    \centering
    \includegraphics[width=0.99\linewidth]{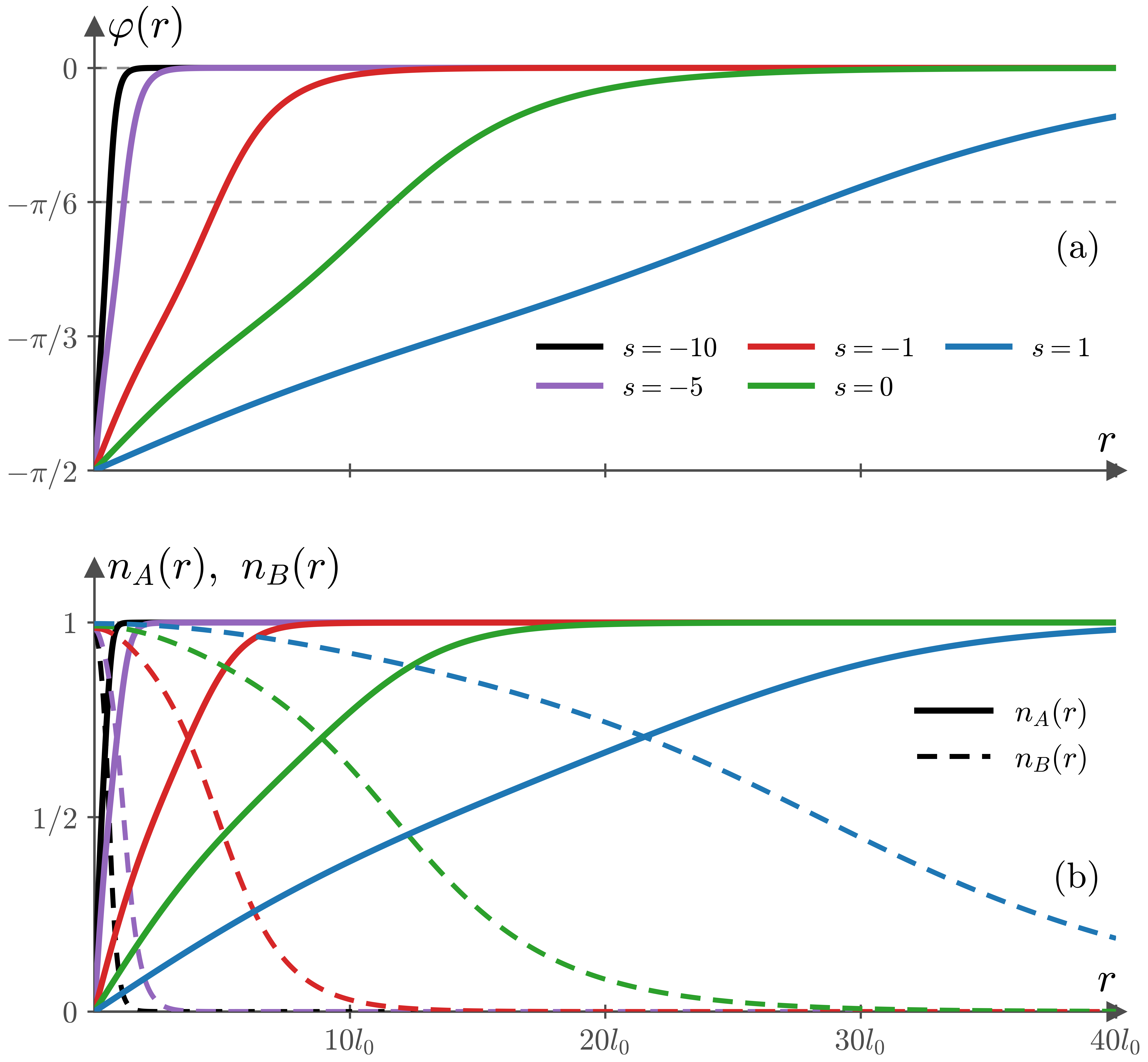}
    \caption{$\varphi(r)$, $n_A(r)$ (solid), and $n_B(r)$ (dashed) of the $\pi$-vortex \eqref{pivortexRP2} with an $\mathbb{R}P^2$ core, from \eqref{pivortexRP2eq} with $\gamma_2/\gamma_1=0.1$, for the same Landau parameter ratios $s=\beta/\sqrt{3\alpha\gamma_1}$ as in figure~\ref{fig:pivortices}. $\varphi(r)$ is unfolded from its domain $[-\pi/6,\pi/6]$ to $[-\pi/2,0]$}
    \label{fig:RP2profile}
\end{figure}

\begin{figure}[H]
    \centering
    \includegraphics[width=0.99\linewidth]{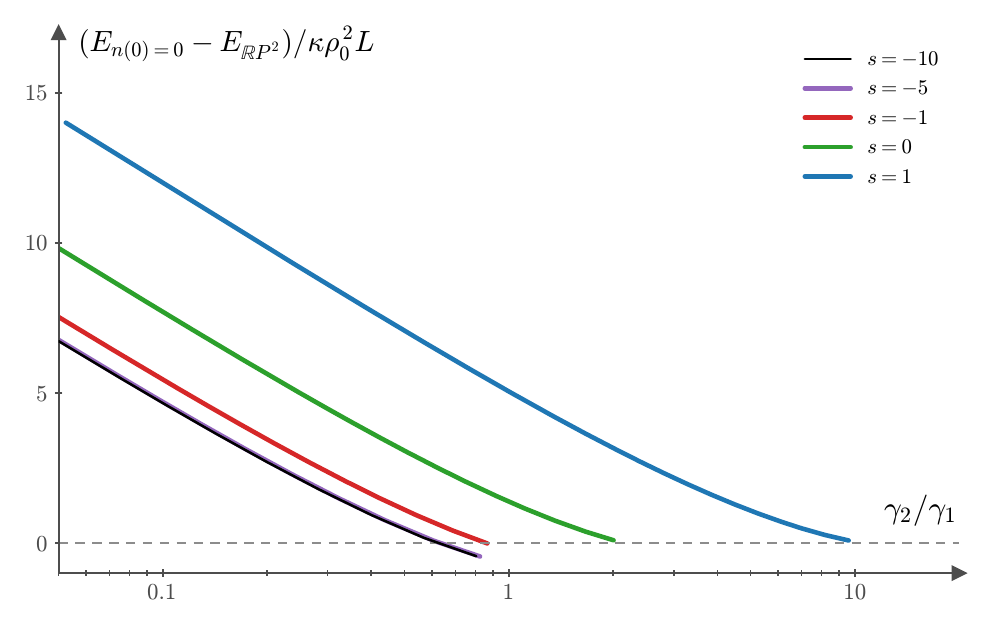}
    \caption{Energy per unit length gained by the $\mathbb{R}P^2$ core relative to the separable solution, for a system of radius $R=100\,l_0$. Each curve ends where the solution with an $\mathbb{R}P^2$ core ceases to exist.}
    \label{fig:RP2energy}
\end{figure}

Figure~\ref{fig:RP2profile} shows the numerical solutions of \eqref{pivortexRP2eq} for $\gamma_2/\gamma_1=0.1$ and the same values of $s$ as in Fig.~\ref{fig:pivortices}. As shown in figure~\ref{fig:RP2energy}, the $\mathbb{R}P^2$ core lowers the energy of the vortex for sufficeintly small values of $\gamma_2/\gamma_1$ for all ploted values of $s$. 

\begin{figure}[H]
    \centering
    \includegraphics[width=0.99\linewidth]{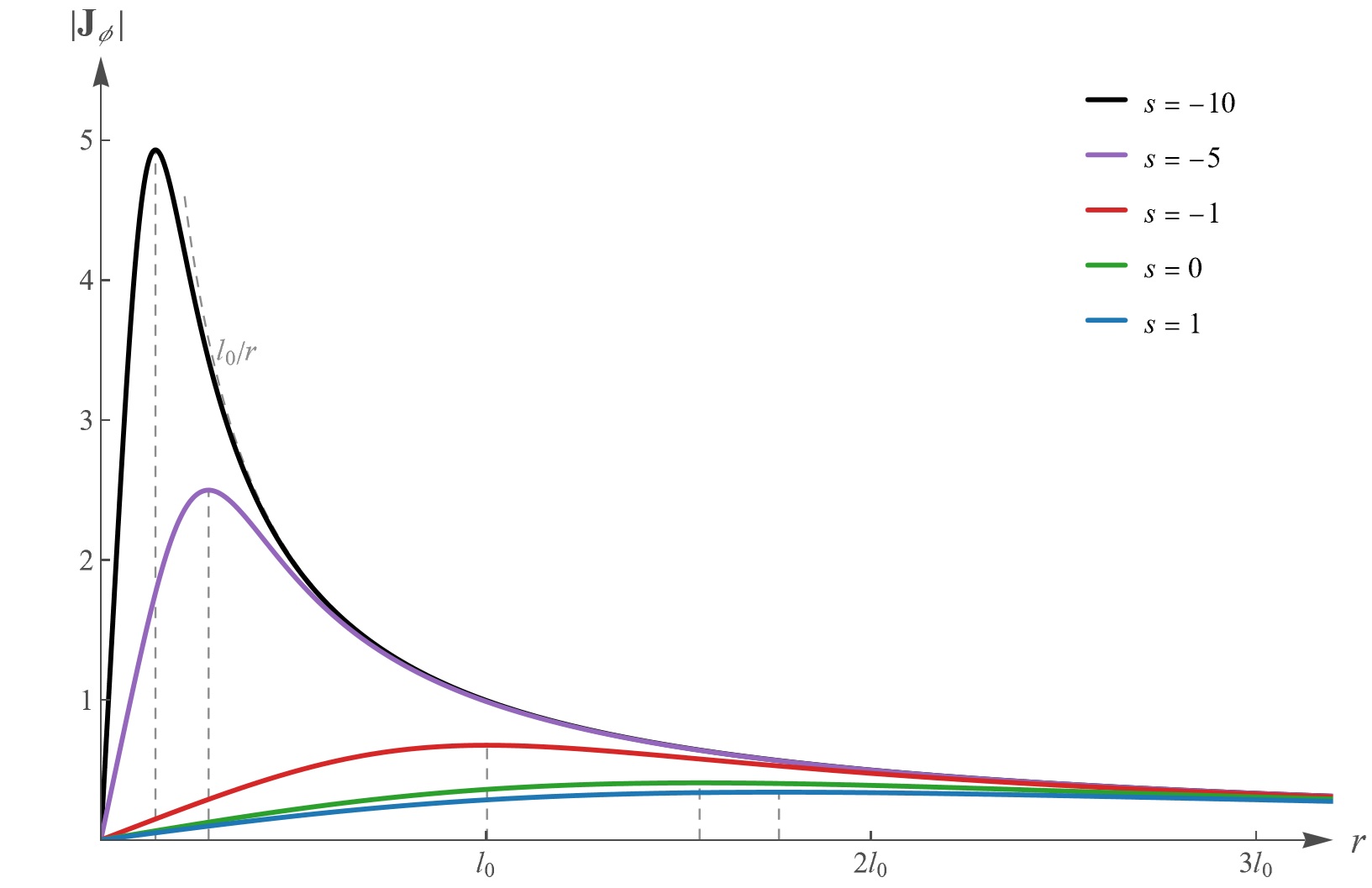}
    \caption{Magnitude of the spin angular momentum current (in units of $2\kappa\rho_0^2/l_0$) from \eqref{spincurrent} versus distance $r$ away from the vortex. $|{\bf J}_\phi|=2\kappa\rho_0^2n(r)^2/r$ where $n(r)$ are the altermagnetic strengths in figure~\ref{fig:pivortices}.}
    \label{fig:spincurrent}
\end{figure}

The spin part of the angular momentum Noether current density is the $\mathfrak{so}(3)$-valued vector field \begin{align}\begin{split}{\bf J}_{ab}({\bf r})&=2\kappa\left[N({\bf r}),\nabla N({\bf r})\right]_{ab}\\&=-2\kappa\rho_0^2\frac{n(r)^2}{r}(L_z)_{ab}\hat{\bf e}_\phi.\end{split}\label{spincurrent}\end{align} To see this, under an infinitesimal rotation of the order parameter $N\to RNR^T=N+[\boldsymbol\omega,N]+O(\omega^2)$, for $R_{ab}=\exp(\boldsymbol\omega)_{ab}=\delta_{ab}+\omega_{ab}+O(\omega^2)$, \begin{align}\begin{split}\delta_{\boldsymbol\omega}N_{ab}\frac{\delta\mathcal{E}}{\delta(\partial_i N_{ab})}&=2\kappa\mathrm{Tr}\left([\boldsymbol\omega,N]\partial_iN\right)\\&=2\kappa\mathrm{Tr}\left(\boldsymbol\omega[N,\partial_iN]\right),\end{split}\end{align} which equals $-\omega_{ab}J_{i,ab}=\mathrm{Tr}(\boldsymbol\omega J_i)$, for any infinitesimal anti-symmetric matrix $\boldsymbol\omega$ in $\mathfrak{so}(3)$. The second equality of \eqref{spincurrent} is obtained by directly applying \eqref{vortexseparationofvariables} for the $\pi$-vortex $N(\phi)$ defined in \eqref{pivortexA}. In this case, far away from the vortex, $[N(\phi),\partial_\phi N(\phi)]=-\rho_0^2L_z$ is the angular momentum about the $z$-axis, which is parallel to the zero eigen-direction of $N$, i.e.~the momentum direction ${\bf p}$ where the electronic altermagnetic potential $U_A({\bf r},{\bf p})$ in \eqref{eq: altermagnetic potential} vanishes. Eq.\eqref{spincurrent} shows that there is a circular spin angular momentum current around the vortex line. The magnitude of the current density is shown in figure~\ref{fig:spincurrent}. It increases linearly close to the vortex line, and falls off algebraically $\sim1/r$ at large distances. The maximum position of the current density and the mean radius of the current density increase monotonically as the Landau parameter ratio $s=\beta/\sqrt{3\alpha\gamma_1}$ increases. For the $\mathbb{R}P^2$ core \eqref{pivortexRP2}, $D^z_{\pi/6,1}$ commutes with $L_z$ and $D_{0,1}$, and thus $n(r)^2$ in \eqref{spincurrent} is replaced by $n_A(r)^2$, i.e.~the current still vanishes at the core even though the order parameter does not.

\begin{figure}[H]
    \centering
    \includegraphics[width=0.99\linewidth]{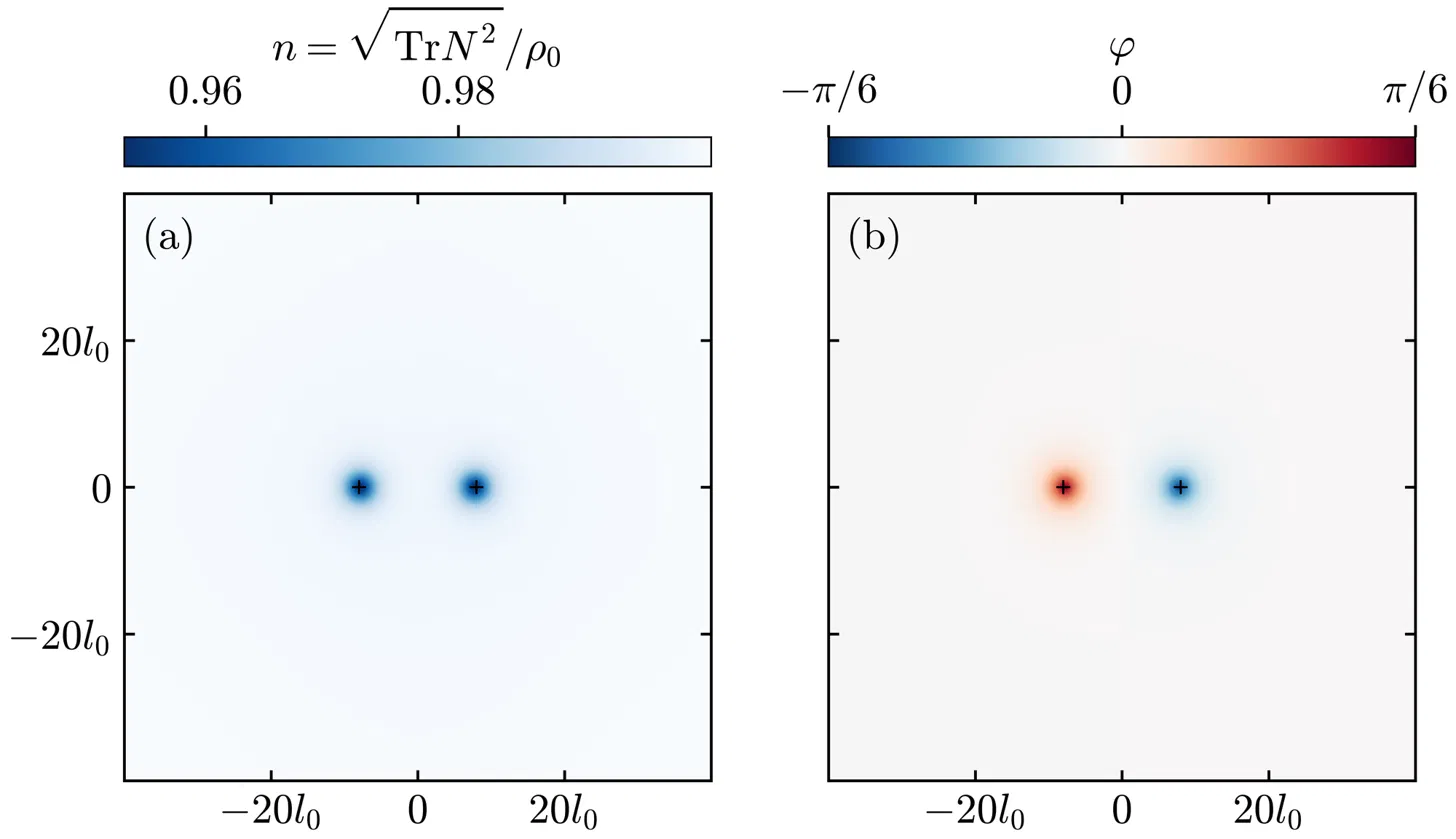}
    \caption{The minimum energy $\pi$-vortex $\{\pm i\sigma_z\}$ in the $A$ phase on a square of side $80\,l_0$, for $s=0$ and $\gamma_2/\gamma_1=1$. (a) The altermagnetic strength $n=\sqrt{\mathrm{Tr}(N^2)}/\rho_0$. (b) $\sin(3\varphi)=\sqrt{6}I_3/I_2^{3/2}$, which is $0$ in the $A$ phase and $\pm1$ at the $\mathbb{R}P^2$ points $\varphi=\pm\pi/6$. The vortex has split into two $\pi$-vortices whose cores ($+$) are at $\varphi=\pi/6$ and $\varphi=-\pi/6$.}
    \label{fig:pivortexsplit}
\end{figure}

Although the $\mathbb{R}P^2$ core avoids the cost of suppressing the altermagnetic strength, the solution \eqref{pivortexRP2} is in fact not the minimum energy solution either. Indeed, the $\pi$-vortex $\{\pm i\sigma_z\}$ is topologically allowed to split into the $\pi$-vortices $\{\pm i\sigma_x\}$ and $\{\pm i\sigma_y\}$, since $i\sigma_x\,i\sigma_y=-i\sigma_z$. To see if this process is energetically favorable, we consider the order parameter far away from the core, $N(\infty,\phi)=\rho_0R_{\hat{\bf u}}(\phi/2)D_{0,1}R_{\hat{\bf u}}(\phi/2)^T$. The energy cost of such a $\phi$ dependence is governed by the kinetic term
\begin{align}\begin{split}
&\kappa\,\mathrm{Tr}\left(\frac{1}{r}\partial_\phi N\right)^2=\kappa\frac{\rho_0^2}{4r^2}I_{\hat{\bf u}},\\
&I_{\hat{\bf u}}=\mathrm{Tr}\left(\partial_\theta\left.\left[R_{\hat{\bf u}}(\theta)D_{1,0}R_{\hat{\bf u}}(\theta)^T\right]\right|_{\theta=0}\right)^2.
\end{split}\label{quintetfarfield}\end{align}
Integrating \eqref{quintetfarfield} over an annulus from the core radius $r_c$ to $R$, we find
\begin{align}
E_{\rm far}=2\pi\kappa\rho_0^2L\left(\frac{1}{2}\right)^2I_{\hat{\bf u}}\ln\left(\frac{R}{r_c}\right),
\end{align}
where $I_z=4$, which recovers the logarithmic divergence above, while $I_x=I_y=1$, since rotations about the $x$ and $y$ axes only mix the zero eigenvalue of $D_{1,0}$ with $\pm1/\sqrt{2}$. Now let us consider the scenario where the two vortices are a distance $d$ apart, with $r_c\ll d\ll R$. Within a distance $d$ of either core, each vortex is seen alone, while for $r>d$ only the total holonomy $\{\pm i\sigma_z\}$ is seen. Thus,
\begin{align}\begin{split}\label{eq:quintet vortex split}
E_\pi-E_{\pi_x+\pi_y}&=2\pi\kappa\rho_0^2L\left(\frac{1}{2}\right)^2\left(I_z-I_x-I_y\right)\ln\left(\frac{d}{r_c}\right)\\
&=\pi\kappa\rho_0^2L\ln\left(\frac{d}{r_c}\right)>0,
\end{split}\end{align}
up to the difference in core energies. In other words, the two vortices repel with force $\pi\kappa\rho_0^2L/d$, and it is energetically favorable for the $\pi$-vortex to split. Indeed, minimizing the energy over all $N(r,\phi)$ on a square of side $80\,l_0$ with $N=\rho_0N(\phi)$ on its edges, for $s=0$ and $\gamma_2/\gamma_1=1$, we find two vortices a distance $d\approx16\,l_0$ apart. The energy of this solution is $\approx9.0\,\kappa\rho_0^2L$ lower than the solution with an $\mathbb{R}P^2$ core (figure~\ref{fig:pivortexsplit}). Each core is again at an $\mathbb{R}P^2$ point, with $\varphi=\pi/6$ for one and $\varphi=-\pi/6$ for the other. At the vortex core, the value of the order paramater dips below its bulk value of 1 to $n\approx0.953$

\begin{figure}[H]
    \centering
    \includegraphics[width=0.99\linewidth]{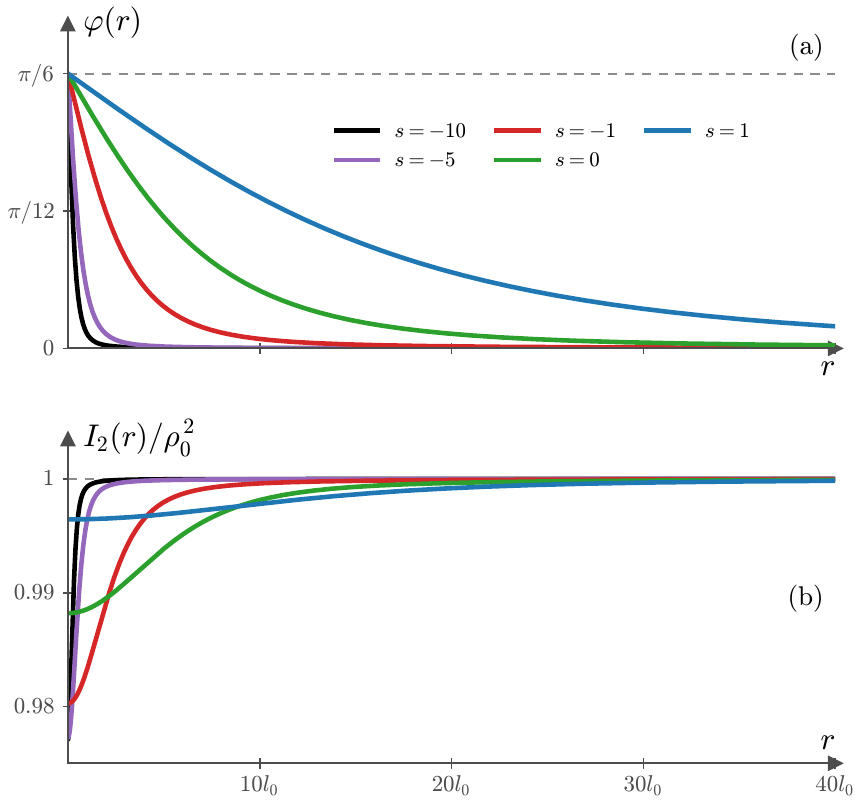}
    \caption{The  $I_2(r)$ and $\phi(r)$ of the $\pi$-vortex $\{\pm i\sigma_x\}$ \eqref{pivortexRP2x}, from \eqref{pivortexRP2eq} with $\mathbb{R}P^2$ core, for $\gamma_2/\gamma_1=0.1$ and the same Landau parameter ratios $s=\beta/\sqrt{3\alpha\gamma_1}$ as in figure~\ref{fig:pivortices}. The core is at the $\mathbb{R}P^2$ point $N(0)=\rho_0n_B(0)N_B^x$.}
    \label{fig:sigmaxprofile}
\end{figure}

Having shown that the $\{\pm i\sigma_x\}$ and $\{\pm i\sigma_y\}$ vortices are the fundamental vortices in the $A$ phase, we present the $\{\pm i\sigma_x\}$ vortex solution. We take
\begin{align}
N(r,\phi)=R_x(\phi/2)\,M(r)\,R_x(\phi/2)^T,\label{pivortexRP2x}
\end{align}
where $M(\infty)=\rho_0D_{1,0}$, and single-valuedness requires $M(r)$ to be invariant under $R_x(\pi)$. Continuity at $r=0$ requires $M(0)$ to be invariant under all rotations about the $x$-axis, i.e.~$M(0)$ is either zero or uniaxial along the $x$-axis, which is the $\mathbb{R}P^2$ point $\varphi=\pi/6$. Notice that $D_{1,0}$ already has a nonzero component along this uniaxial state, and thus no symmetry forces $M(0)=0$. Indeed, minimizing the energy we find that the core is at the $\mathbb{R}P^2$ point for all $s$ (Fig.~\ref{fig:sigmaxprofile}). As $r$ decreases, $\varphi$ goes from the $A$ phase $\varphi=0$ to $\varphi=\pi/6$ at the core, while $I_2$ stays close to $\rho_0^2$, with $I_2(0)$ between $0.977\rho_0^2$ for $s=-10$ and $0.996\rho_0^2$ for $s=1$. In other words, the order parameter does not vanish at the core, and instead moves along the orbit space from the $A$ point to the $\mathbb{R}P^2$ point, over a distance that increases with $s$. For $s=0$ and $\gamma_2/\gamma_1=1$, $I_2(0)=0.910\rho_0^2$, which agrees with the cores in Fig.~\ref{fig:pivortexsplit}.

\subsubsection{Monopoles, 2D skyrmions, and periodic flux cycles}\label{sec:quadrupolar2Dskyrmions}
From table~\ref{tab:spin2homotopy}, we see that $\pi_2(\mathcal{G}_{A,C})=0$ are trivial, while the $B$-phase has a non-trivial second homotopy group $\pi_2(\mathcal{G}_B)=\mathbb{Z}$ and supports topological monopole point defects in 3D and skyrmion textures in 2D. The connected component $\mathcal{G}_{\rho_0,\pi/6}=\mathbb{R}P^2$ of the order parameter space $\mathcal{G}_B$ is identical to that of a chiral nematic liquid crystal, whose topological defects are well-studied, for example in ref.~\onlinecite{WrightMermin89,FukudaZumer11}. Here, we review and present the connection to altermagnets.

The altermagnetic order parameters in the connected component $\mathcal{G}_{\rho_0,\pi/6}=\mathbb{R}P^2$ are traceless symmetric $3\times3$ matrices $N$ with degenerate negative eigenvalues. Such matrices can be expressed using a vector ${\bf a}=(a_1,a_2,a_3)$ \begin{align}N_{ij}=a_ia_j-\frac{1}{3}|{\bf a}|^2\delta_{ij}.\label{eq:spin2N from director}\end{align} This expression has an internal $\mathbb{Z}_2$ symmetry and is invariant under ${\bf a}\to-{\bf a}$. The length of the vector $a_0=|{\bf a}|$ is related the isotropic invariants of $N$ by $I_2=\mathrm{Tr}(N^2)=\rho_0^2=2a_0^4/3$ and $I_3=\mathrm{Tr}(N^3)=\rho_0^3/\sqrt{6}=2a_0^6/9$.

We first describe the topological classification of isolated skyrmions in 2D and monopoles in 3D. If the skyrmion texture $N({\bf r})$ on a 2D disc $D$ (or a thin 3D layer) has a fixed boundary condition $N|_{\partial D}=N_0$, then the domain space can be regarded as a 2D sphere $\mathbb{S}^2=D/\partial D$ by collapsing the boundary of the disc to a point $x_0$.  Since $D/\partial D$ is simply connected, the skyrmion texture map $N:(D,\partial D)\to(\mathbb{R}P^2,N_0)$ can be lifted to a unique continuous vector field ${\bf a}:(D,\partial D)\to(\mathbb{S}^2,{\bf n}_0)$ obeying \eqref{eq:spin2N from director}, where ${\bf n}_0$ is a fixed vector that corresponds to $N_0$. Therefore, 2D skyrmions in a quadrupolar altermagnet in its $B$-phase with a fixed boundary condition have the same $\mathbb{Z}$ topological classification as 2D skyrmions in a helical ferromagnet or a triplet altermagnet discussed previously in section~\ref{sec:tripletskyrmions}. The skyrmion charge number is the Brouwer degree in \eqref{eq: triplet degree}. 

The topological classification of monopoles in 3D are related to but slightly different from that of skyrmions in 2D. A single monopole point defect in 3D real space is surrounded by a sphere $\mathbb{S}^2=\partial B$, where $B$ is a 3D ball containing the monopole at its center. At large radius, the order parameter is a map $N:\partial B\to\mathbb{R}P^2$ without a fixed point. The free (un-pointed) homotopy classification of such maps is \begin{align}\left[\mathbb{S}^2,\mathbb{R}P^2\right]=\mathbb{N},\label{freeS2RP2}\end{align} the set of natural numbers $0,1,2,\ldots$. Eq.\eqref{freeS2RP2} is the quotient of the pointed homotopy group $\pi_2(\mathbb{R}P^2)=\mathbb{Z}$ by the action from $\pi_1(\mathbb{R}P^2)=\mathbb{Z}_2$, which flips the sign of the integers. To see this, we again lift the order parameter function $N({\bf r})$ to a continuous vector field ${\bf a}({\bf r})$ that satisfies \eqref{eq:spin2N from director}. However, since there is no fixed base-point, the opposite vector field $-{\bf a}({\bf r})$ also satisfies \eqref{eq:spin2N from director}. These two vector fields have opposite Brouwer degrees in \eqref{eq: triplet degree} and the sign ambiguity reduces the free homotopy classification to to set $\mathbb{Z}/\mathbb{Z}_2=\mathbb{N}$. Unlike ferromagnets and triplet altermagnets discussed in section~\ref{sec:tripletskyrmions}, the monopole charge number in a quadrupolar altermagnet cannot be summed. For instance, the number of primitive monopoles inside a 3D ball does not determine the natural number classification \eqref{freeS2RP2} of the order parameter $N({\bf r})$ on the spherical boundary surface.

We now address the energetic stability of 2D skyrmions. (Here we only consider the flux-less case.) The director vector field expression \eqref{eq:spin2N from director} gives the following equalities in the gradient terms \begin{align}\begin{split}\label{eq:quintet to triplet derivs}&\mathrm{Tr}\left(\partial_iN\partial^iN\right)=2a_0^2|\nabla{\bf a}|^2-\frac{4}{3}\left|{\bf a}\cdot\nabla{\bf a}\right|^2,\\&\varepsilon_{ijk}N_{li}\partial_j N_{kl}=a_0^2{\bf a}\cdot\left(\nabla\times{\bf a}\right).\end{split}\end{align} If the Landau potential parameters in \eqref{eq:quintet N rotation} are strong so that $a_0=|{\bf a}|=(3\rho_0^2/2)^{1/4}$ is pinned, ${\bf a}\cdot\nabla{\bf a}=\nabla({\bf a}\cdot{\bf a})/2=0$ and skyrmions can be stabilized by a similar potential to \eqref{DMIanisotropy} that includes a Dzyaloshinsky–Moriya interaction (DMI) term $\varepsilon_{ijk}N_{li}\partial_j N_{kl}$ and an out-of-plane altermagnetic anisoptropy term such as 
\begin{align} \label{eq:quintet to triplet anisotropy}\left[3\mathrm{Tr}\left(P_zN^2\right)/a_0^2-2\mathrm{Tr}\left(P_zN\right)\right]^2=\left[|{\bf a}|^2-({\bf a}\cdot\hat{\bf z})^2\right]^2\end{align} where $P_z$ is the diagonal projection matrix $\mathrm{diag}(0,0,1)$. The energy minimizing skyrmion solutions can be found in section~\ref{sec:tripletskyrmions} below \eqref{skyrmionE1} for a single isolated skyrmion and below \eqref{SkLEnergy} for a 2D skyrmion lattice (SkL). (See figure~\ref{fig:hexagonSkL} for the vector field plot of the hexagonal SkL.)

There are subtle distinctions between the topological classification of skyrmion lattices in a quadrupolar altermagnet versus those in helical ferromagnets and triplet altermagnets discussed in section~\ref{sec:tripletskyrmions}. Such distinctions have been addressed in nematic liquid crystals~\cite{Janich87,SachsHien99,BryanChenthesis}. The order parameter of a periodic skyrmion lattice in a quasi-2D quadrupolar altermagnet is a map $N:\mathbb{T}^2\to\mathbb{R}P^2$, where the 2D torus $\mathbb{T}^2=\mathbb{S}^1\times\mathbb{S}^1$ is the unit-cell of the periodic lattice in real space. The topological classification of such maps depends on the fluxes of the two 1-cycles in the torus that are classified by $\pi_1(\mathbb{R}P^2)=\mathbb{Z}_2$. We first present the case when fluxes are absent, i.e.~the restrictions $N(\phi)$ on both 1-cycles $\mathbb{S}^1$ are trivial loops in $\mathbb{R}P^2$. In this case, the order parameter map $N({\bf r})$ can be continuously deformed into one that is constant on the boundary of the unit-cell  $\mathbb{S}^1\vee\mathbb{S}^1$ (i.e. the 1-skeleton), which is two circles joined by a point. By collapsing $\mathbb{S}^1\vee\mathbb{S}^1$ to a single point, $\mathbb{S}^2=\mathbb{T}^2/(\mathbb{S}^1\vee\mathbb{S}^1)$ and $N({\bf r})$ is a now map $\mathbb{S}^2\to\mathbb{R}P^2$. Since there is no fixed base-point, such maps are homotopically classified by \eqref{freeS2RP2}. \begin{align}\left[\mathbb{T}^2,\mathbb{R}P^2\right]_0=\mathbb{N}\label{T2RP20}\end{align} where the subscript $0$ indicates the condition that 1D fluxes are absent, in other words, the induced homomorphism $N_\ast:\pi_1(\mathbb{T}^2)\to\pi_1(\mathbb{R}P^2)$ is trivial. Examples of such skyrmion lattices can be extracted from those in the triplet altermagnetic case in section~\ref{sec:tripletskyrmions}. Substituting the periodic vector fields ${\bf a}_\square({\bf r})$ and ${\bf a}_\Delta({\bf r})$ from \eqref{periodicsquareskyrmion} and \eqref{periodichexagonskyrmion} into \eqref{eq:spin2N from director} gives periodic textures $N_\square({\bf r})$ and $N_\Delta({\bf r})$.

The presence of 1D fluxes in the texture $N({\bf r})=N(x,y)$ alters the topological classification. The non-trivial flux prohibits the lifting of the order parameter map $N:\mathbb{T}^2\to\mathbb{R}P^2$ to a continuous vector field ${\bf a}:\mathbb{T}^2\to\mathbb{S}^2$ from \eqref{eq:spin2N from director}. Restricting to textures $N(x,y)$ where there is a $\pi$-flux in the $x$ cycle, the free (un-pointed) homotopy classification is the cyclic group $\left[\mathbb{T}^2,\mathbb{R}P^2\right]_1=\mathbb{Z}_4$. The four homotopy classes can be represented by the models~\cite{Janich87,SachsHien99} \begin{align}\begin{split}&N_k(x,y)=R_k(x,y)D_{\rho_0,\pi/6}R_k(x,y)^T\\&R_k(x,y)=R_z\left(\pi i\left(\frac{x}{\mathsf{c}_1}+k\frac{y}{\mathsf{c}_2}\right)\right),\label{T2RP2vortexA}\end{split}\end{align} for $k=-1,0,1,2$, where $\mathsf{c}_{1,2}$ are the lattice periods. \begin{align}R_z(\phi)=e^{i\phi L_z}=\left(\begin{smallmatrix}\cos\phi&-\sin\phi&0\\\sin\phi&\cos\phi&0\\0&0&1\end{smallmatrix}\right)\label{Rzphi}\end{align} is the 3D rotation about the $(001)$-axis, and $D_{\rho_0,\pi/6}$ is the diagonal matrix $\rho_0\mathrm{diag}(2,-1,-1)/\sqrt{6}$. The four textures above are homotopically distinct, while $N_k\simeq N_{k+4}$ are equivalent. Including the reflected textures $x\leftrightarrow y$, overall there is a set of six distinct homotopy classes of 2D periodic textures with non-trivial 1D fluxes. The models are \begin{align}\begin{split}&N_{k_1k_2}(x,y)=R_{k_1k_2}(x,y)D_{\rho_0,\pi/6}R_{k_1k_2}(x,y)^T\\&R_{k_1k_2}(x,y)=R_z\left(\pi i\left(k_1\frac{x}{\mathsf{c}_1}+k_2\frac{y}{\mathsf{c}_2}\right)\right),\label{T2RP2vortexB}\end{split}\end{align} where $(k_1,k_2)=(1,0)$, $(1,1)$, $(1,2)$, $(1,-1)$, $(0,1)$, and $(2,1)$. The 1D flux is determined by the induced homomorphism $N_\ast:\pi_1(\mathbb{T}^2)=\mathbb{Z}^2\to\pi_1(\mathbb{R}P^2)=\mathbb{Z}_2$, which sends $(m,n)$ to $l_1m+l_2 n$ mod 2, where $l_1=N_\ast(1,0)$, $l_2=N_\ast(0,1)$ mod 2. Hence, there are four possible flux cycle scenarios, $(l_1,l_2)=(0,0)$, $(1,0)$, $(0,1)$, and $(1,1)$, where $l_{1,2}$ indicate whether a $\pi$-flux is present/absent in the $x$ and $y$ cycles. The $\mathbb{N}$ classification in \eqref{T2RP20} applies to the flux-less case $(0,0)$. In each of the other three cases with a fixed non-trivial $(l_1,l_2)\neq0$, the $N({\bf r})$ textures are classified by the set \begin{align}\left[\mathbb{T}^2,\mathbb{R}P^2\right]_{l_1l_2}=\mathbb{Z}_2.\label{T2RP21}\end{align}

A non-trivial periodic skyrmion lattice in \eqref{T2RP20}, where fluxes are absent along the lattice 1-cycles, must have a surjective order parameter map $N:\mathbb{T}^2\to\mathbb{R}P^2$, which covers the entire connected component of the order parameter space over a lattice unit-cell. On the other hand, when fluxes are present along a 1-cycle, the topological examples in \eqref{T2RP2vortexB} and \eqref{T2RP2vortexB} have images lying entirely on a 1D great circle in $\mathbb{R}P^2$. Therefore, we refer to the six topological textures in \eqref{T2RP21} as 2D periodic flux cycles rather than skyrmion lattices.

Topological fluxes can also arise in the $A$ and $C$ phases of a quadrupolar altermagnet because of the non-trivial homotopy classification from \eqref{pi1GAC}. Consequently, they lead to non-trivial 2D periodic flux cycles $N:\mathbb{T}^2\to\mathbb{S}^3/Q_8$, where $\mathbb{S}^3/Q_8$ is the connected component of the order parameter space of the $A$ and $C$ phases. We now present the topological classification of such 2D periodic flux cycles. First, the allowed flux classes $[V_{x,y}]$, in $[\mathbb{S}^1,\mathbb{S}^3/Q_8]$ from \eqref{pi1GAC}, along the $x$ and $y$ cycles in the periodic unit-cell $\mathbb{T}^2$ are restricted. In order for the order parameter texture $N({\bf r})$ to extend continuously from the 1-skeleton $\mathbb{S}^1\vee\mathbb{S}^1$ to the entire unit-cell $\mathbb{T}^2=\mathbb{S}^1\times\mathbb{S}^1$, the flux classes in the $x,y$ cycles must be represented by commuting elements in $Q_8$, i.e. \begin{align}\label{eq:2D flux commutator}V_xV_yV_x^{-1}V_y^{-1}=1.\end{align} This is because the cycle combination $xyx^{-1}y^{-1}$ is the boundary of the interior of the unit-cell, which is the 2-cell of $\mathbb{T}^2$. Moreover, the free (un-pointed) homotopy classification of flux 2-tuples $(V_x,V_y)$ only depends on the conjugacy class \begin{align}\label{eq:quintet commuting pairs} [V_x,V_y]=\left\{(gV_xg^{-1},gV_yg^{-1}):g\in Q_8\right\},\end{align} which un-fix the basepoint by quotienting off the action of $\pi_1(\mathbb{S}^3/Q_8)=Q_8$. 

The trivial and $2\pi$ flux classes $\{\mathbb{I}\},\{-\mathbb{I}\}$ are in the center of $Q_8$, and correspond to the 4 homotopy classes of central 2D periodic flux cycles \begin{align}\begin{split}\left[V_x,V_y\right]&=\left[\mathbb{I},\mathbb{I}\right],\left[\mathbb{I},-\mathbb{I}\right],\left[-\mathbb{I},\mathbb{I}\right],\left[-\mathbb{I},-\mathbb{I}\right],\end{split}\label{central2Dcycles}\end{align} where the first is the trivial class. A non-central 2D periodic flux cycle contains at least one $\pi$-flux. There are 18 non-central classes \begin{align}\begin{split}\left[V_x,V_y\right]=&\;\left[i\sigma_j,\mathbb{I}\right],\left[i\sigma_j,-\mathbb{I}\right],\left[i\sigma_j,i\sigma_j\right],\label{noncentral2Dcycles}\\&\;\left[\mathbb{I},i\sigma_j\right],\left[-\mathbb{I},i\sigma_j\right],\left[i\sigma_j,-i\sigma_j\right],\end{split}\end{align} where $j=x,y,z$. Non-commuting flux classes, such as $\left(i\sigma_x,i\sigma_y\right)$, are forbidden in bi-periodic cycles. Focusing on the $A$-phase, examples of bi-periodic flux cycles can be given by \begin{align}\begin{split}N(\phi_x,\phi_y)&=R_z(\phi)D_{\rho_0,0}R_z(\phi)^T,\quad\\&=\frac{\rho_0}{\sqrt{2}}\begin{pmatrix}\cos2\phi&\sin2\phi&0\\\sin2\phi&-\cos2\phi&0\\0&0&0\end{pmatrix},\\\phi&=n_x\phi_x+n_y\phi_y.\end{split}\end{align} The 4 central bi-periodic cycles have $n_{x,y}=0,1$. The 6 non-central bi-periodic cycles containing a $\pi$-flux $\{\pm i\sigma_z\}$ have $(n_x,n_y)=(1/2,0)$, $(0,1/2)$, $(1/2,1)$, $(1,1/2)$, $(1/2,1/2)$, and $(1/2,-1/2)$. The other 12 non-central bi-periodic cycles with the $\pi$-flux $\{\pm i\sigma_{x,y}\}$ can be generated by replacing the rotation $R_z$ with $R_{x,y}$. Since $\pi_2(\mathbb{S}^3/Q_8)=0$, the 1D flux classifications $V_{x,y}$ from $\pi_1(\mathbb{S}^3/Q_8)=Q_8$ along the two 1-cycles completely classify the 22 distinct 2D periodic cycles up to free homotopy, \begin{align}\left[\mathbb{T}^2,\mathbb{S}^3/Q_8\right]=\left\{\left[V_x,V_y\right]:V_{x,y}\in Q_8,\;V_xV_y=V_yV_x\right\}\label{T2S3}.\end{align}

\subsubsection{3D skyrmions and hopfions}\label{sec:quadrupolar hopfions}
In this section, we present the 3D topological textures of the order parameter $N({\bf r})$ in the $A,B,C$ phases of a quadrupolar altermagnet.

\paragraph{Hopfions in the $B$-phase}
We begin with the $B$-phase where the connected component of the order parameter space $\mathcal{G}_B$ is the real projective space $\mathcal{G}_{\rho_0,\pi/6}=\mathbb{R}P^2$. Lifting the order parameter to a director vector field ${\bf a}({\bf r})$ using \eqref{eq:spin2N from director}, it allows the integral Hopf invariant $h[N({\bf r})]=h[{\bf n}({\bf r})]$ of the order parameter to be defined using the Chern-Simons integral \eqref{eq: Hopf invariant} by substituting the unit vector with ${\bf n}={\bf a}/|{\bf a}|$. Moreover, since the Chern-Simons integrand is even in the director vector ${\bf a}$ and is invariant under the $\mathbb{Z}_2$ action ${\bf a}\to-{\bf a}$, there is no sign ambiguity in the Hopf invariant $h[N({\bf r})]$. Consequently, the free (un-pointed) homotopy classes of textures in $[\mathbb{S}^3,\mathbb{R}P^2]$ is identical to those in the (pointed) homotopy group $\pi_3(\mathbb{R}P^2)=\mathbb{Z}$. The formation of such topological textures may be stabilized by the same topological term described in section~\ref{sec:triplethopfions}. In \eqref{eq:single hopfion energy}, the ``Maxwell" term from the curvature form $F_{ij}=\varepsilon_{lmn}a_l\partial_ia_m\partial_ja_n/(4\pi)$ is \begin{align}&F^{ij}F_{ij}\\&=\frac{1}{64\pi^2}\varepsilon_{ijk}\varepsilon_{lmn}\left(N_{il}+\sqrt{\frac{I_2}{6}}\delta_{il}\right)\nabla^2N_{jm}\nabla^2N_{kn},\nonumber\end{align} where $I_2=\mathrm{Tr}(N^2)=2|{\bf a}|^4/3$. 
Together with the Chern-Simons term, they can stabilize an isolated hopfion or a hopfion lattice.

\paragraph{Skyrmions in the $A,C$-phases}
Next, we move on to 3D skyrmions in the $A$ and $C$ phase of a quadrupolar altermagnet. Here, the connected component of the order parameter space $\mathcal{G}_{A,C}$ is $\mathcal{G}_{\rho_0,\varphi}=\mathbb{S}^3/Q_8$, where the angle $\varphi=0$ for the $A$-phase or $0<|\varphi|<\pi/6$ for the $C$-phase. An isolated 3D skyrmion is a continuous texture of the order parameter $N({\bf r})$ in a 3D region $B$ with fixed boundary condition, $N|_{\partial B}=N_0$, on its continuous boundary surface $\partial B$. By collapsing the boundary to a single point, the 3D region becomes a closed orientable manifold $M^3=B/\partial B$. For example, if the region $B$ is a ball (or any contractible open bounded neighborhood), $B/\partial B$ is topologically equivalent to the 3D sphere $\mathbb{S}^3$ and the order parameter texture map $N:\mathbb{S}^3\to\mathcal{G}_{\rho_0,\varphi}=\mathbb{S}^3/Q_8$ is homotopically classified by $\pi_3(\mathbb{S}^3/Q_8)=\mathbb{Z}$. In general, if $N:M^3\to\mathbb{S}^3/Q_8$ is defined on a simply-connected closed orientable 3-manifold $M^3$ (which must topologically be equivalent to $\mathbb{S}^3$ due to the Poincar\'e conjecture~\cite{Poincare1904,Perelman2002,Perelman2003a,Perelman2003b}), then the order parameter texture can be lifted to the universal cover $\mathbb{S}^3=SU(2)$~\cite{hatcher2005algebraic} and there is a continuous map $g:M^3\to SU(2)$ such that \begin{align}\begin{split}&N({\bf r})=O({\bf r})D_{\rho_0,\varphi}O({\bf r})^T,\\&O({\bf r})_i^j\sigma_j=g({\bf r})\sigma_ig({\bf r})^\dagger,\end{split}\label{NOg}\end{align} where $O({\bf r})$ is the corresponding $SO(3)$ rotation of $g({\bf r})$, $\sigma_{j=1,2,3}$ are the Pauli matrices, and $D_{\rho_0,\varphi}=\mathrm{diag}(\nu_1,\nu_2,\nu_3)$ is the diagonal matrix with eigenvalues defined in \eqref{eq:quintet vectors}. Such maps are homotopically classified by the integral (Brouwer) degree 
\begin{align}&\deg\left[g({\bf r})\right]=\frac{-1}{24\pi^2}\int_{M^3}\mathrm{Tr}\left[\left(g^{-1}dg\right)^{\wedge3}\right]\label{eq:degreeS3}\\&=\frac{-1}{24\pi^2}\int_{M^3}\varepsilon_{ijk}\mathrm{Tr}\left(g\frac{\partial g^{-1}}{\partial x^i}\frac{\partial g}{\partial x^j}\frac{\partial g^{-1}}{\partial x^k}\right)dx^1dx^2dx^3,\nonumber\end{align} 
 which is identical to the integral invariants \begin{align}\label{eq:quintet degree}\begin{split}&\deg\left[O({\bf r})\right]=\frac{-1}{96\pi^2}\int_{M^3}\mathrm{Tr}\left[\left(O^{-1}dO\right)^{\wedge3}\right]\\&=\deg\left[N({\bf r})\right]\\&=\frac{1}{48\pi^2\left[\rho_0^3\cos(3\varphi)\right]^2}\int_{M^3}\mathrm{Tr}\left\{\left[N,dN\right]^{\wedge3}\right\}\end{split}\end{align} that classify $[M^3,SO(3)]=[M^3,\mathbb{S}^3/Q_8]=\mathbb{Z}$. Here, $\left[\rho_0^3\cos(3\varphi)\right]^2=I_2^3-6I_3^2$ is a combination of the isotropic invariants $I_{2,3}$ in  \eqref{eq:quintetenergies} and \eqref{eq:quintet isotropic invariants}, and it is non-zero as long as $0\leq|\varphi|<\pi/6$.

Example of an isolated 3D skyrmion can be obtained by substituting the $g({\bf r})$ in \eqref{NOg} with the stereographic projection map $U({\bf r})$ in \eqref{3Dstereo}. It has the fixed boundary condition $U({\bf r}\to\infty)=\mathbb{I}$ (i.e.~$N({\bf r}\to\infty)=D_{\rho_0,\varphi}$), and its Brouwer degree is $\deg[U({\bf r})]=1$. A 3D skyrmion lattice can be generated by substituting the cubic lattice model $g({\bf r})$ from \eqref{eq:hopfionlattice} into \eqref{NOg}. Altermagnetic skyrmions can be energetically stabilized by introducing additional terms to the Landau energy \eqref{eq:quintet N rotation}. To motivate this, we first consider the following energy density of the $g({\bf r})$ field that gives rise to the original $SU(2)$ skyrmions in mesons and baryons~\cite{skyrme1961nonlinear,SKYRME1962556}.
\begin{align}\begin{split}
    \mathcal{E}_\vartheta[g({\bf r})]&=\tilde\kappa\mathrm{Tr}\left(\partial_ig^{\dagger}\partial_ig\right)+\tilde\mu\mathrm{Tr}(\mathcal{F}_{ij}\mathcal{F}_{ji})\\&\quad\quad+\frac{\vartheta}{24\pi^2}\varepsilon_{ijk}\mathrm{Tr}\left(g\frac{\partial g^\dagger}{\partial x^i}\frac{\partial g}{\partial x^j}\frac{\partial g^\dagger}{\partial x^k}\right)
\end{split}\label{eq:quintet 3D skyrmion energy}\end{align} where $\mathcal{F}=d(g^\dagger dg)=-(g^\dagger dg)\wedge(g^\dagger dg)$ is the exterior derivative of the Maurer-Cartan form $g^\dagger dg$,
\begin{equation}
    \mathcal{F}_{ij}=\partial_ig^\dagger \partial_jg-\partial_jg^\dagger \partial_ig.
\end{equation}
The energy without the $\vartheta$ term is the well-known Skyrme model and is bounded from below by the degree of $g({\bf r})$ \cite{faddeev1976some,manton1986skyrmions,manton1987geometry}. 
\begin{equation}\label{eq:quintet 3D skyrmion energy lower bound}
    \int_{\mathbb{R}^3}d^3{\bf r}\mathcal{E}_{\vartheta}\geq \left(48\sqrt{2}\pi^2\sqrt{\tilde\mu\tilde\kappa}-\vartheta\right)\left|\deg(g)\right|
\end{equation} and is therefore bounded from below if $48\sqrt{2}\pi^2\sqrt{\tilde\mu\tilde\kappa}>\vartheta$. We consider a 1-parameter family of models $g_l({\bf r})=U({\bf r})$ from eq.~\eqref{3Dstereo}, where the linear skyrmion size $l$ is the variational parameter. The energy is minimized at 
\begin{equation}\label{eq:quintet single skyrmion variational energy}
    E_{\mathrm{min}}=\int_{\mathbb{R}^3}d^3{\bf r}\mathcal{E}_\vartheta\left[g_{l_\ast}({\bf r})\right]=96\pi^2\sqrt{\tilde\mu\tilde\kappa}-\vartheta,
\end{equation} with skyrmion size $l_\ast=2\sqrt{\tilde\mu/\tilde\kappa}$. The skyrmion energy is less than the trivial state ($g=\mathbb{I}$), $E_{\mathrm{min}}<0$, when $\vartheta>96\pi^2\sqrt{\tilde\mu\tilde\kappa}$. This violates the positive definiteness of the energy \eqref{eq:quintet 3D skyrmion energy lower bound}. On the other hand, for physical skyrmions in a compact region $B$, the energy remains bounded from below. Ref.~\onlinecite{harland2014topological} provided a lower bound for the
Skyrme term on a domain of finite volume $M^3=B/\partial B$ (see also
Refs.~\onlinecite{manton1987geometry,adam2014topological}), \begin{equation}
\int_{M^3}d^3{\bf r}\mathrm{Tr}\left(F_{ij}F_{ji}\right)\;\geq\;
48\frac{\left(2\pi^2\left|\deg g\right|\right)^{4/3}}
{\mathrm{Vol}(M^3)^{1/3}}. \end{equation} Ignoring the positive kinetic exchange $\tilde\kappa$ term and subtracting the topological $\vartheta$ term, we obtain
\begin{align}\begin{split}
E_\vartheta&\geq
48\tilde\mu\frac{\left(2\pi^2\left|\deg g\right|\right)^{4/3}}
{\mathrm{Vol}(M^3)^{1/3}}-\vartheta\left|\deg g\right|\\&\geq-\frac{\vartheta^4}{2^{24}\pi^8\tilde\mu^3}\,\mathrm{Vol}(M^3),
\end{split}\end{align}
where the last inequality follows from the minimization over $|\deg g|$. The energy per unit volume is therefore bounded from below for all
$\vartheta$. The Skyrme term $\mathrm{Tr}\left(\mathcal{F}_{ij}\mathcal{F}_{ji}\right)$ penalizes the degree density $b$ (the last term in \eqref{eq:quintet 3D skyrmion energy}) as $|b|^{4/3}$, which dominates the linear gain from the topological term. 

When $\vartheta$ is above the variational threshold around $96\pi^2\sqrt{\tilde\mu\tilde\kappa}$, the ground state $SU(2)$ field $g({\bf r})$ becomes a 3D skyrmion lattice texture of a finite density, rather than an instability. An example of 3D skyrmions packed into a face-centered cubic (FCC) lattice can be given by \begin{align}g({\bf r})&=\frac{h_0({\bf r})\mathbb{I}+i\left[h_1({\bf r})\sigma_x+h_2({\bf r})\sigma_y+h_3({\bf r})\sigma_z\right]}{\sqrt{h_0({\bf r})^2+|{\bf h}({\bf r})|^2}},\nonumber\\h_0({\bf r})&=-8+\delta+\sum_{s=1}^8\cos\left({\bf r}\cdot{\bf b}_s\right),\label{FCC}\\{\bf h}({\bf r})&=\left(h_1({\bf r}),h_2({\bf r}),h_3({\bf r})\right)=v\sum_{s=1}^8\sin\left({\bf r}\cdot{\bf b}_s\right){\bf b}_s,\nonumber\end{align} where ${\bf b}_1=\frac{2\pi}{\mathsf{c}}(-1,1,1)$, ${\bf b}_2=\frac{2\pi}{\mathsf{c}}(1,-1,1)$, and ${\bf b}_3=\frac{2\pi}{\mathsf{c}}(1,1,-1)$ are the primitive reciprocal vectors of the FCC lattice. ${\bf b}_{4,5,6}=-{\bf b}_{1,2,3}$, and ${\bf b}_7=-{\bf b}_8=\frac{2\pi}{\mathsf{c}}(1,1,1)$. $\mathsf{c}$ is the lattice constant. The periodic $SU(2)$ field \eqref{FCC} is non-singular and has unit Brouwer degree $\deg(g)=1$ over the FCC unit-cell $M^3=\mathbb{T}^3$ from \eqref{eq:degreeS3} when $v>0$ and $0<\delta<8$. 
We postulate that the model \eqref{FCC} with parameters $v,\delta,\mathsf{c}$ has a variational ground state in energy \eqref{eq:quintet 3D skyrmion energy}. Studies of simple cubic, body-centered cubic, and face-centered cubic lattices of $\mathbb{S}^3$ skyrmions can be found in Ref.~\onlinecite{KLEBANOV1985133,kugler1989skyrmion,CASTILLEJO1989801}.

After reviewing the $SU(2)=\mathbb{S}^3$ skyrmions in 3D, we now go back to skyrmions in the quadrupolar altermagnetic $A$ and $C$ phases. Here, we present additional terms to the Landau energy density \eqref{eq:quintetenergies} that map to the $SU(2)$ Skyrme model \eqref{eq:quintet 3D skyrmion energy}. If $g({\bf r})$ is a $SU(2)$ lift of the altermagnetic order parameter $N({\bf r})$ in \eqref{NOg}, then it can be shown that the $\tilde\kappa$ kinectic exchange density term is identical to 
\begin{align}\begin{split}&\frac{8}{7}\rho_0^2\cos^2(3\varphi)\mathrm{Tr}\left(\partial_ig^\dagger\partial_ig\right)\\&=\mathrm{Tr}\left(\partial_iN\partial_iN\right)-\mathrm{Tr}\left(K\partial_iN\partial_iN\right),\\&K=\frac{4}{7\rho_0^2}\left(\sqrt{6}\rho_0\sin(3\varphi)N+3N^2\right),\end{split}\label{Kexchange}\end{align} and the $\tilde\mu$ Skyrme term equals \begin{align}\begin{split}&2\rho_0^{10}\cos^4(3\varphi)\mathrm{Tr}\left(\mathcal{F}_{ij}\mathcal{F}_{ji}\right)=\mathrm{Tr}\left(\mathbb{F}_{ij}M\mathbb{F}_{ji}\right),\\&\mathbb{F}_{ij}=\left[\left[N,\partial_iN\right],\left[N,\partial_jN\right]\right],\\&M=-7\rho_0^2\mathbb{I}-2\sqrt{6}\rho_0\sin(3\varphi)N+30N^2.\end{split}\label{MFF}\end{align} Here, $\cos^2(3\varphi)=1-6I_3^2/I_2^3$ and $\sin(3\varphi)=\sqrt{6}I_3/I_2^{3/2}$, where $I_2=\rho_0^2$ and $I_3$ are the isotropic invariants in \eqref{eq:quintetenergies} and \eqref{eq:quintet isotropic invariants}. Hence, the $SU(2)$ Skyrme model \eqref{eq:quintet 3D skyrmion energy} is identical to the Landau energy density \eqref{eq:quintetenergies} with the following additional terms \begin{align}\begin{split}&\mathcal{U}_\vartheta[N({\bf r})]=-\kappa\mathrm{Tr}\left(K\partial_iN\partial_iN\right)+\mu\mathrm{Tr}\left(\mathbb{F}_{ij}M\mathbb{F}_{ji}\right)\\&\quad\quad\quad\quad-\frac{\vartheta\varepsilon_{ijk}\mathrm{Tr}\left\{\left[N,\partial_iN\right]\left[N,\partial_jN\right]\left[N,\partial_kN\right]\right\}}{48\pi^2\left[\rho_0^3\cos(3\varphi)\right]^2}\end{split}\label{S3Q8Skyrme}\end{align} in the limit where the Landau parameters $\alpha(T)$, $\beta$, and $\gamma_{1.2}$ are large so that the altermagnetic strength $\rho_0$ and angle $\varphi$ are pinned. The energy parameters in the $SU(2)$ Skyrme model \eqref{eq:quintet 3D skyrmion energy} are related to those in \eqref{S3Q8Skyrme} by \begin{align}\tilde\kappa=\frac{8}{7}\kappa\rho_0^2\cos^2(3\varphi),\quad\tilde\mu=2\mu\rho_0^{10}\cos^4(3\varphi),\end{align} which are non-zero in the $A$ and $C$ phases when $|\varphi|\neq\pi/6$. The Skyrme theory favors an quadrupolar altermagnetic 3D skyrmion lattice when the topological term is strong enough, $\vartheta\gtrsim384\pi^2\sqrt{\mu\kappa/7}\rho_0^6\cos^3(3\varphi)$. Moreover, we postulate that the $K$ and $M$ parameters do not need to be fine-tuned in \eqref{Kexchange} and \eqref{MFF}, and a skyrmion lattice may be stabilized by simply adding \begin{align}&\mathcal{U}_\vartheta[N({\bf r})]=\mu\mathrm{Tr}\left(\mathbb{F}_{ij}\mathbb{F}_{ji}\right)\\&\quad\quad\quad\quad-\frac{\vartheta\varepsilon_{ijk}\mathrm{Tr}\left\{\left[N,\partial_iN\right]\left[N,\partial_jN\right]\left[N,\partial_kN\right]\right\}}{48\pi^2\left[\rho_0^3\cos(3\varphi)\right]^2}\nonumber\end{align} to the Landau energy density \eqref{eq:quintetenergies}, with some range of $\vartheta\gg\sqrt{\mu\kappa}$. We defer the numerical confirmation of this to a later work.

\paragraph{3D periodic textures in the $B$-phase}
Due to the non-vanishing lower dimensional homotopies $\pi_{d=1,2}(\mathcal{G}_{A,B,C})$, there may be non-trivial topologies in the lower dimensional cycles in a 3D periodic texture. This is analogous to the 2D periodic flux cycles presented previously in section~\ref{sec:quadrupolar2Dskyrmions} and the triplet altermagnetic hopf-skyrmion lattice in section~\ref{sec:hopfskyrmion}. We begin the homotopy analysis of 3D periodic textures starting with the quadrupolar altermagnet in the $B$-phase, where the connected component of the order parameter space $\mathcal{G}_B$ is $\mathcal{G}_{\rho_0,\pi/6}=\mathbb{R}P^2$. Periodic textures $N({\bf r})$ are continuous maps from $\mathbb{T}^3\to\mathbb{R}P^2$, where $\mathbb{T}^3=(\mathbb{S}^1)^3$ is the periodic unit-cell. The homotopy classification can be found in the context of liquid crystals~\cite{MachonGareth2016}. The 3-torus has three independent 1-cycles that form the 1-skeleton $(\mathbb{T}^3)^{(1)}=\mathbb{S}^1\cup\mathbb{S}^1\cup\mathbb{S}^1$, and three independent 2-cycles that form the 2-skeleton $(\mathbb{T}^3)^{(2)}=\mathbb{T}^2\cup\mathbb{T}^2\cup\mathbb{T}^2$. The three circles in the 1-skeleton are the periodic $a,b,c$-axes that intersect at the origin (i.e.~the 0-skeleton), and the three 2-tori in the 2-skeleton are the periodic $ab,bc,ac$-planes that pairwise intersect on the 1-skeleton. The order parameter $N({\bf r})$ may wind non-trivially on these lower dimensional cycles due to the non-trivial $\pi_1(\mathbb{R}P^2)=\mathbb{Z}_2$ and $\pi_2(\mathbb{R}P^2)=\mathbb{Z}$. The free homotopy classes of maps in $[\mathbb{T}^3,\mathbb{R}P^2]$ are identified by a set of the topological indices $(\nu_0;q_1q_2q_3;k_1k_2k_3)$.

First we restrict to the $k_{1,2,3}=0$ case when $N({\bf r})$ has no 1D flux cycles, i.e.~when restricted to the 1-skeleton, $N:(\mathbb{T}^3)^{(1)}\to\mathbb{R}P^2$ is homotopically trivial. In this case, the $\mathbb{R}P^2$ texture $N({\bf r})$ can be lifted to a continuous non-zero vector field ${\bf a}({\bf r})$ using \eqref{eq:spin2N from director}. The set of free homotopy classes of continuous maps ${\bf n}={\bf a}/|{\bf a}|:\mathbb{T}^3\to\mathbb{S}^2$ was fully discussed in the triplet altermagnet section~\ref{sec:triplethopfions}. Such maps are classified by (i) the three integral Brouwer degrees $q_1,q_2,q_3$ on the three 2-cycles that count the 2D skyrmion numbers on the periodic $ab,bc,ac$-planes, and (ii) the Pontryagin invariant $\nu_0$ in $\mathbb{Z}_{2\mathrm{gcd}(q_1,q_2,q_3)}$. In the particular case when there is no 2D skyrmions ($q_{1,2,3}=0$), $\mathbb{Z}_{2\mathrm{gcd}(0,0,0)}=\mathbb{Z}$ and $\nu_0$ is the Hopf integer $h[N({\bf r})]=h[{\bf n}({\bf r})]$ defined using the Chern-Simons integral in \eqref{eq: Hopf invariant}. In the previous subsection~\ref{sec:quadrupolar2Dskyrmions}, we saw that 2D skyrmion numbers have a sign ambiguity (because both $\pm{\bf a}({\bf r})$ correspond to the same texture $N({\bf r})$ in \eqref{eq:spin2N from director}), and therefore 2D skyrmion numbers are natural numbers rather than integers in $[\mathbb{T}^2,\mathbb{R}P^2]_0=\mathbb{N}$. Therefore, the three 2D skyrmion numbers $(q_1,q_2,q_3)$ are equivalent up to an overall sign $-(q_1,q_2,q_3)$. Periodic flux-less textures in the $B$-phase in 3D are classified by \begin{align}\left[\mathbb{T}^3,\mathbb{R}P^2\right]_{k_{1,2,3}=0}=\bigcup_{[q_1q_2q_3]\in\mathbb{Z}^3/\mathbb{Z}_2}\mathbb{Z}_{2\mathrm{gcd}(q_1,q_2,q_3)}\label{T3RP20}\end{align} where $[q_1q_2q_3]=\{\pm(q_1,q_2,q_3)\}$ is the $\mathbb{Z}_2$ equivalent class of the three 2D skyrmion integers.

Next we consider the cases where there are non-trivial holonomys/fluxes along periodic 1D cycles. The $\pi_1(\mathbb{R}P^2)=\mathbb{Z}_2$ vortices in the $B$-phase were discussed in section~\ref{sec:spin2vortices}. In a 3D periodic texture, they are classified by three numbers $(l_1,l_2,l_3)$ in $\left[(\mathbb{T}^3)^{(1)},\mathbb{R}P^2\right]=\pi_1(\mathbb{R}P^2)^3=(\mathbb{Z}_2)^3$ that count the flux parities along the periodic $a,b,c$-axes. In section~\ref{sec:quadrupolar2Dskyrmions}, we saw that there were 6 distinct non-trivial 2D periodic flux cycles on $\mathbb{T}^2$ (see \eqref{T2RP2vortexB}). In 3D, there are 28 distinct periodic flux cycles. They are labeled by three numbers $k_1,k_2,k_3=-1,0,1,2$, and are represented by the models \begin{align}\begin{split}&N_{\bf k}(x,y,z)=R_{\bf k}(x,y,z)D_{\rho_0,\pi/6}R_{\bf k}(x,y,z)^T\\&R_{\bf k}(x,y,z)=R_z\left(\pi i\left(k_1\frac{x}{\mathsf{c}_1}+k_2\frac{y}{\mathsf{c}_2}+k_3\frac{z}{\mathsf{c}_3}\right)\right)\end{split},\label{T3RP2vortex}\end{align} where $\mathsf{c}_{1,2,3}$ are the lattice periods in the $a,b,c$ axes, 
$R_z$ is the 3D rotation \eqref{Rzphi} about the $(001)$-axis, and $D_{\rho_0,\pi/6}$ is the diagonal matrix $\rho_0\mathrm{diag}(2,-1,-1)/\sqrt{6}$. The 3D periodic cycle is trivial when $k_{1,2,3}$ are all even, and $N_{\bf k}({\bf r})\simeq N_{-{\bf k}}({\bf r})$ are homotopically equivalent. Hence, there are 28 distinct 3D periodic cycles labeled by $[{\bf k}]=[-{\bf k}]=[k_1k_2k_3]$, where $k_{1,2,3}=-1,0,1,2$ are not all even. The 1D holonomy along each cycle in the periodic unit-cell is $l_{j=1,2,3}=k_j$ mod 2. For each non-trivial $(l_1,l_2,l_3)$ in $(\mathbb{Z}_2)^3$, there are 4 homotopically distinct 3D periodic cycle labels $[{\bf k}]$. Any non-trivial $(l_1,l_2,l_3)$ can be rotated by a $SL(3,\mathbb{Z})$ modular transformation to $(1,0,0)$ mod 2, and it is associated with the 4 distinct 3D periodic cycle labels $[100]$, $[120]$, $[102]$, and $[122]$.

For each of the 28 non-trivial cycle labels $[k_1k_2k_3]\not\equiv[000]$ mod 2, the 3D periodic texture can also carry an integral Hopf number. \begin{align}\left[{\bf T}^3,\mathbb{R}P^2\right]_{[k_1k_2k_3]}=\mathbb{Z}\label{T3RP2Hopf}\end{align}In other words, a 3D hopfion lattice in the $B$-phase can simultaneously carry non-trivial 1D holonomy/flux cycles. Models of such lattices can be given by the textures \begin{align}N({\bf r})=O({\bf r})N_{\bf k}({\bf r})O({\bf r})^T,\end{align} where $N_{\bf k}({\bf r})$ is one of the periodic cycle models in \eqref{T3RP2vortex}, and the map $O:\mathbb{T}^3\to SO(3)$ can be lifted continuously to a matrix function $g({\bf r})$ in $SU(2)$ (see \eqref{NOg}). The Hopf number in each unit-cell is the integral Brouwer degree $\nu_0=h[N({\bf r})]=\deg[g({\bf r})]$. The Hopf number $\nu_0=h$ and the cycle label $[k_1k_2k_3]$ completely classify 3D Hopf lattices in the $B$-phase with non-trivial cycles. \begin{align}\begin{split}&\left[{\bf T}^3,\mathbb{R}P^2\right]_{[{\bf k}]\neq0}\\&=\bigcup_{\substack{[k_1k_2k_3]\in(\mathbb{Z}_4)^3/\mathbb{Z}_2\\ (k_1k_2k_3)\not\equiv(000)\;\mathrm{mod}\;2}}\left[{\bf T}^3,\mathbb{R}P^2\right]_{[k_1k_2k_3]}\end{split}\label{T3RP21}\end{align} To summarize, a 3D periodic texture of the altermagnetic $B$-phase is topologically classified by (1) $(\nu_0;q_1q_2q_3)$, where $\nu_0\in\mathbb{Z}_{2\mathrm{gcd}(q_1,q_2,q_3)}$ is the Pontryagin invariant and $[q_1q_2q_3]\in\mathbb{Z}^3/\mathbb{Z}_2$ are the 2D skyrmion numbers (up to an overall sign), when 1D cycles are absent (see \eqref{T3RP20}), or (2) $(\nu_0;k_1k_2k_3)$, where $\nu_0\in\mathbb{Z}$ is the Hopf number and $[k_1k_2k_3]\in(\mathbb{Z}_4)^2/\mathbb{Z}_2$ are the non-trivial cycle indices, when $(l_1l_2l_3)\equiv(k_1k_2k_3)\not\equiv(000)$ mod 2 (see \eqref{T3RP2Hopf} and \eqref{T3RP21}).

\paragraph{3D periodic textures in the $A,C$-phases}\label{sec:S3/Q8 3D fluxes}
Skyrmion lattices in three dimensions in the altermagnetic $A$ and $C$ phases can simultaneously carry 1D cycles/fluxes because $\pi_1(\mathcal{G}_{A,C})=\pi_1(\mathbb{S}^3/Q_8)=Q_8$ is non-trivial. The homotopy classification of maps $\mathbb{T}^3\to\mathbb{S}^3/Q_8$ are known in the mathematics literature~\cite{hatcher2005algebraic,Olum53}, and is relevant in the context of biaxial nematic liquid crystals~\cite{Mermin79} as well as superfluid He3~\cite{volovik_mineev_1977}. In section~\ref{sec:quadrupolar2Dskyrmions}, we presented the $22=4+18$ distinct 2D periodic cycles (see \eqref{central2Dcycles}, \eqref{noncentral2Dcycles} and \eqref{T2S3}). Here, in three dimensions, there are $92=8+84$ distinct $3D$ cycles. Each cycle can be indexed by $[V_x,V_y,V_z]$, where $V_{x,y,z}\in\pi_1(\mathbb{S}^3/Q_8)=Q_8$ represent the holonomys/fluxes along the periodic $a,b,c$ axes. These flux cycles can be extended to a continuous texture in the 2-skeleton $(\mathbb{T}^3)^{(2)}=\mathbb{T}^2\cup\mathbb{T}^2\cup\mathbb{T}^2$, i.e.~on the periodic $ab$, $bc$, and $ac$ planes, only when the cycles mutually commute \begin{align}\label{eq:3D flux commutivity}V_xV_y=V_yV_x,\quad V_yV_z=V_zV_y,\quad V_xV_z=V_zV_x.\end{align} This is because loops combination, such as $aba^{-1}b^{-1}$, are contractible. At the same time, the free homotopy classification $\left[(\mathbb{T}^3)^{(1)},\mathbb{S}^3/Q_8\right]$ relaxes the base-point and therefore the cycle indices are equivalent up to conjugacy. \begin{align}\left[(\mathbb{T}^3)^{(1)},\mathbb{S}^3/Q_8\right]=\frac{\pi_1(\mathbb{S}^3/Q_8)^3}{\pi_1(\mathbb{S}^3/Q_8)},\end{align} which contains the homotopy equivalent classes \begin{align}\label{eq:S3/Q8 3D flux configs}[V_x,V_y,V_z]=\left\{(gV_xg^{-1},gV_yg^{-1},gV_zg^{-1}):g\in Q_8\right\}.\end{align} 

There are $2^3=8$ central periodic cycles where $V_{x,y,z}\in\{\pm\mathbb{I}\}$ is either the trivial or the $2\pi$ holonomy (see \eqref{pi1GAC}). There are $3\times28=84$ non-central periodic cycles where there is a $\pi$ flux. For example, if the $\pi$ flux is $i\sigma_x$, then $V_{x,y,z}$ must be elements in the subgroup $\mathbb{Z}_4=\{\pm\mathbb{I},\pm i\sigma_x\}$ so that the cycles mutually commutes. In this case, $[V_x,V_y,V_z]\in(\mathbb{Z}_4)^3/\mathbb{Z}_2$ and $V_{x,y,z}^2$ are not all trivial, where the $\mathbb{Z}_2$ action is the adjoint action from other non-commuting elements in $Q_8$ that sends $i\sigma_x\to-i\sigma_x$ while keeping $\pm\mathbb{I}$ unchanged. There are $28$ such cases (c.f.~the 28 cycles in \ref{T3RP21} in the $B$-phase). Including the $y$ and $z$ fluxes in addition to the $x$ flux, there are 84 non-central cycle configurations. 

These periodic cycles can be represented by the models \begin{align}\begin{split}&N^\alpha_{\bf k}(x,y,z)=R^\alpha_{\bf k}(x,y,z)D_{\rho_0,\varphi}R^\alpha_{\bf k}(x,y,z)^T\\&R^\alpha_{\bf k}(x,y,z)=R_\alpha\left(\pi i\left(k_1\frac{x}{\mathsf{c}_1}+k_2\frac{y}{\mathsf{c}_2}+k_3\frac{z}{\mathsf{c}_3}\right)\right)\end{split},\label{T3S3Q8vortex}\end{align} where $\mathsf{c}_{1,2,3}$ are the lattice periods, $D_{\rho_0,\varphi}=\mathrm{diag}(\nu_1,\nu_2,\nu_3)$ is the diagonal matrix with eigenvalues in \eqref{eq:quintet vectors}, for $\varphi\in(-\pi/6,\pi/6)$, $\alpha=x,y,z$ are the $(100),(010),(001)$ rotation axes, and $k_{1,2,3}=-1,0,1,2$. The $8$ central cycles are all trivial or $2\pi$ fluxes. Therefore, $k_{1,2,3}=0,2$, and $\alpha$ can be any axis. If there is a $\pi$ flux, say $\pm i\sigma_x$, then $\alpha=x$, and there are 28 such non-central cycles labeled by $[k_1k_2k_3]\in(\mathbb{Z}_4)^3/\mathbb{Z}_2$ and $(k_1,k_2,k_3)\not\equiv(0,0,0)$ mod 2 (c.f.~the counting below \eqref{T3RP2vortex} in the $B$-phase). The cycle indices $V_{x,y,z}$ are the $SU(2)$ holonomies $V_j=\exp\left(i\frac{\pi}{2}k_j\sigma_\alpha\right)$, for $j=x,y,z=1,2,3$.

Since $\pi_2(\mathbb{S}^3/Q_8)=0$, the texture map can be extended from the 2-skeleton $(\mathbb{T}^3)^{(2)}$ to the entire 3D periodic unit-cell $\mathbb{T}^3$. These extensions are homotopically classified by the cohomology $H^3\left(\mathbb{T}^3,\pi_3(\mathbb{S}^3/Q_8)\right)=H^3(\mathbb{T}^3,\mathbb{Z})=\mathbb{Z}$~\cite{hatcher2005algebraic}, which is characterized by the 3D skyrmion number in each unit-cell using the Brouwer degree in \eqref{eq:quintet degree} and substituting $M^3$ with $\mathbb{T}^3$. Overall, a periodic 3D skyrmion lattice with cycles $[V_x,V_y,V_z]$ can be represented by the model $N({\bf r})=O({\bf r})N_{\bf k}^\alpha({\bf r})O({\bf r})^T$, where $N_{\bf k}^\alpha({\bf r})$ is a cycle model in \eqref{T3S3Q8vortex} and the rotation map $O:\mathbb{T}^3\to SO(3)$, having trivial map $O_*$ on fundamental groups, can be continuously lifted to $SU(2)$ (see \eqref{NOg}).

\section{Octupolar altermagnet}\label{sec:Septet}
In this section, we consider the case where the altermagnet order parameter $n_{ijk}=n_{ijk}^{MO}$ is in the septet sector $[3]=\mathbb{R}^7$ in the $SO(3)$ spin decomposition \eqref{eq:nijkdecomposition}. The octupolar order parameter $n_{ijk}^{MO}$ is a traceless, symmetric 3-tensor which can be written in terms of the cubic polynomials \eqref{eq: cubic polys} via the formula \eqref{eq:pol tens formula}. The projection onto this sector can be favored by having only the $\alpha_4>0$ term in the potential energy \eqref{eq:Vproj}. We note that the tensor $n^{MO}_{ijk}$ has been studied in the context of liquid crystals and elasticity tensors \cite{gaeta2023review,olive2022characterization,olive2022erratum}.

\subsection{Landau free energy}\label{sec:septet Landau}

\begin{figure*}[t]
\centering\includegraphics[width=0.8\textwidth]{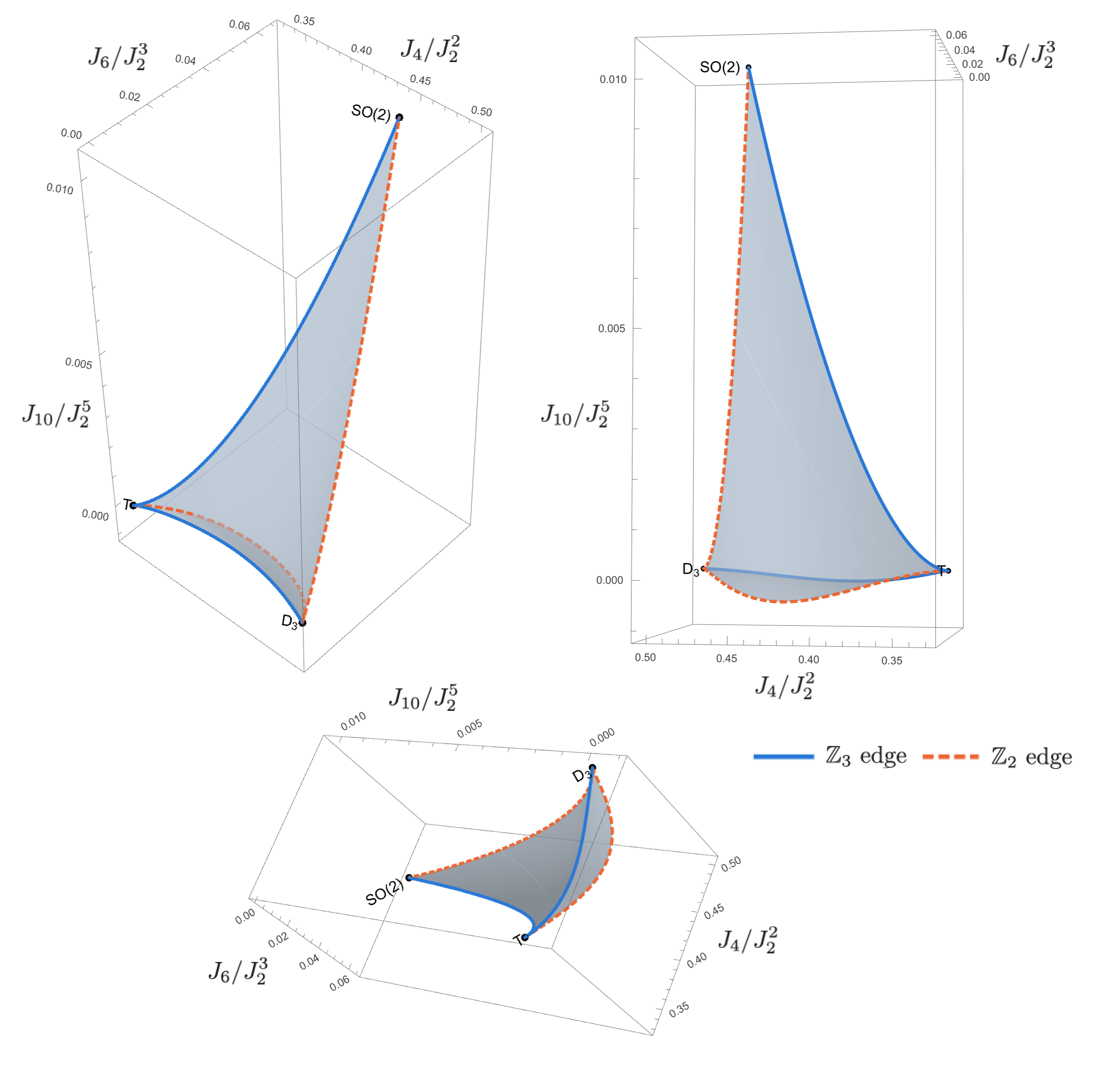}
\caption{The orbifold $\mathbb{S}^6/SO(3)$ parametrized by the isotropic invariants $J_4/J_2^2$, $J_6/J_2^3$ and $J_{10}/J_2^5$. }\label{fig: S6 mod SO(3)}
\end{figure*}

The Landau free energy for the order parameter can be expressed in terms of the minimal integrity basis $J_2,J_4,J_6,$ and $J_{10}$~\cite{smith1997isotropic,chen2019irreducible} of isotropic invariants that are unchanged under $SO(3)$ rotations, $(O\cdot n)_{ijk}=n_{i'j'k'}O^{i'}_iO^{j'}_jO^{k'}_k$, and are even under time reversal conjugation $\mathcal{T}:n_{ijk}\rightarrow-n_{ijk}$ .
\ifdefined\tikzexternaldisable\tikzexternaldisable\fi 
\begin{equation}
\tikzset{dot/.style={circle,fill,inner sep=1.1pt},
         every picture/.style={baseline=(current bounding box.center),scale=0.8}}
\renewcommand{\arraystretch}{1.3}
\begin{array}{@{}l@{\qquad}c@{}}
v_i=n_{rjk}n_{rjl}n_{kli} &
    \begin{tikzpicture}
        \node[dot] (a) at (-0.45,-0.7) {};
        \node[dot] (b) at (0.45,-0.7) {};
        \node[dot] (c) at (0,0) {};
        \draw (a) to[bend left=30] (b);
        \draw (a) to[bend right=30] (b);
        \draw (a) -- (c) -- (b);
        \draw (c) -- (0,0.55) node[above] {\scriptsize $i$};
    \end{tikzpicture}\\
J_2=n_{ijk}n_{ijk} &
    \begin{tikzpicture}
        \node[dot] (a) at (0,0) {};
        \node[dot] (b) at (1,0) {};
        \draw (a) -- (b);
        \draw (a) to[bend left=55] (b);
        \draw (a) to[bend right=55] (b);
    \end{tikzpicture}\\
J_4=n_{ijk}n_{ijl}n_{pqk}n_{pql} &
    \begin{tikzpicture}
        \node[dot] (a) at (0,0.8) {};
        \node[dot] (b) at (1,0.8) {};
        \node[dot] (c) at (0,0) {};
        \node[dot] (d) at (1,0) {};
        \draw (a) to[bend left=30] (b);
        \draw (a) to[bend right=30] (b);
        \draw (c) to[bend left=30] (d);
        \draw (c) to[bend right=30] (d);
        \draw (a) -- (c);
        \draw (b) -- (d);
    \end{tikzpicture}\\
J_6=v_iv_i &
    \begin{tikzpicture}
        \node[dot] (c1) at (0,0) {};
        \node[dot] (a1) at (-0.7,0.45) {};
        \node[dot] (b1) at (-0.7,-0.45) {};
        \draw (a1) to[bend left=30] (b1);
        \draw (a1) to[bend right=30] (b1);
        \draw (a1) -- (c1) -- (b1);
        \node[dot] (c2) at (1,0) {};
        \node[dot] (a2) at (1.7,0.45) {};
        \node[dot] (b2) at (1.7,-0.45) {};
        \draw (a2) to[bend left=30] (b2);
        \draw (a2) to[bend right=30] (b2);
        \draw (a2) -- (c2) -- (b2);
        \draw (c1) -- (c2);
    \end{tikzpicture}\\
J_{10}=n_{ijk}v_iv_jv_k &
    \begin{tikzpicture}
        \node[dot] (o) at (0,0) {};
        \foreach \t in {90,210,330}{
          \begin{scope}[rotate=\t]
            \node[dot] (c) at (0.8,0) {};
            \node[dot] (a) at (1.5,0.45) {};
            \node[dot] (b) at (1.5,-0.45) {};
            \draw (a) to[bend left=30] (b);
            \draw (a) to[bend right=30] (b);
            \draw (a) -- (c) -- (b);
            \draw (o) -- (c);
          \end{scope}
        }
    \end{tikzpicture}
\end{array}
\label{eq:septet isotropic invariants}
\end{equation}
\ifdefined\tikzexternalenable\tikzexternalenable\fi
where in the diagrams, each vertex denotes an $n_{ijk}$ and each line a summed index $i=1,2,3$. As was the case in the quintet sector from section~\ref{sec:quintetsector}, all four of the invariants $J_2,J_4,J_6,$ and $J_{10}$ are necessary to specify a point on the orbifold $\mathbb{R}^7/SO(3)$ (see figure~\ref{fig: S6 mod SO(3)}). Each point on the orbifold is an equivalent class of octupolar order parameters $n_{ijk}$ related to each other under $SO(3)$ rotations. All even isotropic invariants can be expressed as a function of the integrity basis $J_{2,4,6,10}$. For example, 
\ifdefined\tikzexternaldisable\tikzexternaldisable\fi
\begin{align}\begin{split}
\tikzset{dot/.style={circle,fill,inner sep=1.1pt},
         every picture/.style={baseline=(current bounding box.center),scale=0.8}}
\begin{tikzpicture}
        \node[dot] (a) at (0,0.8) {};
        \node[dot] (b) at (1,0.8) {};
        \node[dot] (c) at (0,0) {};
        \node[dot] (d) at (1,0) {};
        \draw (a) -- (b);
        \draw (a) -- (c);
        \draw (a) -- (d);
        \draw (b) -- (c);
        \draw (b) -- (d);
        \draw (c) -- (d);
    \end{tikzpicture} &= -J_4+\frac{1}{2}J_2^2\\
\tikzset{dot/.style={circle,fill,inner sep=1.1pt},
         every picture/.style={baseline=(current bounding box.center),scale=0.8}}
\begin{tikzpicture}
        \node[dot] (a) at (0,0.8) {};
        \node[dot] (b) at (1,0.8) {};
        \node[dot] (c) at (2,0.8) {};
        \node[dot] (d) at (0,0) {};
        \node[dot] (e) at (1,0) {};
        \node[dot] (f) at (2,0) {};
        \draw (a) -- (d);
        \draw (a) -- (e);
        \draw (a) -- (f);
        \draw (b) -- (d);
        \draw (b) -- (e);
        \draw (b) -- (f);
        \draw (c) -- (d);
        \draw (c) -- (e);
        \draw (c) -- (f);
    \end{tikzpicture} &= -\frac{1}{2}J_6+\frac{7}{6}J_2J_4-\frac{1}{3}J_2^3.
\end{split}\end{align}
\ifdefined\tikzexternalenable\tikzexternalenable\fi
The $O(3)$ integrity basis \cite{smith1997isotropic} contains one further invariant $J_{15}$ of degree 15, 
\begin{align}\begin{split}\label{eq: septet N and J15}
N_{ij} &= n_{ikl}n_{jkl},\\
J_{15}&=\varepsilon_{ijk}v_iN_{jl}v_lN_{km}N_{mn}v_n,
\end{split}\end{align}
which is time-reversal odd and distinguishes $n_{ijk}$ from $-n_{ijk}$. We truncate our Landau free energy to $10^{\mathrm{th}}$ order in $n_{ijk}$ and write the Landau free energy as
\begin{equation}\label{eq:septetenergies}
\begin{split}
    \mathcal{E}[n(\mathbf{r})]&=\kappa\,\partial_ln_{ijk}\partial_ln_{ijk}+\mathcal{U}[n(\mathbf{r})],\\
    \mathcal{U}[n(\mathbf{r})]&=-\alpha(T)J_2+\beta_1J_2^2+\beta_2J_4\\
    &\quad+\gamma_1J_2J_4+\gamma_2J_6+\gamma_3J_2^3\\
    &\quad+\delta_1J_2^4+\delta_2J_2^2J_4+\delta_3J_4^2+\delta_4J_2J_6\\
    &\quad+\lambda_1J_2^5+\lambda_2J_2^3J_4+\lambda_3J_2J_4^2\\
    &\quad+\lambda_4J_2^2J_6+\lambda_5J_4J_6+\lambda_6J_{10},
\end{split}
\end{equation}
which contains every invariant monomial of degree ~$\leq 10$ in $n_{ijk}$, and is bounded from below provided the tenth order part
\begin{equation*}
    J_2^5(\lambda_1+\lambda_2x+\lambda_3x^2+\lambda_4y+\lambda_5xy+\lambda_6z)
\end{equation*}
is positive on the orbifold, where $(x,y,z)=(J_4/J_2^2,J_6/J_2^3,J_{10}/J_2^5)$.

The $2^{\mathrm{nd}}$ order invariant $J_2$ defines a norm $\|n_{ijk}\|=\sqrt{J_2}$ in the space $\mathbb{R}^7$ of octupolar order parameters. A generic Landau energy is minimized at a finite $n_0=\|n_{ijk}\|>0$ in the altermagnetic ordered phase. $\mathbb{S}^6$ is the sphere with constant altermagnetic strength $n_0$ in $\mathbb{R}^7$. This 6-sphere is closed under the $SO(3)$ and time-reversal actions. Here, we describe the $\mathbb{S}^6/SO(3)$ orbifold, and the high symmetry surfaces, lines and points therein. 

Figure~\ref{fig: S6 mod SO(3)} above depicts the orbifold $\mathbb{S}^6/SO(3)$ (more precisely, $\mathbb{S}^6/(\mathbb{Z}_2^{\mathcal{T}}\times SO(3))$ where $\mathbb{Z}_2^{\mathcal{T}}$ is the time-reversal symmetry group). Each order parameter $n_{ijk}$ along with its $SO(3)$ rotations and their time reversal conjugates correspond to a single point in the colored 3D region in figure~\ref{fig: S6 mod SO(3)}. Distinct points have different values of the isotropic invariants $(x,y,z)=(J_4/J_2^2,J_6/J_2^3,J_{10}/J_2^5)$ and therefore are not related by $SO(3)$ rotations or time reversal conjugation. Points in the interior, boundary surface, edges, and corners of the orbifold have distinct symmetries~\cite{olive2022characterization,olive2022erratum}. (1) Each point in the interior of the colored region corresponds to two disjoint $SO(3)$ orbits $[n_{ijk}]=\{(O\cdot n)_{ijk}:O\in SO(3)\}$ and $[-n_{ijk}]$. Order parameters in the interior have a trivial stabilizer subgroup. Equivalently, $SO(3)$ acts freely on these orbits so that $O\cdot n\neq n$ unless $O=\mathbb{I}$ is the identity.

(2) Points on the boundary surface of the colored region in figure~\ref{fig: S6 mod SO(3)} are $SO(3)$ orbits that are closed under time-reversal conjugation, $[n_{ijk}]=[-n_{ijk}]$. The order parameter is invariant under a magnetic rotation $n_{ijk}=-(O\cdot n)_{ijk}$, where $O$ is some twofold rotation. Ordinary $SO(3)$ rotations still act freely on the orbit, and the rotational stabilizer subgroup is trivial, $H=0$. However, the magnetic rotation $\mathcal{T}O$ generates a non-trivial magnetic stabilizer subgroup $M=\mathbb{Z}^2$ (Hermann–Mauguin notation $2'$) in $\mathbb{Z}_2^{\mathcal{T}}\times SO(3)$.

(3) The solid blue and orange dashed edges in figure~\ref{fig: S6 mod SO(3)} contain points that have non-trivial rotational stabilizer subgroups $H=\mathbb{Z}_3$ and $H=\mathbb{Z}_2$  respectively (Hermann–Mauguin notations $3$ and $2$). In addition to the threefold/twofold rotation symmetry, $n_{ijk}=(O\cdot n)_{ijk}$, the order parameters here are also invariant under a magnetic rotation, $n_{ijk}=-(O'\cdot n)_{ijk}$, where $O'$ is a twofold rotation about an axis perpendicular to that of the principal rotation axis of $O$. Together, they form the magnetic stabilizer subgroups $M=D_3$ and $M=D_2$ respectively (Hermann–Mauguin notation $32'$ and $22'$) in $\mathbb{Z}_2^{\mathcal{T}}\times SO(3)$.

(4) The three corners/cusps on the orbifold in figure~\ref{fig: S6 mod SO(3)} correspond to $SO(3)$ orbits with the highest symmetry stabilizers. Order parameters are symmetric under distinct non-trivial rotational stabilizer subgroups $H=D_3$, $T$, and $C_\infty=SO(2)$ (Hermann–Mauguin notations $32$, $23$, and $\infty$). $D_3$ is the dihedral group with a threefold principal axis and three twofold axes perpendicular to the principal one. $T$ is the tetrahedral point group with three mutually perpendicular twofold axes and four threefold body-diagonal axes. $SO(2)$ is the continuous group of rotations about a single axis. Order parameters are also symmetric under magnetic rotations, which extends $H$ into the magnetic stabilizer subgroups $M=D_6$ the dihedral group, $O$ the cubic point group, and $D_\infty=O(2)$ respectively (Hermann–Mauguin notation $6'22'$, $4'32'$ and $\infty2'$).

Representative tensors and the values of the scale-invariant ratios $(x,y,z)$ at the three high-symmetry points are summarized in Table~\ref{tab:septet invariants}. 
\begin{table}[H]
\centering
\setlength{\tabcolsep}{4pt}
\renewcommand{\arraystretch}{1.2}
\begin{tabular}{l|l|ccc}
$H$ & Polynomial & $x$ & $y$ & $z$\\\hline
$T$ & $2\mathsf{xyz}$ & $\tfrac{1}{3}$ & $0$ & $0$\\
$D_3$ & $\mathsf{x}^3-3\mathsf{xy}^2$ & $\tfrac{1}{2}$ & $0$ & $0$\\
$SO(2)$ & $\mathsf{z}(2\mathsf{z}^2-3\mathsf{x}^2-3\mathsf{y}^2)$ & $\tfrac{11}{25}$ & $\tfrac{8}{125}$ & $\tfrac{32}{3125}$\\
\end{tabular}
\caption{Representative cubic polynomials $P_T(\mathsf{x},\mathsf{y},\mathsf{z})$, that are equivalent to traceless symmetric 3-tensors by Eq.~\eqref{eq:pol tens formula}, and the scale-invariant ratios $(x,y,z)=(J_4/J_2^2,J_6/J_2^3,J_{10}/J_2^5)$ at the high-symmetry points of Fig.~\ref{fig: S6 mod SO(3)} with stabilizer $H$.}\label{tab:septet invariants}
\end{table}

\begin{figure}[H]
    \centering
    \includegraphics[width=0.4\textwidth]{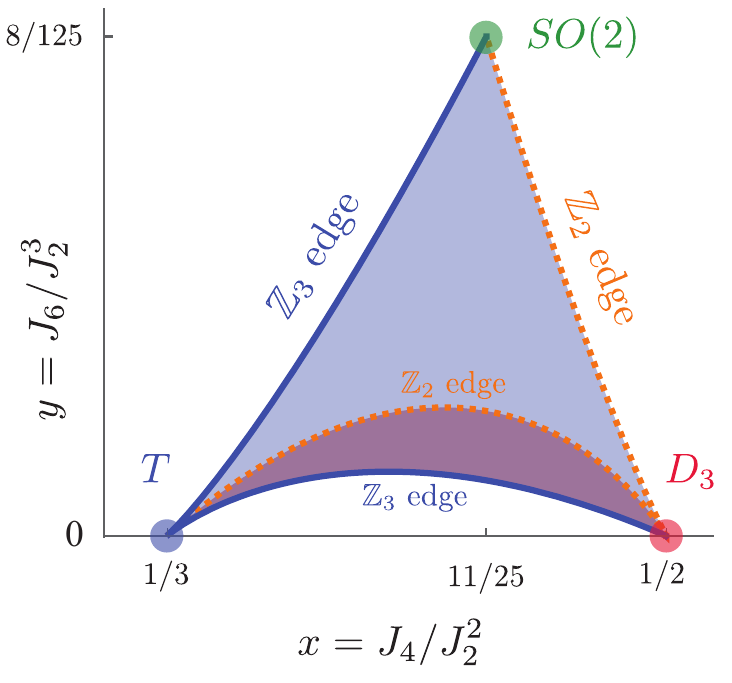}
    \caption{Projection of the orbifold $\mathbb{S}^6/SO(3)$ of Fig.~\ref{fig: S6 mod SO(3)} onto the $(x,y)=(J_4/J_2^2,J_6/J_2^3)$ plane. The projection is injective along the $\mathbb{Z}_2$ and $\mathbb{Z}_3$ lines, and the convex hull of its image is the triangle whose vertices are the $T$, $D_3$ and $SO(2)$ points of Table~\ref{tab:septet invariants}.}
    \label{fig: S6 mod SO(3) projection}
\end{figure}

In general, for any given octupolar order parameter $n^0_{ijk}$, we may construct the following Landau potential density from the isotropic invariants $J_{2,4,6,10}$ \begin{equation}
    \mathcal{U}[n_{ijk}({\bf r})]=u\sum_{r=2,4,6,10}\left[J_r\left(n_{ijk}({\bf r})\right)-J_r\left(n^0_{ijk}\right)\right]^2.
\end{equation} It is bounded from below and has a unique minimum at $n_{ijk}=n^0_{ijk}$. However, from Fig.~\ref{fig: S6 mod SO(3)} and more clearly from Fig.~\ref{fig: S6 mod SO(3) projection}, we see that we may construct Landau theories whose ground state is at one of the high symmetry point $T$, $D_3$ or $SO(2)$ using only up to $6^{\mathrm{th}}$ order terms in $n_{ijk}$.
Indeed, Figs.~\ref{fig: S6 mod SO(3)} and \ref{fig: S6 mod SO(3) projection} show that the $\mathbb{S}^6/SO(3)$ orbifold projects onto a triangular region on the $(J_4,J_6)$ plane. The projection is injective along the boundary of the triangular region that consists of the entire $\mathbb{Z}_3$ edge and part of the $\mathbb{Z}_2$ edge between the $D_3$ and $SO(2)$ points. In particular, the boundary contains the three high symmetry points which are uniquely specified by their scale-invariant ratios $(x,y,z)=(J_4/J_2^2,J_6/J_2^3,J_{10}/J_2^5)$ in table~\ref{tab:septet invariants}. We now explicitly construct examples of $6^{\mathrm{th}}$ order Landau theories whose unique minima are at one of the $T$, $D_3$, and $SO(2)$ points. Dropping the quartic, eighth, and tenth order terms ($\beta_{1,2}=\delta_{1,\ldots,4}=\lambda_{1,\ldots,6}=0$) in Eq.~\eqref{eq:septetenergies}, we have
\begin{equation}\label{eq:septet 6th order energy}
\begin{split}
    \mathcal{E}&=\kappa\left(\partial_ln_{ijk}\right)^2-\alpha(T)J_2
    +(\gamma_1x +\gamma_2y+\gamma_3)J_2^3.
\end{split}
\end{equation}
We assume $\gamma_3\gg\gamma_1,\gamma_2$ so that the Landau free energy is bounded from below. This is because $1/3\leq x\leq1/2$ and $0\leq y\leq8/125$ are bounded in the triangular region in Fig.~\ref{fig: S6 mod SO(3) projection}. The minimum energy solution can be obtained by first extremizing Eq.~\eqref{eq:septet 6th order energy} with respect to $J_2$, which gives $J_2^*=\sqrt{\alpha(T)/3K(x,y)}$ and the altermagnetic strength $n_0=\sqrt{J_2^\ast}$. Plugging $J_2^*$ back into Eq.~\eqref{eq:septet 6th order energy}, the minimized energy density is
\begin{equation}\label{eq:septet high sym energies}
    \mathcal{E}[x,y]=-\frac{2\alpha(T)^{3/2}}{3\sqrt{3K(x,y)}},
\end{equation}
where $K(x,y)$ is the positive linear function
\begin{equation}
K(x,y)=\gamma_1x+\gamma_2y+\gamma_3.
\end{equation}
The minimum of $K(x,y)$ in the convex triangular region in Fig.~\ref{fig: S6 mod SO(3) projection} must be at a vertex, i.e.~one of the high symmetry points. The phase diagram in Fig.~\ref{fig:septet 6th order Landau phase diagram} below shows the three open regions in the $\gamma_1,\gamma_2$ plane (with $|\gamma_1|,|\gamma_2|\ll\gamma_3$) where either the $T$, $D_3$, or $SO(2)$ point is the ground state. Explicitly, using Table~\ref{tab:septet invariants}, $K(x,y)$ takes the following values at the three high symmetry points
\begin{equation}
\begin{split}
    K_T&=\tfrac{1}{3}\gamma_1+\gamma_3,\\
    K_{D_3}&=\tfrac{1}{2}\gamma_1+\gamma_3,\\
    K_{SO(2)}&=\tfrac{11}{25}\gamma_1+\tfrac{8}{125}\gamma_2+\gamma_3.
\end{split}
\end{equation}
The $T$ phase occupies $\{\gamma_1>0,\ \gamma_2>-\tfrac{5}{3}\gamma_1\}$, the $D_3$ phase occupies $\{\gamma_1<0,\ \gamma_2>\tfrac{15}{16}\gamma_1\}$, and the $SO(2)$ phase occupies the remaining wedge. 

\begin{figure}[H]
    \centering
\includegraphics[width=0.75\linewidth]{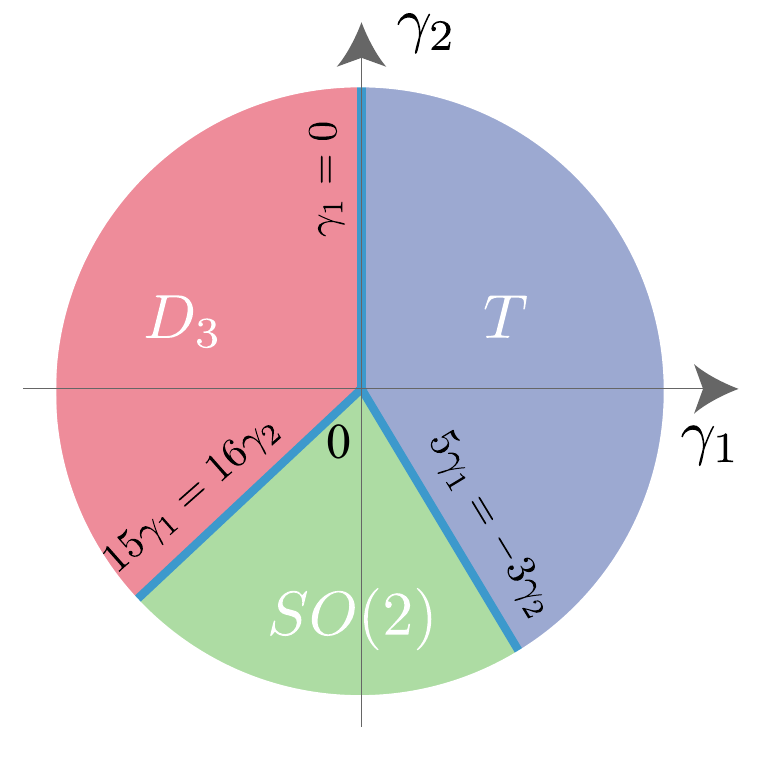}
    \caption{Phase diagram of the sixth order Landau theory Eq.~\eqref{eq:septet 6th order energy} in $(\gamma_1,\gamma_2)$ with $\gamma_3\gg|\gamma_1|,|\gamma_2|$. The uniform ground state is the $T$, $D_3$ or $SO(2)$ point, separated by the phase boundaries $\gamma_1=0$ ($T$--$D_3$), $\gamma_2=-\tfrac{5}{3}\gamma_1$ ($T$--$SO(2)$) and $\gamma_2=\tfrac{15}{16}\gamma_1$ ($D_3$--$SO(2)$).}
    \label{fig:septet 6th order Landau phase diagram}
\end{figure}

The octupolar altermagnetic order - disorder phase transition is qualitatively similar to the quadrupolar counterpart (see figure~\ref{fig: quadrupolar phase diagram} and \ref{fig: Discontinuous phase transition}). By including the quartic $\beta_1J_2^2$ term to the Landau free energy \eqref{eq:septet 6th order energy}, if $\beta_1>0$, a continuous second order transition occurs between the ordered phase ($\alpha(T)>0$) and the disordered phase ($\alpha(T)<0$). If $\beta_1<0$, then a finite discontinuous first order transition phase is sandwiched between the ordered and disordered phase. A tricritical point separates the continuous and discontinuous transitions at $\beta_1=0$.

Within the ordered phase, adding higher order terms in the Landau potential allows access to other orbifold points in the phase diagram in figure~\ref{fig: S6 mod SO(3)} and \ref{fig: S6 mod SO(3) projection}. By including the eighth order terms $\delta_{1,\ldots,4}$ to \eqref{eq:septet 6th order energy}, the critical lines in the phase diagram in figure~\ref{fig:septet 6th order Landau phase diagram} are either thickened to be first order transition phases or crossover regions that are occupied by order parameters along the $\mathbb{Z}_2$ and $\mathbb{Z}_3$ lines in figure~\ref{fig: S6 mod SO(3) projection}. This is analogous to the insertion of the $C$-phase or the mixed phase between the $A$ and $B$ phases in the quadrupolar case (see figure~\ref{fig:ABCPhases}). Moreover, including the tenth order terms $\lambda_{1,\ldots,6}$ to the Landau energy further gives access to all other orbifold points in figure~\ref{fig: S6 mod SO(3)}.

\subsection{Topological defects}\label{sec:septet defects}

We now study the topology of the ground state manifolds/order parameter spaces $\mathcal{G}=SO(3)/H$ of the septet octupolar order parameter $n_{ijk}^{MO}$ by their lowest few homotopy groups, shown in Table~\ref{tab:spin3homotopy} below. We specify to the cases where the $SO(3)$ stabilizer subgroup $H$ is non-trivial.

\begin{table}[H]
\centering\begin{tabular}{l|lllll}
&$\mathcal{G}^T$&$\mathcal{G}^{D_3}$&$\mathcal{G}^{SO(2)}$&$\mathcal{G}^{\mathbb{Z}_2}$&$\mathcal{G}^{\mathbb{Z}_3}$\\\hline
$\pi_0$&0&$0$&$0$&$0$&$0$\\
$\pi_1$&$2T$&$Q_{12}$&$0$&$\mathbb{Z}_4$&$\mathbb{Z}_6$\\
$\pi_2$&0&$0$&$\mathbb{Z}$&$0$&0\\
$\pi_3$&$\mathbb{Z}$&$\mathbb{Z}$&$\mathbb{Z}$&$\mathbb{Z}$&$\mathbb{Z}$\\
\end{tabular}
\caption{Lowest few homotopy groups of the allowed ground state manifolds $\mathcal{G}^H=SO(3)/H$ for $n_{ijk}=n^{MO}_{ijk}$. Here $2T$ is the binary tetrahedral group and $Q_{12}$ the dicyclic group of order 12.}\label{tab:spin3homotopy}
\end{table}

\subsubsection{Vortices}\label{sec:septet vortices}
Before discussing particular examples of vortices, we first present a method by which one may determine the topological defect present in an order parameter $n^{MO}_{ijk}(\theta)$.
Given $n_{ijk}^{MO}(\theta)$, with $\theta\in [0,2\pi)$, we may determine $\pi([n_{ijk}(\theta)])\in H$ where $[n_{ijk}(\theta)]\in\pi_1(SO(3)/H)$, and $\pi:SU(2)\rightarrow SO(3)$ is the covering map from $SU(2)$ to $SO(3)$. Moving towards this classification of the vortices in $n^{MO}_{ijk}$, we consider the generalized eigenvector condition mentioned above
\begin{equation}\label{eq:generalized eigenvector}
    x^ix^jn^{MO}_{ijk}(\theta)=x_k,
\end{equation}
where the vectors $\mathbf{x}(\theta)$ solving this equation are the extrema of the polynomial $n^{MO}_{ijk}(\theta)x^ix^jx^k$ with $|\mathbf{x}|=1$. Let us denote the set of solutions, which we also refer to as the eigenvectors, to Eq.~\eqref{eq:generalized eigenvector} by the ordered set $\{\mathbf{x}_1(\theta),...,\mathbf{x}_k(\theta)\}$, which one may visually see for a fixed $\theta$ in Fig.~\ref{fig: septet spin textures} as the collection of points where the spin texture is normal to the 2-sphere. Returning to Eq.~\eqref{eq:generalized eigenvector}, we write $n^{MO}_{ijk}(\theta)=(R(\theta)\cdot n^{MO}(0))_{ijk}$ for a path $R(\theta)$ in $SO(3)$ with $R(0)=\mathbf{I}$, which is always possible since $n^{MO}_{ijk}(\theta)$ lies in a single orbit $SO(3)/H$. It is then easy to see that given the solution $\mathbf{x}_i(\theta)$ to Eq.~\eqref{eq:generalized eigenvector} for $\theta=0$, $\mathbf{x}_i(\theta)=R(\theta)\cdot \mathbf{x}_i(0)$. But $n^{MO}_{ijk}(0)=n^{MO}_{ijk}(2\pi)$, so that $R(2\pi)\in H$, while in general $\mathbf{x}_i(0)\neq \mathbf{x}_i(2 \pi)$, i.e.\ the eigenvector $\mathbf{x}_i(\theta)$ doesn't return to itself under $2 \pi$ evolution yet remains an eigenvector. Thus, we see that $\{\mathbf{x}_1(2\pi),...,\mathbf{x}_k(2\pi)\} =\{\mathbf{x}_{\sigma(1)}(0),...,\mathbf{x}_{\sigma (k)}(0)\},$ where the permutation of the eigenvectors $\sigma$ defines the permutation representation of $R(2\pi)$. Thus, we have an explicit functional of $n^{MO}_{ijk}(\theta)$, let us call it $\gamma$, that outputs an element of the permutation representation of $H\leq S_k$.

Following section \ref{sec:spin2vortices}, we look for the radial dependence of the order parameter governed by the equation $\frac{\delta E}{\delta n_{ijk}}=0$,
\begin{equation}\label{eq:septet vortex eom}
    2\kappa\nabla^2 n_{ijk} = \frac{\partial U}{\partial n_{ijk}},
\end{equation}
where $U=-\alpha(T)J_2+J_2^3K(x,y)$. Rescaling $\mathbf{r}\rightarrow\mathbf{r}/l_0$ shows that the vortex core size is set by the length scale $l_0=\sqrt{\kappa/\alpha(T)}$. We first consider the $\pi$ vortex solution for the order parameter $n^{MO}_{ijk}$ in the $T$ phase. A separable solution to Eq.~\eqref{eq:septet vortex eom} takes the form
\begin{equation}\label{eq: septet seperation of vars}
    n_{ijk}(r,\phi)=\rho_0f(r)\,(R_z(\phi/2)\cdot \hat{n})_{ijk},
\end{equation}
where $R_z(\phi/2)=\exp(\phi L_z/2)$ is the uniform rotation about the vortex core, $\hat{n}_{ijk}$ is the normalized tensor corresponding to the polynomial $2xyz$, $\rho_0=\sqrt{J_2^*}$ is the bulk magnitude of $n_{ijk}$, and $f(r)$ obeys the boundary conditions $f(0)=0$ and $f(\infty)=1$. Substituting Eq.~\eqref{eq: septet seperation of vars} into Eq.~\eqref{eq:septet vortex eom} and measuring $r$ in units of $l_0$ gives
\begin{equation}\label{eq:septet radial eq}
    f''+\frac{f'}{r}-\frac{f}{r^2}+f-f^5=0,
\end{equation}
As was the case in the quintet sector, the separable solution Eq.~\eqref{eq: septet seperation of vars} is too restrictive as it forces the order parameter to vanish at the origin. We again consider the possibility that $n_{ijk}(0,\phi)\neq0$ and $[n_{ijk}(0)]$ is the $SO(2)$ point in Fig.~\ref{fig: S6 mod SO(3)}. Indeed, the general form of $n_{ijk}(r,\phi)$ for a $\pi-$vortex about the $z-$axis is
\begin{equation}\label{eq: septet pi seperation}
   n_{ijk}(r,\phi)=(R_z(\phi/2)\cdot m(r))_{ijk},
\end{equation}
where $m_{ijk}(r)\equiv n_{ijk}(r,0)$, Single-valuedness of the order parameter requires $\exp(\pi L_z)\cdot m_{ijk}(r)=m_{ijk}(r)$, i.e.\ $[m_{ijk}(r)]$ lies on the $\mathbb{Z}_2$ line (about the $z$-axis) in Fig.~\ref{fig: S6 mod SO(3) projection} for all $r$. Thus, since $R(0,\phi)=\exp(\phi L_z/2)$, we see that $\lim\limits_{r\rightarrow0} n_{ijk}(r,\phi)=(\exp(\phi L_z/2)\cdot m(0))_{ijk}$ is $\phi$ independent $\iff$ $m_{ijk}(0)$ is stabilized by $SO(2)$ rotations about the $z-$axis. In the case where $m_{ijk}(0)\neq 0$, $[m_{ijk}(r)]$ moves along the $\mathbb{Z}_2$ line from the $SO(2)$ point at $r=0$ to the $T$ point as $r\rightarrow\infty$. The single-core vortex solutions where $m_{ijk}(r)$ does and does not vanish at the origin are plotted in Fig.~\ref{fig:vanishing and SO(2) vortex} below.
\begin{figure}[H]
    \centering
    \includegraphics[width=0.75\linewidth]{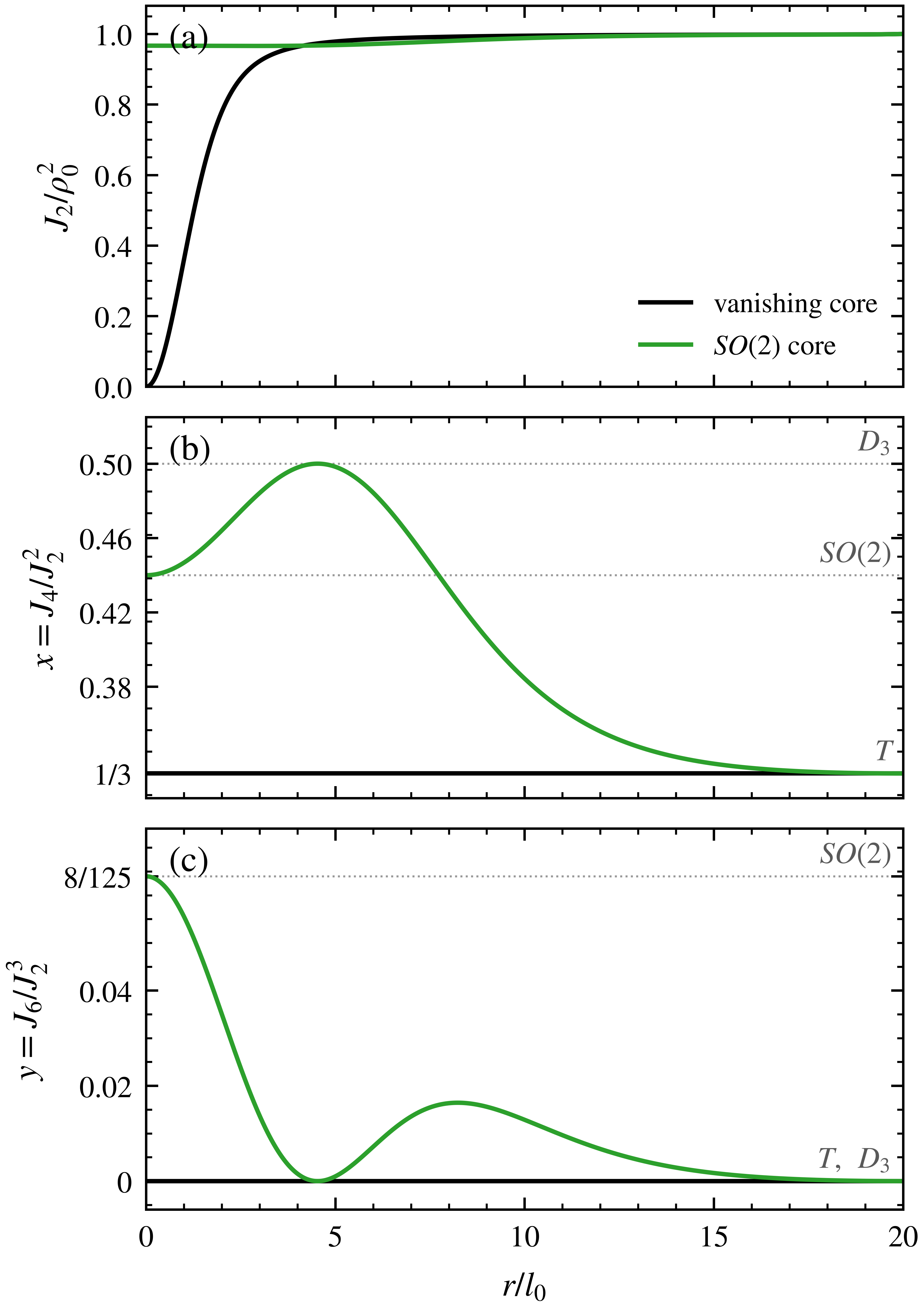}
    \caption{$(J_2(r),J_4/J_2^2(r),J_6/J_2^3(r))$ for the $\pi$-vortex with a single vanishing core (black) and with a single $SO(2)$ core (green), with $\alpha =1$ and $(\gamma_1,\gamma_2,\gamma_3)= (0.19,0.06,1)$. The path $(J_2(r),J_4/J_2^2(r),J_6/J_2^3(r))$ travels from the $SO(2)$ point to the $T$ point along the $\mathbb{Z}_2$ line in Fig.~\ref{fig: S6 mod SO(3) projection}.}
    \label{fig:vanishing and SO(2) vortex}
\end{figure}
Figure~\ref{fig:vanishing and SO(2) vortex} depicts $(J_2(r),x(r),y(r))$ for the separable solution Eq.~\eqref{eq: septet seperation of vars} in the case of a vanishing core and an $SO(2)$ core solution. The solution depicted by the black line, where $J_2(0)=0$, recovers to the bulk value $J_2^*$ over a length scale $l_0=\sqrt{\kappa/\alpha}$, while $x(r)$ and $y(r)$ are fixed at their $T$ point values. For the $SO(2)$ core solution, in green, $J_2(r)$ is essentially a constant function whereas $J_4/J_2^2$ and $J_6/J_2^3$ vary strongly. Since $(\gamma_1,\gamma_2)\ll \gamma_3,\alpha$, there is a small energy penalty for having $J_4/J_2^2$ and $J_6/J_2^3$ deviate from their bulk values, thus allowing the $SO(2)$ core solution to have a smoother radial dependence and thus a lower energy, as is shown in Fig.~\ref{fig:vanishing and SO(2) vortex energies} below. We may obtain a length scale for this vortex by equating the gradient cost $\kappa J_2^*/l^2$ to the potential cost $\gamma (J_2^*)^3$ of moving along the $\mathbb{Z}_2$ line gives a core size $l_\gamma\sim\sqrt{\kappa/\gamma (J_2^*)^2}=l_0\sqrt{3K_T/\gamma}\gg l_0$, where $\gamma\sim\gamma_1,\gamma_2$.

\begin{figure}[H]
    \centering
    \includegraphics[width=0.75\linewidth]{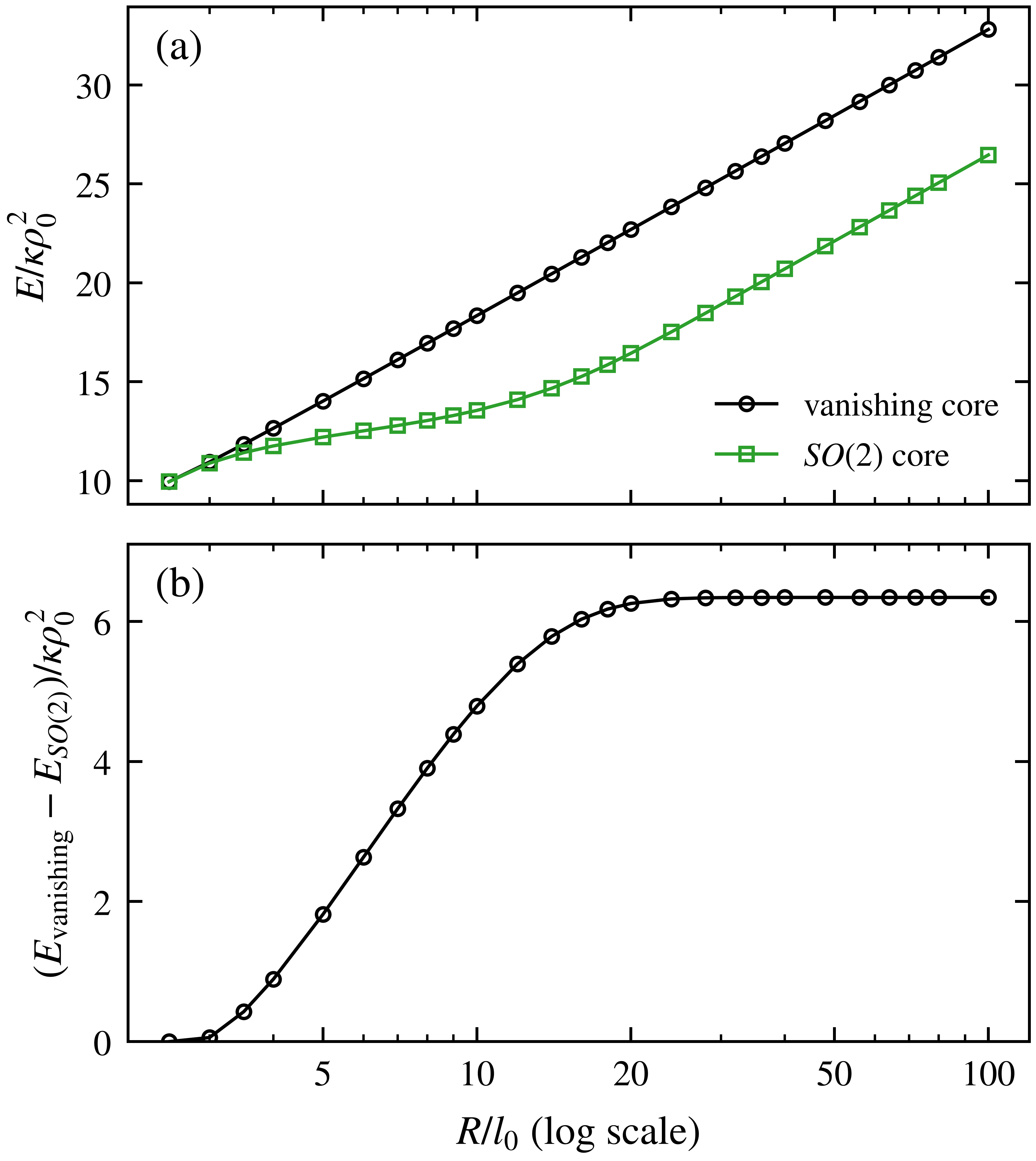}
    \caption{Energy of the vanishing core vs $SO(2)$ core $\pi$-vortex with $\alpha =1$ and $(\gamma_1,\gamma_2,\gamma_3)= (0.19,0.06,1)$. The energy difference saturates at $6.34\kappa \rho_0^2$. }
    \label{fig:vanishing and SO(2) vortex energies}
\end{figure}

Although the solution in Fig.~\ref{fig:vanishing and SO(2) vortex} with the $SO(2)$ core is lower in energy than the solution where the order parameter vanishes at the vortex core by an amount $6.34\kappa J_2^*$, it is in fact not the minimum energy solution. Indeed, a $\pi$-vortex about the $z-$axis, which in the permutation representation is $(12)(34)$, is topologically allowed to split into two $2\pi/3$ vortices about, for example, the $(1,1,1)$ and $(-1,1,-1)$ axes, i.e.\ $(12)(34)=(123)(234)$. To see if this process is energetically favorable, we consider the order parameter far away from the vortex core where it only depends on $\phi$, i.e.\ $n_{ijk}(\infty,\phi)=n_{ijk}(\phi)= (R_z(\phi/2)\cdot n(\infty,0))_{ijk}$, with $R_z(\phi/2)= \exp(L_z\phi/2)$. The energy cost of such a $\phi$ dependence is governed by the term
\begin{equation}\label{eq:septet faraway vortex energy}
   \kappa\left( \frac{1}{r}\partial_\phi n(\phi)_{ijk}\right)^2=\kappa\left(\frac{1}{2r}L_{n}(L_z)_{ijk}\right)^2,
\end{equation}
where $L_n:\mathfrak{so}(3)\rightarrow \mathbb{R}^7$ is defined as
\begin{equation}\label{eq:L_n}
    L_n(X)_{ijk}
=
X_{ir}\, n_{rjk}
+
X_{jr}\, n_{irk}
+
X_{kr}\, n_{ijr}
\end{equation}
for all $X \in \mathfrak{so}(3)$. Integrating Eq.~\eqref{eq:septet faraway vortex energy} over an annulus of radius $r_c$ to $R$, where $r_c\gg l_0$, we find
\begin{equation}
    E_{\mathrm{far}}=2\pi \kappa J_2^*\left(\frac{1}{2}\right)^2 (L_{{\hat{n}}}(L_z))^2\ln\left(\frac{R}{r_c}\right),
\end{equation}
where $(\hat{n}_{ijk})^2=1$. $\frac{d}{d\phi}(\exp(\phi X)\cdot n)|_{\phi=0}=L_{\hat{n}}(X)$ defines the real, octupolar representation of $\mathfrak{so}(3)$ that has quadratic Casmir element
$\sum_{a}(L_{\hat{n}}(L_a))^2=\ell(\ell+1)=12$ for $\ell=3$. Since $T$ acts irreducibly on $\mathfrak{so}(3)\cong \mathbb{R}^3$ the quadratic form $\boldsymbol{\omega}\mapsto(L_{\hat{n}}(\boldsymbol{\omega}\cdot\mathbf{L}))^2$ is isotropic, so that $(L_{\hat{n}}(\hat{\boldsymbol{\omega}}\cdot\mathbf{L}))^2=4$ for rotations about any axis $\hat{\boldsymbol{\omega}}$, in particular the z-axis.

Now let us consider the scenario where the $\pi-$vortex splits into two $2\pi/3$ vortices whose cores are a distance $d\gg r_c$ away from each other. Since the vortices are well separated, their energies add linearly for $r_c<r<d$, while for $r>d$ the far field is that of the original $\pi$-vortex, and we find the energy difference between the single $\pi-$vortex and the two $2\pi/3 $ vortices to be
\begin{equation}\label{eq:septet vortex split}
\begin{split}
    \Delta E&=8\pi\kappa J_2^*\left[\left(\frac{1}{2}\right)^2-2\left(\frac{1}{3}\right)^2\right]\ln\left(\frac{d}{r_c}\right)\\
    &=\frac{2\pi}{9}\kappa J_2^*\ln\left(\frac{d}{r_c}\right)>0,
\end{split}
\end{equation}
i.e.\ $\Delta E\propto ((1/2)^2-2(1/3)^2) =\frac{1}{36}>0$. Thus, it is energetically favorable for the $\pi-$vortex to split. This is the non-abelian analog of Frank's rule \cite{frank1958liquid}. The split configuration is in fact the minimum energy solution, as shown in Fig.~\ref{fig:septet split pi-vortex} below, obtained by extremizing the energy functional Eq.~\eqref{eq:septet 6th order energy} over a rectangular region with the boundary condition that $n_{ijk}$ is rotated uniformly as we go around the vortex.
\begin{figure}[H]
    \centering
    \includegraphics[width=0.75\linewidth]{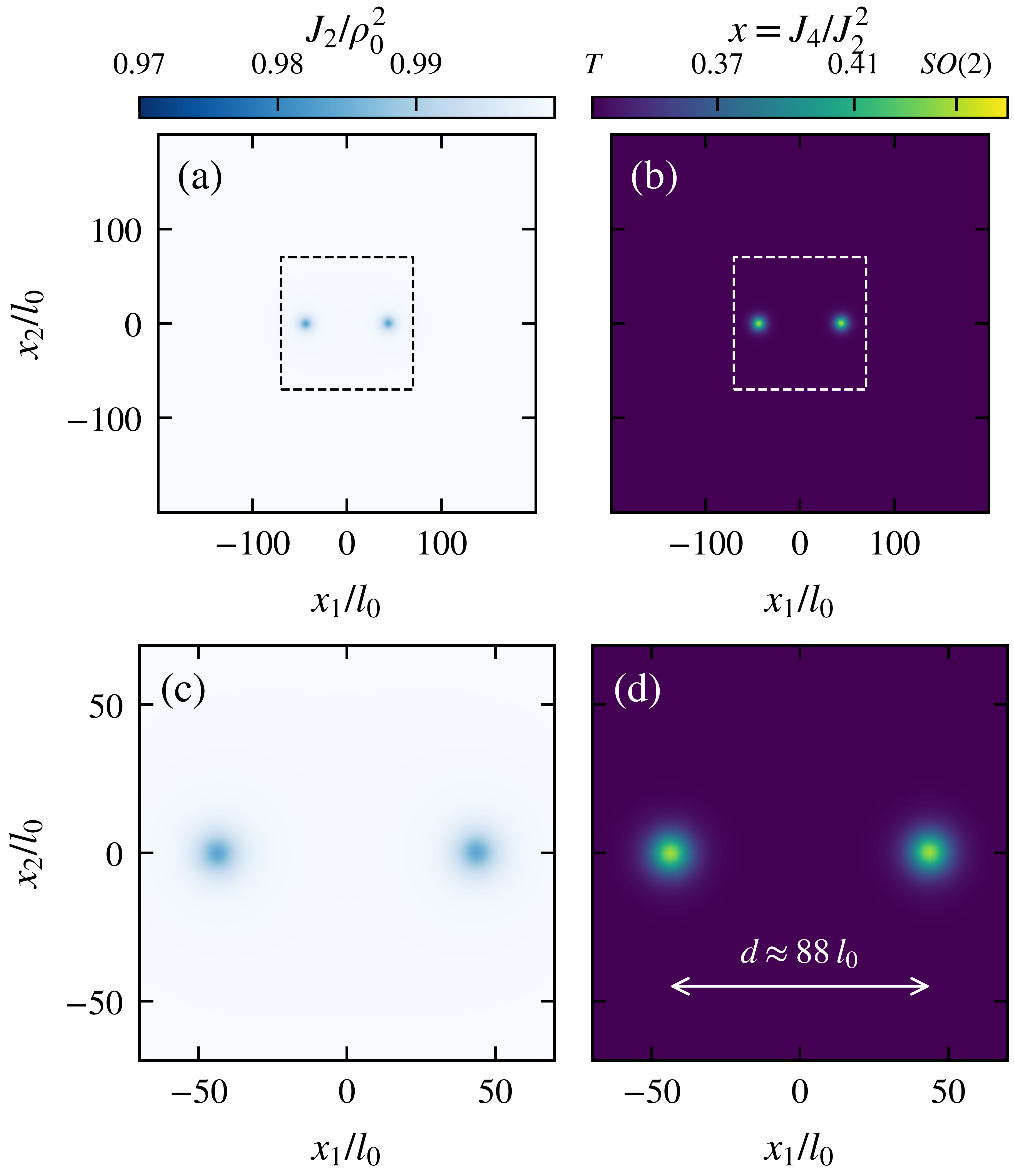}
    \caption{Minimum energy $\pi$ vortex solution obtained by extremizing Eq.~\eqref{eq:septet 6th order energy} over a $400l_0\times 400l_0$ region with boundary condition $n_{ijk}(r
,\phi)=(R(\phi)\cdot \rho_0T)_{ijk}$, where $T_{ijk}$ is the tensor corresponding to the polynomial $2xyz$ under Eq.~\eqref{eq:pol tens formula} and where $R(\phi) = \exp(\phi L_z/2)$ for all $r$ on the boundary.}    \label{fig:septet split pi-vortex}
\end{figure}
Fig.~\ref{fig:septet split pi-vortex} shows that the $2\pi/3$ vorticies are the elementary vorticies in the $T$ phase. We again take a separable ansatz of the form Eq.~\eqref{eq: septet pi seperation},

\begin{equation}
   n_{ijk}(r,\phi)=(R_{(1,1,1)}(\phi/3)\cdot m(r))_{ijk},
\end{equation}
where the definitions are the same as in Eq.~\eqref{eq: septet pi seperation}. Plugging in this ansatz into Eq.~\eqref{eq:septet vortex eom}, we find the numerical solution in Fig.~\ref{fig:2pi3vortex} below
\begin{figure}[H]
    \centering
    \includegraphics[width=0.99\linewidth]{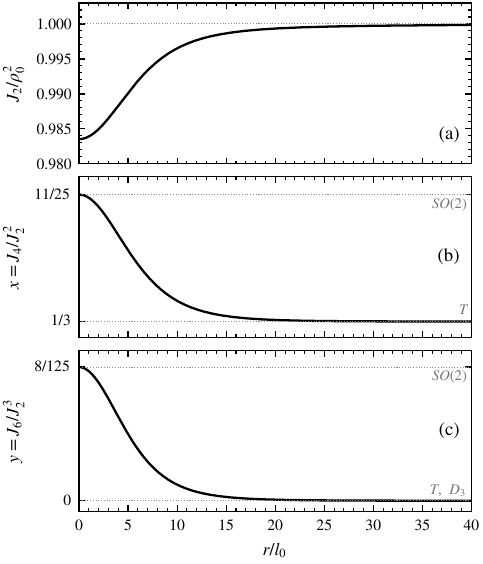}
    \caption{The minimum energy $2\pi/3$-vortex about the $(111)$ axis in the $T$ phase, for $(\gamma_1,\gamma_2,\gamma_3)=(0.19,0.06,1)$. (a) The altermagnetic strength $J_2/\rho_0^2$. (b), (c) The orbit space coordinates $x=J_4/J_2^2$ and $y=J_6/J_2^3$, which go from the $SO(2)$ point at the core to the $T$ point along the $\mathbb{Z}_3$ line in Fig.~\ref{fig: S6 mod SO(3) projection}.}
    \label{fig:2pi3vortex}
\end{figure}
We may obtain the solution Fig.~\ref{fig:2pi3vortex} by either minimizing the 6th order energy \eqref{eq:septetenergies} or numerically solving the ODE \eqref{eq:septet vortex eom} with appropriate boundary conditions. 
By either method, we find that the core is the $SO(2)$ point with $J_2(0)=0.984\rho_0^2$ as seen in Fig.~\ref{fig:2pi3vortex}). In other words, the magnitude of the order parameter barely changes as a function of $\mathbf{r}$ and its spatial variation is instead dictated by its motion in the orbit space Fig.~\ref{fig: S6 mod SO(3) projection}.

\subsubsection{Monopoles and skyrmions}\label{sec:septet monopoles}

In this section we present the 2D topological textures in the order parameter $n_{ijk}(\mathbf{r})$ of an octupolar altermagnet.

\paragraph{Skyrmions and monopoles in the $SO(2)$ phase}
From Table \ref{tab:spin3homotopy}, we see that the only nontrivial second homotopy group is given by $\pi_2(\mathbb{S}^2)\cong\mathbb{Z}$. We have seen above for the triplet and quintet order parameter that such a topological invariant can be understood as the degree of a vector field -  the same is true in this case. Given an normalized vector $\mathbf{v}\in \mathbb{S}^2$ we may define the septet order parameter

\begin{equation}
    T(\mathbf{v})_{ijk}=v_iv_jv_k-\frac{3}{5}(\delta_{(ij}v_{k)}),
\end{equation}
which is traceless and symmetric. The map $T(\mathbf{v})$ is injective and has inverse
\begin{equation}\label{eq: T inverse}
    v_i = (125/8) T_{ijk}T_{pqj}T_{pqk}
\end{equation}
Moreover, we see that $T(\mathbf{v})$ is polynomial in $\mathbf{v}$ and hence is smooth map of $\mathbf{v}$. Moreover, $T(\mathbf{v})_{ijk}$ is stabilized by $SO(2)$ rotations about $\mathbf{v}$. Thus, given any order paramater $n_{ijk}$ with $SO(2)$ stablizer about an axis $\mathbf{v}$, there is an order paramater $T_{ijk(\mathbf{v}})$ that we know is unique as there is only one $SO(2)$ point in Fig.~\ref{fig: S6 mod SO(3)}. Thus, we have shown that $T:\mathbb{S}^2\hookrightarrow\mathbb{R}^7$ is a smooth embedding of $\mathbb{S}^2$ into $\mathbb{R}^7$ where the image of $T$ are elements of the $SO(2)$ point in Fig.~\eqref{fig: S6 mod SO(3)}. Thus, the Landau theories realizing isolated and periodic 2D skyrmions established in section \ref{sec:tripletskyrmions} above carries over directly for this class of order parameters.
\paragraph{2D flux configurations}
As was discussed in section \ref{sec:quadrupolar2Dskyrmions} above, there will be 2D flux configurations appearing in the $T,D_3,\mathbb{Z}_2, $ and $\mathbb{Z}_3$ phases. Since the second homotopy group for all of these phases is trivial, the fixed basepoint classification of the 2D periodic vortex cycles simply classified by the pairs of vorticies on the $x-$cycle and the $y-$cycle of $\mathbb{T}^2$. This may be stated more formally as 
\begin{equation}\label{eq:septet 2DPVC fixed point classifcation}
[\mathbb{T}^2,\mathcal{G}]_*=\mathrm{Hom(\mathbb{Z}^2,\pi_1(\mathcal{G}))}
\cong \pi_1(\mathcal{G})^2,
\end{equation}
where $\mathcal{G}\in\{\mathcal{G}_T,\mathcal{G}_{D_3},\mathcal{G}_{\mathbb{Z}_3},\mathcal{G}_{\mathbb{Z}_2}\}$. We may use the fixed basepoint classification Eq.~\eqref{eq:septet 2DPVC fixed point classifcation} to obtain the free basepoint classification by considering the conjugacy classes of the vortex pairs as in Eq.~\eqref{eq:quintet commuting pairs}. For the $\mathbb{Z}_2$ and $\mathbb{Z}_3$ phases, where the fundamental groups are abelian, the fixed basepoint and free basepoint classification of the 2D periodic vortex cycles are equivalent. Therefore, we have that $[\mathbb{T}^2,\mathcal{G}_{\mathbb{Z}_2}]_*\cong \mathbb{Z}_4\times \mathbb{Z}_4$, and $[\mathbb{T}^2,\mathcal{G}_{\mathbb{Z}_3}]_* \cong \mathbb{Z}_6\times \mathbb{Z}_6$ are the groups which classify topologically classify the possible 2D fluxes. Since the fundamnetal groups are abelian, the possible 2D flux configurations are simply characterized by all of the different possible vortex winding on the $x$ and $y$ cycle of $\mathbb{T}^2$. An explicit example of such a 2D flux configuration in the $\mathbb{Z}_2$ phase is 

\begin{align}\begin{split}&n_{ijk}(x,y)=(R_{l_1,l_2}(x,y)\cdot n(0))_{ijk},\\&R_{l_1,l_2}(x,y)=R_z\left(\pi i\left(\frac{l_1x}{\mathsf{c}_1}+\frac{l_2y}{\mathsf{c}_2}\right)\right),\label{T2Z2vortex}\end{split}\end{align}
where $\mathsf{c}_{1,2}$ are the lattice periods and $l_1,l_2\in \{-1,0,1,2\}$. A similar construction may be used to construct the 2D periodic vortex cycles in the $\mathbb{Z}_3$ phase.

For the non-abelian cases, the possible 2D flux configurations follow an analogous free basepoint classification as discussed in section \ref{sec:quadrupolar2Dskyrmions} applied to the $D_3$ and $T$ phases, with order parameter spaces
$\mathbb{S}^3/2D_3\cong\SO(3)/D_3$ and $\mathbb{S}^3/2T\cong\SO(3)/T$ respectively. In the
$D_3$ phase, $\pi_1(\mathbb{S}^3/2D_3)=2D_3$ is generated by the $2\pi/3$-vortex $a=e^{i\pi\sigma_z/3}$
and the $\pi$-vortex $b=i\sigma_y$, with $bab^{-1}=a^{-1}$ (App.~\ref{app:2D3}). A non-central
2D periodic flux cycle contains at least one $2\pi/3$-type vortex $\{a^{\pm1}\}$, $\{a^{\pm2}\}$
or one $\pi$-vortex $\{a^{2\ell}b\}$, $\{-a^{2\ell}b\}$. There are 16 non-central classes built
from $2\pi/3$-type vortices,
\begin{equation}
  [V_x,V_y]=[a,a^{\ell}]\,,\ [a^2,a^{\ell}]\,,\ [\pm I,a]\,,\ [\pm I,a^2]\,,
\end{equation}
where $\ell=0,\dots,5$, and 12 containing a $\pi$-vortex,
\begin{equation}
  [V_x,V_y]=[\pm b,\pm I]\,,\ [\pm I,\pm b]\,,\ [b,\pm b]\,,\ [-b,\pm b].
\end{equation}
Unlike $\pm i\sigma_j$ in $Q_8$, $b$ and $-b$ are not conjugate. Non-commuting vortex
classes, such as $(a,b)$, are forbidden in bi-periodic cycles. Together with the 4 central
classes in Eq.~\eqref{central2Dcycles}, these give the 32 distinct 2D periodic cycles,
\begin{equation}
  \bigl[T^2,S^3/2D_3\bigr]=\bigl\{[V_x,V_y] : V_{x,y}\in 2D_3,\ V_xV_y=V_yV_x\bigr\}.
\end{equation}
Focusing on the $D_3$-phase, we may construct examples of the $2 \pi/3$ 2D periodic vortex cycles as \begin{align}\begin{split}n_{ijk}(\phi_x,\phi_y)&=(R_z(\phi)\cdot n(0))_{ijk},\\\phi&=n_x\phi_x+n_y\phi_y.\end{split}\end{align} The 4 central bi-periodic cycles have $n_{x,y}=0,1$. The 8 non-central bi-periodic cycles containing a $2\pi/3$-vortex $\{\pm a\}$ have $(n_x,n_y)= (1/3,0),$ $(1/3,1/3),$ $(1/3,2/3),$ $(1/3,1),$ $,(1/3,-1/3),$ $(1/3,-2/3),$ $(0,1/3),$ $(-1,1/3)$. There are an additional 8 non-central vorticies with $4\pi/3$ winding about the $z$-axis $\{\pm a^2\}$ that have $(n_x,n_y)=(2/3,0)$, $(2/3,1/3)$, $(2/3,2/3)$, $(2/3,1)$, $(2/3,-1/3)$, $(2/3,-2/3)$, $(0,2/3)$, $(1,2/3)$. The last collection of non-central 2D periodic vortex cycles are given by rotations about the $y$ axis, which are given by
\begin{align}\begin{split}n_{ijk}(\phi_x,\phi_y)&=(R_y(\phi)\cdot n(0))_{ijk},\\\phi&=n_x\phi_x+n_y\phi_y.\end{split}\end{align}
with 12 possible values of $(n_x,n_y)$=~$(\pm1/2,0)$,~$(\pm 1/2,1)$,~$(0,\pm1/2)$,$(1,\pm 1/2)$, $(1/2,\pm 1/2)$,$(-1/2,\pm 1/2)$

In the $T$ phase, $\pi_1(S^3/2T)=2T$ contains $Q_8$ together with the $2\pi/3$-type vortices
generated by $\omega=\tfrac12(-I+i\sigma_x+i\sigma_y+i\sigma_z)$ (App.~\ref{app:2T}). Since
conjugation by $\omega$ cyclically permutes $i\sigma_{x,y,z}$, the 18 non-central classes in
Eq.~\eqref{noncentral2Dcycles} collapse to 6 classes containing a $\pi$-vortex,
\begin{align}
    \begin{split}       &[V_x,V_y]=[i\sigma_z,I]\,,\ [i\sigma_z,-I]\,,\ [I,i\sigma_z]\, ,
      \\
      &\ [-I,i\sigma_z]\,,\
    [i\sigma_z,i\sigma_z]\,,\ [i\sigma_z,-i\sigma_z]\,.
  \end{split}
\end{align}
The vortices commuting with $\omega$ form $\{\pm I,\pm\omega,\pm\omega^2\}\cong\ZZ_6$, giving 32
non-central classes containing a $2\pi/3$-type vortex,
\begin{equation}
  [V_x,V_y]=[s_x\omega^{m},s_y\omega^{n}]\,,
\end{equation}
where $s_{x,y}=\pm1$ and $(m,n)\in\{0,1,2\}^2\setminus\{(0,0)\}$. Unlike in $2D_3$, these are not
further identified, since $\omega$ and $\omega^2$ are not conjugate in $2T$. Non-commuting vortex
classes, such as $(i\sigma_x,\omega)$, are forbidden in bi-periodic cycles. Together with the 4
central classes, these give the 42 distinct 2D periodic cycles,
\begin{equation}
  \bigl[T^2,S^3/2T\bigr]=\bigl\{[V_x,V_y] : V_{x,y}\in 2T,\ V_xV_y=V_yV_x\bigr\}.
\end{equation}
The models realizing these topological textures are obtained by realizing that $\omega$ corresponds to the lift of an $SO(3)$ rotation about the $(111)$ axis. Generalizing from the discussion of the models in the $2D_3$ group is straightforward and we do not present it here.

\subsubsection{Hopfions and 3D skyrmions}\label{sec:septet hopfions}

In this section, we present 3D topological textures in the order paramater $n_{ijk}(\mathbf{r})$ in the $T,D_3,SO(2),\mathbb{Z}_2,$ and $\mathbb{Z}_3$ phases of an octupolar altermagnet.
\paragraph{Hopfions in the $SO(2)$ phase}
Given an order paramater field $n^{MO}_{ijk}(\mathbf{r})$ where $n^{MO}_{ijk}$ has $SO(2)$ stabilzer for all $\mathbf{r}\in$ $\mathbb{S}^3$, we may compute the element of $[n_{ijk}(\mathbf{r})]\in\ ~(\pi_3(\mathbb{S}^2))$ by computing the Hopf number of the corresponding $\mathbf{v}(\mathbf{r})$ obtained via Eq.~\eqref{eq: T inverse}. The discussion of the isolated and periodic 3D topological textures in section \ref{sec:triplethopfions} thus carry over directly to this class of octupolar order parameters.
\paragraph{3D skyrmions in the $T,D_3,\mathbb{Z}_2$ and $\mathbb{Z}_3$ phases}
For the $\mathbb{Z}_2$ and $\mathbb{Z}_3$ lines excluding the $T$ and $D_3$ points, the symmetric traceless matrix $N_{ij}=(n_{ipq}n_{jpq}-J_2\delta_{ij})$ has non-degenerate eigenvalues. Thus, we may map the problem of Landau energies and topological terms in the $\mathbb{Z}_2$ and $\mathbb{Z}_3$ phases to the problem considered in the quadrupolar order parameter in section~\ref{sec:quadrupolar hopfions}.
At the $D_3$ point, the matrix $N_{ij}$ has two degenerate eigenvalues and maps onto a quadrupolar order parameter in the $B$ phase. Therefore, may use the results of section \ref{sec:quadrupolar hopfions} and \ref{sec:triplethopfions} to construct Landau theories that realize isolated Hopfions and Hopfion lattices in $N_{ij}$, with the understanding that such textures are describing isolated 3D Skyrmions and 3D Skyrmion lattice configurations in $n_{ijk}(\mathbf{r})$. To see this, we note that in general when the ground state manifold for the octupolar order parameter $n_{ijk}$ is of the form $SO(3)/D$, where $D$ is a discrete group we have an analogous formula to Eq.~\eqref{eq:quintet degree},
\begin{align}\label{eq:septet degree}\begin{split}&\deg\left[O({\bf r})\right]=\frac{-1}{96\pi^2}\int_{M^3}\mathrm{Tr}\left[\left(O^{-1}dO\right)^{\wedge3}\right]\\&=\deg\left[n_{ijk}(\mathbf{r})\right]\\&= \frac{-1}{96\pi^2}\int_{M^3}\mathrm{Tr}\left[(L^{-1}_n (dn_{ijk}))^{\wedge3}\right],\end{split}\end{align}
where $M^3$ is a simply-connected, closed, and oriented 3-manifold and where $L_{n}:\mathfrak{so}(3)\rightarrow\mathbb{R}^7$ was defined in Eq.~\eqref{eq:L_n}. The map $L_n$ arises as $L_n(R^TdR)=dn_{ijk}$ and so $R^TdR=L_n^{-1}(n_{ijk})$, giving us the same degree formula as in Eq.~\eqref{eq:quintet degree}. The map $L_n$ is injective only when the stabilizer of $n_{ijk}$ is discrete. Returning back to the symmetric traceless matrix $N_{ij}$ in the $B-$phase, we have. $\deg[O(\mathbf{r})]=h[\mathbf{a}(\mathbf{r})]$, where $h[\mathbf{a(\mathbf{r})}]$ is the Hopf invariant \eqref{eq: Hopf invariant} of the director \eqref{eq:spin2N from director}, we see that isolated Hopfions and Hopfion lattices in $\mathbf{a}(\mathbf{r})$ correspond to 3D Skyrmions and 3D Skyrmion lattices in $n_{ijk}(\mathbf{r})$.

It is not possible to do such a reduction to a quadrupolar order parameter for the $T$ phase. Indeed, the group $T$ acts on $\mathbb{R}^3$ via rotations irreducibly as all such rotations leave no lines or planes invariant. Since $N_{ij}\rightarrow R^{i'}_iN_{i'j'}R^{j'}_j=N_{ij},$ for all $R\in T$, by Schur's Lemma we have that $N_{ij}\propto \mathbb{I}_{3\times 3}$. In this case, $N_{ij}=0$ as we have taken it to be traceless. We leave the consideration of 3D Skyrmions and 3D Skyrmion lattices in the $T$ phase stabilized by Eq.~\eqref{eq:septet degree} for future work.

\paragraph{3D fluxes in the $T,D_3,\mathbb{Z}_2,$ and $\mathbb{Z}_3$ phases}
In three dimensions in the altermagnetic $T,D_3,\mathbb{Z}_2$, and $\mathbb{Z}_3$ phases can simultaneously carry 1D cycles/fluxes because $\pi_1(\mathcal{G})\neq0$, for $\mathcal{G}\in \{\mathcal{G}_{T},\mathcal{G}_{D_3},\mathcal{G}_{\mathbb{Z}_2},\mathcal{G}_{\mathbb{Z}_3}\}$ is non-trivial. In sections~\ref{sec:quadrupolar2Dskyrmions} and~\ref{sec:septet monopoles} we presented the 2D periodic cycles occurring in the quadrupolar and octupolar order parameters respectively. Here, in three dimensions for the octupolar sector, the classifcation is analagous to the 2D periodic vortex cycles present in the $A$ and $C$ phases in section~\ref{sec:S3/Q8 3D fluxes}. We present the counting arguments to determine the number of free basepoint flux configurations in each octupolar phase, i.e. the cardinality of

\begin{align}\label{}
\left[(\mathbb{T}^3)^{(1)},\mathcal{G}\right]=\frac{\pi_1(\mathcal{G})^3}{\pi_1(\mathcal{G}^3)},\end{align}
which contains the homotopy equivalent classes \begin{align}[V_x,V_y,V_z]=\left\{(gV_xg^{-1},gV_yg^{-1},gV_zg^{-1}):g\in\pi_1(\mathcal{G})\right\}.\end{align} 
for $\mathcal{G}\in \{\mathcal{G}_{T},\mathcal{G}_{D_3},\mathcal{G}_{\mathbb{Z}_2},\mathcal{G}_{\mathbb{Z}_3}\}$. For the $\mathbb{Z}_2$ and $\mathbb{Z}_3$ phases, the  classification of the 3D fluxes are given by the groups $\mathbb{Z}_4^3$ and $\mathbb{Z}_6^3$ respectively. 

For the $D_3$ phase, there are 8 central classes where $V_{x,y,z}\in \{\pm \mathbb{I}\}$ is either the trivial or $2\pi$ holonomy. The number of non-central fluxes with at least one of the $V_{x,y,z}$ a $2\pi/3$ flux, is given by $[V_x,V_y,V_z]\in \mathbb{Z}_6^3/\mathbb{Z}_2$, and $[V_x,V_y,V_z]\notin Z(2D_3)^3$, where $Z(2D_3)=\{\pm \mathbb{I}\}$ is the center of $2D_3$ and the $\mathbb{Z}_2$ action is the conjugation by $b=i\sigma_y$ that sends $a\rightarrow bab^{-1}=-a$. There are $(6^3-8)/2=104$ such triples $[V_x,V_y,V_z]$. Fixing $V_x$ to be a $\pi$ holonomy, we have $\mathbb{Z}_4=\{\pm \mathbb{I},\pm b\}$ commuting elements. Thus, we have $4^3-8=56$ possible flux configurations with at least one $\pi$ holonomy. There is no $\mathbb{Z}_2$ action as $b$ and $-b$ are in different conjugacy classes (Appendix \ref{app: Group thy}). There are thus a total of $168=8+104+56$ flux configurations in 3 dimensions for the $D_3$ phase of an octupolar altermagnet.
The $T$ phase also has $8$ central classes, and $244=8+28+208$ flux configurations in $3D$. The $28$ non-central fluxes have already been counted in section \ref{sec:S3/Q8 3D fluxes}. This is because $Q_8\leq 2T$ and the $\pi$ holonomys about the three coordinate axes are related by conjugation in $2T$. The remaining $208$ non-central fluxes corresponding to when there is at least one $2\pi/3$ holonomy $\omega$ present in the triple $[V_x,V_y,V_z]$. As described above in the $2D$ case above, the set of elements commuting with $\omega$ form a $\mathbb{Z}_6=\{\pm \mathbb{I},\pm \omega,\pm \omega^2\}$. Thus, there are $6^3-8=208$ such flux configurations containing at least a single $2\pi/3$ holonomy in $3D$. There is no overcounting above as $\ \{\pm\omega,\pm\omega^2\}$ all lie in different conjugacy classes (Appendix \ref{app: Group thy}).

The commutation relation \eqref{eq:3D flux commutivity} ensures that all of the 3D flux configurations extend to the two skeleton $(\mathbb{T}^3)^{(2)}$, and since $\pi_2(\mathbb{S}^3/D)=0$ for any discrete group $D$, the 3D flux configurations can be extended can be extended from the 2-skeleton $(\mathbb{T}^3)^{(2)}$ to the entire 3D periodic unit-cell $\mathbb{T}^3$. These extensions are homotopically classified by the cohomology $H^3\left(\mathbb{T}^3,\pi_3(\mathbb{S}^3/Q_8)\right)=H^3(\mathbb{T}^3,\mathbb{Z})=\mathbb{Z}$~\cite{hatcher2005algebraic}, which is characterized by the 3D skyrmion number in each unit-cell using the Brouwer degree in \eqref{eq:quintet degree} and substituting $M^3$ with $\mathbb{T}^3$. 

\section{Conclusion}\label{sec:conclusion}

In this work, we decomposed the order parameter $n_{ijk}$ of a three-dimensional altermagnet with SOC into its total angular momentum sectors, constructed the Landau theory of each sector from its isotropic invariants, and classified the topological defects of the resulting phases (Fig.~\ref{fig:outline}). In the triplet sector, we found variational solutions lower in energy than the uniform state for skyrmions, hopfions and their lattices. In the quadrupolar sector, the $A$, $B$ and $C$ phases host quaternionic and $\mathbb{Z}_2$ vortices, domain walls, 2D and 3D skyrmions, hopfions, and periodic flux configurations. We find that the $\pi$-vortex along the $z$ axis of the $A$ phase splits into two $\pi$-vortices along the $x$ and $y$ axes whose cores are in the $B$ phase. In the octupolar sector, the $T$, $D_3$, $SO(2)$, $\mathbb{Z}_2$ and $\mathbb{Z}_3$ phases host the analogous defects, and the $\pi$-vortex along the $z-$axis of the $T$ phase splits into two $2\pi/3$-vortices along the $111$ and $\overline{1}\overline{1}1$ axes with $SO(2)$ cores. We now discuss the unadressed points in our work and possible future directions.

\subsection{Open directions}

Several energetic questions about topological defects considered within this paper remain open. In the triplet sector, Derrick's theorem~\cite{derrick1964comments} rules out a stable monopole in our Landau theory with DMI, and we only postulated that a soft-core monopole is stabilized by a Skyrme--Faddeev or Maxwell term (Sec.~\ref{sec:tripletskyrmions}). Moreover, the Hopf-skyrmion lattice of Sec.~\ref{sec:hopfskyrmion} is the only periodic texture for which we did not find a variational state lower in energy than the uniform one. In the quadrupolar sector, we postulated that the FCC lattice of 3D skyrmions is stabilized without fine tuning the $K$ and $M$ terms, and the numerical confirmation of this is still needed (Sec.~\ref{sec:quadrupolar hopfions}). In the octupolar sector, the 3D skyrmions of the $T$ phase cannot be reduced to a quadrupolar order parameter since $N_{ij}=0$ there, and thus their energetics is open (Sec.~\ref{sec:septet hopfions}). For the line defects, we solved for the $\pi$-vortex of the $A$ phase and the $\pi$- and $2\pi/3$-vortices of the $T$ phase. The vortices of the $B$, $C$, $D_3$, $\mathbb{Z}_2$ and $\mathbb{Z}_3$ phases, as well as the $2\pi$-vortex in the class $\Cl{-1}$, have not been solved, and it is natural to ask whether their cores also move into a higher symmetry phase, as was the case above. Similarly, the point defects of the $B$ phase are hedgehogs in an $\mathbb{R}P^2$ order parameter, which in uniaxial nematics can lower their energy by opening into a small disclination ring~\cite{penzenstadler1989fine}, and whether the same happens here is open. Finally, all of our solutions use a single gradient term, $\kappa\,\mathrm{Tr}(\partial_iN\partial_iN)$ and its octupolar analog. With SOC, terms such as $\partial_iN_{ij}\partial_kN_{kj}$, which couple spatial and internal rotations, are also allowed, and these may change which vortex splittings and core structures are favorable.

Having classified the topological defects of a 3D altermagnet with SOC at second order in momentum, it is natural to ask what kinds of defects may arise in $g$- and $i$-wave altermagnets, especially since $g$-wave altermagnetism has been observed in bulk CrSb~\cite{long20263d}. These appear at fourth and sixth order in the momentum expansion about the $\Gamma$ point, where the order parameter is a tensor $n_{i_1\cdots i_4k}$ or $n_{i_1\cdots i_6k}$. At fourth order, the momentum indices carry orbital angular momentum $\ell=0,2,4$, and combining these with the spin gives the sectors $J=1,\dots,5$. Thus, a $g$-wave altermagnet may host the topologically protected textures of Secs.~\ref{sec:quadrupolar defects} and~\ref{sec:septet defects}, and in addition it may support topological defects with $J=4$ and $J=5$. Similarly, at sixth order $\ell=0,2,4,6$, giving $J=1,\dots,7$. The possible stabilizer subgroups of $SO(3)$ for the $J=4$ and $J=5$ sectors are known~\cite{olive2022characterization}. The $J=4$ sector has ground state manifolds $SO(3)/H$ with $H\in\{\{e\},\mathbb{Z}_2,D_2,D_3,D_4,O(2),O\}$, where $O$ is the octahedral group of order $24$. The $J=5$ sector has ground state manifolds $SO(3)/K$ with $K\in\{\{e\},\mathbb{Z}_2,\mathbb{Z}_3,\mathbb{Z}_4,\mathbb{Z}_5,D_2,D_3,D_4,D_5,SO(2)\}$. The homotopy groups follow from the fibration $H\rightarrow SO(3)\rightarrow SO(3)/H$~\cite{hatcher2005algebraic}. The orbifold, which classifies all of the possible Landau theories, for a total angular momentum sector can be described in terms of $2J+1-3$ isotropic invariants. The structure of these invariants for $J=4$ \cite{olive2022characterization} and $J=5$ \cite{brouwer2010decimic} are known. To our knowledge such invariants are not known for $J=6$ and $J=7$. The geometric structure of the resulting orbifolds along with which of the phases appear as minima of low order Landau theories, as we found for the quadrupolar and octupolar altermagnets in Sections~\ref{sec:quintetsector} and~\ref{sec:Septet}, remains open.

The non-abelian fundamental groups considered in the quadrupolar and octupolar altermagnets also give selection rules for which defects may coexist. For example, in a quadrupolar altermagnet in the $A$ or $C$ phases, the non-commutativity of $[i\sigma_x,i\sigma_y]\neq0$ means that it is impossible to link a $i\sigma_x$ vortex with an $i\sigma_y$ vortex. The same topological considerations tells us that non-abelian vortex lattices with and the commuting flux configurations counted above are incompatible unless the net holonomy of the vortices in each unit cell is trivial. We leave the further discussion of these "topological selection rules" in quadrupolar and octupolar altermagnets to future work.

Our Landau theories are mean-field theories with phenomenological coefficients. For an itinerant altermagnet, we may additionally study the quantum fluctuations about our mean-field theory and microscopically obtain the coefficients in our proposed Ginzburg--Landau theories by treating $n_{ijk}$ as a spin-channel Pomeranchuk order parameter~\cite{wu2004dynamic,wu2007fermi}. This would determine which of the phases above a given Fermi liquid realizes, and thus which of our defects it can host. It would also determine the propagation of the Goldstone modes. Without SOC, the density-channel Goldstone modes of the $\alpha$ phases are anisotropically overdamped, whereas the spin-channel Goldstone modes have a nearly isotropic, underdamped dispersion~\cite{wu2007fermi}. With SOC, however, a rotation of $n_{ijk}$ rotates spin and spatial indices together, and thus it is not clear a priori how this affects the Goldstone modes. Similarly, at the quantum critical point of the nematic Fermi fluid, Landau damping by particle-hole excitations gives a dynamical critical exponent $z=3$~\cite{oganesyan2001quantum}. The quantum fluctuations also determine the critical behavior of the continuous transitions, which are unstable to quantum fluctuation in three dimensions. We leave the renormalization group analysis of the critical exponents to future work.

Finally, our order parameters are defined through the spin splitting of the bands about the $\Gamma$ point, and it is natural to ask what real-space spin structure they correspond to if we take $n_{ijk}$ to be $\mathbf{r}$ independent. For $d$-wave unconventional magnetism, a weak periodic non-magnetic potential was recently shown to produce a real-space spin quadrupole distribution without enlarging the unit cell~\cite{yuan2026spin}. It would be interesting to repeat this analysis for a uniform $n_{ijk}$ in each sector, i.e.~to find the real-space spin structure of the $A$, $B$, $T$, $D_3$ and $SO(2)$ phases, and to see how it changes near the defect cores found above. This would also make precise our interpretation of $n_{ijk}(\mathbf{r})$ as a coarse-grained magnetic octupole density.

\section*{Acknowledgments}
JCYT thank Bryan G. Chen for introducing the Pontryagin invariants and the Pontryagin-Thom construction. The authors acknowledge the use of Gemini (Google) and Claude (Anthropic) to assist with language editing in the preparation of this manuscript and numerical coding. The authors independently derived and verified all mathematical results and take full responsibility for the scientific accuracy and content of the final work.

\appendix
\section{Numerical solution to the hexagonal skyrmion lattice}\label{app:hexagonSkL}
\begin{figure}[H]
\centering
    \includegraphics[width=0.49\textwidth]{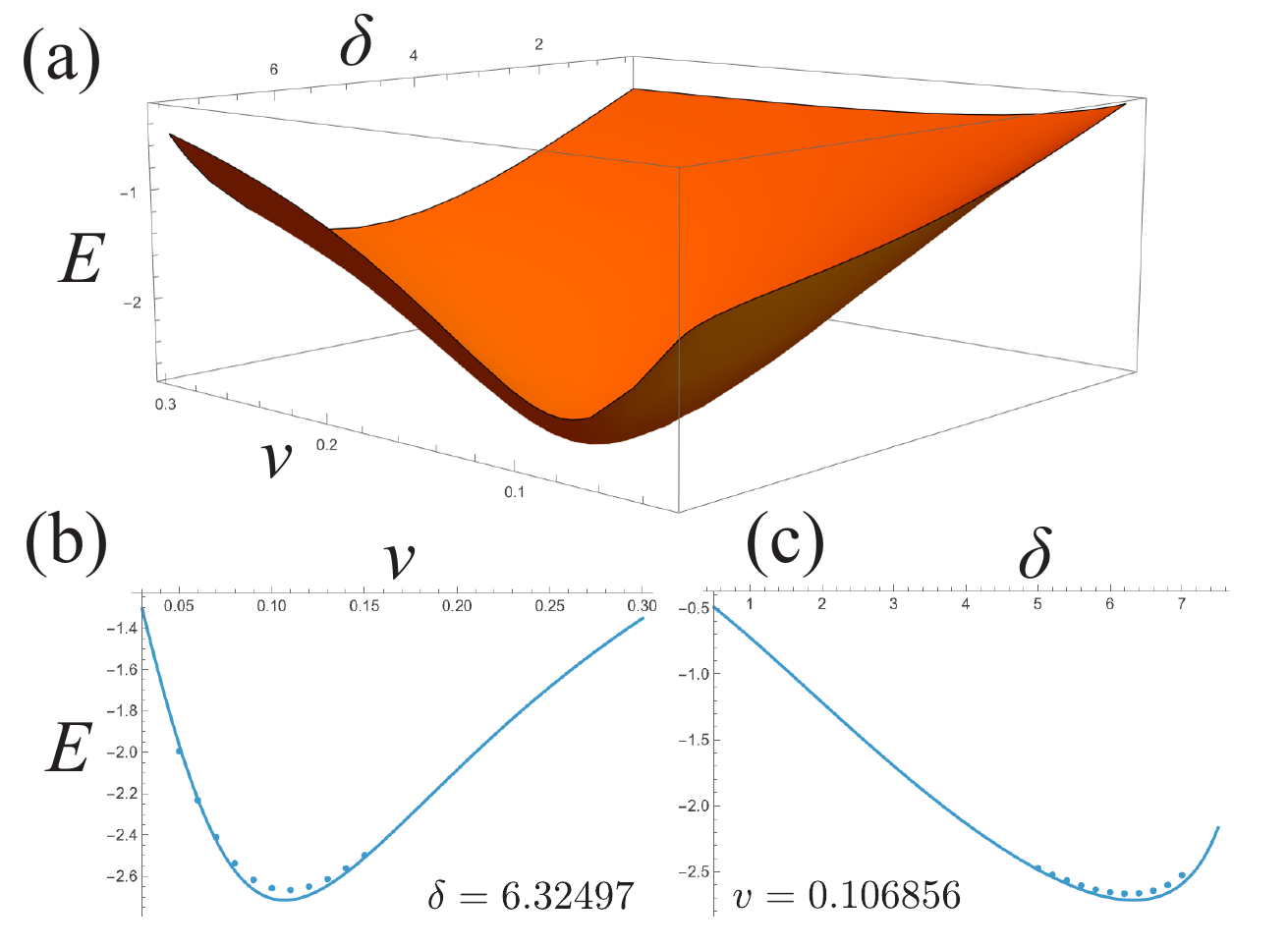}
    \caption{
    The energy per unit area $(E-E_0)/\mathrm{Area}$ (in units of $2a_0^4u_0/\sqrt{3}$) of the hexagonal skyrmion lattice with $\chi=D^2/(a_0^2u_0\kappa)=15$ and lattice constant $\mathsf{c}_0$ in \eqref{SkLenergyapp} versus model parameters $0.03\leq v\leq0.3$ and $0.5\leq\delta\leq7.5$. The 3D plot in (a) and the curves in (b,c) are generated by the rational function approximations in \eqref{rationalfunctionapprox}. $(v_0,\delta_0)=(0.106856,6.32497)$ minimizes the energy. The dots in (b,c) are exact energy values computed using the integrals in \eqref{SkLintegrals}.
    }\label{fig:skyrmionenergyfit}
\end{figure}

In this appendix, we present the numerical approximation to the minimum solution to the variational Landau energy \eqref{SkLEnergy} of the 2D triangular skyrmion lattice (SkL) model \eqref{periodichexagonskyrmion}. We first approximate the following integrals \begin{align}\begin{split}f(v,\delta)&=\int_{\mathrm{unitcell}}\left|\nabla\hat{\bf a}({\bf r})\right|^2d^2{\bf r}
\\\mathsf{c}g(v,\delta)\cos(\varphi)&=\int_{\mathrm{unitcell}}\hat{\bf a}({\bf r})\cdot\left[\nabla\times\hat{\bf a}({\bf r})\right]d^2{\bf r}
\\\mathsf{c}^2h(v,\delta)&=\int_{\mathrm{unitcell}}\left[1-\left(\hat{\bf a}({\bf r})\cdot\hat{\bf z}\right)^2\right]^2
\end{split}\label{SkLintegrals}\end{align} of the unit vector field $\hat{\bf a}({\bf r})=R_z(\varphi){\bf a}_\Delta({\bf r})/|{\bf a}_\Delta({\bf r})|$, where $R_z(\varphi)$ is the rotation matrix of angle $\varphi$ about the $z$-axis and ${\bf a}_\Delta({\bf r})$ is defined in \eqref{periodichexagonskyrmion}. The model texture ${\bf a}_\Delta({\bf r})$ depends on the parameters $v>0$ and $0<\delta<8$. $\mathsf{c}$ is the lattice constant. We numerically evaluated the above three integrals on discrete values of $(v,\delta)$ on a $10\times8$ grid on $[0.03,0.3]\times[0.5,7.5]$. Subsequently, we fit these discrete values using rational functions $p(v,\delta)/q(v,\delta)$, where $p$ and $q$ are degree 2 real polynomials of the form $p+qv+r\delta+sv^2+t\delta^2+uv\delta$. The integrals approximately equal 
\begin{widetext}
\begin{align}\begin{split}
f(v,\delta)&\approx\frac{-0.0748985 \delta ^2+0.560567 \delta +137.46 v^2-5.25225 \delta  v+26.4336 v+1}{0.000186863 \delta ^2-0.000834185 \delta +0.936075 v^2-0.258993 \delta  v+1.93529 v},\\
g(v,\delta)&\approx\frac{-0.15328 \delta ^2+1.12848 \delta +3.25423 v^2-1.02358 \delta  v+7.65635 v+0.970415}{-0.00646372 \delta ^2-0.071638 \delta +0.924459 v^2-0.184702 \delta  v+1.42182 v+1},\\
h(v,\delta)&\approx\frac{-0.00204775 \delta ^2+0.0100637 \delta +22.8829 v^2+2.22619 \delta  v-0.4143 v-0.00308393}{-0.0762353 \delta ^2+0.895997 \delta +28.419 v^2+0.656903 \delta  v+12.3806 v+1}.
\end{split}\label{rationalfunctionapprox}\end{align}
\end{widetext}
Since $g(v,\delta)>0$, the energy \eqref{SkLEnergy} is minimized at $\varphi=0$ or $\pi$ so that $D\cos(\varphi)=-|D|$. The lattice constant $\mathsf{c}_0$ that minimizes the energy is $\mathsf{c}_0=\frac{2f(v,\delta)}{g(v,\delta)}\frac{\kappa}{D}$. Substituting into \eqref{SkLEnergy}, the energy becomes \begin{align}\begin{split}\frac{E(v,\delta)-E_0}{\mathrm{Area}}=\frac{2a_0^4u_0}{\sqrt{3}}\left[h(v,\delta)-\frac{g(v,\delta)^2}{4f(v,\delta)}\chi\right]\end{split}\label{SkLenergyapp}\end{align} where $\chi$ is the positive dimensionless parameter $\chi=D^2/(a_0^2u_0\kappa )$, and $a_0=\sqrt{\alpha(T)/2\beta}$ is the altermagnetic strength pinned by the strong Landau potential terms in \eqref{eq:tripletenergies}. Figure~\ref{fig:skyrmionenergyfit} shows that, when $\chi=15$, the SkL energy has a minimum at $(v_0,\delta_0)\approx(0.106856,6.32497)$ with $(E_{min}-E_0)/\mathrm{Area}\approx-3.02737a_0^4u_0$ and lattice constant $\mathsf{c}_0=16.3378\kappa/D$. 

\begin{figure}[H]
\centering
    \includegraphics[width=0.49\textwidth]{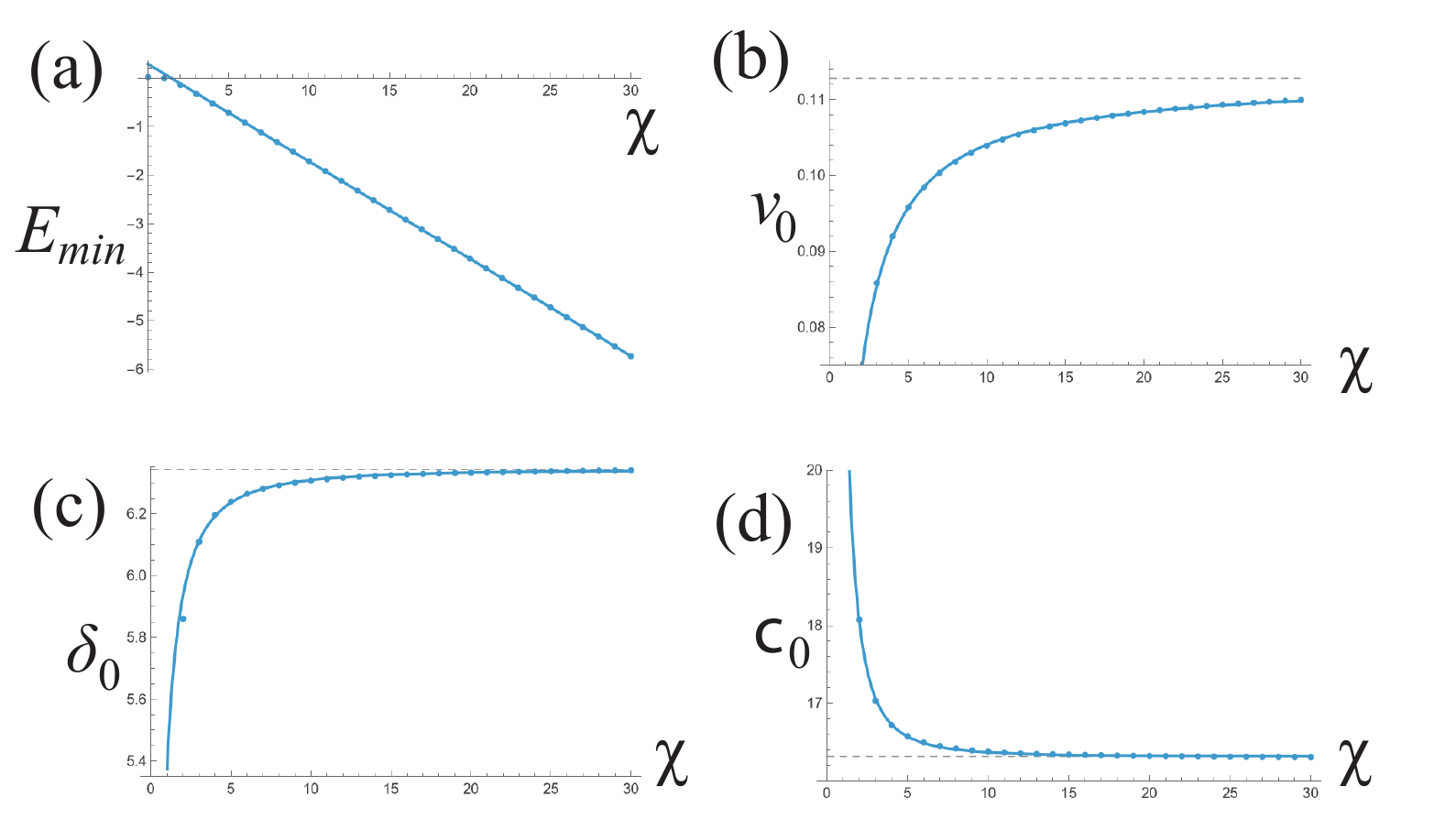}
    \caption{
    (a) The minimized energy $E_{min}$ in \eqref{SkLenergyapp} falls approximately linearly in $\chi=D^2/(a_0^2u_0\kappa)$ for large $\chi\gtrsim10$. $(E_{min}-E_0)/\mathrm{Area}\approx2a_0^4u_0(0.2903- 0.2006\chi)/\sqrt{3}$. (b,c,d) The model parameters $(v_0,\delta_0)$ that minimize $E(v,\delta)$ in \eqref{SkLenergyapp} and the lattice constant $\mathsf{c}_0$ can be approximated by $v_0\approx0.1128 - 0.0898/\chi + 0.0236/\chi^2$, $\delta_0\approx4.038 \tan^{-1}(3.2229 \chi + 0.8652\chi^2)$, and $\mathsf{c}_0\approx16.3148- 0.1901/\chi + 7.3625/\chi^2$.
    }\label{fig:skyrmionEvdc0}
\end{figure}

Using the rational function approximations in \eqref{rationalfunctionapprox} and minimizing the energy expression \eqref{SkLenergyapp} in $(v,\delta)$, we extrapolate a linear relation for $E_{min}(\chi)$ when $\chi\gtrsim10$. The model parameters $(v_0,\delta_0)$ that minimize the energy increase monotonically while the lattice constant $\mathsf{c}_0$ decreases monotonically as $\chi$ increases, but they all plateau at a non-zero finite value for large $\chi$. These are presented in figure~\ref{fig:skyrmionEvdc0}.

\section{Free homotopy classes, conjugacy classes, and first homology}
\label{app: Group thy}
 
This appendix collects the group theory behind the classification of line defects used in the
main text. Section~\ref{app:freehomotopy} explains why the physical labels are conjugacy classes
in $\pi_1$ rather than elements of $\pi_1$, and why passing to first homology restores a group
law at the price of losing information. Section~\ref{app:conventions} fixes quaternionic
conventions; Secs.~\ref{app:Q8}--\ref{app:2T} give realizations, conjugacy classes, and
abelianizations for the three fundamental groups occurring in our theory. Finally,
Sec.~\ref{app:freehomotopy} shows that the induced map from conjugacy classes to first homology is
always surjective but injective only in the abelian case, and quantifies the failure for each
group.
 
\subsection{Free homotopy classes and the first homology group}
\label{app:freehomotopy}
 
A line defect in a medium with order-parameter space $X$ is labelled by the homotopy class of
the order parameter $a(\vec r)$ restricted to a loop encircling the defect. Notice that 
the choice of loop enclosing the line defect is arbitrary.
Indeed, we should physically not distinguish between $a(\vec r)|_{(\mathbb{S}^1_a,x_a)}$ and
$a(\vec r)|_{(\mathbb{S}^1_b,x_b)}$, where $(\mathbb{S}^1_a,x_a)$ and $(\mathbb{S}^1_b,x_b)$ are
loops encircling the line defect that can be continuously deformed to one another. In other
words, we forget the basepoints within the fundamental group and are instead interested in the
free homotopy classes, which in this case are the conjugacy classes in the fundamental group
\cite{hatcher2005algebraic}
\begin{equation}
  \bigl[\mathbb{S}^1,X\bigr]\ \cong\ \Conj(\pi_1(X,x_0)).
\end{equation}
The conjugacy classes for all fundamental groups arising in our theory are listed in
Secs.~\ref{app:Q8}--\ref{app:2T} below.
 
We note that the conjugacy classes of a non-abelian group don't have a natural group structure. The set-theoretic product
$\Cl{x}\Cl{y}=\{x'y':x'\in\Cl{x},\,y'\in\Cl{y}\}$ is in general a union of several
classes rather than a single one, which is precisely the statement that the fusion of two
non-abelian line defects is path dependent and multivalued  \cite{Mermin79}. To regain the group structure we abelianize
the fundamental group, resulting in the first homology group. By the Hurewicz theorem, for
path-connected $X$,
\begin{equation}
  H_1(X;\ZZ)\ \cong\  \pi_1(X,x_0)/[\pi_1(X,x_0),\pi_1(X,x_0)]
  \label{eq:hurewicz}
\end{equation}
with $h:\pi_1(X,x_0)\to H_1(X;\ZZ)$ the Hurewicz homomorphism and $\ker h=[G,G]$
\cite{hatcher2005algebraic}. The map from the conjugacy classes of $\pi_1(X,x_0)$ to $H_1(X)$ is
clearly surjective; however, it is often not injective, as can be in the tables below. Schematically, we have the two quotients,
\begin{equation}
  G\ \twoheadrightarrow\ \Conj(G)\ \overset{\bar h}{\twoheadrightarrow}\ H_1(X;\ZZ),
  \label{eq:twoquotients}
\end{equation}
the first forgetting the basepoint, the second restoring an abelian group law at the cost of
discarding the non-abelian data.

\subsection{Quaternionic conventions}
\label{app:conventions}
 
The only non-abelian fundamental groups arising in our theory are $Q_8,2D_3,$ and $2T$. All three groups are realized inside the unit quaternions. Let $\HH$ have $\mathbb{R}$-basis $1,i,j,k$ with
\begin{equation}
  i^2=j^2=k^2=ijk=-1,
\end{equation}
hence $ij=k$, $jk=i$, $ki=j$. The unit quaternions form
$S^3=\Sp(1)=\{q\in\HH:|q|=1\}\cong\SU(2)$, and is the double cover of $SO(3)$.
We write $[G,G]$ for the commutator subgroup, $G^{\ab}=G/[G,G]$, and $\Conj(G)$ for the set of
conjugacy classes. Tables~\ref{tab:Q8}--\ref{tab:2T} list, for each group, the conjugacy classes
together with their images under $\bar h$.
 
\subsection{The quaternion group \texorpdfstring{$Q_8$}{Q8}}
\label{app:Q8}

The quaternion group is
\begin{equation}
  Q_8=\{\pm1,\pm i,\pm j,\pm k\}\subset S^3,
\end{equation}
with presentation $\langle i,j\mid i^4=1,\ i^2=j^2,\ jij^{-1}=i^{-1}\rangle$. Its image in
$\SO(3)$ is the Klein four-group $D_2$ of half-turns about the coordinate axes, so $Q_8=2D_2$ is
also the binary dihedral group of order $8$.
 
Conjugation acts on $\operatorname{Im}\HH$ by rotation, and $jij^{-1}=-i$, $kjk^{-1}=-j$,
$iki^{-1}=-k$, so each imaginary generator is conjugate to its negative and to nothing else:
there are five classes. Since $[i,j]=iji^{-1}j^{-1}=-1$, the commutator subgroup is the center,
\begin{equation}
  [Q_8,Q_8]=Z(Q_8)=\{\pm1\},\qquad Q_8^{\ab}\cong\Z_2\times\Z_2,
\end{equation}
generated by $\bar\imath,\bar\jmath$; here abelianization coincides with the covering projection
$Q_8\to Q_8/\{\pm1\}\cong D_2$. Table~\ref{tab:Q8} collects the classes and their images: only
the two central classes merge, matching the four one-dimensional characters of $Q_8$.

\begin{table}[H]
\caption{\label{tab:Q8}%
Conjugacy classes of $Q_8$ and their images under abelianization,
$\bar h:\Conj(Q_8)\to Q_8^{\ab}\cong\Z_2\times\Z_2$.}
\begin{ruledtabular}
\begin{tabular}{llccc}
Class & Elements & Size & Order & $\bar h(\mathcal{C})$ \\
\colrule
$\Cl{1}$  & $\{1\}$        & $1$ & $1$ & $(0,0)$ \\
$\Cl{-1}$ & $\{-1\}$       & $1$ & $2$ & $(0,0)$ \\
$\Cl{i}$  & $\{\,i,-i\,\}$ & $2$ & $4$ & $(1,0)$ \\
$\Cl{j}$  & $\{\,j,-j\,\}$ & $2$ & $4$ & $(0,1)$ \\
$\Cl{k}$  & $\{\,k,-k\,\}$ & $2$ & $4$ & $(1,1)$ \\
\end{tabular}
\end{ruledtabular}
\end{table}
 
\subsection{The binary dihedral group \texorpdfstring{$2D_3=\Dic_3$}{2D3}}
\label{app:2D3}

Let $a=e^{i\pi/3}=\tfrac12+\tfrac{\sqrt3}{2}i$ and $b=j$. Then $a$ has order $6$, $a^3=-1$, and
$jij^{-1}=-i$ gives $bab^{-1}=a^{-1}$, so
\begin{equation}
  2D_3=\{a^{\ell}\}_{\ell=0}^{5}\cup\{a^{\ell}b\}_{\ell=0}^{5},
\end{equation}
with presentation $\langle a,b\mid a^6=1,\ b^2=a^3,\ bab^{-1}=a^{-1}\rangle$ and $|2D_3|=12$.
This is the dicyclic group $\Dic_3$, the preimage in $S^3$ of $D_3\subset\SO(3)$. Because
$(a^{\ell}b)^2=a^{\ell}a^{-\ell}b^2=-1$ for all $\ell$, every element outside $\langle a\rangle$
has order $4$: apart from $-1$ the group has no involutions, which distinguishes $2D_3$ from the
dihedral group $D_6$ of the same order. From $ba^{\ell}b^{-1}=a^{-\ell}$ and $a(a^{\ell}b)a^{-1}=a^{\ell+2}b$ one obtains six classes,
the elements $a^{\ell}b$ splitting by the parity of $\ell$. Since
$[b,a]=a^{-2}$,
\begin{equation}
  [2D_3,2D_3]=\langle a^2\rangle\cong\Z_3,\qquad (2D_3)^{\ab}\cong\Z_4 ,
\end{equation}
Table~\ref{tab:2D3} lists the conjugacy class and their elements as well as the image of each conjugacy class in the $\mathbb{Z}_4$.

\begin{table}[H]
\caption{\label{tab:2D3}%
Conjugacy classes of $2D_3$ and their images under abelianization,
$\bar h:\Conj(2D_3)\to(2D_3)^{\ab}\cong\ZZ/4$, written additively with $\bar b=1$.}
\begin{ruledtabular}
\begin{tabular}{llccc}
Class & Elements & Size & Order & $\bar h(\mathcal{C})$ \\
\colrule
$\Cl{1}$   & $\{1\}$                & $1$ & $1$ & $0$ \\
$\Cl{-1}$  & $\{a^3\}=\{-1\}$       & $1$ & $2$ & $2$ \\
$\Cl{a}$   & $\{a,\,a^5\}$          & $2$ & $6$ & $2$ \\
$\Cl{a^2}$ & $\{a^2,\,a^4\}$        & $2$ & $3$ & $0$ \\
$\Cl{b}$   & $\{b,\,a^2b,\,a^4b\}$  & $3$ & $4$ & $1$ \\
$\Cl{ab}$  & $\{ab,\,a^3b,\,a^5b\}$ & $3$ & $4$ & $3$ \\
\end{tabular}
\end{ruledtabular}
\end{table}

\subsection{The binary tetrahedral group \texorpdfstring{$2T$}{2T}}
\label{app:2T}

The binary tetrahedral group is the group of Hurwitz units,
\begin{equation}
  2T=\{\pm1,\pm i,\pm j,\pm k\}\cup\bigl\{\tfrac12(\pm1\pm i\pm j\pm k)\bigr\},
\end{equation}
of order $8+16=24$, the preimage in $S^3$ of the tetrahedral rotation group $T\cong A_4$. Let $\omega=\tfrac12(-1+i+j+k)$, so that $\omega^3=1$ and
conjugation by $\omega$ cyclically permutes the imaginary units,
\begin{equation}
  \omega i\omega^{-1}=k,\qquad \omega k\omega^{-1}=j,\qquad \omega j\omega^{-1}=i .
\end{equation}
Hence $Q_8\trianglelefteq 2T$ and $2T\cong Q_8\rtimes\ZZ/3$. Let $\varepsilon(q)$ be the number of
minus signs among the $i,j,k$ coefficients. One may check that there are eight
elements that have order $3$ and eight with
order $6$. Conjugating $\omega$ by $i,j,k$ flips two signs at
a time, so each set of eight splits into two classes of four according to the parity of
$\varepsilon$, giving seven classes of sizes $1+1+6+4+4+4+4=24$. Explicitly,
\begin{align}
  \Cl{\omega}   &= \tfrac12\{-1+i+j+k,\ -1+i-j-k,\notag\\
                &\qquad\ \ -1-i+j-k,\ -1-i-j+k\},\\
  \Cl{\omega^2} &= \tfrac12\{-1-i-j-k,\ -1-i+j+k,\notag\\
                &\qquad\ \ -1+i-j+k,\ -1+i+j-k\},
\end{align}
with $\Cl{-\omega}=-\Cl{\omega^2}$ and $\Cl{-\omega^2}=-\Cl{\omega}$.
 
The commutator subgroup is the quaternionic normal subgroup,
\begin{equation}
  [2T,2T]=Q_8,\qquad (2T)^{\ab}\cong\ZZ/3,
\end{equation}
and abelianization is the coset projection $q\mapsto 0,1,2$ according as
$q\in Q_8,\ \omega Q_8,\ \omega^2Q_8$. Since $-1\in Q_8$,
\begin{equation}
  \omega Q_8=\Cl{\omega}\sqcup\Cl{-\omega},\qquad
  \omega^2Q_8=\Cl{\omega^2}\sqcup\Cl{-\omega^2},
\end{equation}
so each order-$3$ class and its negative (an order-$6$ class) share an image, as recorded in
Table~\ref{tab:2T}. 
\begin{table}[H]
\caption{\label{tab:2T}%
Conjugacy classes of $2T$ and their images under abelianization,
$\bar h:\Conj(2T)\to(2T)^{\ab}\cong\ZZ/3$. Here $\varepsilon(q)$ is the number of minus signs
among the $i,j,k$ coefficients of $q=\tfrac12(\pm1\pm i\pm j\pm k)$.}
\begin{ruledtabular}
\begin{tabular}{llccc}
Class & Elements & Size & Order & $\bar h(\mathcal{C})$ \\
\colrule
$\Cl{1}$         & $\{1\}$                  & $1$ & $1$ & $0$ \\
$\Cl{-1}$        & $\{-1\}$                 & $1$ & $2$ & $0$ \\
$\Cl{i}$         & $\{\pm i,\pm j,\pm k\}$  & $6$ & $4$ & $0$ \\
$\Cl{\omega}$    & $\operatorname{Re}=-\tfrac12$, $\varepsilon$ even & $4$ & $3$ & $1$ \\
$\Cl{\omega^2}$  & $\operatorname{Re}=-\tfrac12$, $\varepsilon$ odd  & $4$ & $3$ & $2$ \\
$\Cl{-\omega}$   & $\operatorname{Re}=+\tfrac12$, $\varepsilon$ odd  & $4$ & $6$ & $1$ \\
$\Cl{-\omega^2}$ & $\operatorname{Re}=+\tfrac12$, $\varepsilon$ even & $4$ & $6$ & $2$ \\
\end{tabular}
\end{ruledtabular}
\end{table}

\bibliography{refs}

\begin{thebibliography}{89}%
\makeatletter
\providecommand \@ifxundefined [1]{%
 \@ifx{#1\undefined}
}%
\providecommand \@ifnum [1]{%
 \ifnum #1\expandafter \@firstoftwo
 \else \expandafter \@secondoftwo
 \fi
}%
\providecommand \@ifx [1]{%
 \ifx #1\expandafter \@firstoftwo
 \else \expandafter \@secondoftwo
 \fi
}%
\providecommand \natexlab [1]{#1}%
\providecommand \enquote  [1]{``#1''}%
\providecommand \bibnamefont  [1]{#1}%
\providecommand \bibfnamefont [1]{#1}%
\providecommand \citenamefont [1]{#1}%
\providecommand \href@noop [0]{\@secondoftwo}%
\providecommand \href [0]{\begingroup \@sanitize@url \@href}%
\providecommand \@href[1]{\@@startlink{#1}\@@href}%
\providecommand \@@href[1]{\endgroup#1\@@endlink}%
\providecommand \@sanitize@url [0]{\catcode `\\12\catcode `\$12\catcode
  `\&12\catcode `\#12\catcode `\^12\catcode `\_12\catcode `\%12\relax}%
\providecommand \@@startlink[1]{}%
\providecommand \@@endlink[0]{}%
\providecommand \url  [0]{\begingroup\@sanitize@url \@url }%
\providecommand \@url [1]{\endgroup\@href {#1}{\urlprefix }}%
\providecommand \urlprefix  [0]{URL }%
\providecommand \Eprint [0]{\href }%
\providecommand \doibase [0]{https://doi.org/}%
\providecommand \selectlanguage [0]{\@gobble}%
\providecommand \bibinfo  [0]{\@secondoftwo}%
\providecommand \bibfield  [0]{\@secondoftwo}%
\providecommand \translation [1]{[#1]}%
\providecommand \BibitemOpen [0]{}%
\providecommand \bibitemStop [0]{}%
\providecommand \bibitemNoStop [0]{.\EOS\space}%
\providecommand \EOS [0]{\spacefactor3000\relax}%
\providecommand \BibitemShut  [1]{\csname bibitem#1\endcsname}%
\let\auto@bib@innerbib\@empty
\bibitem [{\citenamefont {{\ifmmode \check{S}\else \v{S}\fi{}}mejkal}\ \emph
  {et~al.}(2022)\citenamefont {{\ifmmode \check{S}\else \v{S}\fi{}}mejkal},
  \citenamefont {Sinova},\ and\ \citenamefont
  {Jungwirth}}]{vsmejkal2022beyond}%
  \BibitemOpen
  \bibfield  {author} {\bibinfo {author} {\bibfnamefont {L.}~\bibnamefont
  {{\ifmmode \check{S}\else \v{S}\fi{}}mejkal}}, \bibinfo {author}
  {\bibfnamefont {J.}~\bibnamefont {Sinova}},\ and\ \bibinfo {author}
  {\bibfnamefont {T.}~\bibnamefont {Jungwirth}},\ }\bibfield  {title} {\bibinfo
  {title} {Beyond conventional ferromagnetism and antiferromagnetism: A phase
  with nonrelativistic spin and crystal rotation symmetry},\ }\href
  {https://doi.org/10.1103/PhysRevX.12.031042} {\bibfield  {journal} {\bibinfo
  {journal} {Phys. Rev. X}\ }\textbf {\bibinfo {volume} {12}},\ \bibinfo
  {pages} {031042} (\bibinfo {year} {2022})}\BibitemShut {NoStop}%
\bibitem [{\citenamefont {{\v{S}}mejkal}\ \emph {et~al.}(2022)\citenamefont
  {{\v{S}}mejkal}, \citenamefont {Sinova},\ and\ \citenamefont
  {Jungwirth}}]{vsmejkal2022emerging}%
  \BibitemOpen
  \bibfield  {author} {\bibinfo {author} {\bibfnamefont {L.}~\bibnamefont
  {{\v{S}}mejkal}}, \bibinfo {author} {\bibfnamefont {J.}~\bibnamefont
  {Sinova}},\ and\ \bibinfo {author} {\bibfnamefont {T.}~\bibnamefont
  {Jungwirth}},\ }\bibfield  {title} {\bibinfo {title} {Emerging research
  landscape of altermagnetism},\ }\href@noop {} {\bibfield  {journal} {\bibinfo
   {journal} {Physical Review X}\ }\textbf {\bibinfo {volume} {12}},\ \bibinfo
  {pages} {040501} (\bibinfo {year} {2022})}\BibitemShut {NoStop}%
\bibitem [{\citenamefont {Fernandes}\ \emph {et~al.}(2024)\citenamefont
  {Fernandes}, \citenamefont {De~Carvalho}, \citenamefont {Birol},\ and\
  \citenamefont {Pereira}}]{fernandes2024topological}%
  \BibitemOpen
  \bibfield  {author} {\bibinfo {author} {\bibfnamefont {R.~M.}\ \bibnamefont
  {Fernandes}}, \bibinfo {author} {\bibfnamefont {V.~S.}\ \bibnamefont
  {De~Carvalho}}, \bibinfo {author} {\bibfnamefont {T.}~\bibnamefont {Birol}},\
  and\ \bibinfo {author} {\bibfnamefont {R.~G.}\ \bibnamefont {Pereira}},\
  }\bibfield  {title} {\bibinfo {title} {Topological transition from nodal to
  nodeless zeeman splitting in altermagnets},\ }\href@noop {} {\bibfield
  {journal} {\bibinfo  {journal} {Physical Review B}\ }\textbf {\bibinfo
  {volume} {109}},\ \bibinfo {pages} {024404} (\bibinfo {year}
  {2024})}\BibitemShut {NoStop}%
\bibitem [{\citenamefont {Krempask{\'y}}\ \emph {et~al.}(2024)\citenamefont
  {Krempask{\'y}}, \citenamefont {{\v{S}}mejkal}, \citenamefont {D'Souza},
  \citenamefont {Hajlaoui}, \citenamefont {Springholz}, \citenamefont
  {Uhl{\'i}{\v{r}}ov{\'a}}, \citenamefont {Alarab}, \citenamefont
  {Constantinou}, \citenamefont {Strocov}, \citenamefont {Usanov},
  \citenamefont {Pudelko}, \citenamefont {Gonz{\'a}lez-Hern{\'a}ndez},
  \citenamefont {Birk~Hellenes}, \citenamefont {Jansa}, \citenamefont
  {Reichlov{\'a}}, \citenamefont {{\v{S}}ob{\'a}{\v{n}}}, \citenamefont
  {Gonzalez~Betancourt}, \citenamefont {Wadley}, \citenamefont {Sinova},
  \citenamefont {Kriegner}, \citenamefont {Min{\'a}r}, \citenamefont {Dil},\
  and\ \citenamefont {Jungwirth}}]{krempasky2024altermagnetic}%
  \BibitemOpen
  \bibfield  {author} {\bibinfo {author} {\bibfnamefont {J.}~\bibnamefont
  {Krempask{\'y}}}, \bibinfo {author} {\bibfnamefont {L.}~\bibnamefont
  {{\v{S}}mejkal}}, \bibinfo {author} {\bibfnamefont {S.~W.}\ \bibnamefont
  {D'Souza}}, \bibinfo {author} {\bibfnamefont {M.}~\bibnamefont {Hajlaoui}},
  \bibinfo {author} {\bibfnamefont {G.}~\bibnamefont {Springholz}}, \bibinfo
  {author} {\bibfnamefont {K.}~\bibnamefont {Uhl{\'i}{\v{r}}ov{\'a}}}, \bibinfo
  {author} {\bibfnamefont {F.}~\bibnamefont {Alarab}}, \bibinfo {author}
  {\bibfnamefont {P.~C.}\ \bibnamefont {Constantinou}}, \bibinfo {author}
  {\bibfnamefont {V.}~\bibnamefont {Strocov}}, \bibinfo {author} {\bibfnamefont
  {D.}~\bibnamefont {Usanov}}, \bibinfo {author} {\bibfnamefont {W.~R.}\
  \bibnamefont {Pudelko}}, \bibinfo {author} {\bibfnamefont {R.}~\bibnamefont
  {Gonz{\'a}lez-Hern{\'a}ndez}}, \bibinfo {author} {\bibfnamefont
  {A.}~\bibnamefont {Birk~Hellenes}}, \bibinfo {author} {\bibfnamefont
  {Z.}~\bibnamefont {Jansa}}, \bibinfo {author} {\bibfnamefont
  {H.}~\bibnamefont {Reichlov{\'a}}}, \bibinfo {author} {\bibfnamefont
  {Z.}~\bibnamefont {{\v{S}}ob{\'a}{\v{n}}}}, \bibinfo {author} {\bibfnamefont
  {R.~D.}\ \bibnamefont {Gonzalez~Betancourt}}, \bibinfo {author}
  {\bibfnamefont {P.}~\bibnamefont {Wadley}}, \bibinfo {author} {\bibfnamefont
  {J.}~\bibnamefont {Sinova}}, \bibinfo {author} {\bibfnamefont
  {D.}~\bibnamefont {Kriegner}}, \bibinfo {author} {\bibfnamefont
  {J.}~\bibnamefont {Min{\'a}r}}, \bibinfo {author} {\bibfnamefont {J.~H.}\
  \bibnamefont {Dil}},\ and\ \bibinfo {author} {\bibfnamefont {T.}~\bibnamefont
  {Jungwirth}},\ }\bibfield  {title} {\bibinfo {title} {Altermagnetic lifting
  of {K}ramers spin degeneracy},\ }\href
  {https://doi.org/10.1038/s41586-023-06907-7} {\bibfield  {journal} {\bibinfo
  {journal} {Nature}\ }\textbf {\bibinfo {volume} {626}},\ \bibinfo {pages}
  {517} (\bibinfo {year} {2024})}\BibitemShut {NoStop}%
\bibitem [{\citenamefont {Long}\ \emph {et~al.}(2026)\citenamefont {Long},
  \citenamefont {Weinberger}, \citenamefont {Wu}, \citenamefont {Hansen},
  \citenamefont {Tao}, \citenamefont {Shrestha}, \citenamefont {Graf},
  \citenamefont {Skourski}, \citenamefont {Grosche},\ and\ \citenamefont
  {Eaton}}]{long20263d}%
  \BibitemOpen
  \bibfield  {author} {\bibinfo {author} {\bibfnamefont {M.}~\bibnamefont
  {Long}}, \bibinfo {author} {\bibfnamefont {T.~I.}\ \bibnamefont
  {Weinberger}}, \bibinfo {author} {\bibfnamefont {Z.}~\bibnamefont {Wu}},
  \bibinfo {author} {\bibfnamefont {M.~F.}\ \bibnamefont {Hansen}}, \bibinfo
  {author} {\bibfnamefont {R.}~\bibnamefont {Tao}}, \bibinfo {author}
  {\bibfnamefont {M.}~\bibnamefont {Shrestha}}, \bibinfo {author}
  {\bibfnamefont {D.}~\bibnamefont {Graf}}, \bibinfo {author} {\bibfnamefont
  {Y.}~\bibnamefont {Skourski}}, \bibinfo {author} {\bibfnamefont {F.~M.}\
  \bibnamefont {Grosche}},\ and\ \bibinfo {author} {\bibfnamefont {A.~G.}\
  \bibnamefont {Eaton}},\ }\bibfield  {title} {\bibinfo {title} {3d
  bulk-resolved g-wave altermagnetic order parameter in crsb},\ }\href@noop {}
  {\bibfield  {journal} {\bibinfo  {journal} {Nature}\ }\textbf {\bibinfo
  {volume} {656}},\ \bibinfo {pages} {854} (\bibinfo {year}
  {2026})}\BibitemShut {NoStop}%
\bibitem [{\citenamefont {Roig}\ \emph {et~al.}(2024)\citenamefont {Roig},
  \citenamefont {Kreisel}, \citenamefont {Yu}, \citenamefont {Andersen},\ and\
  \citenamefont {Agterberg}}]{roig2024minimal}%
  \BibitemOpen
  \bibfield  {author} {\bibinfo {author} {\bibfnamefont {M.}~\bibnamefont
  {Roig}}, \bibinfo {author} {\bibfnamefont {A.}~\bibnamefont {Kreisel}},
  \bibinfo {author} {\bibfnamefont {Y.}~\bibnamefont {Yu}}, \bibinfo {author}
  {\bibfnamefont {B.~M.}\ \bibnamefont {Andersen}},\ and\ \bibinfo {author}
  {\bibfnamefont {D.~F.}\ \bibnamefont {Agterberg}},\ }\bibfield  {title}
  {\bibinfo {title} {Minimal models for altermagnetism},\ }\href@noop {}
  {\bibfield  {journal} {\bibinfo  {journal} {Physical Review B}\ }\textbf
  {\bibinfo {volume} {110}},\ \bibinfo {pages} {144412} (\bibinfo {year}
  {2024})}\BibitemShut {NoStop}%
\bibitem [{\citenamefont {Rao}\ \emph {et~al.}(2024)\citenamefont {Rao},
  \citenamefont {Mook},\ and\ \citenamefont {Knolle}}]{rao2024tunable}%
  \BibitemOpen
  \bibfield  {author} {\bibinfo {author} {\bibfnamefont {P.}~\bibnamefont
  {Rao}}, \bibinfo {author} {\bibfnamefont {A.}~\bibnamefont {Mook}},\ and\
  \bibinfo {author} {\bibfnamefont {J.}~\bibnamefont {Knolle}},\ }\bibfield
  {title} {\bibinfo {title} {Tunable band topology and optical conductivity in
  altermagnets},\ }\href@noop {} {\bibfield  {journal} {\bibinfo  {journal}
  {Physical Review B}\ }\textbf {\bibinfo {volume} {110}},\ \bibinfo {pages}
  {024425} (\bibinfo {year} {2024})}\BibitemShut {NoStop}%
\bibitem [{\citenamefont {Pomeranchuk}(1959)}]{pomeranchuk1959stability}%
  \BibitemOpen
  \bibfield  {author} {\bibinfo {author} {\bibfnamefont {I.~I.}\ \bibnamefont
  {Pomeranchuk}},\ }\bibfield  {title} {\bibinfo {title} {On the stability of a
  {F}ermi liquid},\ }\href@noop {} {\bibfield  {journal} {\bibinfo  {journal}
  {Sov. Phys. JETP}\ }\textbf {\bibinfo {volume} {8}},\ \bibinfo {pages} {361}
  (\bibinfo {year} {1959})},\ \bibinfo {note} {[Zh. Eksp. Teor. Fiz.
  \textbf{35}, 524 (1958)]}\BibitemShut {NoStop}%
\bibitem [{\citenamefont {Wu}\ and\ \citenamefont
  {Zhang}(2004)}]{wu2004dynamic}%
  \BibitemOpen
  \bibfield  {author} {\bibinfo {author} {\bibfnamefont {C.}~\bibnamefont
  {Wu}}\ and\ \bibinfo {author} {\bibfnamefont {S.-C.}\ \bibnamefont {Zhang}},\
  }\bibfield  {title} {\bibinfo {title} {Dynamic generation of spin-orbit
  coupling},\ }\href {https://doi.org/10.1103/PhysRevLett.93.036403} {\bibfield
   {journal} {\bibinfo  {journal} {Phys. Rev. Lett.}\ }\textbf {\bibinfo
  {volume} {93}},\ \bibinfo {pages} {036403} (\bibinfo {year}
  {2004})}\BibitemShut {NoStop}%
\bibitem [{\citenamefont {Wu}\ \emph {et~al.}(2007)\citenamefont {Wu},
  \citenamefont {Sun}, \citenamefont {Fradkin},\ and\ \citenamefont
  {Zhang}}]{wu2007fermi}%
  \BibitemOpen
  \bibfield  {author} {\bibinfo {author} {\bibfnamefont {C.}~\bibnamefont
  {Wu}}, \bibinfo {author} {\bibfnamefont {K.}~\bibnamefont {Sun}}, \bibinfo
  {author} {\bibfnamefont {E.}~\bibnamefont {Fradkin}},\ and\ \bibinfo {author}
  {\bibfnamefont {S.-C.}\ \bibnamefont {Zhang}},\ }\bibfield  {title} {\bibinfo
  {title} {Fermi liquid instabilities in the spin channel},\ }\href
  {https://doi.org/10.1103/PhysRevB.75.115103} {\bibfield  {journal} {\bibinfo
  {journal} {Phys. Rev. B}\ }\textbf {\bibinfo {volume} {75}},\ \bibinfo
  {pages} {115103} (\bibinfo {year} {2007})}\BibitemShut {NoStop}%
\bibitem [{\citenamefont {Oganesyan}\ \emph {et~al.}(2001)\citenamefont
  {Oganesyan}, \citenamefont {Kivelson},\ and\ \citenamefont
  {Fradkin}}]{oganesyan2001quantum}%
  \BibitemOpen
  \bibfield  {author} {\bibinfo {author} {\bibfnamefont {V.}~\bibnamefont
  {Oganesyan}}, \bibinfo {author} {\bibfnamefont {S.~A.}\ \bibnamefont
  {Kivelson}},\ and\ \bibinfo {author} {\bibfnamefont {E.}~\bibnamefont
  {Fradkin}},\ }\bibfield  {title} {\bibinfo {title} {Quantum theory of a
  nematic {F}ermi fluid},\ }\href {https://doi.org/10.1103/PhysRevB.64.195109}
  {\bibfield  {journal} {\bibinfo  {journal} {Phys. Rev. B}\ }\textbf {\bibinfo
  {volume} {64}},\ \bibinfo {pages} {195109} (\bibinfo {year}
  {2001})}\BibitemShut {NoStop}%
\bibitem [{\citenamefont {Fradkin}\ \emph {et~al.}(2010)\citenamefont
  {Fradkin}, \citenamefont {Kivelson}, \citenamefont {Lawler}, \citenamefont
  {Eisenstein},\ and\ \citenamefont {Mackenzie}}]{fradkin2010nematic}%
  \BibitemOpen
  \bibfield  {author} {\bibinfo {author} {\bibfnamefont {E.}~\bibnamefont
  {Fradkin}}, \bibinfo {author} {\bibfnamefont {S.~A.}\ \bibnamefont
  {Kivelson}}, \bibinfo {author} {\bibfnamefont {M.~J.}\ \bibnamefont
  {Lawler}}, \bibinfo {author} {\bibfnamefont {J.~P.}\ \bibnamefont
  {Eisenstein}},\ and\ \bibinfo {author} {\bibfnamefont {A.~P.}\ \bibnamefont
  {Mackenzie}},\ }\bibfield  {title} {\bibinfo {title} {Nematic {F}ermi fluids
  in condensed matter physics},\ }\href
  {https://doi.org/10.1146/annurev-conmatphys-070909-103925} {\bibfield
  {journal} {\bibinfo  {journal} {Annu. Rev. Condens. Matter Phys.}\ }\textbf
  {\bibinfo {volume} {1}},\ \bibinfo {pages} {153} (\bibinfo {year}
  {2010})}\BibitemShut {NoStop}%
\bibitem [{\citenamefont {Jungwirth}\ \emph {et~al.}(2024)\citenamefont
  {Jungwirth}, \citenamefont {Fernandes}, \citenamefont {Sinova},\ and\
  \citenamefont {{\v{S}}mejkal}}]{jungwirth2024altermagnets}%
  \BibitemOpen
  \bibfield  {author} {\bibinfo {author} {\bibfnamefont {T.}~\bibnamefont
  {Jungwirth}}, \bibinfo {author} {\bibfnamefont {R.~M.}\ \bibnamefont
  {Fernandes}}, \bibinfo {author} {\bibfnamefont {J.}~\bibnamefont {Sinova}},\
  and\ \bibinfo {author} {\bibfnamefont {L.}~\bibnamefont {{\v{S}}mejkal}},\
  }\bibfield  {title} {\bibinfo {title} {Altermagnets and beyond: Nodal
  magnetically-ordered phases},\ }\href@noop {} {\bibfield  {journal} {\bibinfo
   {journal} {arXiv:2409.10034}\ } (\bibinfo {year} {2024})},\ \Eprint
  {https://arxiv.org/abs/2409.10034} {arXiv:2409.10034} \BibitemShut {NoStop}%
\bibitem [{\citenamefont {Qian}\ \emph {et~al.}(2025)\citenamefont {Qian},
  \citenamefont {Yang}, \citenamefont {Liu},\ and\ \citenamefont
  {Wu}}]{qian2025fragile}%
  \BibitemOpen
  \bibfield  {author} {\bibinfo {author} {\bibfnamefont {Z.}~\bibnamefont
  {Qian}}, \bibinfo {author} {\bibfnamefont {Y.}~\bibnamefont {Yang}}, \bibinfo
  {author} {\bibfnamefont {S.}~\bibnamefont {Liu}},\ and\ \bibinfo {author}
  {\bibfnamefont {C.}~\bibnamefont {Wu}},\ }\bibfield  {title} {\bibinfo
  {title} {Fragile unconventional magnetism in {RuO$_2$} by proximity to
  {L}andau-{P}omeranchuk instability},\ }\href
  {https://doi.org/10.1103/PhysRevB.111.174425} {\bibfield  {journal} {\bibinfo
   {journal} {Phys. Rev. B}\ }\textbf {\bibinfo {volume} {111}},\ \bibinfo
  {pages} {174425} (\bibinfo {year} {2025})}\BibitemShut {NoStop}%
\bibitem [{\citenamefont {Yuan}\ \emph
  {et~al.}(2026{\natexlab{a}})\citenamefont {Yuan}, \citenamefont {Pan},\ and\
  \citenamefont {Wu}}]{yuan2026unconventional}%
  \BibitemOpen
  \bibfield  {author} {\bibinfo {author} {\bibfnamefont {J.-K.}\ \bibnamefont
  {Yuan}}, \bibinfo {author} {\bibfnamefont {Z.}~\bibnamefont {Pan}},\ and\
  \bibinfo {author} {\bibfnamefont {C.}~\bibnamefont {Wu}},\ }\bibfield
  {title} {\bibinfo {title} {Unconventional magnetism in spin-orbit coupled
  systems},\ }\href@noop {} {\bibfield  {journal} {\bibinfo  {journal}
  {Physical Review B}\ }\textbf {\bibinfo {volume} {113}},\ \bibinfo {pages}
  {014426} (\bibinfo {year} {2026}{\natexlab{a}})}\BibitemShut {NoStop}%
\bibitem [{\citenamefont {Bhowal}\ and\ \citenamefont
  {Spaldin}(2024)}]{bhowal2024ferroically}%
  \BibitemOpen
  \bibfield  {author} {\bibinfo {author} {\bibfnamefont {S.}~\bibnamefont
  {Bhowal}}\ and\ \bibinfo {author} {\bibfnamefont {N.~A.}\ \bibnamefont
  {Spaldin}},\ }\bibfield  {title} {\bibinfo {title} {Ferroically ordered
  magnetic octupoles in $d$-wave altermagnets},\ }\href
  {https://doi.org/10.1103/PhysRevX.14.011019} {\bibfield  {journal} {\bibinfo
  {journal} {Phys. Rev. X}\ }\textbf {\bibinfo {volume} {14}},\ \bibinfo
  {pages} {011019} (\bibinfo {year} {2024})}\BibitemShut {NoStop}%
\bibitem [{\citenamefont {McClarty}\ and\ \citenamefont
  {Rau}(2024)}]{mcclarty2024landau}%
  \BibitemOpen
  \bibfield  {author} {\bibinfo {author} {\bibfnamefont {P.~A.}\ \bibnamefont
  {McClarty}}\ and\ \bibinfo {author} {\bibfnamefont {J.~G.}\ \bibnamefont
  {Rau}},\ }\bibfield  {title} {\bibinfo {title} {Landau theory of
  altermagnetism},\ }\href {https://doi.org/10.1103/PhysRevLett.132.176702}
  {\bibfield  {journal} {\bibinfo  {journal} {Phys. Rev. Lett.}\ }\textbf
  {\bibinfo {volume} {132}},\ \bibinfo {pages} {176702} (\bibinfo {year}
  {2024})}\BibitemShut {NoStop}%
\bibitem [{\citenamefont {Urru}\ and\ \citenamefont
  {Spaldin}(2022)}]{urru2022magnetic}%
  \BibitemOpen
  \bibfield  {author} {\bibinfo {author} {\bibfnamefont {A.}~\bibnamefont
  {Urru}}\ and\ \bibinfo {author} {\bibfnamefont {N.~A.}\ \bibnamefont
  {Spaldin}},\ }\bibfield  {title} {\bibinfo {title} {Magnetic octupole tensor
  decomposition and second-order magnetoelectric effect},\ }\href@noop {}
  {\bibfield  {journal} {\bibinfo  {journal} {Annals of Physics}\ }\textbf
  {\bibinfo {volume} {447}},\ \bibinfo {pages} {168964} (\bibinfo {year}
  {2022})}\BibitemShut {NoStop}%
\bibitem [{\citenamefont {Sato}\ and\ \citenamefont
  {Hayami}(2026)}]{sato2026quantum}%
  \BibitemOpen
  \bibfield  {author} {\bibinfo {author} {\bibfnamefont {T.}~\bibnamefont
  {Sato}}\ and\ \bibinfo {author} {\bibfnamefont {S.}~\bibnamefont {Hayami}},\
  }\bibfield  {title} {\bibinfo {title} {Quantum theory of magnetic octupole in
  periodic crystals and application to d-wave altermagnets},\ }\href@noop {}
  {\bibfield  {journal} {\bibinfo  {journal} {npj Quantum Materials}\ }
  (\bibinfo {year} {2026})}\BibitemShut {NoStop}%
\bibitem [{\citenamefont {Hayami}\ and\ \citenamefont
  {Kusunose}(2021)}]{hayami2021essential}%
  \BibitemOpen
  \bibfield  {author} {\bibinfo {author} {\bibfnamefont {S.}~\bibnamefont
  {Hayami}}\ and\ \bibinfo {author} {\bibfnamefont {H.}~\bibnamefont
  {Kusunose}},\ }\bibfield  {title} {\bibinfo {title} {Essential role of the
  anisotropic magnetic dipole in the anomalous hall effect},\ }\href@noop {}
  {\bibfield  {journal} {\bibinfo  {journal} {Physical Review B}\ }\textbf
  {\bibinfo {volume} {103}},\ \bibinfo {pages} {L180407} (\bibinfo {year}
  {2021})}\BibitemShut {NoStop}%
\bibitem [{\citenamefont {Hayami}\ and\ \citenamefont
  {Yatsushiro}(2022)}]{hayami2022spin}%
  \BibitemOpen
  \bibfield  {author} {\bibinfo {author} {\bibfnamefont {S.}~\bibnamefont
  {Hayami}}\ and\ \bibinfo {author} {\bibfnamefont {M.}~\bibnamefont
  {Yatsushiro}},\ }\bibfield  {title} {\bibinfo {title} {Spin conductivity
  based on magnetic toroidal quadrupole hidden in antiferromagnets},\
  }\href@noop {} {\bibfield  {journal} {\bibinfo  {journal} {Journal of the
  Physical Society of Japan}\ }\textbf {\bibinfo {volume} {91}},\ \bibinfo
  {pages} {063702} (\bibinfo {year} {2022})}\BibitemShut {NoStop}%
\bibitem [{\citenamefont {Gomonay}\ \emph {et~al.}(2024)\citenamefont
  {Gomonay}, \citenamefont {Kravchuk}, \citenamefont {Jaeschke-Ubiergo},
  \citenamefont {Yershov}, \citenamefont {Jungwirth}, \citenamefont
  {{\v{S}}mejkal}, \citenamefont {van~den Brink},\ and\ \citenamefont
  {Sinova}}]{gomonay2024structure}%
  \BibitemOpen
  \bibfield  {author} {\bibinfo {author} {\bibfnamefont {O.}~\bibnamefont
  {Gomonay}}, \bibinfo {author} {\bibfnamefont {V.~P.}\ \bibnamefont
  {Kravchuk}}, \bibinfo {author} {\bibfnamefont {R.}~\bibnamefont
  {Jaeschke-Ubiergo}}, \bibinfo {author} {\bibfnamefont {K.~V.}\ \bibnamefont
  {Yershov}}, \bibinfo {author} {\bibfnamefont {T.}~\bibnamefont {Jungwirth}},
  \bibinfo {author} {\bibfnamefont {L.}~\bibnamefont {{\v{S}}mejkal}}, \bibinfo
  {author} {\bibfnamefont {J.}~\bibnamefont {van~den Brink}},\ and\ \bibinfo
  {author} {\bibfnamefont {J.}~\bibnamefont {Sinova}},\ }\bibfield  {title}
  {\bibinfo {title} {Structure, control, and dynamics of altermagnetic
  textures},\ }\href {https://doi.org/10.1038/s44306-024-00042-3} {\bibfield
  {journal} {\bibinfo  {journal} {npj Spintronics}\ }\textbf {\bibinfo {volume}
  {2}},\ \bibinfo {pages} {35} (\bibinfo {year} {2024})}\BibitemShut {NoStop}%
\bibitem [{\citenamefont {Vakili}\ \emph {et~al.}(2025)\citenamefont {Vakili},
  \citenamefont {Schwartz},\ and\ \citenamefont {Kovalev}}]{vakili2025spin}%
  \BibitemOpen
  \bibfield  {author} {\bibinfo {author} {\bibfnamefont {H.}~\bibnamefont
  {Vakili}}, \bibinfo {author} {\bibfnamefont {E.}~\bibnamefont {Schwartz}},\
  and\ \bibinfo {author} {\bibfnamefont {A.~A.}\ \bibnamefont {Kovalev}},\
  }\bibfield  {title} {\bibinfo {title} {Spin-transfer torque in altermagnets
  with magnetic textures},\ }\href
  {https://doi.org/10.1103/PhysRevLett.134.176401} {\bibfield  {journal}
  {\bibinfo  {journal} {Phys. Rev. Lett.}\ }\textbf {\bibinfo {volume} {134}},\
  \bibinfo {pages} {176401} (\bibinfo {year} {2025})}\BibitemShut {NoStop}%
\bibitem [{\citenamefont {Amin}\ \emph {et~al.}(2024)\citenamefont {Amin},
  \citenamefont {Dal~Din}, \citenamefont {Golias}, \citenamefont {Niu},
  \citenamefont {Zakharov}, \citenamefont {Fromage}, \citenamefont {Fields},
  \citenamefont {Heywood}, \citenamefont {Cousins}, \citenamefont {Maccherozzi}
  \emph {et~al.}}]{amin2024nanoscale}%
  \BibitemOpen
  \bibfield  {author} {\bibinfo {author} {\bibfnamefont {O.}~\bibnamefont
  {Amin}}, \bibinfo {author} {\bibfnamefont {A.}~\bibnamefont {Dal~Din}},
  \bibinfo {author} {\bibfnamefont {E.}~\bibnamefont {Golias}}, \bibinfo
  {author} {\bibfnamefont {Y.}~\bibnamefont {Niu}}, \bibinfo {author}
  {\bibfnamefont {A.}~\bibnamefont {Zakharov}}, \bibinfo {author}
  {\bibfnamefont {S.}~\bibnamefont {Fromage}}, \bibinfo {author} {\bibfnamefont
  {C.}~\bibnamefont {Fields}}, \bibinfo {author} {\bibfnamefont
  {S.}~\bibnamefont {Heywood}}, \bibinfo {author} {\bibfnamefont
  {R.}~\bibnamefont {Cousins}}, \bibinfo {author} {\bibfnamefont
  {F.}~\bibnamefont {Maccherozzi}}, \emph {et~al.},\ }\bibfield  {title}
  {\bibinfo {title} {Nanoscale imaging and control of altermagnetism in mnte},\
  }\href@noop {} {\bibfield  {journal} {\bibinfo  {journal} {Nature}\ }\textbf
  {\bibinfo {volume} {636}},\ \bibinfo {pages} {348} (\bibinfo {year}
  {2024})}\BibitemShut {NoStop}%
\bibitem [{\citenamefont {Mermin}(1979)}]{Mermin79}%
  \BibitemOpen
  \bibfield  {author} {\bibinfo {author} {\bibfnamefont {N.~D.}\ \bibnamefont
  {Mermin}},\ }\bibfield  {title} {\bibinfo {title} {The topological theory of
  defects in ordered media},\ }\href
  {https://doi.org/10.1103/RevModPhys.51.591} {\bibfield  {journal} {\bibinfo
  {journal} {Rev. Mod. Phys.}\ }\textbf {\bibinfo {volume} {51}},\ \bibinfo
  {pages} {591} (\bibinfo {year} {1979})}\BibitemShut {NoStop}%
\bibitem [{\citenamefont {Gaeta}\ and\ \citenamefont
  {Virga}(2023)}]{gaeta2023review}%
  \BibitemOpen
  \bibfield  {author} {\bibinfo {author} {\bibfnamefont {G.}~\bibnamefont
  {Gaeta}}\ and\ \bibinfo {author} {\bibfnamefont {E.~G.}\ \bibnamefont
  {Virga}},\ }\bibfield  {title} {\bibinfo {title} {A review on octupolar
  tensors},\ }\href@noop {} {\bibfield  {journal} {\bibinfo  {journal} {Journal
  of Physics A: Mathematical and Theoretical}\ }\textbf {\bibinfo {volume}
  {56}},\ \bibinfo {pages} {363001} (\bibinfo {year} {2023})}\BibitemShut
  {NoStop}%
\bibitem [{\citenamefont {Volovik}\ and\ \citenamefont
  {Mineev}(1977)}]{volovik_mineev_1977}%
  \BibitemOpen
  \bibfield  {author} {\bibinfo {author} {\bibfnamefont {G.}~\bibnamefont
  {Volovik}}\ and\ \bibinfo {author} {\bibfnamefont {V.}~\bibnamefont
  {Mineev}},\ }\bibfield  {title} {\bibinfo {title} {Investigation of
  singularities in superfluid he3 and liquid crystals by homotopic topology
  methods},\ }\href@noop {} {\bibfield  {journal} {\bibinfo  {journal} {Zh.
  Ehksp. Teor. Fiz.}\ }\textbf {\bibinfo {volume} {72}},\ \bibinfo {pages}
  {2256–2274} (\bibinfo {year} {1977})}\BibitemShut {NoStop}%
\bibitem [{\citenamefont {Cheong}\ and\ \citenamefont
  {Huang}(2024)}]{cheong2024altermagnetism}%
  \BibitemOpen
  \bibfield  {author} {\bibinfo {author} {\bibfnamefont {S.-W.}\ \bibnamefont
  {Cheong}}\ and\ \bibinfo {author} {\bibfnamefont {F.-T.}\ \bibnamefont
  {Huang}},\ }\bibfield  {title} {\bibinfo {title} {Altermagnetism with
  non-collinear spins},\ }\href@noop {} {\bibfield  {journal} {\bibinfo
  {journal} {npj Quantum Materials}\ }\textbf {\bibinfo {volume} {9}},\
  \bibinfo {pages} {13} (\bibinfo {year} {2024})}\BibitemShut {NoStop}%
\bibitem [{\citenamefont {Sandratskii}\ \emph {et~al.}(2026)\citenamefont
  {Sandratskii}, \citenamefont {Carva},\ and\ \citenamefont
  {Silkin}}]{sandratskii2026spin}%
  \BibitemOpen
  \bibfield  {author} {\bibinfo {author} {\bibfnamefont {L.}~\bibnamefont
  {Sandratskii}}, \bibinfo {author} {\bibfnamefont {K.}~\bibnamefont {Carva}},\
  and\ \bibinfo {author} {\bibfnamefont {V.}~\bibnamefont {Silkin}},\
  }\bibfield  {title} {\bibinfo {title} {Spin-orbit coupling effects in
  altermagnets: Interplay of weak spin and orbital ferromagnetism with
  relativistic splitting of electron states},\ }\href@noop {} {\bibfield
  {journal} {\bibinfo  {journal} {arXiv preprint arXiv:2605.01780}\ } (\bibinfo
  {year} {2026})}\BibitemShut {NoStop}%
\bibitem [{\citenamefont {Bott}\ \emph {et~al.}(1982)\citenamefont {Bott},
  \citenamefont {Tu} \emph {et~al.}}]{bott1982differential}%
  \BibitemOpen
  \bibfield  {author} {\bibinfo {author} {\bibfnamefont {R.}~\bibnamefont
  {Bott}}, \bibinfo {author} {\bibfnamefont {L.~W.}\ \bibnamefont {Tu}}, \emph
  {et~al.},\ }\href@noop {} {\emph {\bibinfo {title} {Differential forms in
  algebraic topology}}},\ Vol.~\bibinfo {volume} {82}\ (\bibinfo  {publisher}
  {Springer},\ \bibinfo {year} {1982})\BibitemShut {NoStop}%
\bibitem [{\citenamefont {Lee}(2003)}]{lee2003smooth}%
  \BibitemOpen
  \bibfield  {author} {\bibinfo {author} {\bibfnamefont {J.~M.}\ \bibnamefont
  {Lee}},\ }\bibfield  {title} {\bibinfo {title} {Smooth manifolds},\ }in\
  \href@noop {} {\emph {\bibinfo {booktitle} {Introduction to smooth
  manifolds}}}\ (\bibinfo  {publisher} {Springer},\ \bibinfo {year} {2003})\
  pp.\ \bibinfo {pages} {1--29}\BibitemShut {NoStop}%
\bibitem [{\citenamefont {Hatcher}(2005)}]{hatcher2005algebraic}%
  \BibitemOpen
  \bibfield  {author} {\bibinfo {author} {\bibfnamefont {A.}~\bibnamefont
  {Hatcher}},\ }\href@noop {} {\emph {\bibinfo {title} {Algebraic topology}}}\
  (\bibinfo  {publisher} {Cambridge University Press},\ \bibinfo {year}
  {2005})\BibitemShut {NoStop}%
\bibitem [{\citenamefont {Brouwer}(1911)}]{BrouwerberAV}%
  \BibitemOpen
  \bibfield  {author} {\bibinfo {author} {\bibfnamefont {L.~E.~J.}\
  \bibnamefont {Brouwer}},\ }\bibfield  {title} {\bibinfo {title} {{\"U}ber
  abbildung von mannigfaltigkeiten},\ }\href
  {https://api.semanticscholar.org/CorpusID:177796823} {\bibfield  {journal}
  {\bibinfo  {journal} {Mathematische Annalen}\ }\textbf {\bibinfo {volume}
  {71}},\ \bibinfo {pages} {97} (\bibinfo {year} {1911})}\BibitemShut {NoStop}%
\bibitem [{\citenamefont {Hopf}(1933)}]{HopfDegreeThm}%
  \BibitemOpen
  \bibfield  {author} {\bibinfo {author} {\bibfnamefont {H.}~\bibnamefont
  {Hopf}},\ }\bibfield  {title} {\bibinfo {title} {Die klassen der abbildungen
  der n-dimensionalen polyeder auf die n-dimensionale sph{\"a}re},\ }\href
  {https://doi.org/10.1007/BF01297505} {\bibfield  {journal} {\bibinfo
  {journal} {Commentarii Mathematici Helvetici}\ }\textbf {\bibinfo {volume}
  {5}},\ \bibinfo {pages} {39} (\bibinfo {year} {1933})}\BibitemShut {NoStop}%
\bibitem [{\citenamefont {Dzyaloshinsky}(1958)}]{Dzyaloshinsky58}%
  \BibitemOpen
  \bibfield  {author} {\bibinfo {author} {\bibfnamefont {I.}~\bibnamefont
  {Dzyaloshinsky}},\ }\bibfield  {title} {\bibinfo {title} {A thermodynamic
  theory of “weak” ferromagnetism of antiferromagnetics},\ }\href
  {https://doi.org/https://doi.org/10.1016/0022-3697(58)90076-3} {\bibfield
  {journal} {\bibinfo  {journal} {Journal of Physics and Chemistry of Solids}\
  }\textbf {\bibinfo {volume} {4}},\ \bibinfo {pages} {241} (\bibinfo {year}
  {1958})}\BibitemShut {NoStop}%
\bibitem [{\citenamefont {Moriya}(1960)}]{Moriya60}%
  \BibitemOpen
  \bibfield  {author} {\bibinfo {author} {\bibfnamefont {T.}~\bibnamefont
  {Moriya}},\ }\bibfield  {title} {\bibinfo {title} {Anisotropic superexchange
  interaction and weak ferromagnetism},\ }\href
  {https://doi.org/10.1103/PhysRev.120.91} {\bibfield  {journal} {\bibinfo
  {journal} {Phys. Rev.}\ }\textbf {\bibinfo {volume} {120}},\ \bibinfo {pages}
  {91} (\bibinfo {year} {1960})}\BibitemShut {NoStop}%
\bibitem [{\citenamefont {Dzyaloshinsky}(1964)}]{Dzyaloshinsky64}%
  \BibitemOpen
  \bibfield  {author} {\bibinfo {author} {\bibfnamefont {I.}~\bibnamefont
  {Dzyaloshinsky}},\ }\bibfield  {title} {\bibinfo {title} {Theory of
  helicoidal structures in antiferromagnets. i. nonmetals},\ }\href
  {https://jetp.ras.ru/cgi-bin/e/index/e/19/4/p960?a=list} {\bibfield
  {journal} {\bibinfo  {journal} {Journal of Experimental and Theoretical
  Physics}\ }\textbf {\bibinfo {volume} {19}},\ \bibinfo {pages} {960}
  (\bibinfo {year} {1964})}\BibitemShut {NoStop}%
\bibitem [{\citenamefont {Derrick}(1964)}]{derrick1964comments}%
  \BibitemOpen
  \bibfield  {author} {\bibinfo {author} {\bibfnamefont {G.~H.}\ \bibnamefont
  {Derrick}},\ }\bibfield  {title} {\bibinfo {title} {Comments on nonlinear
  wave equations as models for elementary particles},\ }\href
  {https://doi.org/10.1063/1.1704233} {\bibfield  {journal} {\bibinfo
  {journal} {Journal of Mathematical Physics}\ }\textbf {\bibinfo {volume}
  {5}},\ \bibinfo {pages} {1252} (\bibinfo {year} {1964})}\BibitemShut
  {NoStop}%
\bibitem [{\citenamefont {Elias}\ and\ \citenamefont
  {Verga}(2011)}]{elias2011magnetization}%
  \BibitemOpen
  \bibfield  {author} {\bibinfo {author} {\bibfnamefont {R.~G.}\ \bibnamefont
  {Elias}}\ and\ \bibinfo {author} {\bibfnamefont {A.}~\bibnamefont {Verga}},\
  }\bibfield  {title} {\bibinfo {title} {Magnetization structure of a bloch
  point singularity},\ }\href {https://doi.org/10.1140/epjb/e2011-20146-6}
  {\bibfield  {journal} {\bibinfo  {journal} {The European Physical Journal B}\
  }\textbf {\bibinfo {volume} {82}},\ \bibinfo {pages} {159} (\bibinfo {year}
  {2011})}\BibitemShut {NoStop}%
\bibitem [{\citenamefont {Skyrme}(1961)}]{skyrme1961nonlinear}%
  \BibitemOpen
  \bibfield  {author} {\bibinfo {author} {\bibfnamefont {T.~H.~R.}\
  \bibnamefont {Skyrme}},\ }\bibfield  {title} {\bibinfo {title} {A non-linear
  field theory},\ }\href {https://doi.org/10.1098/rspa.1961.0018} {\bibfield
  {journal} {\bibinfo  {journal} {Proceedings of the Royal Society of London.
  Series A. Mathematical and Physical Sciences}\ }\textbf {\bibinfo {volume}
  {260}},\ \bibinfo {pages} {127} (\bibinfo {year} {1961})}\BibitemShut
  {NoStop}%
\bibitem [{\citenamefont {Faddeev}\ and\ \citenamefont
  {Niemi}(1997)}]{faddeev1997stable}%
  \BibitemOpen
  \bibfield  {author} {\bibinfo {author} {\bibfnamefont {L.}~\bibnamefont
  {Faddeev}}\ and\ \bibinfo {author} {\bibfnamefont {A.~J.}\ \bibnamefont
  {Niemi}},\ }\bibfield  {title} {\bibinfo {title} {Stable knot-like structures
  in classical field theory},\ }\href {https://doi.org/10.1038/387058a0}
  {\bibfield  {journal} {\bibinfo  {journal} {Nature}\ }\textbf {\bibinfo
  {volume} {387}},\ \bibinfo {pages} {58} (\bibinfo {year} {1997})}\BibitemShut
  {NoStop}%
\bibitem [{\citenamefont {Hopf}(1931)}]{HopfnumberS3S2}%
  \BibitemOpen
  \bibfield  {author} {\bibinfo {author} {\bibfnamefont {H.}~\bibnamefont
  {Hopf}},\ }\bibfield  {title} {\bibinfo {title} {{\"U}ber die abbildungen der
  dreidimensionalen sph{\"a}re auf die kugelfl{\"a}che},\ }\href
  {https://doi.org/10.1007/BF01457962} {\bibfield  {journal} {\bibinfo
  {journal} {Math. Ann.}\ }\textbf {\bibinfo {volume} {104}},\ \bibinfo {pages}
  {637} (\bibinfo {year} {1931})}\BibitemShut {NoStop}%
\bibitem [{\citenamefont {Seifert}(1935)}]{SeifertSurface}%
  \BibitemOpen
  \bibfield  {author} {\bibinfo {author} {\bibfnamefont {H.}~\bibnamefont
  {Seifert}},\ }\bibfield  {title} {\bibinfo {title} {\"uber das geschlecht von
  knoten},\ }\href {https://doi.org/10.1007/BF01448044} {\bibfield  {journal}
  {\bibinfo  {journal} {Math. Ann.}\ }\textbf {\bibinfo {volume} {110}},\
  \bibinfo {pages} {571–592} (\bibinfo {year} {1935})}\BibitemShut {NoStop}%
\bibitem [{\citenamefont {Whitehead}(1947)}]{Whitehead}%
  \BibitemOpen
  \bibfield  {author} {\bibinfo {author} {\bibfnamefont {J.~H.~C.}\
  \bibnamefont {Whitehead}},\ }\bibfield  {title} {\bibinfo {title} {An
  expression of hopf's invariant as an integral},\ }\href
  {https://doi.org/10.1073/pnas.33.5.117} {\bibfield  {journal} {\bibinfo
  {journal} {Proceedings of the National Academy of Sciences}\ }\textbf
  {\bibinfo {volume} {33}},\ \bibinfo {pages} {117} (\bibinfo {year} {1947})},\
  \Eprint
  {https://arxiv.org/abs/https://www.pnas.org/doi/pdf/10.1073/pnas.33.5.117}
  {https://www.pnas.org/doi/pdf/10.1073/pnas.33.5.117} \BibitemShut {NoStop}%
\bibitem [{\citenamefont {Chern}\ and\ \citenamefont
  {Simons}(1974)}]{ChernSimons}%
  \BibitemOpen
  \bibfield  {author} {\bibinfo {author} {\bibfnamefont {S.-S.}\ \bibnamefont
  {Chern}}\ and\ \bibinfo {author} {\bibfnamefont {J.}~\bibnamefont {Simons}},\
  }\bibfield  {title} {\bibinfo {title} {Characteristic forms and geometric
  invariants},\ }\href {http://www.jstor.org/stable/1971013} {\bibfield
  {journal} {\bibinfo  {journal} {Annals of Mathematics}\ }\textbf {\bibinfo
  {volume} {99}},\ \bibinfo {pages} {48} (\bibinfo {year} {1974})}\BibitemShut
  {NoStop}%
\bibitem [{\citenamefont {Ward}(1999)}]{ward1999hopf}%
  \BibitemOpen
  \bibfield  {author} {\bibinfo {author} {\bibfnamefont {R.}~\bibnamefont
  {Ward}},\ }\bibfield  {title} {\bibinfo {title} {Hopf solitons on s 3 and
  3},\ }\href@noop {} {\bibfield  {journal} {\bibinfo  {journal}
  {Nonlinearity}\ }\textbf {\bibinfo {volume} {12}},\ \bibinfo {pages} {241}
  (\bibinfo {year} {1999})}\BibitemShut {NoStop}%
\bibitem [{\citenamefont {Pontryagin}(1941)}]{Pontryagin}%
  \BibitemOpen
  \bibfield  {author} {\bibinfo {author} {\bibfnamefont {L.}~\bibnamefont
  {Pontryagin}},\ }\bibfield  {title} {\bibinfo {title} {A classification of
  mappings of the three-dimensional complex into the two-dimensional sphere},\
  }\href {http://mi.mathnet.ru/eng/sm6073} {\bibfield  {journal} {\bibinfo
  {journal} {Rec. Math. [Mat. Sbornik] N. S.}\ }\textbf {\bibinfo {volume}
  {9(51)}},\ \bibinfo {pages} {331–363} (\bibinfo {year} {1941})}\BibitemShut
  {NoStop}%
\bibitem [{\citenamefont {Ward}(2018)}]{ward2018hopf}%
  \BibitemOpen
  \bibfield  {author} {\bibinfo {author} {\bibfnamefont {R.}~\bibnamefont
  {Ward}},\ }\bibfield  {title} {\bibinfo {title} {Hopf solitons on compact
  manifolds},\ }\href@noop {} {\bibfield  {journal} {\bibinfo  {journal}
  {Journal of Mathematical Physics}\ }\textbf {\bibinfo {volume} {59}}
  (\bibinfo {year} {2018})}\BibitemShut {NoStop}%
\bibitem [{\citenamefont {Kennedy}(2016)}]{Kennedy16}%
  \BibitemOpen
  \bibfield  {author} {\bibinfo {author} {\bibfnamefont {R.}~\bibnamefont
  {Kennedy}},\ }\bibfield  {title} {\bibinfo {title} {Topological hopf-chern
  insulators and the hopf superconductor},\ }\href
  {https://doi.org/10.1103/PhysRevB.94.035137} {\bibfield  {journal} {\bibinfo
  {journal} {Phys. Rev. B}\ }\textbf {\bibinfo {volume} {94}},\ \bibinfo
  {pages} {035137} (\bibinfo {year} {2016})}\BibitemShut {NoStop}%
\bibitem [{\citenamefont {Jankowski}\ \emph {et~al.}(2024)\citenamefont
  {Jankowski}, \citenamefont {Morris}, \citenamefont {Davoyan}, \citenamefont
  {Bouhon}, \citenamefont {\"Unal},\ and\ \citenamefont
  {Slager}}]{HopfEulerInsulators24}%
  \BibitemOpen
  \bibfield  {author} {\bibinfo {author} {\bibfnamefont {W.~J.}\ \bibnamefont
  {Jankowski}}, \bibinfo {author} {\bibfnamefont {A.~S.}\ \bibnamefont
  {Morris}}, \bibinfo {author} {\bibfnamefont {Z.}~\bibnamefont {Davoyan}},
  \bibinfo {author} {\bibfnamefont {A.}~\bibnamefont {Bouhon}}, \bibinfo
  {author} {\bibfnamefont {F.~N.}\ \bibnamefont {\"Unal}},\ and\ \bibinfo
  {author} {\bibfnamefont {R.-J.}\ \bibnamefont {Slager}},\ }\bibfield  {title}
  {\bibinfo {title} {Non-abelian hopf-euler insulators},\ }\href
  {https://doi.org/10.1103/PhysRevB.110.075135} {\bibfield  {journal} {\bibinfo
   {journal} {Phys. Rev. B}\ }\textbf {\bibinfo {volume} {110}},\ \bibinfo
  {pages} {075135} (\bibinfo {year} {2024})}\BibitemShut {NoStop}%
\bibitem [{\citenamefont {Milnor}\ and\ \citenamefont
  {Weaver}(1997)}]{milnor1997topology}%
  \BibitemOpen
  \bibfield  {author} {\bibinfo {author} {\bibfnamefont {J.}~\bibnamefont
  {Milnor}}\ and\ \bibinfo {author} {\bibfnamefont {D.}~\bibnamefont
  {Weaver}},\ }\href {https://books.google.ne/books?id=ORCnDwAAQBAJ} {\emph
  {\bibinfo {title} {Topology from the Differentiable Viewpoint}}},\ Princeton
  Landmarks in Mathematics and Physics\ (\bibinfo  {publisher} {Princeton
  University Press},\ \bibinfo {year} {1997})\BibitemShut {NoStop}%
\bibitem [{\citenamefont {Huang}(2014)}]{Huang2014}%
  \BibitemOpen
  \bibfield  {author} {\bibinfo {author} {\bibfnamefont {Y.}~\bibnamefont
  {Huang}},\ }\bibfield  {title} {\bibinfo {title} {Bypass attachments and
  homotopy classes of 2-plane fields in contact topology},\ }\href
  {https://doi.org/10.4310/JSG.2014.v12.n3.a7} {\bibfield  {journal} {\bibinfo
  {journal} {Journal of Symplectic Geometry}\ }\textbf {\bibinfo {volume}
  {12}},\ \bibinfo {pages} {599} (\bibinfo {year} {2014})}\BibitemShut
  {NoStop}%
\bibitem [{\citenamefont {Chen}\ \emph {et~al.}(2013)\citenamefont {Chen},
  \citenamefont {Ackerman}, \citenamefont {Alexander}, \citenamefont {Kamien},\
  and\ \citenamefont {Smalyukh}}]{BryanChen2013}%
  \BibitemOpen
  \bibfield  {author} {\bibinfo {author} {\bibfnamefont {B.~G.-g.}\
  \bibnamefont {Chen}}, \bibinfo {author} {\bibfnamefont {P.~J.}\ \bibnamefont
  {Ackerman}}, \bibinfo {author} {\bibfnamefont {G.~P.}\ \bibnamefont
  {Alexander}}, \bibinfo {author} {\bibfnamefont {R.~D.}\ \bibnamefont
  {Kamien}},\ and\ \bibinfo {author} {\bibfnamefont {I.~I.}\ \bibnamefont
  {Smalyukh}},\ }\bibfield  {title} {\bibinfo {title} {Generating the hopf
  fibration experimentally in nematic liquid crystals},\ }\href
  {https://doi.org/10.1103/PhysRevLett.110.237801} {\bibfield  {journal}
  {\bibinfo  {journal} {Phys. Rev. Lett.}\ }\textbf {\bibinfo {volume} {110}},\
  \bibinfo {pages} {237801} (\bibinfo {year} {2013})}\BibitemShut {NoStop}%
\bibitem [{\citenamefont {De~Gennes}\ \emph {et~al.}(1995)\citenamefont
  {De~Gennes}, \citenamefont {Prost},\ and\ \citenamefont
  {Pelcovits}}]{de1995physics}%
  \BibitemOpen
  \bibfield  {author} {\bibinfo {author} {\bibfnamefont {P.-G.}\ \bibnamefont
  {De~Gennes}}, \bibinfo {author} {\bibfnamefont {J.}~\bibnamefont {Prost}},\
  and\ \bibinfo {author} {\bibfnamefont {R.}~\bibnamefont {Pelcovits}},\
  }\href@noop {} {\bibinfo {title} {The physics of liquid crystals}} (\bibinfo
  {year} {1995})\BibitemShut {NoStop}%
\bibitem [{\citenamefont {Jackson}(1999)}]{jackson_classical_1999}%
  \BibitemOpen
  \bibfield  {author} {\bibinfo {author} {\bibfnamefont {J.~D.}\ \bibnamefont
  {Jackson}},\ }\href@noop {} {\emph {\bibinfo {title} {Classical
  Electrodynamics}}},\ \bibinfo {edition} {3rd}\ ed.\ (\bibinfo  {publisher}
  {Wiley},\ \bibinfo {address} {New York, NY},\ \bibinfo {year}
  {1999})\BibitemShut {NoStop}%
\bibitem [{\citenamefont {Zheng}(1994)}]{Zhengtensorreview94}%
  \BibitemOpen
  \bibfield  {author} {\bibinfo {author} {\bibfnamefont {Q.-S.}\ \bibnamefont
  {Zheng}},\ }\bibfield  {title} {\bibinfo {title} {Theory of representations
  for tensor functions—a unified invariant approach to constitutive
  equations},\ }\href {https://doi.org/10.1115/1.3111066} {\bibfield  {journal}
  {\bibinfo  {journal} {Applied Mechanics Reviews}\ }\textbf {\bibinfo {volume}
  {47}},\ \bibinfo {pages} {545} (\bibinfo {year} {1994})}\BibitemShut
  {NoStop}%
\bibitem [{\citenamefont {Landau}\ and\ \citenamefont
  {Lifshitz}(2013)}]{landau2013statistical}%
  \BibitemOpen
  \bibfield  {author} {\bibinfo {author} {\bibfnamefont {L.~D.}\ \bibnamefont
  {Landau}}\ and\ \bibinfo {author} {\bibfnamefont {E.~M.}\ \bibnamefont
  {Lifshitz}},\ }\href@noop {} {\emph {\bibinfo {title} {Statistical physics:
  volume 5}}},\ Vol.~\bibinfo {volume} {5}\ (\bibinfo  {publisher} {Elsevier},\
  \bibinfo {year} {2013})\BibitemShut {NoStop}%
\bibitem [{\citenamefont {Arovas}(2019)}]{arovas2019thermodynamics}%
  \BibitemOpen
  \bibfield  {author} {\bibinfo {author} {\bibfnamefont {D.}~\bibnamefont
  {Arovas}},\ }\href@noop {} {\bibinfo {title} {Lecture notes on thermodynamics
  and statistical mechanics}} (\bibinfo {year} {2019})\BibitemShut {NoStop}%
\bibitem [{\citenamefont {Wu}\ \emph {et~al.}(2025)\citenamefont {Wu},
  \citenamefont {Valenzuela}, \citenamefont {Bowick},\ and\ \citenamefont
  {Smalyukh}}]{WuSmalyukh25}%
  \BibitemOpen
  \bibfield  {author} {\bibinfo {author} {\bibfnamefont {J.-S.}\ \bibnamefont
  {Wu}}, \bibinfo {author} {\bibfnamefont {R.~A.}\ \bibnamefont {Valenzuela}},
  \bibinfo {author} {\bibfnamefont {M.~J.}\ \bibnamefont {Bowick}},\ and\
  \bibinfo {author} {\bibfnamefont {I.~I.}\ \bibnamefont {Smalyukh}},\
  }\bibfield  {title} {\bibinfo {title} {Topological rigidity and non-abelian
  defect junctions in chiral nematic systems with effective biaxial symmetry},\
  }\href {https://doi.org/10.1103/PhysRevX.15.021036} {\bibfield  {journal}
  {\bibinfo  {journal} {Phys. Rev. X}\ }\textbf {\bibinfo {volume} {15}},\
  \bibinfo {pages} {021036} (\bibinfo {year} {2025})}\BibitemShut {NoStop}%
\bibitem [{\citenamefont {Schopohl}\ and\ \citenamefont
  {Sluckin}(1987)}]{SchopohlSluckin87}%
  \BibitemOpen
  \bibfield  {author} {\bibinfo {author} {\bibfnamefont {N.}~\bibnamefont
  {Schopohl}}\ and\ \bibinfo {author} {\bibfnamefont {T.~J.}\ \bibnamefont
  {Sluckin}},\ }\bibfield  {title} {\bibinfo {title} {Defect core structure in
  nematic liquid crystals},\ }\href
  {https://doi.org/10.1103/PhysRevLett.59.2582} {\bibfield  {journal} {\bibinfo
   {journal} {Phys. Rev. Lett.}\ }\textbf {\bibinfo {volume} {59}},\ \bibinfo
  {pages} {2582} (\bibinfo {year} {1987})}\BibitemShut {NoStop}%
\bibitem [{\citenamefont {Di~Fratta}\ \emph {et~al.}(2016)\citenamefont
  {Di~Fratta}, \citenamefont {Robbins}, \citenamefont {Slastikov},\ and\
  \citenamefont {Zarnescu}}]{DiFratta16}%
  \BibitemOpen
  \bibfield  {author} {\bibinfo {author} {\bibfnamefont {G.}~\bibnamefont
  {Di~Fratta}}, \bibinfo {author} {\bibfnamefont {J.~M.}\ \bibnamefont
  {Robbins}}, \bibinfo {author} {\bibfnamefont {V.}~\bibnamefont {Slastikov}},\
  and\ \bibinfo {author} {\bibfnamefont {A.}~\bibnamefont {Zarnescu}},\
  }\bibfield  {title} {\bibinfo {title} {Half-integer point defects in the
  {$Q$}-tensor theory of nematic liquid crystals},\ }\href
  {https://doi.org/10.1007/s00332-015-9271-8} {\bibfield  {journal} {\bibinfo
  {journal} {J. Nonlinear Sci.}\ }\textbf {\bibinfo {volume} {26}},\ \bibinfo
  {pages} {121} (\bibinfo {year} {2016})}\BibitemShut {NoStop}%
\bibitem [{\citenamefont {Wright}\ and\ \citenamefont
  {Mermin}(1989)}]{WrightMermin89}%
  \BibitemOpen
  \bibfield  {author} {\bibinfo {author} {\bibfnamefont {D.~C.}\ \bibnamefont
  {Wright}}\ and\ \bibinfo {author} {\bibfnamefont {N.~D.}\ \bibnamefont
  {Mermin}},\ }\bibfield  {title} {\bibinfo {title} {Crystalline liquids: the
  blue phases},\ }\href {https://doi.org/10.1103/RevModPhys.61.385} {\bibfield
  {journal} {\bibinfo  {journal} {Rev. Mod. Phys.}\ }\textbf {\bibinfo {volume}
  {61}},\ \bibinfo {pages} {385} (\bibinfo {year} {1989})}\BibitemShut
  {NoStop}%
\bibitem [{\citenamefont {Fukuda}\ and\ \citenamefont
  {Zumer}(2011)}]{FukudaZumer11}%
  \BibitemOpen
  \bibfield  {author} {\bibinfo {author} {\bibfnamefont {J.-i.}\ \bibnamefont
  {Fukuda}}\ and\ \bibinfo {author} {\bibfnamefont {S.}~\bibnamefont {Zumer}},\
  }\bibfield  {title} {\bibinfo {title} {Quasi-two-dimensional skyrmion
  lattices in a chiral nematic liquid crystal},\ }\href
  {https://doi.org/10.1038/ncomms1250} {\bibfield  {journal} {\bibinfo
  {journal} {Nature Communications}\ }\textbf {\bibinfo {volume} {2}},\
  \bibinfo {pages} {246} (\bibinfo {year} {2011})}\BibitemShut {NoStop}%
\bibitem [{\citenamefont {J\"anich}(1987)}]{Janich87}%
  \BibitemOpen
  \bibfield  {author} {\bibinfo {author} {\bibfnamefont {K.}~\bibnamefont
  {J\"anich}},\ }\bibfield  {title} {\bibinfo {title} {Topological properties
  of ordinary nematics in 3-space},\ }\href
  {https://doi.org/10.1007/BF00046687} {\bibfield  {journal} {\bibinfo
  {journal} {Acta Applicandae Mathematica}\ }\textbf {\bibinfo {volume} {8}},\
  \bibinfo {pages} {65} (\bibinfo {year} {1987})}\BibitemShut {NoStop}%
\bibitem [{\citenamefont {Bechtluft-Sachs}\ and\ \citenamefont
  {Hien}(1999)}]{SachsHien99}%
  \BibitemOpen
  \bibfield  {author} {\bibinfo {author} {\bibfnamefont {S.}~\bibnamefont
  {Bechtluft-Sachs}}\ and\ \bibinfo {author} {\bibfnamefont {M.}~\bibnamefont
  {Hien}},\ }\bibfield  {title} {\bibinfo {title} {The global defect index},\
  }\href {https://doi.org/10.1007/s002200050587} {\bibfield  {journal}
  {\bibinfo  {journal} {Communications in Mathematical Physics}\ }\textbf
  {\bibinfo {volume} {202}},\ \bibinfo {pages} {403} (\bibinfo {year}
  {1999})}\BibitemShut {NoStop}%
\bibitem [{\citenamefont {Chen}(2012)}]{BryanChenthesis}%
  \BibitemOpen
  \bibfield  {author} {\bibinfo {author} {\bibfnamefont {B.~G.}\ \bibnamefont
  {Chen}},\ }\emph {\bibinfo {title} {Topological defects in nematic and
  smectic liquid crystals}},\ \href
  {https://proxy1.library.virginia.edu/login?url=https://www.proquest.com/dissertations-theses/topological-defects-nematic-smectic-liquid/docview/1019056168/se-2}
  {Ph.D. thesis},\ \bibinfo  {school} {University of Pennsylvania} (\bibinfo
  {year} {2012}),\ \bibinfo {note} {copyright - Database copyright ProQuest
  LLC; ProQuest does not claim copyright in the individual underlying works;
  Last updated - 2023-03-04}\BibitemShut {NoStop}%
\bibitem [{\citenamefont {Poincar{\'e}}(1904)}]{Poincare1904}%
  \BibitemOpen
  \bibfield  {author} {\bibinfo {author} {\bibfnamefont {H.}~\bibnamefont
  {Poincar{\'e}}},\ }\bibfield  {title} {\bibinfo {title} {Cinqui{\`e}me
  compl{\'e}ment {\`a} l'analysis situs},\ }\href
  {https://doi.org/10.1007/BF03014091} {\bibfield  {journal} {\bibinfo
  {journal} {Rendiconti del Circolo Matematico di Palermo}\ }\textbf {\bibinfo
  {volume} {18}},\ \bibinfo {pages} {45} (\bibinfo {year} {1904})}\BibitemShut
  {NoStop}%
\bibitem [{\citenamefont {Perelman}(2002)}]{Perelman2002}%
  \BibitemOpen
  \bibfield  {author} {\bibinfo {author} {\bibfnamefont {G.}~\bibnamefont
  {Perelman}},\ }\href@noop {} {\bibinfo {title} {The entropy formula for the
  {R}icci flow and its geometric applications}} (\bibinfo {year} {2002}),\
  \Eprint {https://arxiv.org/abs/math/0211159} {arXiv:math/0211159 [math.DG]}
  \BibitemShut {NoStop}%
\bibitem [{\citenamefont {Perelman}(2003{\natexlab{a}})}]{Perelman2003a}%
  \BibitemOpen
  \bibfield  {author} {\bibinfo {author} {\bibfnamefont {G.}~\bibnamefont
  {Perelman}},\ }\href@noop {} {\bibinfo {title} {Ricci flow with surgery on
  three-manifolds}} (\bibinfo {year} {2003}{\natexlab{a}}),\ \Eprint
  {https://arxiv.org/abs/math/0303109} {arXiv:math/0303109 [math.DG]}
  \BibitemShut {NoStop}%
\bibitem [{\citenamefont {Perelman}(2003{\natexlab{b}})}]{Perelman2003b}%
  \BibitemOpen
  \bibfield  {author} {\bibinfo {author} {\bibfnamefont {G.}~\bibnamefont
  {Perelman}},\ }\href@noop {} {\bibinfo {title} {Finite extinction time for
  the solutions to the {R}icci flow on certain three-manifolds}} (\bibinfo
  {year} {2003}{\natexlab{b}}),\ \Eprint {https://arxiv.org/abs/math/0307245}
  {arXiv:math/0307245 [math.DG]} \BibitemShut {NoStop}%
\bibitem [{\citenamefont {Skyrme}(1962)}]{SKYRME1962556}%
  \BibitemOpen
  \bibfield  {author} {\bibinfo {author} {\bibfnamefont {T.~H.~R.}\
  \bibnamefont {Skyrme}},\ }\bibfield  {title} {\bibinfo {title} {A unified
  field theory of mesons and baryons},\ }\href
  {https://doi.org/https://doi.org/10.1016/0029-5582(62)90775-7} {\bibfield
  {journal} {\bibinfo  {journal} {Nuclear Physics}\ }\textbf {\bibinfo {volume}
  {31}},\ \bibinfo {pages} {556} (\bibinfo {year} {1962})}\BibitemShut
  {NoStop}%
\bibitem [{\citenamefont {Faddeev}(1976)}]{faddeev1976some}%
  \BibitemOpen
  \bibfield  {author} {\bibinfo {author} {\bibfnamefont {L.}~\bibnamefont
  {Faddeev}},\ }\bibfield  {title} {\bibinfo {title} {Some comments on the
  many-dimensional solitons},\ }\href@noop {} {\bibfield  {journal} {\bibinfo
  {journal} {Letters in Mathematical Physics}\ }\textbf {\bibinfo {volume}
  {1}},\ \bibinfo {pages} {289} (\bibinfo {year} {1976})}\BibitemShut {NoStop}%
\bibitem [{\citenamefont {Manton}\ and\ \citenamefont
  {Ruback}(1986)}]{manton1986skyrmions}%
  \BibitemOpen
  \bibfield  {author} {\bibinfo {author} {\bibfnamefont {N.}~\bibnamefont
  {Manton}}\ and\ \bibinfo {author} {\bibfnamefont {P.}~\bibnamefont
  {Ruback}},\ }\bibfield  {title} {\bibinfo {title} {Skyrmions in flat space
  and curved space},\ }\href@noop {} {\bibfield  {journal} {\bibinfo  {journal}
  {Physics Letters B}\ }\textbf {\bibinfo {volume} {181}},\ \bibinfo {pages}
  {137} (\bibinfo {year} {1986})}\BibitemShut {NoStop}%
\bibitem [{\citenamefont {Manton}(1987)}]{manton1987geometry}%
  \BibitemOpen
  \bibfield  {author} {\bibinfo {author} {\bibfnamefont {N.}~\bibnamefont
  {Manton}},\ }\bibfield  {title} {\bibinfo {title} {Geometry of skyrmions},\
  }\href@noop {} {\bibfield  {journal} {\bibinfo  {journal} {Communications in
  Mathematical Physics}\ }\textbf {\bibinfo {volume} {111}},\ \bibinfo {pages}
  {469} (\bibinfo {year} {1987})}\BibitemShut {NoStop}%
\bibitem [{\citenamefont {Harland}(2014)}]{harland2014topological}%
  \BibitemOpen
  \bibfield  {author} {\bibinfo {author} {\bibfnamefont {D.}~\bibnamefont
  {Harland}},\ }\bibfield  {title} {\bibinfo {title} {Topological energy bounds
  for the skyrme and faddeev models with massive pions},\ }\href@noop {}
  {\bibfield  {journal} {\bibinfo  {journal} {Physics Letters B}\ }\textbf
  {\bibinfo {volume} {728}},\ \bibinfo {pages} {518} (\bibinfo {year}
  {2014})}\BibitemShut {NoStop}%
\bibitem [{\citenamefont {Adam}\ and\ \citenamefont
  {Wereszczynski}(2014)}]{adam2014topological}%
  \BibitemOpen
  \bibfield  {author} {\bibinfo {author} {\bibfnamefont {C.}~\bibnamefont
  {Adam}}\ and\ \bibinfo {author} {\bibfnamefont {A.}~\bibnamefont
  {Wereszczynski}},\ }\bibfield  {title} {\bibinfo {title} {Topological energy
  bounds in generalized skyrme models},\ }\href@noop {} {\bibfield  {journal}
  {\bibinfo  {journal} {Physical Review D}\ }\textbf {\bibinfo {volume} {89}},\
  \bibinfo {pages} {065010} (\bibinfo {year} {2014})}\BibitemShut {NoStop}%
\bibitem [{\citenamefont {Klebanov}(1985)}]{KLEBANOV1985133}%
  \BibitemOpen
  \bibfield  {author} {\bibinfo {author} {\bibfnamefont {I.}~\bibnamefont
  {Klebanov}},\ }\bibfield  {title} {\bibinfo {title} {Nuclear matter in the
  skyrme model},\ }\href
  {https://doi.org/https://doi.org/10.1016/0550-3213(85)90068-9} {\bibfield
  {journal} {\bibinfo  {journal} {Nuclear Physics B}\ }\textbf {\bibinfo
  {volume} {262}},\ \bibinfo {pages} {133} (\bibinfo {year}
  {1985})}\BibitemShut {NoStop}%
\bibitem [{\citenamefont {Kugler}\ and\ \citenamefont
  {Shtrikman}(1989)}]{kugler1989skyrmion}%
  \BibitemOpen
  \bibfield  {author} {\bibinfo {author} {\bibfnamefont {M.}~\bibnamefont
  {Kugler}}\ and\ \bibinfo {author} {\bibfnamefont {S.}~\bibnamefont
  {Shtrikman}},\ }\bibfield  {title} {\bibinfo {title} {Skyrmion crystals and
  their symmetries},\ }\href {https://doi.org/10.1103/PhysRevD.40.3421}
  {\bibfield  {journal} {\bibinfo  {journal} {Phys. Rev. D}\ }\textbf {\bibinfo
  {volume} {40}},\ \bibinfo {pages} {3421} (\bibinfo {year}
  {1989})}\BibitemShut {NoStop}%
\bibitem [{\citenamefont {Castillejo}\ \emph {et~al.}(1989)\citenamefont
  {Castillejo}, \citenamefont {Jones}, \citenamefont {Jackson}, \citenamefont
  {Verbaarschot},\ and\ \citenamefont {Jackson}}]{CASTILLEJO1989801}%
  \BibitemOpen
  \bibfield  {author} {\bibinfo {author} {\bibfnamefont {L.}~\bibnamefont
  {Castillejo}}, \bibinfo {author} {\bibfnamefont {P.}~\bibnamefont {Jones}},
  \bibinfo {author} {\bibfnamefont {A.}~\bibnamefont {Jackson}}, \bibinfo
  {author} {\bibfnamefont {J.}~\bibnamefont {Verbaarschot}},\ and\ \bibinfo
  {author} {\bibfnamefont {A.}~\bibnamefont {Jackson}},\ }\bibfield  {title}
  {\bibinfo {title} {Dense skyrmion systems},\ }\href
  {https://doi.org/https://doi.org/10.1016/0375-9474(89)90161-9} {\bibfield
  {journal} {\bibinfo  {journal} {Nuclear Physics A}\ }\textbf {\bibinfo
  {volume} {501}},\ \bibinfo {pages} {801} (\bibinfo {year}
  {1989})}\BibitemShut {NoStop}%
\bibitem [{\citenamefont {Machon}\ and\ \citenamefont
  {Alexander}(2016)}]{MachonGareth2016}%
  \BibitemOpen
  \bibfield  {author} {\bibinfo {author} {\bibfnamefont {T.}~\bibnamefont
  {Machon}}\ and\ \bibinfo {author} {\bibfnamefont {G.~P.}\ \bibnamefont
  {Alexander}},\ }\bibfield  {title} {\bibinfo {title} {Global defect topology
  in nematic liquid crystals},\ }\href {https://doi.org/10.1098/rspa.2016.0265}
  {\bibfield  {journal} {\bibinfo  {journal} {Proceedings of the Royal Society
  A: Mathematical, Physical and Engineering Sciences}\ }\textbf {\bibinfo
  {volume} {472}},\ \bibinfo {pages} {20160265} (\bibinfo {year}
  {2016})}\BibitemShut {NoStop}%
\bibitem [{\citenamefont {Olum}(1953)}]{Olum53}%
  \BibitemOpen
  \bibfield  {author} {\bibinfo {author} {\bibfnamefont {P.}~\bibnamefont
  {Olum}},\ }\bibfield  {title} {\bibinfo {title} {Mappings of manifolds and
  the notion of degree},\ }\href {http://www.jstor.org/stable/1969748}
  {\bibfield  {journal} {\bibinfo  {journal} {Annals of Mathematics}\ }\textbf
  {\bibinfo {volume} {58}},\ \bibinfo {pages} {458} (\bibinfo {year}
  {1953})}\BibitemShut {NoStop}%
\bibitem [{\citenamefont {Olive}\ \emph
  {et~al.}(2022{\natexlab{a}})\citenamefont {Olive}, \citenamefont {Kolev},
  \citenamefont {Desmorat},\ and\ \citenamefont
  {Desmorat}}]{olive2022characterization}%
  \BibitemOpen
  \bibfield  {author} {\bibinfo {author} {\bibfnamefont {M.}~\bibnamefont
  {Olive}}, \bibinfo {author} {\bibfnamefont {B.}~\bibnamefont {Kolev}},
  \bibinfo {author} {\bibfnamefont {R.}~\bibnamefont {Desmorat}},\ and\
  \bibinfo {author} {\bibfnamefont {B.}~\bibnamefont {Desmorat}},\ }\bibfield
  {title} {\bibinfo {title} {Characterization of the symmetry class of an
  elasticity tensor using polynomial covariants},\ }\href@noop {} {\bibfield
  {journal} {\bibinfo  {journal} {Mathematics and Mechanics of Solids}\
  }\textbf {\bibinfo {volume} {27}},\ \bibinfo {pages} {144} (\bibinfo {year}
  {2022}{\natexlab{a}})}\BibitemShut {NoStop}%
\bibitem [{\citenamefont {Olive}\ \emph
  {et~al.}(2022{\natexlab{b}})\citenamefont {Olive}, \citenamefont {Kolev},
  \citenamefont {Desmorat},\ and\ \citenamefont {Desmorat}}]{olive2022erratum}%
  \BibitemOpen
  \bibfield  {author} {\bibinfo {author} {\bibfnamefont {M.}~\bibnamefont
  {Olive}}, \bibinfo {author} {\bibfnamefont {B.}~\bibnamefont {Kolev}},
  \bibinfo {author} {\bibfnamefont {R.}~\bibnamefont {Desmorat}},\ and\
  \bibinfo {author} {\bibfnamefont {B.}~\bibnamefont {Desmorat}},\ }\bibfield
  {title} {\bibinfo {title} {Erratum, characterization of the symmetry class of
  an elasticity tensor using polynomial covariants},\ }\href@noop {} {\bibfield
   {journal} {\bibinfo  {journal} {Mathematics and Mechanics of Solids}\
  }\textbf {\bibinfo {volume} {27}},\ \bibinfo {pages} {2751} (\bibinfo {year}
  {2022}{\natexlab{b}})}\BibitemShut {NoStop}%
\bibitem [{\citenamefont {Smith}\ and\ \citenamefont
  {Bao}(1997)}]{smith1997isotropic}%
  \BibitemOpen
  \bibfield  {author} {\bibinfo {author} {\bibfnamefont {G.}~\bibnamefont
  {Smith}}\ and\ \bibinfo {author} {\bibfnamefont {G.}~\bibnamefont {Bao}},\
  }\bibfield  {title} {\bibinfo {title} {Isotropic invariants of traceless
  symmetric tensors of orders three and four},\ }\href
  {https://doi.org/10.1016/S0020-7225(97)00048-7} {\bibfield  {journal}
  {\bibinfo  {journal} {International Journal of Engineering Science}\ }\textbf
  {\bibinfo {volume} {35}},\ \bibinfo {pages} {1457} (\bibinfo {year}
  {1997})}\BibitemShut {NoStop}%
\bibitem [{\citenamefont {Chen}\ \emph {et~al.}(2019)\citenamefont {Chen},
  \citenamefont {Hu}, \citenamefont {Qi},\ and\ \citenamefont
  {Zou}}]{chen2019irreducible}%
  \BibitemOpen
  \bibfield  {author} {\bibinfo {author} {\bibfnamefont {Y.}~\bibnamefont
  {Chen}}, \bibinfo {author} {\bibfnamefont {S.}~\bibnamefont {Hu}}, \bibinfo
  {author} {\bibfnamefont {L.}~\bibnamefont {Qi}},\ and\ \bibinfo {author}
  {\bibfnamefont {W.}~\bibnamefont {Zou}},\ }\bibfield  {title} {\bibinfo
  {title} {Irreducible function bases of isotropic invariants of a third order
  three-dimensional symmetric and traceless tensor},\ }\href
  {https://doi.org/10.1007/s11464-019-0748-x} {\bibfield  {journal} {\bibinfo
  {journal} {Frontiers of Mathematics in China}\ }\textbf {\bibinfo {volume}
  {14}},\ \bibinfo {pages} {1} (\bibinfo {year} {2019})}\BibitemShut {NoStop}%
\bibitem [{\citenamefont {Frank}(1958)}]{frank1958liquid}%
  \BibitemOpen
  \bibfield  {author} {\bibinfo {author} {\bibfnamefont {F.~C.}\ \bibnamefont
  {Frank}},\ }\bibfield  {title} {\bibinfo {title} {I. liquid crystals. on the
  theory of liquid crystals},\ }\href@noop {} {\bibfield  {journal} {\bibinfo
  {journal} {Discussions of the Faraday Society}\ }\textbf {\bibinfo {volume}
  {25}},\ \bibinfo {pages} {19} (\bibinfo {year} {1958})}\BibitemShut {NoStop}%
\bibitem [{\citenamefont {Penzenstadler}\ and\ \citenamefont
  {Trebin}(1989)}]{penzenstadler1989fine}%
  \BibitemOpen
  \bibfield  {author} {\bibinfo {author} {\bibfnamefont {E.}~\bibnamefont
  {Penzenstadler}}\ and\ \bibinfo {author} {\bibfnamefont {H.-R.}\ \bibnamefont
  {Trebin}},\ }\bibfield  {title} {\bibinfo {title} {Fine structure of point
  defects and soliton decay in nematic liquid crystals},\ }\href
  {https://doi.org/10.1051/jphys:019890050090102700} {\bibfield  {journal}
  {\bibinfo  {journal} {J. Phys. France}\ }\textbf {\bibinfo {volume} {50}},\
  \bibinfo {pages} {1027} (\bibinfo {year} {1989})}\BibitemShut {NoStop}%
\bibitem [{\citenamefont {Brouwer}\ and\ \citenamefont
  {Popoviciu}(2010)}]{brouwer2010decimic}%
  \BibitemOpen
  \bibfield  {author} {\bibinfo {author} {\bibfnamefont {A.~E.}\ \bibnamefont
  {Brouwer}}\ and\ \bibinfo {author} {\bibfnamefont {M.}~\bibnamefont
  {Popoviciu}},\ }\bibfield  {title} {\bibinfo {title} {The invariants of the
  binary decimic},\ }\href {https://doi.org/10.1016/j.jsc.2010.03.002}
  {\bibfield  {journal} {\bibinfo  {journal} {J. Symbolic Comput.}\ }\textbf
  {\bibinfo {volume} {45}},\ \bibinfo {pages} {837} (\bibinfo {year}
  {2010})}\BibitemShut {NoStop}%
\bibitem [{\citenamefont {Yuan}\ \emph
  {et~al.}(2026{\natexlab{b}})\citenamefont {Yuan}, \citenamefont {Pan},\ and\
  \citenamefont {Wu}}]{yuan2026spin}%
  \BibitemOpen
  \bibfield  {author} {\bibinfo {author} {\bibfnamefont {J.-K.}\ \bibnamefont
  {Yuan}}, \bibinfo {author} {\bibfnamefont {Z.}~\bibnamefont {Pan}},\ and\
  \bibinfo {author} {\bibfnamefont {C.}~\bibnamefont {Wu}},\ }\bibfield
  {title} {\bibinfo {title} {Spin quadrupolar orders in $d$-wave unconventional
  magnetism},\ }\href@noop {} {\bibfield  {journal} {\bibinfo  {journal}
  {arXiv:2605.09499}\ } (\bibinfo {year} {2026}{\natexlab{b}})}\BibitemShut
  {NoStop}%
\end{thebibliography}%
\end{document}